%% file: main.tex
\documentclass[a4paper,12pt]{article}

\usepackage[margin=1.2in]{geometry}
\usepackage[dvipdfmx]{graphicx}
\graphicspath{{figures/}}
\usepackage{amssymb}
\usepackage[utf8]{inputenc}
\usepackage[T1]{fontenc}
\usepackage{newunicodechar}
\newunicodechar{ψ}{\ensuremath{\psi}}
\newunicodechar{̄}{\={\ }}
\newunicodechar{π}{\ensuremath{\pi}}
\usepackage{color}
\usepackage{multirow}
\usepackage{arydshln}
\usepackage{microtype}              %
\usepackage{lineno}                 % remove before submission 
\usepackage{microtype}
\usepackage{xurl}
\usepackage{amsmath}
\usepackage{breqn}
\usepackage{bm}
\usepackage{ascmac}
\usepackage{tcolorbox}
\usepackage{wrapfig}
\usepackage{url}
\usepackage{threeparttable}
\usepackage{float}
\usepackage{subfig}

\usepackage[
    backend=biber,
    sorting=none,
    style=phys,
    eprint=true,
    refsegment=section
]{biblatex}

\DeclareSourcemap{
  \maps[datatype=bibtex]{
    \map[overwrite=false]{
      \step[fieldsource=note]
      \step[fieldset=addendum, origfieldval, final]
      \step[fieldset=note, null]
    }
  }
}
\usepackage{suffix}

\newcommand\chapterauthor[1]{\authortoc{#1}\printchapterauthor{#1}}
\WithSuffix\newcommand\chapterauthor*[1]{\printchapterauthor{#1}}

\makeatletter
\newcommand{\printchapterauthor}[1]{%
  {\parindent0pt\vspace*{0pt}% <- tuned from -25pt
  \linespread{1.1}\normalsize\centering#1% <- tuned from large, \scshape removed, \centering added
  \par\nobreak\vspace*{25pt}}% tuned from 35pt
  \@afterheading%
}
\newcommand{\authortoc}[1]{%
  \addtocontents{toc}{\vskip0pt}% <-tuned from -10pt
  \addtocontents{toc}{%
    \protect\contentsline{chapter}%
    {\raggedleft\mdseries\protect\footnotesize#1}{}{}}% tuned from scriptsize, \scshape removed, \hskip1.3em removed, \raggedleft added
  \addtocontents{toc}{\vskip5pt}%
}

\makeatother
\usepackage[noblocks]{authblk}

\usepackage{hyperref}
\hypersetup{
    linktocpage=true,
    hidelinks,
    colorlinks=false,
    citebordercolor=black,
    linkbordercolor=black,
    urlbordercolor=black,
}

\begin{document}

%=====================================================
% Title Page
%=====================================================

\begin{titlepage}
\centering

{\Large J-PARC Hadron Experimental Facility Extension Project \par}
\vspace{1.0cm}

{\huge \bfseries J-PARC K10 Yellow Report 2026 \par}
\vspace{1.5cm}

{\Large How Do Quarks Make Hadrons?\\
Exploring Non-Perturbative QCD through Multi-Strangeness Hadron Physics \par}
\vspace{1cm}

%{A scientific vision for systematic spectroscopy and interaction studies of multi-strangeness hadrons at the extended J-PARC Hadron Experimental Facility
%\par}
%\vspace{2cm}

{\large The J-PARC K10 Collaboration \par}
\vfill

{\large \today \par}

\clearpage
\input{author}

\end{titlepage}

\newpage
%==================================================================%
\section*{\centering Preface}
%==================================================================%

Towards the realization of the extension of the Hadron Experimental Facility at J-PARC, this Yellow Report summarizes the scientific opportunities of the K10 beamline and its potential impact on future hadron physics.

The extension project has been extensively discussed within the particle and nuclear physics communities in Japan since the early stages of J-PARC construction.
Within the user community of the Hadron Experimental Facility, the Hadron Hall Users' Association (HUA) has played a central role in organizing discussions on the facility extension.
To further accelerate the development of key physics programs, a dedicated Task Force was established in 2020.
These efforts led to the publication of the Third White Paper in 2021~\cite{HEFexWP}.

Among the major research directions identified through these community activities, the K10 beamline has emerged as a key project for the extended facility.
The K10 program places multi-strangeness hadron physics at its scientific core while providing a broader experimental platform for hadron spectroscopy, hadron interactions, and studies of hadron structure.

This Yellow Report presents the scientific motivations, physics opportunities, and experimental concept of the K10 beamline.
It summarizes the current understanding of the physics case, the expected experimental capabilities, and the broader international context of the project.
The document builds on the physics discussions presented in the Third White Paper and on subsequent studies of beamline concepts and detector developments. It has been further enriched through a series of workshops and community discussions.

The purpose of this document is to provide a community-driven scientific vision for the K10 program and a common basis for its further development within the newly established K10 Collaboration, toward the realization of the beamline at the extended Hadron Experimental Facility.

\clearpage
%==================================================================%
\begin{abstract}
%==================================================================%

Understanding how hadronic matter emerges from quarks and gluons through Quantum Chromodynamics (QCD) is one of the central challenges of modern nuclear and particle physics.
Although QCD is established as the fundamental theory of strong interactions, the mechanisms governing confinement, hadron structure, and the emergence of effective degrees of freedom remain incompletely understood.

The J-PARC Hadron Experimental Facility has played a major role in exploring these questions through experiments using high-intensity hadron beams.
To further extend its scientific reach toward unexplored regions of hadron physics, the K10 beamline is proposed as part of the extension project of the Hadron Experimental Facility.
The K10 beamline is designed to provide high-intensity, high-momentum-separated kaon and other secondary hadron beams for next-generation hadron physics experiments.

The K10 program places multi-strangeness hadron physics at its scientific core.
Systematic studies of multi-strange baryons and baryon--baryon interactions involving strange quarks provide powerful probes of intrinsic quark dynamics, spin-dependent interactions, and possible diquark correlations.
In multi-strangeness systems, reduced meson-cloud effects are expected to provide cleaner access to the underlying quark dynamics.

In particular, systematic spectroscopy of excited $\Xi$ and $\Omega$ baryons will probe the effective degrees of freedom governing baryon structure, while studies of the $\Omega N$ interaction will extend our knowledge of hadronic forces into the multi-strangeness sector and provide new input relevant to dense hadronic matter.
Beyond this core program, the unique beam capabilities of K10 will enable a broader range of studies in hadron spectroscopy, hadron structure, exotic hadrons, antiproton-induced reactions, and related areas of hadron physics.

This Yellow Report summarizes the scientific motivations and physics opportunities of the K10 program, together with the conceptual design, ongoing optimization, and development of the beamline and experimental systems.
It also discusses the international context of K10 and its role as a future experimental platform for systematic studies of hadron structure and non-perturbative QCD.

\end{abstract}
%==================================================================%

\clearpage

\tableofcontents

\clearpage

\pagenumbering{arabic}

%=====================================================%
\section{Introduction and Scientific Vision}
%=====================================================%

%%%%%%%%%%%%%%%%%%%%%%%%%%%%%%%%%%%%%%%%%%%%%%%%%%%%%%%%%%%%%%%%%%%%%
\subsection{Hadron Physics at J-PARC}

Understanding how quarks and gluons generate the rich structure of hadronic matter is one of the central goals of modern nuclear and particle physics.
Although Quantum Chromodynamics (QCD) is established as the fundamental theory of strong interactions, the mechanisms responsible for confinement, hadron mass generation, and the emergence of composite many-body systems remain incompletely understood.

As the universe cooled from the early quark--gluon phase, quarks and gluons became confined into hadrons, which subsequently formed nuclei and the diverse forms of matter observed today.
Understanding how the fundamental degrees of freedom of QCD are reorganized into hadrons and how effective degrees of freedom emerge at different length and energy scales is therefore essential for describing the origin and evolution of strongly interacting matter.
Hadron spectroscopy and hadron--hadron interactions provide direct experimental access to these non-perturbative phenomena.

The Hadron Experimental Facility (HEF) at the Japan Proton Accelerator Research Complex (J-PARC) has played a central role in addressing these questions through high-intensity hadron beam experiments.
The HEF provides intense secondary beams of pions, kaons, antiprotons, and muons, enabling precision studies of hadron spectroscopy, hadron interactions, hypernuclear systems, and rare strangeness-related processes. To reap the full benefits of modern high-precision electromagnetic data, new high-statistics data from measurements with meson beams, including good angle and energy coverage for a wide range of reactions, are critically needed to advance our knowledge in baryon and meson spectroscopy and other related areas of hadron physics~\cite{Briscoe:2015qia}.

Over the past decade, experiments at the HEF have produced important results in hypernuclear physics, searches for exotic hadronic states, and rare kaon decays.
These studies have advanced our understanding of strong interactions, hadronic matter, and fundamental symmetries.

Despite these advances, many fundamental questions remain unresolved.
Addressing them requires both higher-precision measurements and access to previously unexplored regions of hadron physics.
In particular, systematic studies of multi-strangeness baryons and hadronic interactions involving strange quarks require high-intensity, high-momentum, particle-separated hadron beams beyond the capabilities of the current facility.

To further extend the scientific reach of the HEF, an extension of the facility has been proposed~\cite{HEFexWP}.
The extension project introduces new production targets and additional beamlines, enabling a new generation of experiments with significantly enhanced capabilities.
Within this framework, the K10 beamline is designed to provide high-momentum-separated kaon and other secondary hadron beams up to 10~GeV/$c$, enabling systematic studies of multi-strangeness hadrons together with a broader program of hadron physics.

%%%%%%%%%%%%%%%%%%%%%%%%%%%%%%%%%%%%%%%%%%%%%%%%%%%%%%%%%%%%%%%%%
\subsection{Physics Scope of the K10 Beamline}

The K10 beamline is designed to provide a new experimental platform for exploring how hadron structure and strongly interacting matter emerge from QCD.

A central scientific driver of the K10 program is the systematic study of multi-strangeness hadrons and baryon--baryon interactions involving strange quarks using high-intensity separated kaon beams.
Particular emphasis is placed on:
\begin{itemize}
    \item Systematic spectroscopy of $\Xi$ and $\Omega$ baryons,
    \item Investigation of the flavor dependence of baryon excitation spectra,
    \item Study of diquark correlations and effective degrees of freedom,
    \item Exploration of spin-dependent interactions, including spin-orbit forces,
    \item Investigation of the $\Omega N$ interaction and its connection to dense hadronic matter.
\end{itemize}

The spectroscopy of multi-strangeness baryons provides a particularly powerful probe of non-perturbative QCD.
Compared with non-strange baryons, meson-cloud effects are expected to be reduced, allowing cleaner access to intrinsic quark dynamics and spin-dependent interactions.
In particular, systematic studies of excited $\Xi$ and $\Omega$ baryons provide an opportunity to investigate how effective degrees of freedom emerge from QCD and govern baryon structure.

Beyond this core program, the high-intensity, high-momentum secondary hadron beams available at K10 will enable a broader range of studies in hadron physics.
These include studies of exotic hadrons, hadron structure, physics with antiproton and antideuteron beams, and other topics in hadron spectroscopy and reaction dynamics that exploit the capabilities of high-energy fixed-target hadron reactions.

The K10 program is also strongly complementary to the planned $\pi20$ beamline, which focuses primarily on charmed baryon spectroscopy.
Together, these beamlines will provide a broad experimental framework for exploring hadron structure and non-perturbative QCD across different flavor sectors at the extended J-PARC Hadron Experimental Facility.

%%%%%%%%%%%%%%%%%%%%%%%%%%%%%%%%%%%%%%%%%%%%%%%%%%%%%%%%%%%%%%%%
\subsection{Why K10?}

The K10 beamline provides experimental capabilities that are difficult to achieve at existing hadron physics facilities.
Its combination of high-intensity separated hadron beams, broad momentum coverage up to 10~GeV/$c$, and fixed-target experiments with missing-mass and exclusive measurements opens new opportunities for systematic studies of hadron structure and interactions.
In particular, high-intensity separated kaon beams provide direct access to multi-strangeness baryons and baryon--baryon systems that are difficult to investigate using other experimental approaches.

In recent years, major progress in hadron spectroscopy has been achieved worldwide using complementary experimental approaches.
Experiments such as Belle~II and LHCb have discovered many new hadronic states through high-statistics studies of hadron production and decay, while experiments at Jefferson Lab have advanced baryon and meson spectroscopy using electromagnetic probes.
These approaches have greatly expanded the spectroscopy landscape, but systematic studies of multi-strangeness baryons remain experimentally challenging.
Production cross sections are often poorly known, spin-parity assignments remain uncertain for many states, and states with small branching fractions or complicated decay modes can be difficult to establish.

The K10 program offers a complementary approach based on direct production with separated kaon beams and missing-mass techniques.
This enables systematic access to baryon spectra and absolute production cross sections without requiring the reconstruction of specific decay chains.
This capability is particularly important for the systematic exploration of excited $\Xi$ and $\Omega$ baryons, whose production rates and decay properties remain poorly known.
High-momentum kaon beams are also essential for accessing baryon--baryon systems involving multiple strange quarks.

Beyond this core multi-strangeness program, the availability of high-intensity, high-momentum secondary hadron beams will enable a broader range of fixed-target studies.
These include studies of exotic hadrons, hadron structure, physics with antiproton and antideuteron beams, and other topics in hadron spectroscopy and reaction dynamics.
K10 will therefore provide not only a dedicated capability for multi-strangeness physics but also a versatile experimental platform for a broader hadron physics program.

The scientific timing of the K10 program is also favorable.
Recent developments in lattice QCD and other theoretical approaches have substantially improved predictions for hadron spectra and hadron--hadron interactions, including possible bound states in the $\Omega N$ system.
At the same time, the extension of the J-PARC Hadron Experimental Facility provides a realistic opportunity to establish a next-generation hadron physics program with capabilities complementary to those of existing facilities worldwide.

The K10 beamline, therefore, provides a timely opportunity to advance systematic studies of multi-strangeness hadron physics while establishing a broader experimental platform for exploring the structure and dynamics of strongly interacting matter.

%%%%%%%%%%%%%%%%%%%%%%%%%%%%%%%%%%%%%%%%%%%%%%%%%%%%%%%%%%%%%%%%%
\subsection{Scientific Impact of the K10 Program}

The scientific impact of the K10 program extends beyond the observation of individual hadronic states or interactions.
By establishing systematic experimental information in sectors that remain poorly explored, K10 will provide new benchmarks for understanding non-perturbative QCD and for testing theoretical descriptions of hadron structure.

Systematic spectroscopy of multi-strangeness baryons will reveal patterns in excitation energies, quantum numbers, and flavor dependence that cannot be established from isolated measurements.
Such information will provide stringent constraints on constituent-quark models, lattice QCD calculations, and other approaches to hadron structure, and will help clarify which effective degrees of freedom are relevant in different flavor sectors.

Measurements of baryon--baryon interactions in the strangeness sector will extend our knowledge of hadronic forces beyond the nucleon sector.
In particular, experimental information on interactions involving multi-strangeness baryons will provide important input for understanding strange hadronic systems and the role of strangeness in dense hadronic matter.

More broadly, K10 will expand the experimental landscape of hadron physics by providing access to reactions and observables that are difficult to study at collider and electromagnetic facilities.
The resulting data will complement measurements from other major hadron-physics facilities and contribute to a more unified understanding of hadron structure and strong-interaction dynamics across different flavor sectors.

Through these contributions, the K10 program is expected to provide a lasting experimental foundation for exploring non-perturbative QCD and the emergence of hadronic matter.

%%%%%%%%%%%%%%%%%%%%%%%%%%%%%%%%%%%%%%%%%%%%%%%%%%%%%%%%%%%%%%%%%%%
\subsection{Historical Context and Community Activities}

The scientific opportunities associated with the extension of the J-PARC Hadron Experimental Facility have been discussed continuously since the early stages of J-PARC construction.
Within the HEF user community, the Hadron Hall Users' Association (HUA) has played a central role in coordinating discussions on the future development of the facility and in identifying key physics programs for the extended experimental hall.

To accelerate these activities and strengthen the physics case for the extension project, HUA established a dedicated Task Force in 2020.
The Task Force promoted extensive discussions on strangeness nuclear physics, hadron spectroscopy, and flavor physics, along with future beamline concepts required for next-generation experiments.

These efforts led to the publication of the Third White Paper in 2021~\cite{HEFexWP}, which summarized the scientific motivations and conceptual opportunities of the extension project.
Among the major beamline concepts proposed in the White Paper, the K10 beamline emerged as one of the key projects for future hadron physics at J-PARC.
Following these activities, the K10 Collaboration was formally established in October 2026 to coordinate the further development of the physics program, beamline, and experimental systems.

The present Yellow Report further develops the K10 program by incorporating recent progress in beamline studies and detector developments, together with physics ideas developed through a series of workshops and community discussions.
It provides a common scientific basis for the K10 Collaboration and summarizes the scientific motivations, experimental opportunities, and prospects of the K10 beamline as a key component of the extended Hadron Experimental Facility.

\clearpage
%=====================================================%
\section{Physics Opportunities at K10} \label{sec:k10program}
%=====================================================%

Building on the scientific motivation outlined in the previous chapter, this chapter presents the physics opportunities enabled by the K10 beamline.

The core program centers on multi-strangeness hadron physics, including the spectroscopy of excited $\Xi$ and $\Omega$ baryons and studies of baryon--baryon interactions in the strangeness sector.
At the same time, the high-intensity, high-momentum secondary hadron beams available at K10 enable a broader physics program, including studies of exotic hadrons, hadron structure, physics with antiproton and antideuteron beams, and other topics in hadron spectroscopy and reaction dynamics.

The following sections first summarize the key physics questions and experimental strategy and then describe the principal physics programs envisioned for K10.

%%%%%%%%%%%%%%%%%%%%%%%%%%%%%%%%%%%%%%%%%%%%%%%%%%%%%%%%%%%%%%%%%%%
\subsection{Physics Background and Open Questions} \label{sec:keyquestions}

Despite major progress in hadron physics, the structure and dynamics of baryons remain incompletely understood in the non-perturbative regime of QCD.
In particular, the emergence of effective degrees of freedom, the role of quark correlations, and the flavor dependence of baryon structure remain open questions.

Several key questions motivate the physics program at K10:
\begin{itemize}
    \item What effective degrees of freedom govern the structure and excitation of baryons?
    \item How does baryon structure evolve with quark flavor?
    \item What roles do spin-dependent interactions and internal quark correlations play?
    \item How are internal excitation modes organized across different flavor sectors?
    \item How do hadron--hadron interactions reflect the underlying structure of hadrons and connect to dense hadronic matter?
    \item What do baryon transitions reveal about the multidimensional partonic structure of nucleons and hyperons?
\end{itemize}

Multi-strangeness baryons provide a particularly valuable system for addressing these questions.
The strange quark occupies an intermediate mass regime between light and heavy quarks, making the strange sector well suited for systematic studies of the flavor dependence of baryon structure.
The $\Xi$ and $\Omega$ systems, in particular, provide access to regions of the baryon spectrum that remain poorly explored experimentally.

Beyond these core questions, the broader K10 program addresses complementary aspects of hadron physics, including exotic hadronic configurations, partonic structure, hadron reaction mechanisms, baryon--antibaryon dynamics, and antinucleus interactions.
These topics extend the scientific scope of K10 beyond the multi-strangeness sector and provide additional approaches to understanding strong interaction dynamics.

The questions outlined above form the scientific basis for the core spectroscopy and interaction programs, while the broader topics motivate the additional physics opportunities discussed in the following sections.

%%%%%%%%%%%%%%%%%%%%%%%%%%%%%%%%%%%%%%%%%%%%%%%%%%%%%%%%%%%%%%%%%%%%%%%%
\subsection{Experimental Strategy: K10 and \texorpdfstring{$\pi20$}{pi 20}}

To address these questions, systematic experimental studies across different flavor sectors are essential.
The complementary capabilities of the K10 and $\pi20$ beamlines at J-PARC provide a unique opportunity to pursue such studies within a common experimental framework.

The $\pi20$ beamline focuses primarily on charmed baryon spectroscopy.
In systems containing a heavy charm quark, baryon excitations can be classified in terms of two characteristic modes: the $\lambda$ mode, which describes the relative motion between the heavy quark and the light-quark pair, and the $\rho$ mode, which describes the internal motion of the light-quark pair.
Because of the large quark-mass hierarchy, the separation between these two excitation modes is expected to become clearer in charmed baryons.
Their excitation spectra, therefore, provide a sensitive probe of correlations within the light-quark pair and of the role of diquark degrees of freedom.
Such systems also provide a favorable environment for investigating excitation dynamics and spin-dependent interactions.

In contrast, the K10 beamline is optimized for studies of multi-strangeness baryons, particularly the $\Xi$ and $\Omega$ systems.
These baryons provide complementary information on baryon structure in a different flavor regime.
For $\Xi$ baryons, both $\lambda$- and $\rho$-mode excitations are expected to play important roles, while the $\Omega$ system provides a particularly clean environment for investigating intrinsic quark dynamics and spin-dependent interactions.

Together, the K10 and $\pi20$ programs enable a systematic exploration of baryon structure across different flavor sectors.
Comparative studies of excitation spectra, spin-parity assignments, and production mechanisms are expected to clarify how effective degrees of freedom and interaction mechanisms evolve with quark flavor.

%%%%%%%%%%%%%%%%%%%%%%%%%%%%%%%%%%%%%%%%%%%%%%%%%%%%%%%%%%%%%%%%%%%%%%
\subsection{Physics Program Overview}

Based on the physics questions and experimental strategy outlined above, the K10 beamline will enable a broad range of complementary physics programs.
The following subsections present the principal research topics, with multi-strangeness hadron physics as the central focus, along with broader opportunities in exotic hadrons, hadron structure, physics with antiproton and antideuteron beams, and hadron reaction dynamics.
These programs exploit the capabilities of high-intensity, high-momentum-separated secondary hadron beams and fixed-target experiments at J-PARC.

%%%%%%%%%%%%%%%%%%%%%%%%%%%%%%%%%%%%%%%%%%%%%%%%%%%%%%%%%%%%%%%%
\subsection{Spectroscopy of Multi-Strangeness Baryons}

%\textcolor{red}{Shirotori} \\

Spectroscopy of multi-strangeness baryons is a central physics goal of the K10 program. 
The dynamics of the non-trivial QCD vacuum are directly reflected in the effective degrees of freedom and their interactions in hadrons. 
Through systematic spectroscopic measurements, we aim to elucidate how these vacuum dynamics govern the internal baryon structures.

\begin{figure}[!ht]
\centering
{
    \includegraphics[width=0.45\textwidth,keepaspectratio]{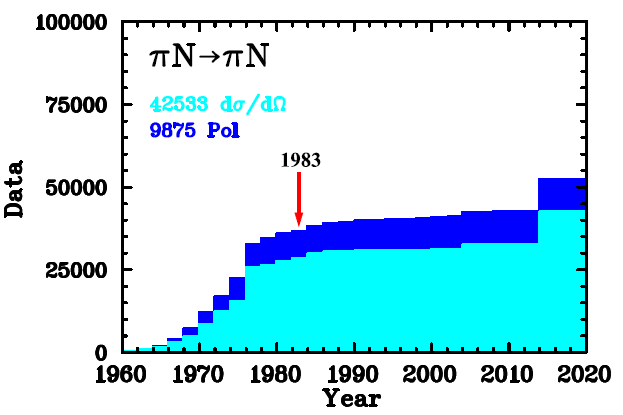}
    \includegraphics[width=0.45\textwidth,keepaspectratio]{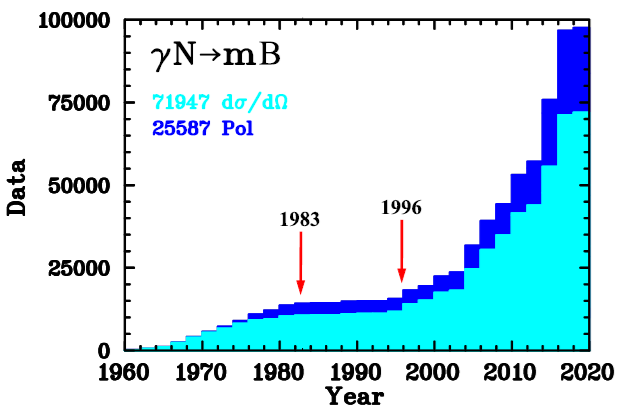}
} 
\centerline{\parbox{1\textwidth}{
\caption[] {\protect\small
\underline{Left}: Stacked histogram of the full experimental pion–-nucleon scattering database $\pi N \to \pi N$ including $\pi^\pm p \to \pi^\pm p$ and $\pi^-p \to \pi^0n$.
\underline{Right}: Stacked histogram of the full database for single meson photoproduction $\gamma N \to mB$. where m = ($\pi$, $\eta$, $\eta^\prime$, $K$, and $\omega$) and B = ($n$, $p$, $\Lambda$, and $\Sigma$). 
Light-shaded: cross sections; dark-shaded: polarization data. The experimental data are from the SAID database below $W = 2.5~\mathrm{GeV}$~{https://gwdac.phys.gwu.edu/.}} 
\label{figpiN} } }
\end{figure}

Over the past two decades, meson photo- and electroproduction data of unprecedented quality and quantity have been measured at electromagnetic facilities worldwide. By contrast, the meson-beam data for the same hadronic final states are mostly outdated and largely of poor quality, or even nonexistent, and thus provide inadequate input to help interpret, analyze, and exploit the full potential of
the new electromagnetic data (see Fig.~\ref{figpiN}, which came from Ref.~\cite{Ireland:2019uwn}). To reap the full benefit of the high-precision electromagnetic data, new high-statistics data from measurements with meson beams, featuring good angular and energy coverage for a wide range of reactions, are critically needed to advance our knowledge in baryon and meson spectroscopy and other related areas of hadron physics~\cite{Briscoe:2015qia, Briscoe:2021cay}.

A while ago, Nathan Isgur and co-workers introduced the quest for ``missing 
resonances''~\cite{Isgur:1977ef} because one needs to complete $SU(3)_F$ 
multiplets~\cite{Nefkens:1997cc}. It is still valid. Actually, 
PDG~\cite{ParticleDataGroup:2024cfk} reported that only about 25\% of baryons are 
predicted by constituent quark models\footnote{In the case of $SU(6)\times O(3)$, 434 states would be present if all revealed multiplets were fleshed out (three $70$ and four $56$), and/or LQCD.}. Major new experimental data on baryon spectroscopy 
will be needed to solve the mystery of the ``missing'' states. The prospects for 
new data in the near future appear to be good. The potential ability of K10 and $\pi 20$ allows us to look for missed states.

%---------------------------------------------------------------

%%%%%%%%%%%%%%%%%%%%%%%%%%%%%%%%%%%%%%%%%%%%%%%%%%%%%%%%%%%%%%%%%%%%%%%
\subsubsection{Status and Prospects of Strange Baryon Spectroscopy}

\begin{figure}[!ht]
\centering
{
    \includegraphics[width=0.45\textwidth,keepaspectratio]{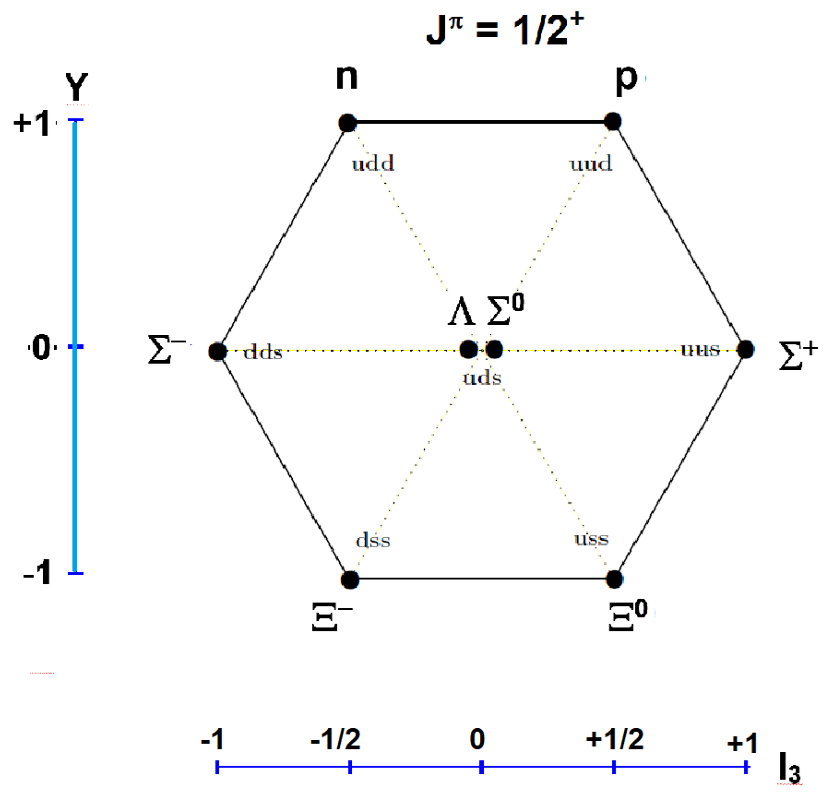}
    \includegraphics[width=0.45\textwidth,keepaspectratio]{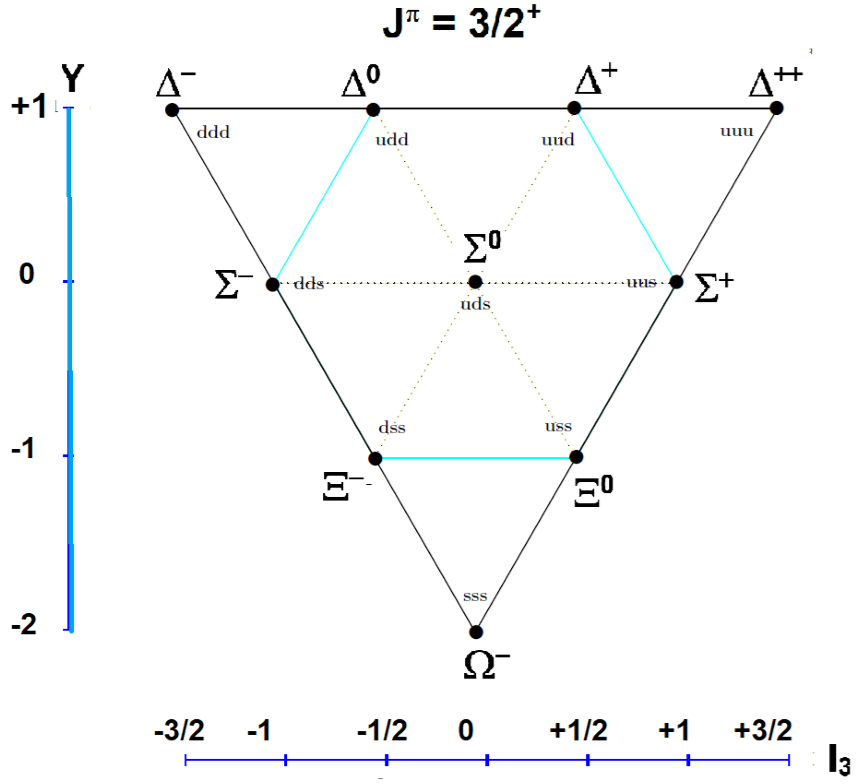}
} 
\centerline{\parbox{1\textwidth}{
\caption[] {\protect\small
The first two baryon SU(3) flavor multiplets are the octet (left) and decuplet (right)~\cite{deSwart:1963pdg}. The valence quark content of the baryons is indicated explicitly. The vertical axes represent the hypercharge $Y = S + B$, given by the strangeness $S$ and baryon number $B$; the horizontal axes indicate the third component 
$I_3 = Q - \frac{1}{2}Y$ of the isospin $I$, which also includes the charge number $Q$. The group-theoretical background and construction of these kinds of diagrams are discussed in depth in textbooks; see \textit{e.g.},~\cite{Cheng:1984vwu}.
\label{figSU3} } }
} 
\end{figure}

Our current experimental knowledge of $\Lambda^\ast$, $\Sigma^\ast$, $\Xi^\ast$, and $\Omega^\ast$ resonances
is far worse than our knowledge of $N^\ast$ and $\Delta^\ast$ resonances~\cite{ParticleDataGroup:2024cfk}. However, within the quark models, they are 
no less fundamental. Clearly, there is a need to learn about baryon resonances in the ``strange sector'' to have a complete understanding of three-quark bound states~\cite{Briscoe:2015qia} (see Fig.~\ref{figSU3}).
%---------------------------------------------------------------
%-------------------------------------------------------------

Hyperons $\Lambda^\ast$ and $\Sigma^\ast$ have been systematically studied in the following formation processes: $K^-p \to K^-p, \bar{K}^0n, \pi^0\Lambda$; $K^-p\to \pi^+\Sigma^-, \pi^0\Sigma^0, \pi^-\Sigma^+$; and $K^-n\to \pi^-\Lambda, \pi^0\Sigma^-, \pi^-\Sigma^0$. Most of our knowledge about multi-strange baryons was obtained from old data measured with Bubble Chambers.

Cascade baryons could be studied with high-momentum Kaon beams and modern multi-particle spectrometers. The lack of appropriate beams and detectors in the past greatly limited our knowledge. Currently, only the cascade ground states of spin-1/2 and spin-3/2 are well identified. For excited states, possible production reactions with Kaon beams are the following: $K^-p\to K^+\Xi^{\ast +}, K^{\ast +}\Xi^{\ast +}, K^{\ast 0}\Xi^{\ast 0}$. Other production processes include single- or multi-pion channels:\\ $K^-p\to K^+\pi^+\pi^-\Xi^{\ast -}, K^+\pi^-\Xi^{\ast 0}$.

High-momentum kaon beams such as K10 and $\pi20$ are also crucial for 
producing baryons, with K10 providing the additional advantage of a separated kaon beam. For example, they could be studied in the inclusive reaction: 
$K^- p\to \Omega^\ast X$ by measuring decay particles. The $\Omega^-$ production mechanism should be quite specific since it is the first baryon whose constituents cannot come from the target proton.

KLF at Jefferson Lab is a complementary program to study multi-strangeness baryons~\cite{KLF:2020gai}.\\

%%%%%%%%%%%%%%%%%%%%%%%%%%%%%%%%%%%%%%%%%%%%%%%%%%%%%%%%%%%%%%%%%%%%%%%%
\subsubsection{Study of Diquark Correlations}

\begin{figure*}[t]
\centering
\includegraphics[width=0.95\textwidth]{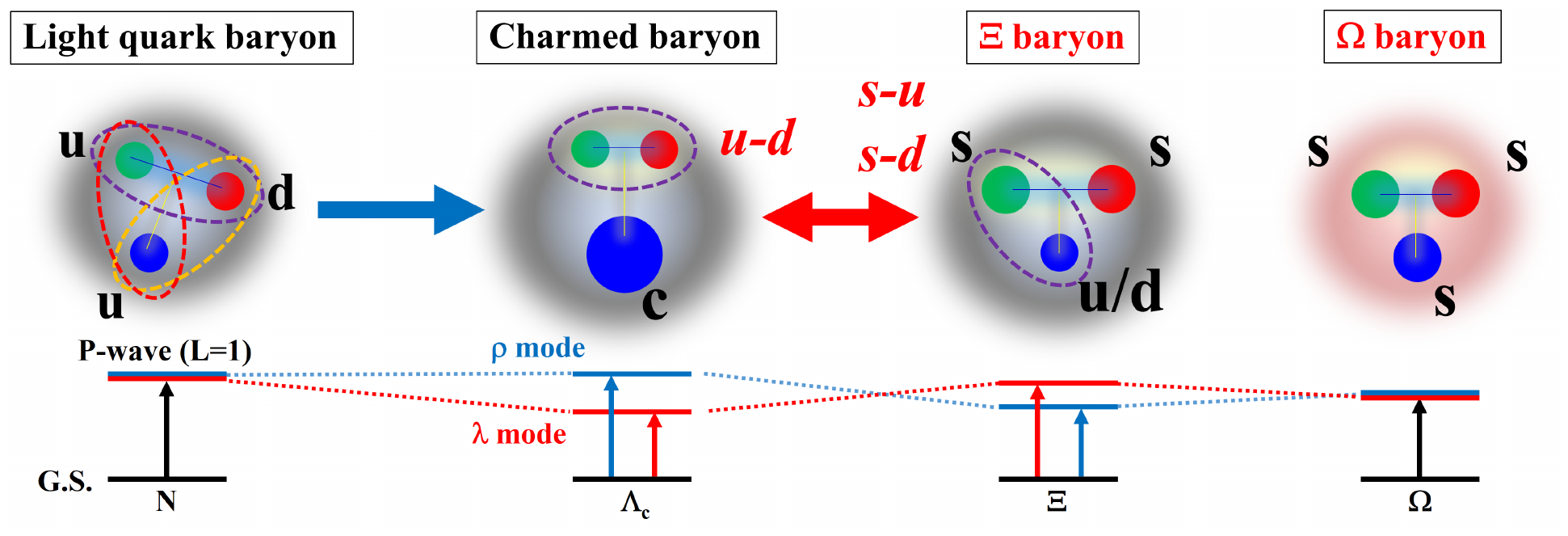}
\caption{ 
 Systematic study of diquark correlations across the $\Lambda_c (\Sigma_c)$, $\Xi$, and $\Omega$ sectors. 
 The $ud$ and $us/ds$ correlations are probed via $\Lambda_c (\Sigma_c)$ and $\Xi$ spectroscopy, respectively, 
 while the $\Omega$ baryon serves as a reference system where scalar diquark correlations are absent due to flavor symmetry.
}
\label{fig:sys_diquark}
\end{figure*}

Attractive spin-spin interactions between quarks give rise to strong pair correlations, known as diquark correlations. 
In baryon spectroscopy, excited-state properties can be systematically probed through the orbital excitation of the diquark system. 
Different quark flavor combinations ($u$, $d$, and $s$) yield distinct physical features, 
making diquark correlations essential for understanding both normal baryons and exotic multiquark configurations.
Systematic comparisons across flavor sectors are crucial for clarifying diquark dynamics (Fig.~\ref{fig:sys_diquark}). 
In charmed baryons, the $ud$ diquark motion is effectively disentangled from heavy-quark dynamics, 
allowing a clear separation and assignment of the $\lambda$ and $\rho$ excitation modes via the isotope shift. 
Extending this framework to $\Xi$ baryons enables the investigation of $us$ and $ds$ correlations and their flavor dependence, 
where an energy inversion between the $\lambda$ and $\rho$ modes is predicted. 
Finally, the $\Omega$ baryon ($sss$) serves as a pivotal reference system. 
Constrained by flavor symmetry to permit only axial-vector diquark configurations, 
the $\Omega$ baryon naturally suppresses scalar diquark correlations, 
offering a clean environment to isolate the underlying quark-core dynamics.

%%%%%%%%%%%%%%%%%%%%%%%%%%%%%%%%%%%%%%%%%%%%%%%%%%%%%%%%%%%%%%%%%%%%
\subsubsection{Study of Spin-dependent Forces and Internal Structure}

\begin{figure}[t]
\centering
\includegraphics[width=0.95\textwidth]{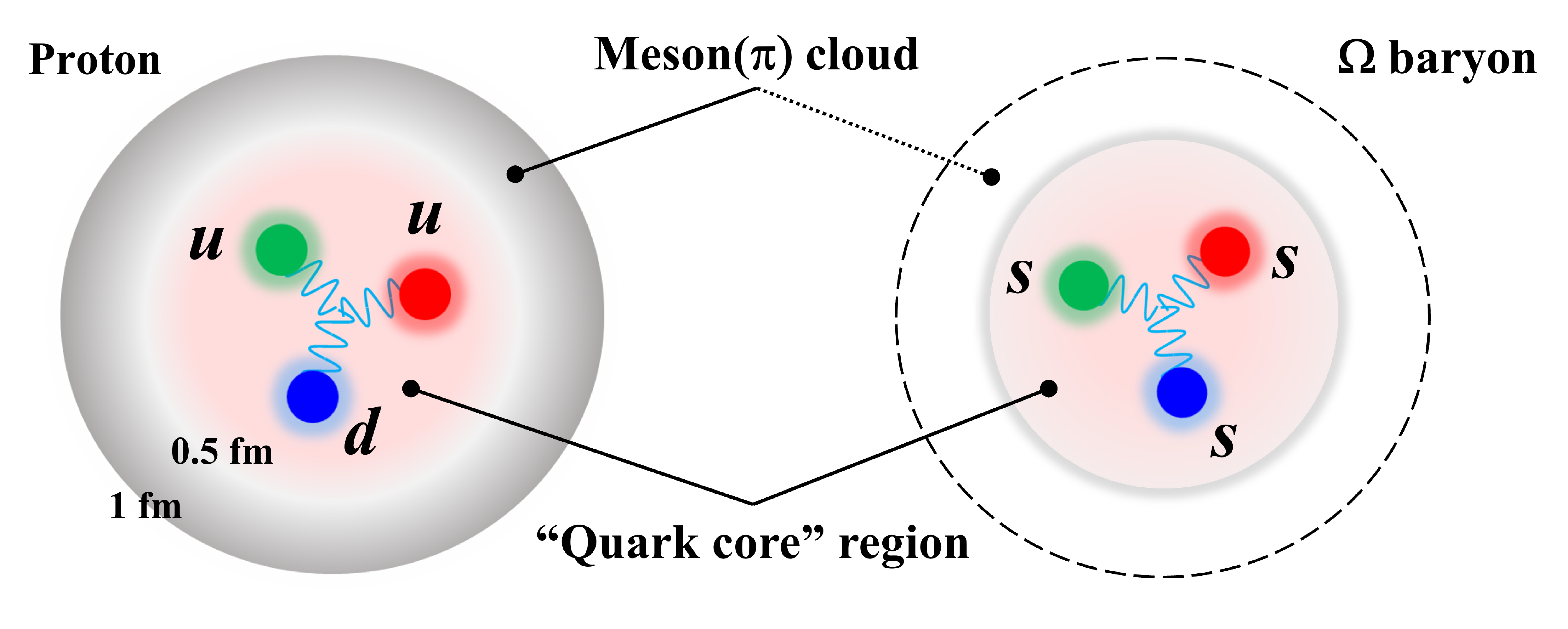}
\caption{ 
Schematic illustration of internal structures for the proton and the $\Omega$ baryon. Unlike the proton, pion-cloud effects are expected to be strongly suppressed in the $\Omega$ baryon because of suppressed single-pion coupling, providing cleaner access to quark-core dynamics.
}
\label{fig:n_omega}
\end{figure}

The origin of spin-dependent forces, specifically the overestimation of spin-spin coupling constants and the suppression of the spin-orbit force in light-quark systems relative to heavy sectors, 
remains a critical open issue. 
To clarify the unresolved spatial distributions of the quark core and the meson cloud, 
we focus on Roper-like resonances, which are characterized by small excitation energies and broad widths. 
In this context, the $\Omega$ baryon plays an essential role.
As a member of the SU(3) flavor decuplet, 
the $\Omega$ baryon reflects flavor symmetry breaking driven by the heavier $s$-quark mass relative to the nearly degenerate $u$ and $d$ quarks. 
This symmetry breaking is evident in the equal mass spacing among decuplet members 
as well as the mass difference between the pion ($m_\pi \sim 140$~MeV) and the kaon ($m_K \sim 500$~MeV).
Crucially, single-pion coupling is suppressed in the $\Omega$ baryon, strongly reduced as indicated by pion-cloud effects (Fig.~\ref{fig:n_omega}). 
Without an extended meson cloud, the $\Omega$ baryon is expected to be more compact than light-flavored baryons, 
providing direct experimental access to the bare ``quark core.'' 
Consequently, this single-flavor system serves as an ideal laboratory for investigating the internal structure of baryons.

%%%%%%%%%%%%%%%%%%%%%%%%%%%%%%%%%%%%%%%%%%%%%%%%%%%%%%%%%%%%%%%%%%
\subsubsection{\texorpdfstring{$\Xi$}{Xi} Baryon Spectroscopy}

\begin{figure}[t]
\begin{center}
\includegraphics[width=0.95\textwidth]{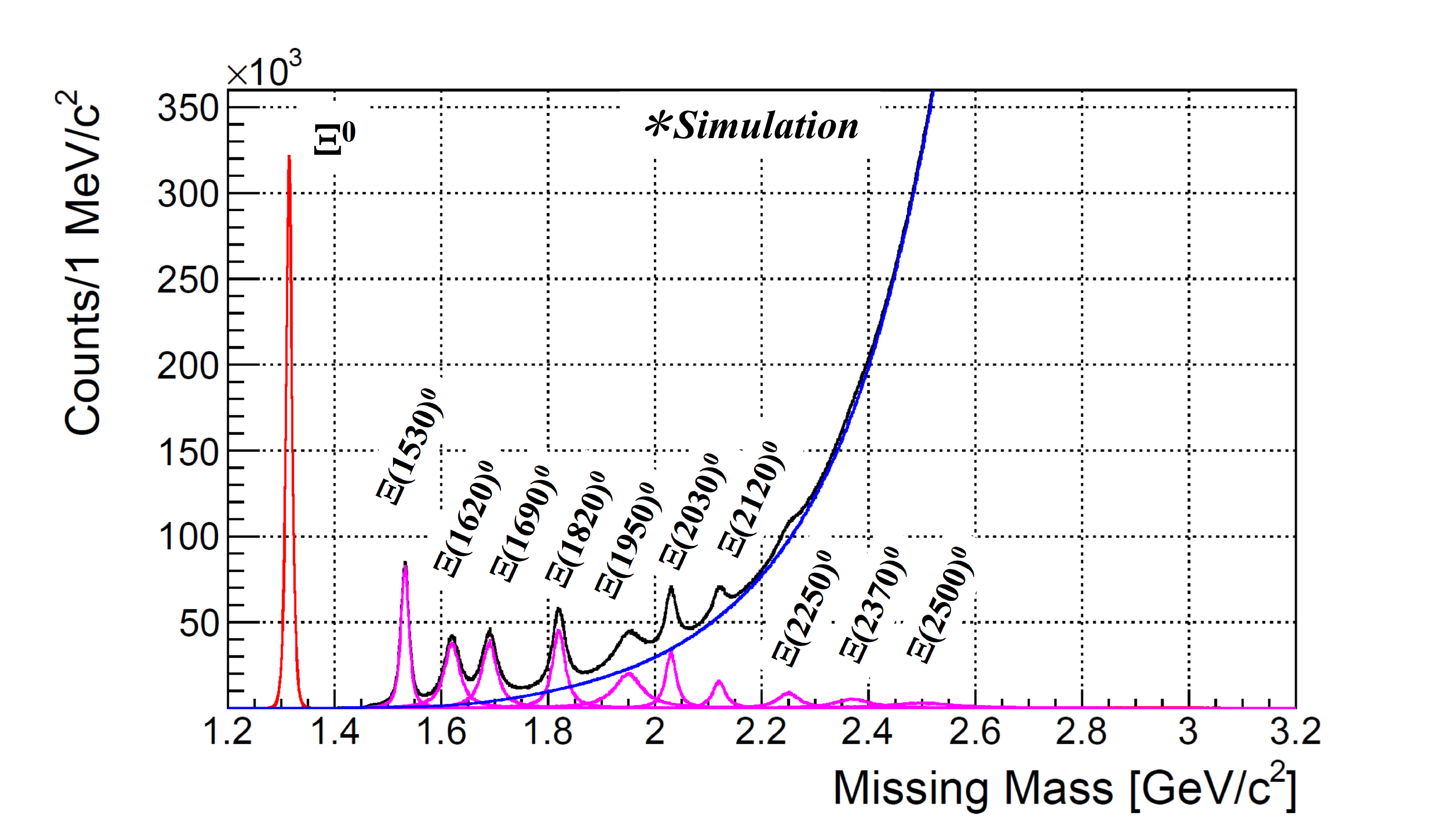}
\end{center}
\caption{ 
 Expected missing-mass spectrum of the $p(K^-, K^{\ast 0})$ reaction at an incident kaon momentum of 8~GeV/$c$. 
 The blue histogram shows the background estimated using JAM. 
 The ground-state $\Xi^0$ and excited states ($\Xi^{\ast 0}$) are represented by red and magenta histograms, respectively.
}
\label{fig:k10_xi1}
\end{figure}

We plan to measure the masses and decay modes of excited $\Xi$ baryons ($\Xi^*$) to investigate $us$ and $ds$ diquark correlations. 
These states will be studied via the $K^- p \rightarrow \Xi^{\ast -} K^+$ and $K^- p \rightarrow \Xi^{\ast 0} K^{\ast 0}$ reactions 
using incident kaon momenta of 5-8~GeV/$c$~\cite{E97}. 
The high-intensity K10 beam enables high-statistics measurements of highly excited $\Xi^\ast$ states.
The missing-mass technique determines the mass of the produced $\Xi^\ast$ (including the ground state $\Xi$) 
using the four-momenta of the initial $K^- p$ system and the final-state $K^+$ or $K^{\ast 0} (\rightarrow K^+ \pi^-)$. 
Since the four-momentum of the produced $\Xi^\ast$ is established from the missing mass, 
its dominant decay modes, 
such as $\Xi^{\ast -} \rightarrow \Lambda K^-$, $\Xi^{\ast 0} \rightarrow \Sigma^+ K^-$, 
$\Xi^{*-} \rightarrow \Xi^0 \pi^-$, and $\Xi^{\ast 0} \rightarrow \Xi^- \pi^+$, 
can be identified simply by detecting the emitted $K^-$ or $\pi^\pm$ 
and reconstructing the missing mass of the daughter hyperon ($\Lambda$, $\Sigma$, or $\Xi$). 
Simultaneous measurements of both production and decay modes are essential for a systematic study of $\Xi^\ast$ resonances. 
Figure~\ref{fig:k10_xi1} shows the expected $\Xi^\ast$ missing-mass spectrum along with background contributions estimated via JAM simulations~\cite{JAM}.

\begin{figure}[t]
\begin{center}
\includegraphics[width=0.95\textwidth]{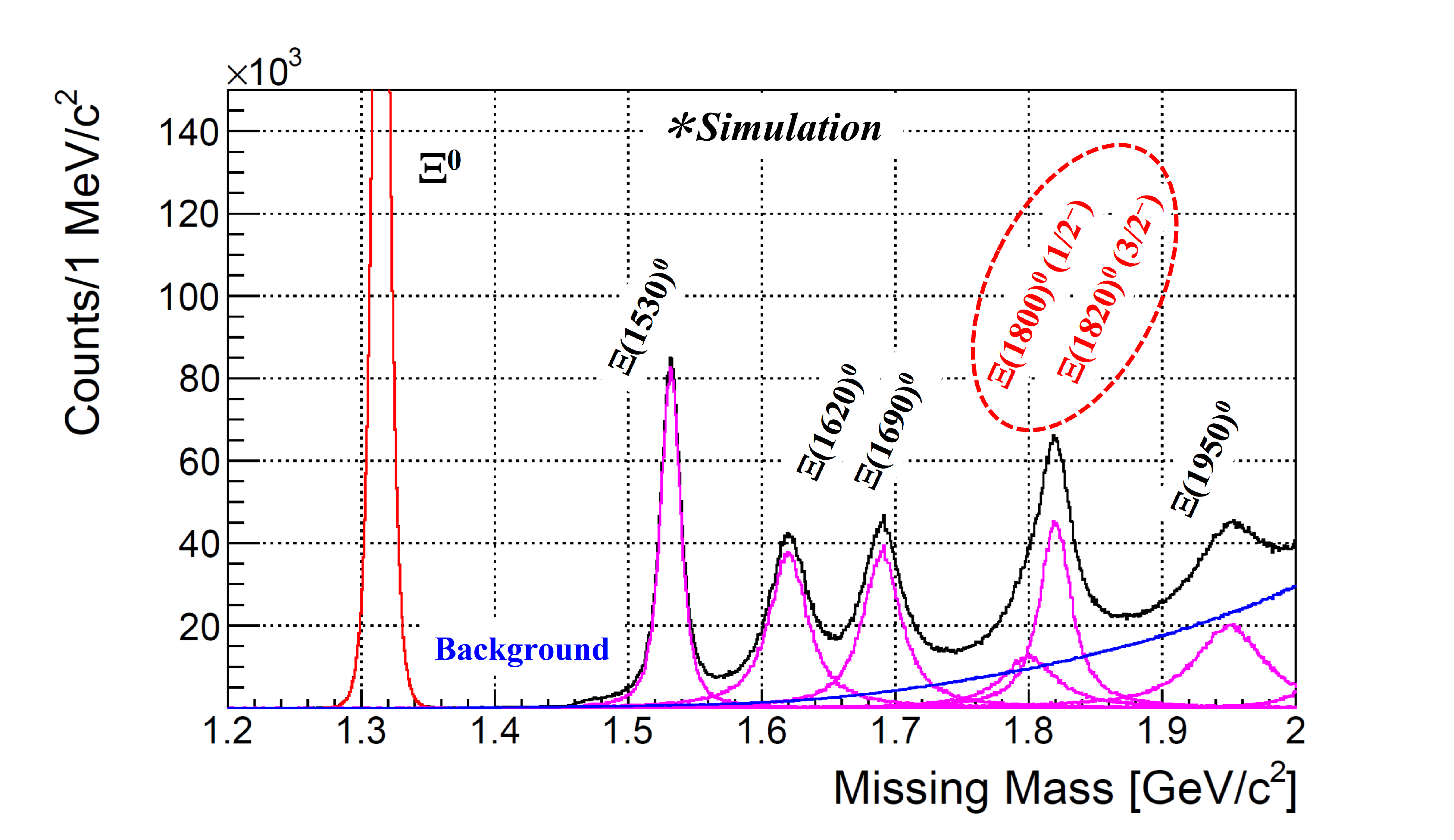}
\end{center}
\caption{ 
 Enlarged view of Fig.~\ref{fig:k10_xi1} in the mass region of 1.2--2.0~GeV/$c^2$, 
 highlighting the $\rho$-mode excited states with $1/2^-$ and $3/2^-$. 
 As a demonstration, the predicted $\Xi(1800)(1/2^-)$ is included as the spin-orbit (LS) partner of the $\Xi(1820)(3/2^-)$, 
 with an assigned mass of 1.800~GeV/$c^2$ and a width of 46~MeV (twice that of the $\Xi(1820)(3/2^-)$).
}
\label{fig:k10_xi2}
\end{figure}

Figure~\ref{fig:k10_xi2} shows an enlarged view of Fig.~\ref{fig:k10_xi1} in the mass range of 1.2--2.0~GeV/$c^2$. 
Here, the $1/2^-$ and $3/2^-$ states corresponding to the $\rho$-mode excitation are highlighted. 
As a demonstration, we assume that the predicted $\Xi(1800)(1/2^-)$ is the spin-orbit (LS) partner of the established $\Xi(1820)(3/2^-)$, 
with an assigned mass of 1.800~GeV/$c^2$, 
a width of 46~MeV (twice that of the $\Xi(1820)(3/2^-)$), 
and a production cross section half that of its partner. 
Although the $\Xi(1800)(1/2^-)$ peak cannot be resolved independently, 
it manifests as an asymmetric distortion in the lower-mass tail of the $\Xi(1820)(3/2^-)$ resonance. 
A detailed line-shape analysis of this asymmetric peak enables the extraction of the mass and width of the $1/2^-$ state.
Because the $\Xi(1820)(3/2^-)$ is expected to be a $\rho$-mode excitation, 
observing both LS partners and measuring their production and decay branching ratios will verify the assignment of the $\lambda$ and $\rho$ excitation modes. 
Furthermore, the large event yields will allow the determination of their spin-parities through decay-angular-distribution analyzes. 
Combining these findings with results from $\Omega^*$ spectroscopy, where diquark correlations are suppressed, 
will elucidate $us$ and $ds$ diquark correlations and the origin of spin-dependent interactions.

%%%%%%%%%%%%%%%%%%%%%%%%%%%%%%%%%%%%%%%%%%%%%%%%%%%%%%%%%%%%%%%%%
\subsubsection[Omega Baryon Spectroscopy]{$\Omega$ Baryon Spectroscopy}

\begin{figure}[t]
\begin{center}
\includegraphics[width=0.95\textwidth]{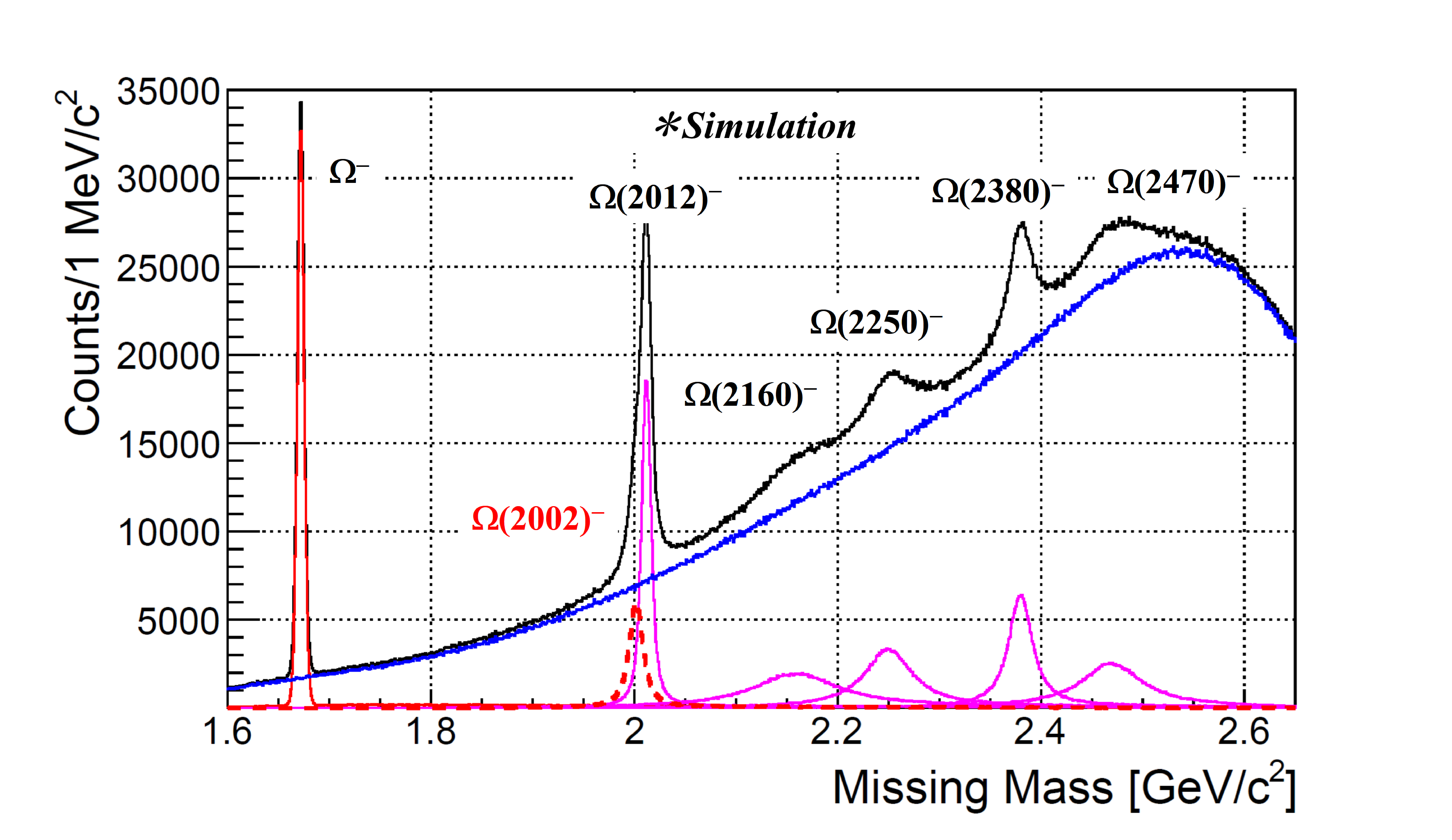}
\end{center}
\caption{ 
 Expected missing-mass spectrum of the $p(K^-, K^+ K^{\ast 0})$ reaction at an incident kaon momentum of 8~GeV/$c$, 
 corresponding to 100~days of beam time at the K10 beamline. 
 The blue curve represents the background estimated using JAM simulations, 
 while the red and magenta lines indicate contributions from the ground-state $\Omega^-$ and excited $\Omega^{\ast -}$ states, respectively.
}
\label{fig:omega_mm}
\end{figure}

We propose an experimental program at the K10 beamline to investigate \\ $\Omega$ baryons~\cite{P85}. 
Our primary objective is to measure the masses and decay modes of excited $\Omega$ states ($\Omega^\ast$) 
via the $K^- p \rightarrow \Omega^{\ast -} K^+ K^{\ast 0}$ reaction at incident kaon momenta of 7--10~GeV/$c$. 
The mass of the produced $\Omega^*$ (including the ground state) is determined via the missing-mass technique 
using the four-momenta of the initial $K^- p$ system and the final $K^+ K^+ \pi^-$ state. 
Events are selected by requiring the $K^+ \pi^-$ invariant mass to match the $K^{*0}$ mass. 
The missing-mass system $p(K^-, K^+ K^{\ast 0})$ uniquely isolates a strangeness of $S = -3$, 
effectively eliminating backgrounds from $\Sigma^\ast$ ($S = -1$) and non-strange production.
Figure~\ref{fig:omega_mm} shows the expected $\Omega^*$ missing-mass spectrum at an incident momentum of 8~GeV/$c$, 
with background estimated via JAM simulations. 
The program targets $\Omega^*$ excitations up to $\sim 1$~GeV. 
Assuming a production cross section of 63~nb~\cite{HEFexWP}, a 100-day run at the K10 beamline will yield $\sim 3.3 \times 10^5$ events per state. 
This high statistics enables a mass precision better than 1~MeV, provided the absolute momentum scale is calibrated using reference hyperon peaks.
The experimental mass resolution is estimated to be 2.5--4.5~MeV ($\sigma$). 
Although overlapping peaks and interference may complicate line-shape fits, 
the widths of isolated resonances can be determined to better than 1~MeV. 
and those of overlapping highly excited states are expected to remain accurate within a few MeV.

The $L=1$ excited states of the $\Omega$ baryon offer a critical testing ground for the spin-orbit (LS) interaction in the strange sector. 
In our simulations (Fig.~\ref{fig:omega_mm}), 
we include the predicted $\Omega(2002)^- (1/2^-)$ as the LS partner of the established $\Omega(2012)^- (3/2^-)$. 
The $\Omega(2002)^-$ is assigned a mass of 2.002~GeV/$c^2$, a width of 12~MeV (twice that of the $\Omega(2012)^-$), 
and an assumed production cross section that is half that of its partner. 
Although not resolved as a distinct peak, the $\Omega(2002)^-$ manifests as a significant asymmetric distortion in the lower-mass tail of the $\Omega(2012)^-$ resonance. 
A detailed line-shape analysis enables the extraction of its mass and width despite this near degeneracy. 
High-statistics data from J-PARC will be essential for resolving this LS partner. 
Furthermore, determining the $1/2^- - 3/2^-$ energy splitting will clarify the strength of the spin-orbit force in a system where meson-cloud effects are strongly suppressed.

For the $2S$ radial excitation, we examine the $\Omega(2160)^- (3/2^+)$ as a candidate Roper-like resonance. 
Given its broad predicted width ($\sim 100$~MeV) and excitation energy ($\sim 500$~MeV), 
its contribution forms a broad shoulder in the missing-mass spectrum rather than a distinct peak. 
Extracting this state requires a dedicated line-shape analysis. 
Measuring its mass will test the flavor systematics of Roper-like resonances across different flavor sectors. 
Furthermore, the decay width of such a state relates to the mean-square momentum of internal quark motion, 
$\langle p_q^2 \rangle$~\cite{arifi}, enabling an estimate of its spatial size via $\langle r_q^2 \rangle \sim 1/\langle p_q^2 \rangle$. 
Because single-pion coupling is suppressed, this width provides a direct indicator of the bare ``quark core'' radius of the $\Omega(2160)^-$ state.

%%%%%%%%%%%%%%%%%%%%%%%%%%%%%%%%%%%%%%%%%%%%%%%%%%%%%%%%%%%%%%%%%
\subsubsection{Predictions for Heavy Hyperons}

The spectroscopy of strange and multi-strange baryons can also be examined through empirical systematics of excited-state masses.
A mass relation originally developed in studies of proton and neutron excitations has been extended to other sets of baryon resonances with the same quantum numbers.
In this approach, excited states within a given quantum-number sequence are described by their radial excitation level.
%---------------------------------------------------------------
\begin{figure}[!ht]
\centering
{  \includegraphics[width=0.47\textwidth,keepaspectratio]{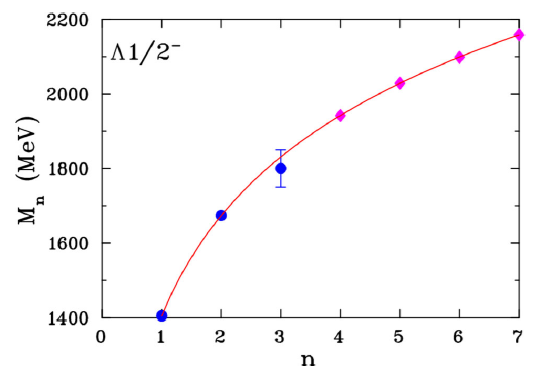}~~~   \includegraphics[width=0.47\textwidth,keepaspectratio]{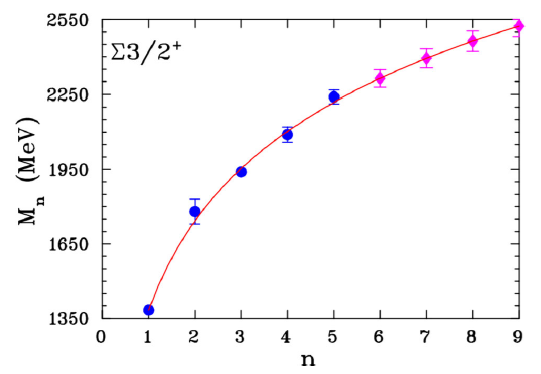}
} 
\centerline{\parbox{1\textwidth}{
\caption[] {\protect\small
   Samples of multi-strange hyperons $\Lambda 1/2^-$ (left) and $\Sigma 3/2^+$ (right). PDG2024 data (blue circles)~\cite{PDG}. Predicted states (magenta diamonds). The solid red curve presents the
   best fit using Eq.~(\ref{eq:eq1})~\cite{Roper:2024ovj}.
\label{figRop}   
   } }
} 
\end{figure}
%-------------------------------------------------------------

In plotting the mass data for the $\Lambda 1/2^-$ and $\Sigma 3/2^+$ data sample sets (Fig.~\ref{figRop}), one finds an excellent fit at fixed $J^P$ for baryons (Breit–Wigner PDG masses~\cite{ParticleDataGroup:2024cfk}) using a $\chi^2$ minimization procedure for the logarithmic function or the Universal Mass Equation (UME) for Equal-Quantum Excited-State sets:
\begin{equation}
    M_n = \alpha~Ln(n)+ \beta \>
    \label{eq:eq1}
\end{equation}
and used the fit to predict the masses of the excited state and four higher excited states of the proton/neutron~\cite{Roper:2024ovj, Roper:2025sli, Roper:2026mqz}. Here, $n$ is the radial excitation level, and $\alpha$ (logarithmic slope) and $\beta$ (essentially the ground mass, $M_1$ in the dataset) are free parameters.

One has identified a UME that fits known equal-quantum excited-state sets and uses it to predict missing and higher-mass states. The predicted states are potentially measurable.

%%%%%%%%%%%%%%%%%%%%%%%%%%%%%%%%%%%%%%%%%%%%%%%%%%%%%%%%%%%%%%
\subsection{\texorpdfstring{$\Omega N$}{Omega N} Interaction and Dense Matter}

%\textcolor{red}{Shirotori} \\

Studying baryon–baryon interactions in the multi-strangeness sector is another major physics goal of the K10 program. 
In particular, the $\Omega N$ interaction is of high interest because 
the $\Omega N$ system, in which the two baryons have no common valence quarks, 
%probing a purely strange baryon system 
provides cleaner access to short-range dynamics. 
Beyond $\Omega^\ast$ spectroscopy, scattering of the ground-state $\Omega^-$ on a nucleon ($N$) is of fundamental importance. 
The $\Omega N$ system belongs to the decuplet–octet representation: 
%(analogous to $\Delta N$ with $J=2$):
\begin{equation}
    10 \otimes 8 = 35 \oplus 27 \oplus 10 \oplus 8 \>.
\end{equation}
Recently, lattice QCD calculations predicted an $\Omega N$ bound state in the $^5S_2$ channel,
driven by the attractive interaction
without a repulsive core and with weak absorption into inelastic channels~\cite{HALQCD:2018qyu, Zhang:2026aly}.
%~\cite{LQCDMorita}.
%Currently, 
Low-energy $\Omega N$ interactions have been investigated via $\Omega^- p$ momentum correlation functions 
in %heavy-ion
nucleus-nucleus 
collisions (femtoscopy)~\cite{LQCDMorita,STAR:2018uho,OmegaN_HI}. 
%The observed correlation function exhibits a %depletion below 1 at relative momenta around %20--40~MeV/$c$, 
%reflecting an attractive potential with a %positive scattering length that suggests a %shallow bound state. 
The observed correlation functions indicate an attractive interaction.
However, whether an $\Omega^- p$ bound state exists remains inconclusive, partly because information on the $J = 1$ interaction potential is still lacking. 
Therefore, a direct $\Omega N$ scattering experiment is indispensable. 
Such a measurement can be realized at the K10 beamline owing to the relatively long lifetime of the weakly decaying $\Omega^-$ baryon.
These studies are also closely related to the physics of dense hadronic matter. 
At high baryon densities, strange baryons are expected to appear and significantly soften the equation of state (EOS) of neutron stars. 
Quark correlations, such as diquark pairing, may also play a crucial role in dense QCD matter. 
Measurements of multi-strangeness baryons and their interactions, therefore, provide essential inputs 
for understanding strongly interacting matter under extreme conditions.

%%%%%%%%%%%%%%%%%%%%%%%%%%%%%%%%%%%%%%%%%%%%%%%%%%%%%%%%%%%%%%%%%%%%
\subsubsection{\texorpdfstring{$\Omega N$}{Omega N} Interaction}

\begin{figure}[t]
\begin{center}
\includegraphics[width=0.95\textwidth]{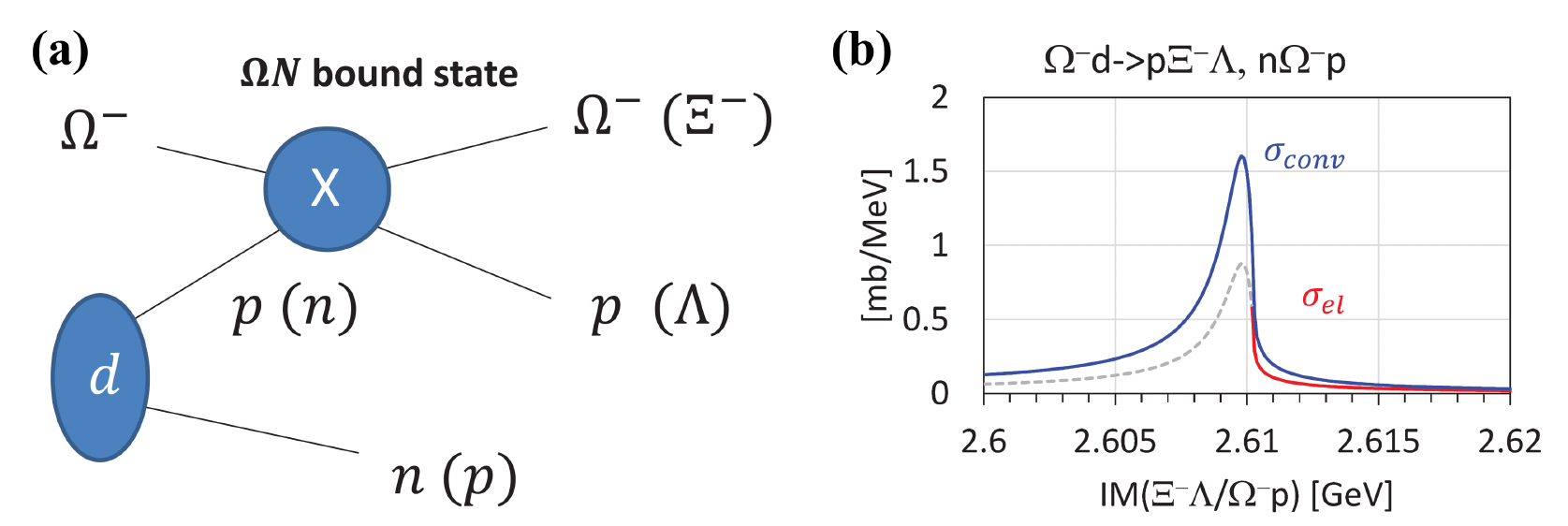}
\end{center}
\caption{ 
 (a) Schematic reaction diagram for the $\Omega^- d \rightarrow \Xi^- \Lambda p$ process. 
 (b) Calculated $\Xi^-\Lambda$ and $\Omega^- p$ invariant mass spectra (squared scattering amplitudes).
}
\label{fig:omega-d}
\end{figure}

The deuteron is the simplest proton--neutron bound system and has provided fundamental insights into the nuclear force. 
A major goal in strangeness nuclear physics at J-PARC is to clarify baryon--baryon interactions within the framework of flavor $SU(3)$ symmetry. 
Experimental data from hypernuclear structure and hyperon--nucleon scattering are thus crucial for extracting hyperon--nucleon potentials.
Recently, the ALICE Collaboration at the LHC extracted the $\Omega^- p$ momentum correlation function in high-energy 
%heavy-ion
nucleus-nucleus
collisions~\cite{OmegaN_HI}. 
The observed distribution 
%is consistent with lattice QCD calculations %that predict an attractive potential 
%and an $\Omega N$ bound state in the $^5S_2$ %spin channel with a binding energy of %$1.54(0.3)%(^{+0.04}_{-0.10})$~MeV~\cite{LQCDMorita}. 
supports the attractive $\Omega N$ interaction predicted by lattice QCD.
%although the existence of a bound state %remains inconclusive. 
Lattice QCD calculations near and at the physical point predict a shallow $\Omega N$ bound state in the $^5S_2$ channel with a binding energy of $\sim 1$~MeV, 
enhanced in the $\Omega^- p$ system by the additional Coulomb attraction~\cite{HALQCD:2018qyu, Zhang:2026aly}.
Directly observing this $\Omega N$ bound state would provide key information on decuplet--octet baryon interactions within flavor $SU(3)$. 
Furthermore, Sekihara \textit{et al.}
constructed a meson-exchange model constrained by lattice QCD results~\cite{Sekihara-omega-n}, 
%simulated the lattice QCD potential using a %meson-exchange model~\cite{Sekihara-omega-n}, 
reporting a pole at $2611.3 - 0.7i$~MeV. 
This suggests the existence of a shallow $\Omega N(^5S_2)$ bound state with a binding energy of $\sim 0.1$~MeV and a narrow width of $\Gamma \sim 1.5$~MeV.
The K10 beamline offers a unique opportunity to search for this $\Omega N$ bound state. 
The $\Omega^-$ baryon is produced via the $K^- p \rightarrow \bar{K}^{(*)0} K^+ \Omega^-$ reaction. 
At an incident kaon momentum of 5~GeV/$c$, the produced $\Omega^-$ has a high momentum ranging from 2 to 4~GeV/$c$ (typically $\sim 3$~GeV/$c$). 
Decelerating these fast $\Omega^-$ baryons close to rest to induce $S$-wave scattering on a free nucleon is experimentally challenging, 
and free-space $\Omega N$ scattering cannot directly access the bound-state region below threshold. 
Therefore, we instead investigate the $\Omega^- d \rightarrow \Xi^- \Lambda p$ reaction, as illustrated in Fig.~\ref{fig:omega-d}(a).

In the $\Omega^- d \rightarrow \Xi^- \Lambda p$ reaction, 
the incident $\Omega^-$ collides with a bound neutron ($n_b$) in the deuteron ($d$) to produce the $\Xi^- \Lambda$ final state, 
with the residual proton acting as a spectator ($N_s$). 
Because the bound neutron is off-shell, the $\Omega^- n_b$ center-of-mass energy can drop below the free $\Omega^- N$ mass threshold ($2.611$~GeV/$c^2$). 
Although high-momentum $\Omega^-$ beams typically result in high center-of-mass energies, 
the tensor interaction in the nuclear force generates a D-wave component in the deuteron wave function with high-momentum tails. 
This high-momentum component provides a measurable probability of reaching the $\Omega^- N$ threshold region even with energetic $\Omega^-$ projectiles.
To evaluate the $\Xi^- \Lambda$ invariant mass spectrum, 
the differential cross section $d\sigma/dM_{\Xi^-\Lambda}$ is factorized into the transition amplitude $T_{\Omega^- n_b \rightarrow \Xi^- \Lambda}(s)$ 
and a nuclear response function representing the collision probability with a bound nucleon of momentum $p_{n_b}$. 
The response function exhibits a broad peak far above threshold corresponding to the beam momentum, 
accompanied by a flat, structureless tail extending down to the $\Omega^- N$ threshold with a finite strength of $\sim 0.006\%$ per MeV.
The $S$-wave conversion amplitude $g(s, \theta)$ for $\Omega^- N \rightarrow \Xi \Lambda$ is calculated 
within a two-channel coupled-channel framework using the scattering parameters from Sekihara \textit{et al.} ($a = 5.3 - 4.3i$~fm and $r_{\rm eff} = 0.74 + 0.04i$~fm). 
Combining this transition amplitude with the response function yields the $\Xi^- \Lambda$ invariant mass spectrum. 
The resulting spectrum in Fig.~\ref{fig:omega-d}(b) exhibits a distinct peak just below the $\Omega^- N$ threshold 
with a narrow width of $\Gamma \sim 1.5$~MeV and a peak cross section of $\sim 3$~mb. 
This demonstrates that searching for the $\Omega^- N$ bound state via a deuteron-target reaction at the K10 beamline is highly promising.

%%%%%%%%%%%%%%%%%%%%%%%%%%%%%%%%%%%%%%%%%%%%%%%%%%%%%%%%%%%%%%%%%%%%%%
\subsubsection{Search for the \texorpdfstring{$\Omega N$}{Omega N} Bound State}

To search for the $\Omega N$ bound state and measure low-energy $\Omega N$ scattering cross sections, 
two distinct reaction mechanisms are investigated: 
$\Omega^- d$ scattering, in which an $\Omega^-$ produced via $K^- d \rightarrow \Omega^- K^+ K^{(\ast)0} n$ 
in a primary target scatters off a nucleon in a secondary target deuteron, 
and direct $\Omega^- N$ production occurring within a single deuteron via $K^- d \rightarrow (\Omega^- n) K^+ K^{(*)0}$. 
In both reactions, the bound state is identified 
by reconstructing the final-state decay chain $\Omega^- n \rightarrow \Xi^- \Lambda \rightarrow (p \pi^- \pi^-)(p \pi^-)$ 
together with the associated $K^+ K^{(*)0}$ mesons, 
resulting in an eight-particle system (five charged tracks to be detected). 
While direct production features a common production and decay vertex, 
$\Omega^- d$ scattering exhibits a distinct vertex displacement 
owing to the finite flight length of the intermediate $\Omega^-$ baryon ($\beta\gamma c\tau \sim 5.2$~cm at $7$~GeV/$c$).
Performing these multi-particle measurements requires a high-intensity $K^-$ beam ($7$--$10$~GeV/$c$) coupled with a wide-acceptance spectrometer. 
Existing forward-angle spectrometers, such as E50, achieve an acceptance of only $\sim 10\%$ for this channel 
because slow pions from $\Omega N$ decays emitted at backward angles ($\theta_{\rm LAB} > 40^\circ$ up to $90^\circ$ 
with $p < 1$~GeV/$c$) fall outside their angular coverage. 
To overcome this limitation, a dedicated spectrometer is required, 
featuring a target placed inside a dipole magnet gap surrounded by low-material tracking detectors. 
This setup achieves an acceptance of $\sim 80\%$ for both production ($K^+ K^{(\ast)0}$) and decay ($\Xi^- \Lambda$) stages, 
yielding a combined detection efficiency of $\sim 64\%$. 
Precise vertex determination is essential to suppress severe combinatorial backgrounds by matching the displaced decay vertices of $K^{(\ast)0}$, $\Xi^-$, 
and $\Lambda$ with their composite three-momenta.

\begin{figure}[t]
 \begin{center}
 \includegraphics[width=0.8\textwidth,clip]{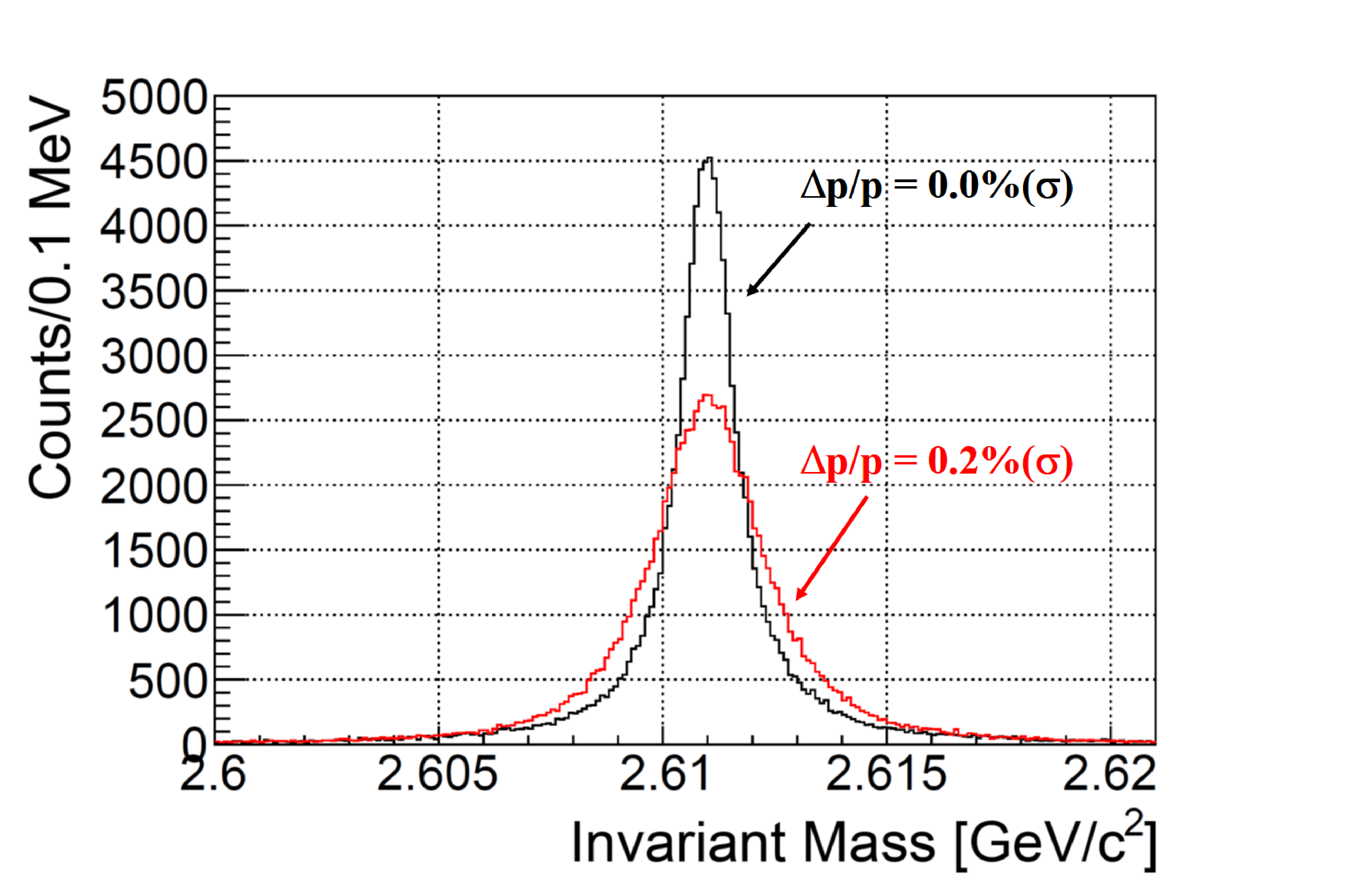}
 \end{center}
 \caption{
 Simulated $\Xi^- \Lambda$ invariant-mass spectrum for the $\Omega^- n$ bound state. 
 The black curve represents the intrinsic spectrum of the predicted bound state, while the red curve incorporates the experimental mass resolution. 
 Background contributions are omitted in this simulation.
 }
\label{fig:omega-n}
\end{figure}

At an incident kaon momentum of $7$~GeV/$c$, 
primary $\Omega^-$ production via $K^- p \rightarrow \Omega^- K^+ K^0$ ($\sigma = 2.0\,\mu\text{b}$) 
and $K^- p \rightarrow \Omega^- K^+ K^{*0}$ ($\sigma = 0.05\,\mu\text{b}$) yields $10.0$ and $0.48$ $\Omega^-/\text{spill}$, respectively, 
providing a total tagged beam intensity of $10.5\,\Omega^-/\text{spill}$. 
For an average $\Omega^-$ momentum of $3.5$~GeV/$c$, 
the mean flight length of $5.2$~cm corresponds to an effective deuteron target thickness of $0.8\,\text{g/cm}^2$. 
Assuming an $\Omega^- n \rightarrow \Xi^- \Lambda$ reaction cross section of $3.6$~mb, 
relevant decay branching ratios ($BR(\Omega^- n \rightarrow \Xi^- \Lambda) = 0.80$, 
$BR(\Xi^- \rightarrow \Lambda \pi^-) = 0.99$, 
$BR(\Lambda \rightarrow p \pi^-) = 0.64$), 
and a five-track detection efficiency of $0.50$, the expected production rate is $\sim 20$ events per day. 
This yields $\sim 2.0 \times 10^3$ events in a 100-day beam time for $\Omega^- d$ scattering, 
with direct $\Omega^- N$ production potentially supplying an additional $\sim 1.0 \times 10^3$ events if its cross section is $\sim 0.3\,\text{nb}$.
The intrinsic mass and width of the $\Omega^- n$ bound state are assumed to be $2611$~MeV/$c^2$ and $1.4$~MeV, respectively, 
in Breit--Wigner simulations, as shown in Fig.~\ref{fig:omega-n}. 
Achieving a spectrometer momentum resolution of $\Delta p / p \le 0.2\% (\sigma)$ provides an invariant-mass resolution of $\sim 1.0$~MeV ($\sigma$), 
which convolutes with the natural resonance width to yield an observed peak width of $1.6$~MeV ($\sigma$). 
Target energy-loss straggling plays a critical role in preserving this line shape: 
Straggling up to $1.0$~MeV ($\sigma$) allows the intrinsic width to be extracted with a precision of $\pm 0.1$~MeV ($\sigma$), 
whereas straggling exceeding $2.0$~MeV ($\sigma$) severely degrades the peak structure. 
Maintaining target thickness and material budget to limit energy straggling below $1.0$~MeV ($\sigma$) is therefore essential for resolving the bound-state parameters.

%%%%%%%%%%%%%%%%%%%%%%%%%%%%%%%%%%%%%%%%%%%%%%%%%%%%%%%%%%%%%%%%%%%
\subsection{Exotic Hadrons}

%\textcolor{red}{Ahn} \\

%---------------------------------------------------------------
\begin{figure}[!ht]
\centering
{
    \includegraphics[width=0.5\textwidth,keepaspectratio]{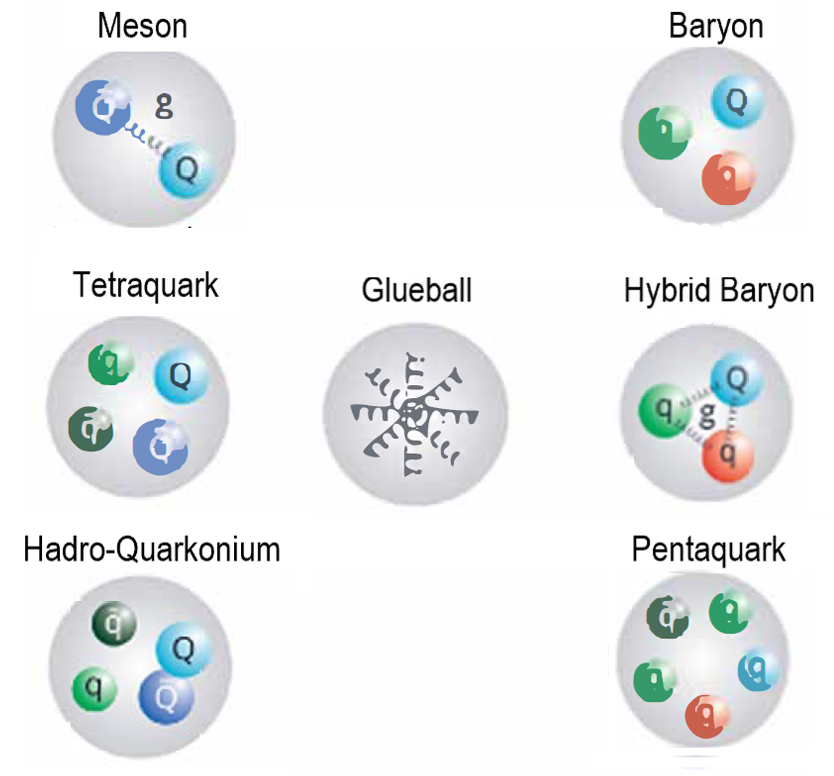}
} 
\centerline{\parbox{1\textwidth}{
\caption[] {\protect\small
   Illustration of elementary quark-gluon configurations of mesons (left) and baryons (right). The object in the center is a glueball, \textit{i.e.}, an extremely exotic hadron consisting solely of self-interacting gluons.
\label{figEx}    
   }} 
} 
\end{figure}
%-------------------------------------------------------------
At first sight, the seemingly simple picture of hadrons emerging from 
QCD is, in fact, deceptive. The complex field-theoretical dynamics lead to a large 
variety of spectroscopic configurations. The basic constituents, quarks and gluons, 
interact in a manifold manner, which will lead to a variety of intrinsic configurations 
forming the inner confined core of a hadron. A selection of expected elementary 
configurations is displayed in Fig.~\ref{figEx}. The core region of a physical 
hadron will contain a mixture of those configurations, \textit{i.e.}, hadron wave 
functions are typically quantum mechanical superpositions of multi-quark, quark-gluon, 
gluon-gluon, \textit{etc.}, components— all embedded atop a highly dynamical 
vacuum. The core region, albeit confined to an incredibly small volume of about
$0.5\times 10^{-45}~\mathrm{m^3}$, is only part of the complete hadron. The quark-gluon core polarizes the vacuum and, as a consequence, is surrounded by a cloud of virtual particles, mainly consisting of pairs of pions and other mesons.

Researchers have been looking for light and heavy exotics for over $60~\mathrm{years}$. If we find no evidence, we must ask a fundamental question: why? Why is our world so simple—why are only 2- and 3-quark objects available? 

%%%%%%%%%%%%%%%%%%%%%%%%%%%%%%%%%%%%%%%%%%%%%%%%%%%%%%%%%%%%%%%
\subsubsection{Light Pentaquarks} 

\begin{figure}[!ht]
\centering
{
    \includegraphics[width=0.6\textwidth,keepaspectratio]{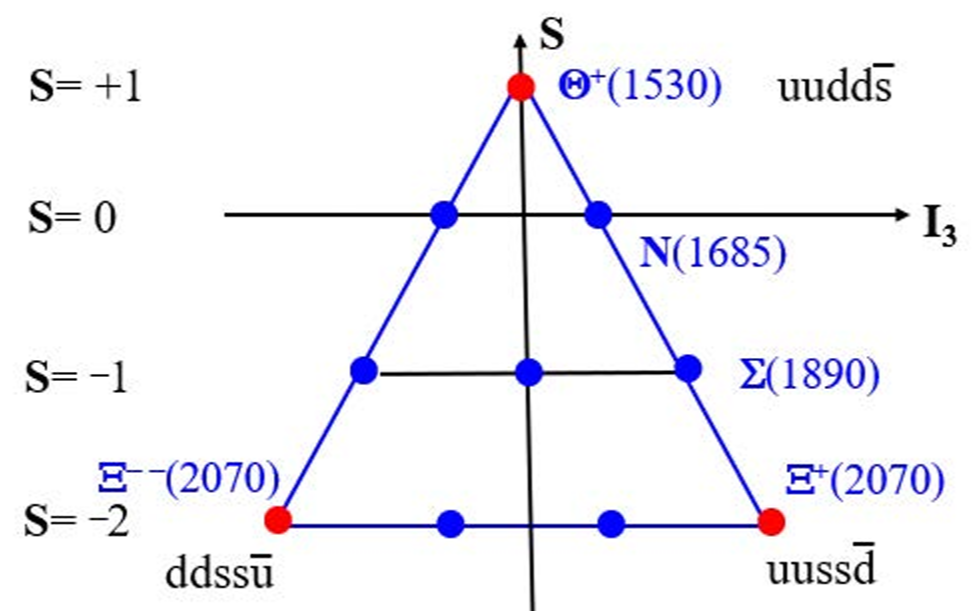}
} 
\centerline{\parbox{0.85\textwidth}{
\caption[] {\protect\small
   $\bar{10}$ plet of exotics baryons~\cite{deSwart:1963pdg}.
\label{fig5q}
   }} 
} 
\end{figure}

A common target in searches for light pentaquarks is the $\Theta^+(1530)$ light pentaquark~\cite{LEPS:2003wug, DIANA:2003uet} as a member of the anti-decuplet
predicted by the Chiral Soliton Model~\cite{Diakonov:1997mm} (Fig.~\ref{fig5q}). This is a strong signature of baryon exotics. While there are two more members of the $\bar{10}$: $\Xi^{--}(2070)$ and $\Xi^+(2070)$ that can also provide a signature. The predicted masses depend on the phenomenological Gell-Mann–Okubo (GMO) mass formula, which provides a sum rule for the masses of hadrons within a specific multiplet,  
determined by their isospin and strangeness or hypercharge generated by SU(3)~\cite{Gell-Mann:1961omu, Okubo:1961jc, Okubo:1962zzc}. Mixing can shift some masses in the GMO mass formula.
%---------------------------------------------------------------
%-------------------------------------------------------------

The reactions to looking at $\Xi^{--}(2070)$ and $\Xi^+(2070)$ are 
$K^-p\to K^+ K^+ \Xi^{--}$, 
$\Xi^{--} \to \Xi^- \pi^- \to (\Lambda \pi^-) \pi^- \to ((p\pi^-) \pi^-) \pi^- \to p 3\pi^-$, 
$\Xi^{--} \to \Sigma^- K^- \to (n \pi^-) K^-$, or 
$\Xi^{--} \to \Xi^\ast(1530)^- \pi^- \to (\Lambda K^-) \pi^- \to ((p\pi^-)K^-)\pi^-$. 
$K^-p\to \Xi^+ K^- \to (\Lambda \pi^+)K^- \to ((p\pi^-)\pi^+)K^+$. 
The threshold is $4.4~\mathrm{GeV/c}$ for a mass of $2070~\mathrm{MeV}$.

\begin{figure}[!ht]
\centering
{
    \includegraphics[width=0.48\textwidth,keepaspectratio]{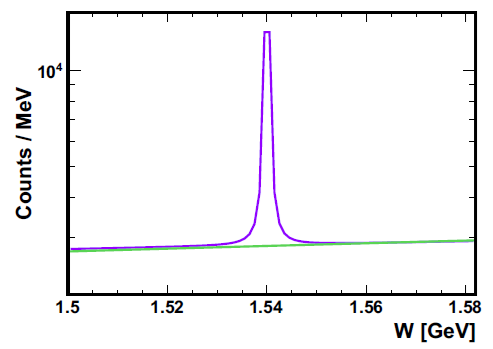}...
    \includegraphics[width=0.44\textwidth,keepaspectratio]{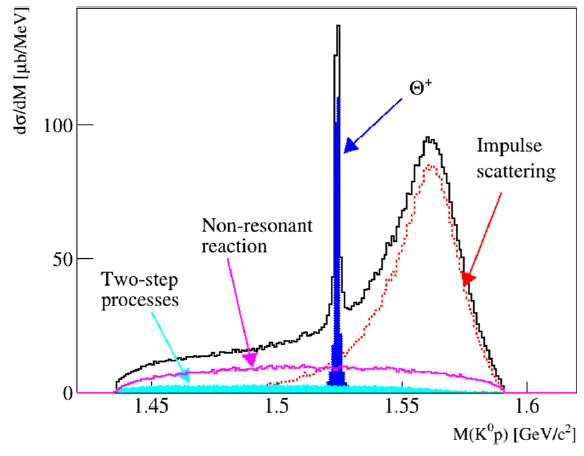}
} 
\centerline{\parbox{0.85\textwidth}{
\caption[] {\protect\small
   \underline{Left:} Expected number of events in reaction $K_Lp \to K^+n$ as a function of $W$ at Jefferson Lab~\cite{Amaryan:2024koq}. The background for $K_Lp \to K^+n$ (solid green curve) was simulated based on the prediction of the model~\cite{Iizawa:2023xsi}.
   \underline{Right:} Simulated $K^0p$ mass spectra for $K^+d \to K^0pp$ reaction at $0.50~\mathrm{GeV/c}$ at 
   J-PARC~\cite{Ahn:2023hiu}.
\label{fig5Nq}
   }} 
} 
\end{figure}

The KLF experiment at Jefferson Lab~\cite{KLF:2020gai} can measure the reaction $K_L p\to K^+n$ and look for the $\Theta^+$~\cite{Amaryan:2024koq}. One can expect 18k~events in the peak in 100~days of running time, taking into account the acceptance and efficiency of kaon registration (Fig.~\ref{fig5Nq}(left)). 

The J-PARC experiment is expected to collect 130k $\Theta^+$ events in 15 days of running time using the reaction $K^+d\to K^0pp$~\cite{Ahn:2023hiu} (Fig.~\ref{fig5Nq}(right)). 

%---------------------------------------------------------------
%-------------------------------------------------------------

The previous attempt to search for $\Xi^{--}$ was made by the NA49 Collaboration at CERN SPS in proton-proton collisions at $\sqrt{s} = 
17~\mathrm{GeV}$~\cite{NA49:2003fxh}. Evidence was shown for the existence of a
narrow $\Xi^-\pi^-$ baryon resonance with a mass of $1.862\pm 0.002~\mathrm{GeV}$ and a width below the detector resolution of about $0.018~\mathrm{GeV}$. The significance was estimated to be above $4.2\sigma$.

%%%%%%%%%%%%%%%%%%%%%%%%%%%%%%%%%%%%%%%%%%%%%%%%%%%%%%%%%%%%%%%%%%%
\subsubsection{Heavy Pentaquarks} 

\begin{figure}[!ht]
\centering
{
    \includegraphics[width=0.45\textwidth,keepaspectratio]{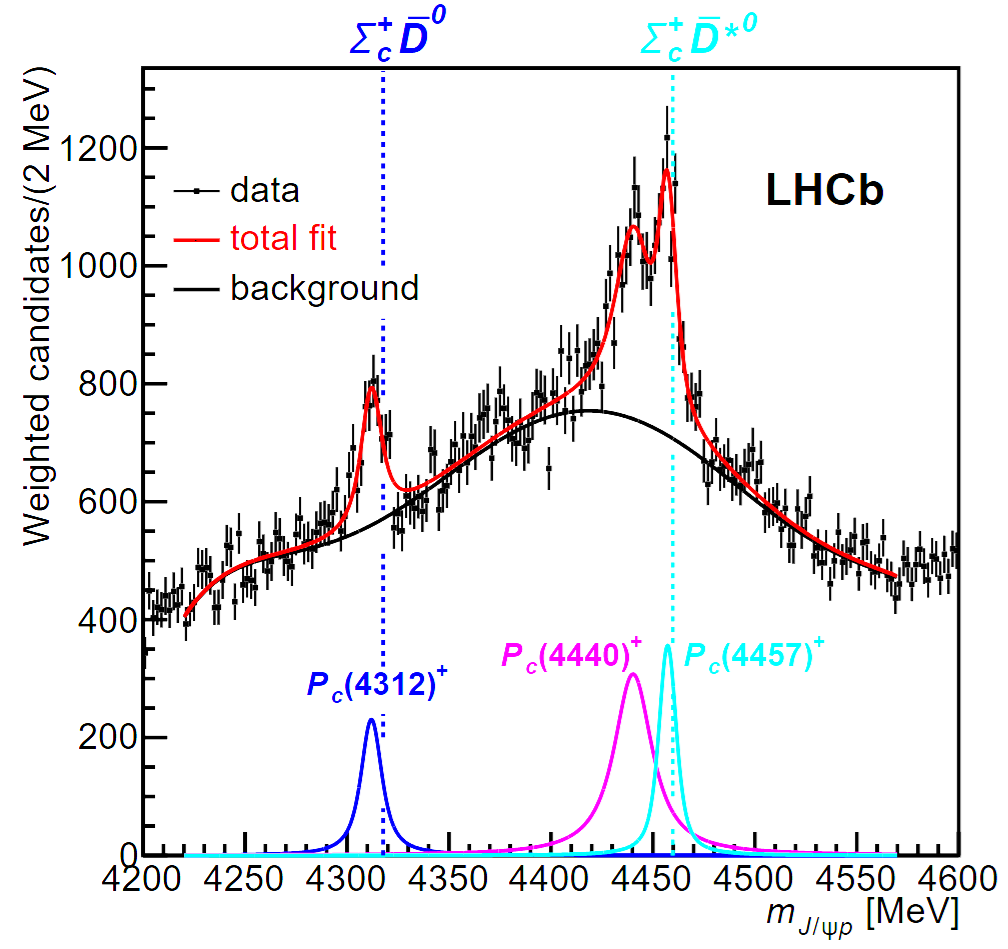}
    \includegraphics[width=0.50\textwidth,keepaspectratio]{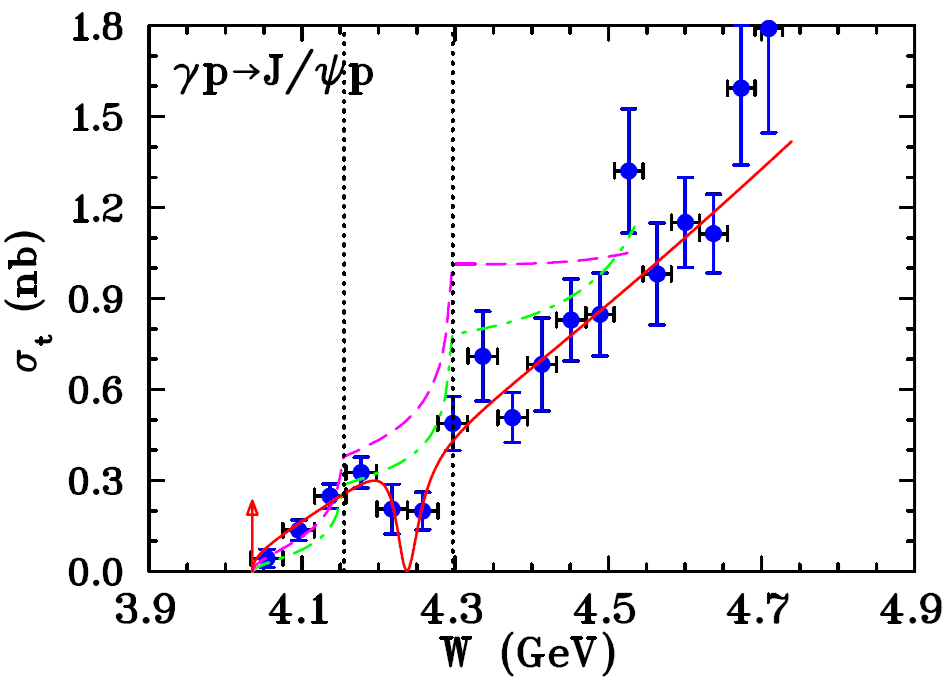}
} 
\centerline{\parbox{1\textwidth}{
\caption[] {\protect\small
\underline{Left}: Fit to the $J/\psi p$ mass distribution, in which 
events were weighted to suppress $\Lambda^\ast \to pK^-$ backgrounds, of three 
Breit--Wigner functions and a sixth-order polynomial background. This fit was used to determine the central values of the masses and widths of the $P^+_{c\bar{c}}$ ̄states (formerly known as $P^+_c$) reported by LHCb~\cite{LHCb:2019kea}. The mass thresholds for the $\Sigma^+_c \bar{D}^0$ and $\Sigma^+_c \bar{D}^{\ast 0}$ final states are superimposed.
\underline{Right}: The GlueX total cross section for the $\gamma p\to J/\psi~p$ 
photoproduction (blue filled circles)~\cite{GlueX:2023pev}. The magenta dashed (green dash-dotted) curve shows the open charm model predictions~\cite{Du:2020bqj} with 
$q_{max} = 1~\mathrm{GeV/c}$ ($q_{max} = 1.2~\mathrm{GeV/c}$). This model does not fit 
the GlueX data and has no normalization factor. The phenomenological best-fit result including the effect of the destructive interference is 
shown by the red solid curve~\cite{Strakovsky:2023kqu}. Vertical black dotted lines show $\Lambda_c \bar{D}^{(\ast)}$ thresholds. The red vertical arrow indicates the 
J/{\ensuremath{\psi}} production threshold ($W = 4.035~\mathrm{GeV}$).
\label{fig5q2} 
} }
}  
\end{figure}

Recently, the LHCb Collaboration 
reported three heavy pentaquark observations using the reaction $\Lambda_b \to 
J/\psi p K^-$ (Fig.~\ref{fig5q2} left)~\cite{LHCb:2019kea}. The GlueX 
Collaboration reported the non-observation of bumps in the inelastic reaction 
$\gamma p \to J/\psi p$~\cite{GlueX:2023pev}. One concern is the apparent dip 
($2.6\sigma$) in the GlueX data at approximately $q = 0.5-0.6~\mathrm{GeV/c}$, 
where $q$ is the CM momentum of $J/\psi$ ($W = 4.2-4.3~\mathrm{ 
GeV}$)\footnote{While the 007 data~\cite{007:2026dow} lacks 
coverage in $q$ to make a firm statement about the existence of the dip, more 
recent CLAS12 electroproduction at small $Q^2$~\cite{CLAS:2026lls} does not show 
evidence of the dip. Still, the uncertainties are very large (due to low 
statistics), making it difficult to solve this puzzle.} (Fig.~\ref{fig5q2}, 
right). This could hypothetically be caused by the destructive interference 
between a small resonant $s$-channel pentaquark signal and a large nonresonant 
contribution~\cite{Strakovsky:2023kqu}.
%---------------------------------------------------------------
%-------------------------------------------------------------

Let us note that the effect of charm exchange is smaller than that of gluon exchange~\cite{Du:2020bqj}. The gluon contribution can be strongly suppressed due to the ``young'' effect~\cite{Strakovsky:2023kqu}. Furthermore, the interference between open charm and gluon exchange may produce a dip, but there is room for a resonance (Fig.~\ref{fig5q2} right)~\cite{Strakovsky:2023kqu}.

There are still no threshold measurements for the reaction $\pi^-p \to 
J/\psi n$. Theoretical predictions for the $J/\psi$ production cross section span a wide range, from $1~\mathrm{pb}$ to $50~\mathrm{nb}$ at $W = 4.4~\mathrm{GeV}$, depending on how these limits are interpreted~\cite {Kim:2016cxr, Sibirtsev:1998cs, Lu:2015fva, Clymton:2026ahm, Wu:2013xma}. If the cross section reaches approximately $4~\mathrm{nb}$ at $p = 9.5~\mathrm{GeV/c}$, the anticipated $J/\psi$ yield in the momentum range of $p = 8.2 -- 11.0~\mathrm{GeV/c}$ is estimated to be $10^4$ events.

We therefore consider whether simple background or resonance interference is capable of reproducing the low-energy behavior visible in the
cross-section data. Through interference, the cross section can develop either a peak or a dip (through constructive or destructive interference). 
We suggested applying the rearrangement interference to reveal faint resonance signals (amplification by interference with a strong background signal). The relative phase leads to constructive (bump) or destructive (dip) interference for a particular partial wave~\cite{Strakovsky:2023kqu}. A pedagogical mini-review of quantum interference is given in Ref.~\cite{Azimov:2009ta}. Most theoretical analyzes of the GlueX photoproduction data treat the non-observation of the LHCb pentaquark as an upper limit due to constructive interference.

Because the interference phase, $\alpha$, in the reaction $\pi^-p\to P_{c\bar{c}}^0 \to J/\psi n$ amplitude $f = b + R~\exp{(2 i \alpha})$ (where $b$ is a non-resonance background and $R$ is a $s$-channel resonance) is unknown, one cannot predict the effect of a heavy exotic resonance, which can manifest itself as a dip, bump, or a more complicated structure~\cite{Lu:2026cfr}.

%%%%%%%%%%%%%%%%%%%%%%%%%%%%%%%%%%%%%%%%%%%%%%%%%%%%%%%%%%%%%%%%%%%%%%
\subsubsection{Open Charm} 

Hidden- and open-charm photoproduction and hadron-induced measurements allow us to understand the dynamics of charmed-light-quark interactions and search for the heavy LHCb pentaquark. There is no open-charm threshold data ($\gamma p \to \Lambda_c^+ \bar{D}^0$), and theory is ``blind'' because most of the couplings are unknown. All predictions for open charm photoproduction are arbitrary (see, for instance,~\cite{Zhang:2025, Tomasi-Gustafsson:2004hel}).

%%%%%%%%%%%%%%%%%%%%%%%%%%%%%%%%%%%%%%%%%%%%%%%%%%%%%%%%%%%%%%%%%%%%%%%%
\subsubsection{Tetraquarks} 

Although it was light hadron spectroscopy that led the way to the discovery of color degrees of freedom and QCD, much of the field remains poorly understood, both theoretically and experimentally~\cite{Pennington:2013gyq}. The availability of pion and kaon beams provides an important opportunity to improve this situation. Experimentally, meson spectroscopy can be investigated by using PWAs to determine quantum numbers from the angular distributions of final-state particles. Such methods will be used to analyze data from future measurements at K10 and $\pi20$.
%---------------------------------------------------------------
\begin{figure}[!htbp]
\centering
{
\includegraphics[width=0.32\textwidth,keepaspectratio]{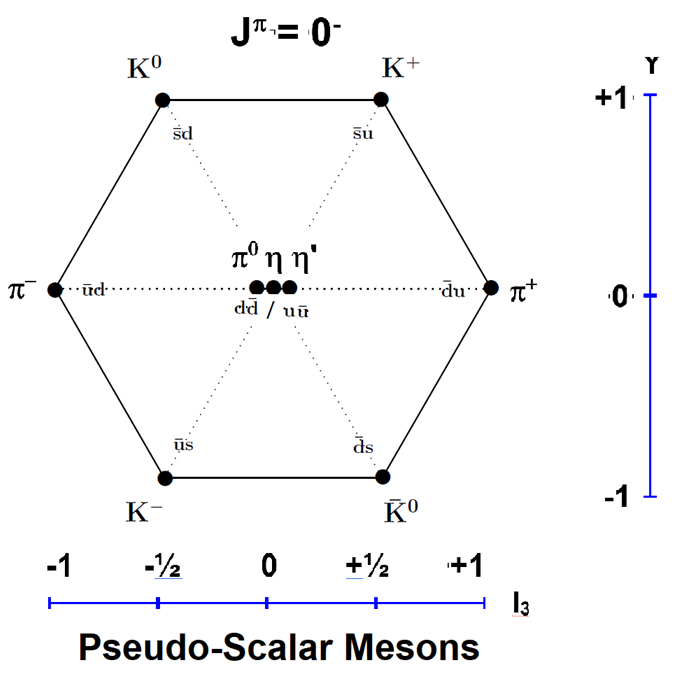}    \includegraphics[width=0.32\textwidth,keepaspectratio]{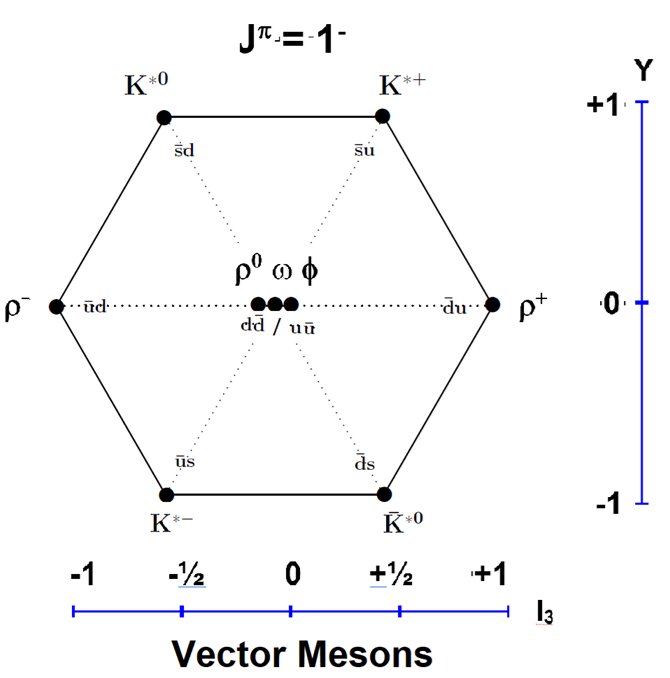}
\includegraphics[width=0.32\textwidth,keepaspectratio]{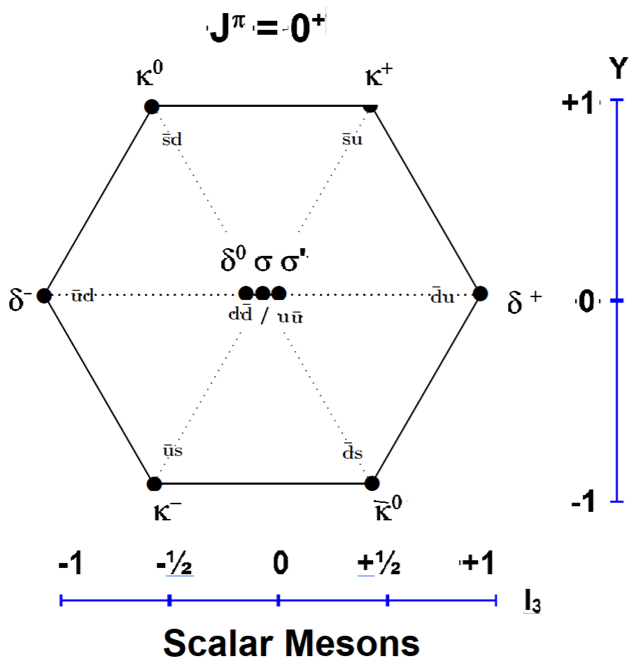}
} 
\centerline{\parbox{1\textwidth}{
\caption[] {\protect\small
The lowest meson SU(3) flavor nonets of pseudoscalar (left), vector (center), and scalar (right) mesons as functions of hypercharge $Y$ and isospin $I_3$~\cite{deSwart:1963pdg}. Different to the baryons, mesonic two-quark systems of $\{u,d,s\} \otimes \{\bar{u}, \bar{d}, \bar{s}\}$ structure arrange into SU(3) octets and accompanying singlets. The isoscalar (charge-neutral) octet mesons obtain an isoscalar singlet partner. The singlet mesons are included in the octet diagrams, giving rise to the octet-singlet pairs $\{\eta,\eta^\prime\}$, $\{\omega,\phi\}$, and $\{\sigma = f_0(500), \kappa = f_0(980)\}$ in the pseudo-scalar, vector, and scalar meson sectors, respectively. Singlets and octets are mixed by, in principle, arbitrary mixing angles. A widely used choice is Ideal Mixing, chosen such that the isoscalar octet mesons $\eta$, $\omega$, $\sigma$ do not contain a $s\bar{s}$ component. Electromagnetic effects lead to $\omega - \rho$ mixing, and correspondingly, $\sigma - \delta^0$ mixing has to be expected. Scalar mesons may contain multi-pion, \textit{i.e.}, multi-$q\bar{q}$ components. The complexities of scalar mesons are especially visible in the isovector scalar meson $\delta = a_0(980)$. $a_0(980)$ is decaying preferentially into $\eta \pi$, finally ending in three pions, but also $K \bar{K}$ and $\eta^\prime \pi$ decays are 
reported~\cite{ParticleDataGroup:2024cfk}. The physical counterpart of the 
$\kappa$~meson is the $K_0^\ast(700)$ meson of a notoriously uncertain pole structure~\cite{ParticleDataGroup:2024cfk}. Thus, the physically observed mesons are not identical to the bare SU(3) mesons.
\label{figMes} 
} }
%\label{figMes} 
}  
\end{figure}
%-------------------------------------------------------------

The chief areas of interest in spectroscopy are light scalar mesons (Fig.~\ref{figMes}) and multiquark states, glueballs, and hybrids (Fig.~\ref{figEx}). The last three represent new forms of matter compared to the familiar quark-antiquark and three-quark states that comprise the majority of mesons and baryons. It has long been suggested that such states can exist, but whether the dynamics of QCD permit them or whether they are observable remains an open and contentious issue today. Because mesons produced by $t$-channel exchange from nuclear targets access all mesonic quantum numbers, these exotic states are open to experimental investigation.

\begin{figure}[!htbp]
\centering
{   \includegraphics[width=1\textwidth,keepaspectratio]{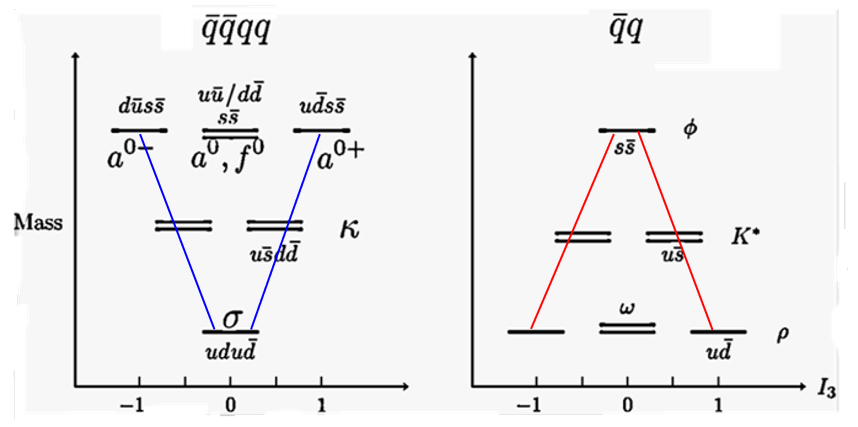}
} 
\centerline{\parbox{1\textwidth}{
\caption[] {\protect\small
   A cartoon representation of the masses of a $\bar{q}\bar{q}qq$ nonet (left) compared with a $q\bar{q}$ nonet (right)~\cite{Jaffe:1999ze}. The blue and red solid lines connecting the points are included only to guide the eye.
\label{fig4q}   
   }} 
%\label{fig4q} 
} 
\end{figure}

Figure~\ref{fig4q} illustrates inverted mass hierarchy tetraquarks for scalar mesons (left) and ordinary meson states for vector mesons (right). It shows a very different mass hierarchy, suggesting $4q$ tetraquarks in a structure of scalar mesons~\cite{Jaffe:1976ig, Jaffe:1999ze}. Certainly, there is no clear distinction between $4q$ exotic and ``meson molecule'' categories.
%---------------------------------------------------------------
%-------------------------------------------------------------

Jose Pelaez says that ``On theoretical issues in Unitarized ChPT, unfortunately, the $a_0$ is the most unstable to reach any robust conclusion. Most likely, out of the lightest scalars,  it is the one with significant mixtures of many different compositions (molecule, genuine $q\bar{q}$, tetraquark).''

%%%%%%%%%%%%%%%%%%%%%%%%%%%%%%%%%%%%%%%%%%%%%%%%%%%%%%%%%%%%%%%%%%%%
\subsection{Structure Functions}

%\textcolor{red}{Tomida, Ahn, Yongsun}\\
%\textcolor{red}{Introduction: Tomida, Ahn, Yongsun} \\
%\textcolor{red}{Transition GPDs: Yongsun, Sangyeong} \\
%\textcolor{red}{Kaon PDF: Tomida}\\
%Text corrected by Hyeon-Dong on 2026-12-29.

To understand the structure of hadrons, it is also important to study them in terms of parton degrees of freedom (quarks and gluons).
%\textcolor{red}{Parton distribution functions and related correlation functions describe
%the momentum and spatial distributions of quarks and gluons inside hadrons.}
%PDF is only a function of momentum fraction.
The simplest description is given by parton distribution functions (PDFs), which describe the probability density of finding a quark or gluon carrying a fraction $x$ of the hadron's longitudinal momentum.
Transverse momentum-dependent distributions (TMDs) extend this description by incorporating the transverse momentum of partons and its correlations with parton and hadron spins.
Generalized parton distributions (GPDs), in turn, encode complementary information on the transverse spatial distribution of partons and its correlation with their longitudinal momentum~\cite{Muller:1994ses,Ji:1996ek, Radyushkin:1996nd, Diehl:2003ny}.

Nucleon PDFs have been determined over a wide kinematic range and provide a well-established description of the longitudinal momentum distributions of quarks and gluons.
Important directions for future PDF studies include polarized nucleon PDFs, sea-quark distributions, and meson PDFs such as those of the kaon.
TMDs have been accessed through semi-inclusive deep inelastic scattering and Drell-Yan processes, although spin-dependent TMDs are much less constrained than unpolarized ones.
%revealing information on the transverse momentum and spin-dependent distributions of partons, although their three-dimensional momentum structure is not yet fully understood.
%GPDs have been investigated mainly through lepton-induced exclusive processes\textcolor{blue}{~\cite{Favart:2015umi, Guidal:2013rya}} and provide access to correlations between the longitudinal momentum and transverse spatial distributions of partons. While significant progress has been made, experimental information on GPDs remains limited compared with PDFs and TMDs, particularly over a broad kinematic region.
% GPDs provide access to correlations between the longitudinal momentum and transverse spatial distributions of partons.
GPDs have been studied mainly through lepton-induced reactions such as deeply virtual Compton scattering (DVCS), $lN \to l' N'\gamma$,
and deeply virtual meson production (DVMP), $lN \to l' N' M$ (see, e.g., Ref.~\cite{Diehl:2023nmm}).
Despite significant progress, experimental constraints on GPDs remain limited compared with those on PDFs and TMDs.

The future Electron-Ion Collider (EIC) will measure a variety of hard exclusive reactions, including DVCS and DVMP, with high precision over a wide kinematic range. In addition, 
the kaon and antiproton beams available at K10 can provide unique opportunities to study partonic structure through previously unexplored reactions and kinematic regions~\cite{Kroll:2019wug, Kumano:2009he}. 

%%%%%%%%%%%%%%%%%%%%%%%%%%%%%%%%%%%%%%%%%%%%%%%%%%%%%%%%%%%%%%%%%
\subsubsection{Transition GPDs} 

The GPD framework for studying the internal structure of the nucleon can be extended to nucleon-to-resonance or nucleon-to-hyperon transitions by introducing the concept of transition GPDs.
This offers systematic tools for describing baryon excitation at the microscopic level of quarks and gluons.
Transition GPDs are defined as non-diagonal hadronic matrix elements of bilocal light-cone QCD operators. They provide richer structural information than diagonal GPDs alone, including how the spin and flavor content of partons is redistributed in the course of the transition~\cite{Diehl:2024bmd}.

Non-diagonal hard exclusive reactions in which the nucleon transitions to a resonance or a hyperon whose mass remains well below the hard scale can be described within collinear factorization in the generalized Bjorken limit.
The corresponding transition GPDs can be accessed through these processes.
Considerable theoretical progress has been made in developing phenomenological predictions for experimental observables~\cite{Kroll:2022roq, Semenov-Tian-Shansky:2023bsy, Diehl:2024bmd}. Experimental investigations have also begun to emerge, with the first beam spin asymmetry measurement of exclusive $\pi^-\Delta^{++}$ electroproduction at Jefferson Lab~\cite{CLAS:2023akb} providing an observable sensitive to $N\to\Delta$ transition GPDs.
These developments establish non-diagonal hard exclusive reactions as promising probes of the partonic structure of hadron resonances.

%\textcolor{olive}{GPDs have been studied mainly through lepton-induced reactions, such as Deeply Virtual Compton Scattering (DVCS), $lN \to l' N'\gamma$,
%and Deeply Virtual Meson Production (DVMP), $lN \to l' N' M$ reactions.
%These reactions will be explored more intensively at the future EIC collider through high-precision measurements over a wide kinematic range.}\textcolor{brown}{(Perhaps these two sentences could be moved to the middle of the introduction part?->Thanks for your comments. We will keep it here.)}

Beyond lepton-induced processes, hadron beams open new avenues for probing GPDs and transition GPDs.
Of particular relevance to J-PARC is the meson-induced exclusive Drell-Yan process, $MN \to l^+l^- B$, in which a massive lepton pair is produced along with a recoiling baryon, $B = N, N^\ast$, or $Y$~\cite{Berger:2001zn, Sawada:2006LoI, Sawada:2016mao}. 
The underlying hard subprocess is the timelike counterpart of that in DVMP. 
This correspondence provides a means of testing the universality of GPDs and the validity of QCD factorization across spacelike and timelike hard exclusive reactions~\cite{Mueller:2012sma}.
Moreover, as in DVMP, the quantum numbers of the incident meson and final-state baryon select QCD operators with a specific flavor transition. 
With isospin and SU(3) flavor symmetry relations imposed, this can help constrain the nucleon GPD associated with a given quark flavor separately from the others.
Other proposals dedicated to hadron-beam experiments also include hadronic reactions, $NN \to \pi NB$~\cite{Kumano:2009he, Tomida:2025Y7}, and single diffractive hard exclusive processes, such as $\pi N \to \gamma\gamma N'$~\cite{Qiu:2022bpq, Qiu:2022pla, Qiu:2024mny, Tomida:2024EPJ}.
These have been proposed as new classes of hard reactions for accessing GPDs, 
where the former probes GPDs in the Efremov-Radyushkin-Brodsky-Lepage region and the latter offers observables with enhanced sensitivity to the $x$-distribution.

\begin{figure}
    \centering
    \includegraphics[width=0.95\linewidth]{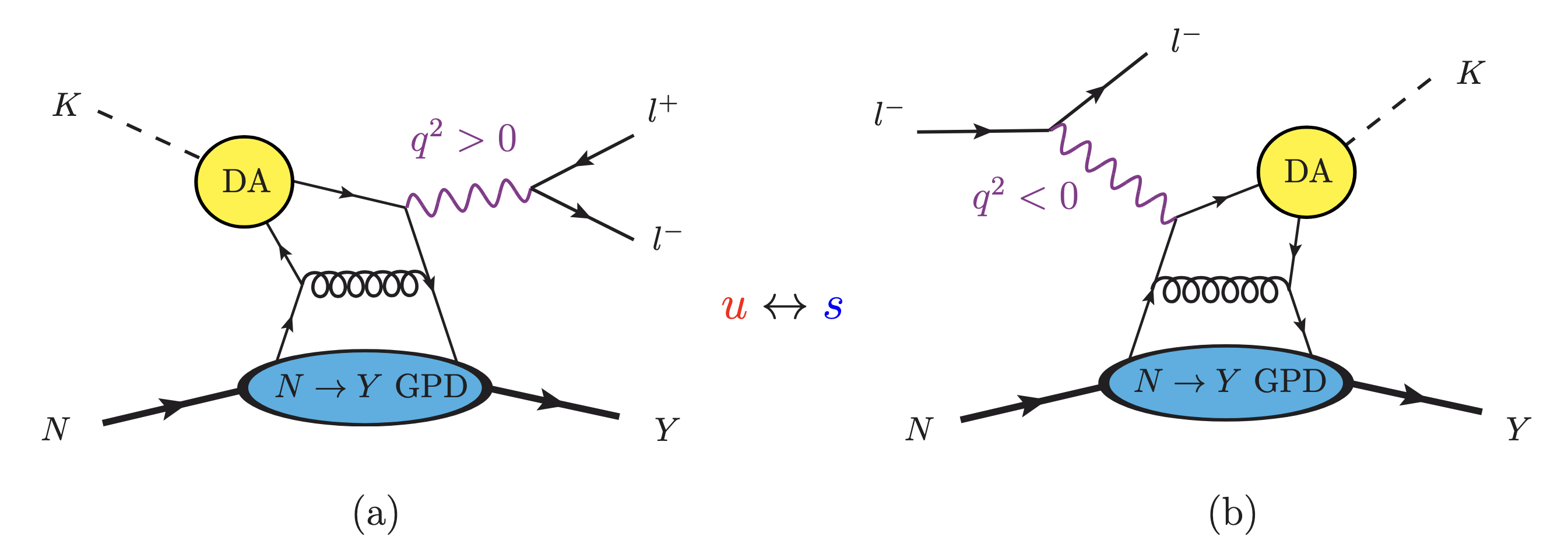}
    \caption{Schematic representation of the factorized amplitudes at leading order for the kaon-induced exclusive Drell-Yan process 
    (a) and its spacelike counterpart, exclusive kaon electroproduction. 
    (b) The corresponding hard coefficient functions are related by crossing of the $u$- and $s$-channel processes.}
    \label{fig:kaon_drell-yan}
\end{figure}

%\textcolor{blue}{The Electron-Ion Collider (EIC), currently under construction at Brookhaven National Laboratory (BNL), is motivated primarily by the need to map \textcolor{red}{multidimensional partonic structure, including GPDs and TMDs,} with unprecedented precision over a broad kinematic range~\cite{Accardi:2012qut, AbdulKhalek:2021gbh}. Through high-luminosity measurements of deeply virtual Compton scattering (DVCS) and deeply virtual meson production (DVMP), the EIC is expected to provide the first genuinely three-dimensional tomographic images of the internal structure of the proton and light nuclei.}

In this context, the K10 beamline can play a complementary role in advancing this physics program.
The kaon beam available at K10 offers an opportunity to access nucleon-to-hyperon transition GPDs through the hard exclusive Drell-Yan process~\cite{Kroll:2019wug, Jia:2026ufq}:
\begin{eqnarray}
    K^-(k) + N(p_N) \to \gamma^*(q) + Y(p_Y) \to l^+(l_1) + l^-(l_2) + Y(p_Y) \>.
    \label{exclusive_DY}
\end{eqnarray}
This reaction is the timelike counterpart of hard exclusive kaon electroproduction~\cite{Berger:2001zn, Mueller:2012sma,Kroll:2019wug}, as illustrated in Fig.~\ref{fig:kaon_drell-yan}. The collinear factorization theorem for this reaction is expected to hold in close analogy with DVMP, with analyticity and time-reversal symmetry relating the hard scattering subprocesses in the spacelike ($q^{2} < 0$) and timelike ($q^{2} > 0$) regions. In the generalized Bjorken limit, characterized by large timelike photon virtuality and invariant mass of the kaon-nucleon system, $q^2, W^2 = (k+p_N)^2 \to \infty$, with the scaling variable $\tau = q^2/{(2p_N\cdot k)}$ held fixed and the momentum transfer $t = (p_Y-p_N)^2$ remaining at the hadronic mass scale, the amplitude factorizes into a perturbatively calculable hard coefficient function and soft matrix elements associated with the two hadronic sectors, represented by the kaon distribution amplitude and the $N \to Y$ transition GPDs.

\begin{figure}
    \centering
    \includegraphics[width=0.7\linewidth]{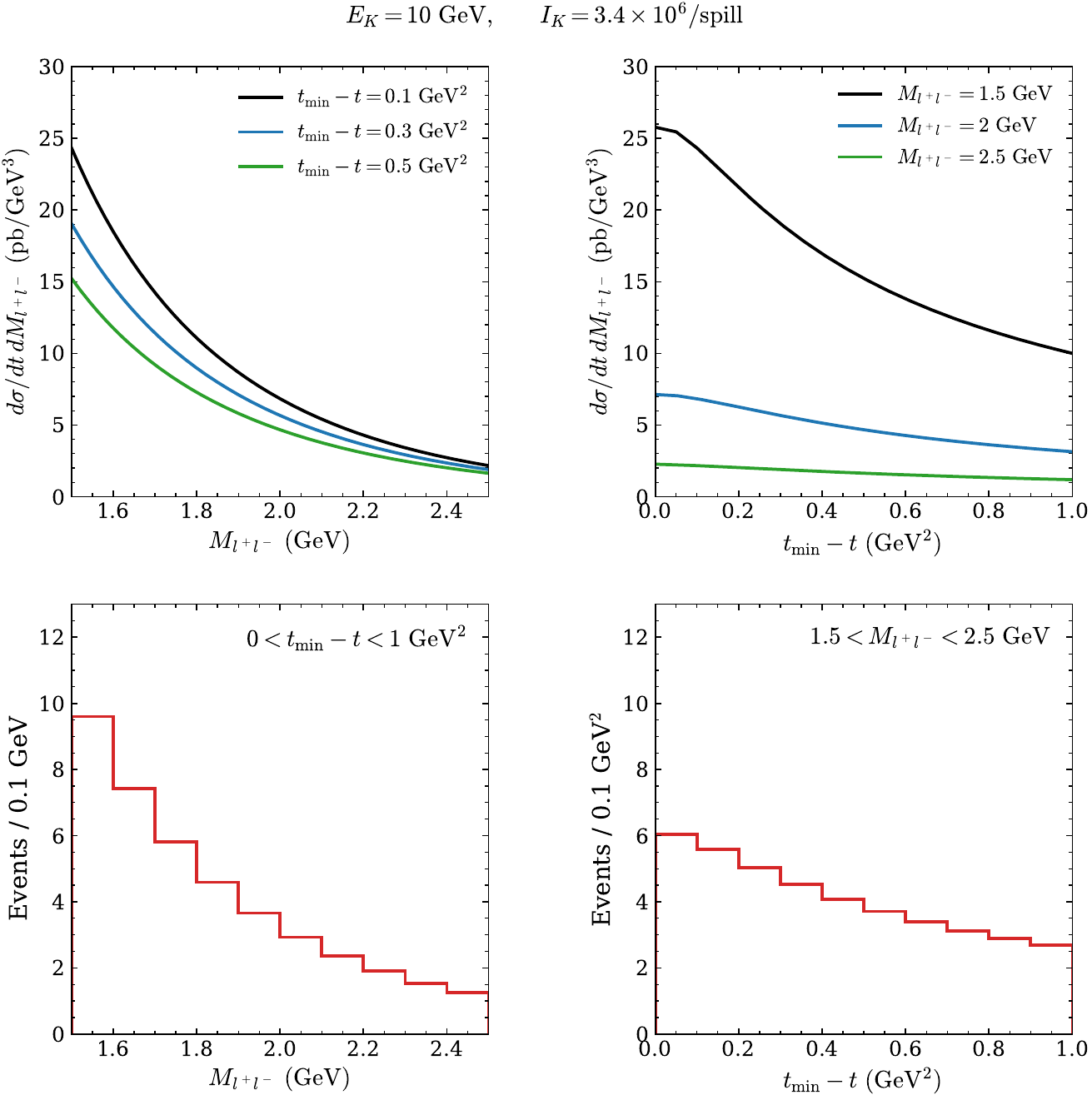}
    \caption{Differential cross sections and expected event yields for the $K^- p \to l^+ l^- \Lambda$ process with a $10~\mathrm{GeV}$ kaon beam. The event yields are estimated under the anticipated K10 beam conditions, assuming a beam intensity of $3.4 \times 10^6 / ~\mathrm{spill}$ with a spill repetition period of $4.24~\mathrm{sec}$, as given in Table~\ref{tbl:K10RFResultK}, a target thickness of $4~\mathrm{gm/cm^2}$, and 50 days of beam time. For illustration, an overall detector acceptance--efficiency of 80\% is assumed. The results are preliminary.}
    \label{fig:kaon_drell-yan_XS}
\end{figure}

Preliminary estimates for the $K^-p\to l^+l^-\Lambda$ process under kinematic conditions relevant to the K10 beamline are presented in Fig.~\ref{fig:kaon_drell-yan_XS}. 
The cross section is calculated within the leading-twist handbag approach, where only the longitudinally polarized virtual photon is retained, and the hard scattering amplitude is evaluated at leading order, as in Refs.~\cite{Berger:2001zn, Sawada:2016mao}. 
The nonperturbative inputs to the convolution integral with the hard coefficient functions are the $p\to\Lambda$ transition GPDs and the kaon distribution amplitude.
The $p\to\Lambda$ transition GPDs are related to the nucleon GPDs through SU(3) flavor symmetry relations, for which the Goloskokov-Kroll model is adopted~\cite{Goloskokov:2009ia, Goloskokov:2011rd, Kroll:2019wug}, while the kaon distribution amplitude is taken from lattice QCD calculations~\cite{RQCD:2019osh}. 
%\textcolor{red}{IS: I would not call the "handbag" model the "Goloskokov-Kroll" model, specifically that Peter Kroll is the primary developer.}
%\textcolor{brown}{SY: Thank you for the comment. Here, GK model refers to the phenomenological model of the nucleon GPDs that I used in the estimation, while the handbag diagram refers to the leading contribution in the factorized description of DVCS/DVMP.Let me try to revise it more clearly.}
The upper panels of Fig.~\ref{fig:kaon_drell-yan_XS} show the dependence of the differential cross section on the dilepton invariant mass $M_{l^+l^-}=\sqrt{q^2}$ and the momentum transfer $t$, while the lower panels present the expected event yields under the assumed experimental conditions specified in the caption. These estimates serve to assess the feasibility of probing $N\to Y$ transition GPDs at K10.

GPD studies using secondary meson beams at J-PARC would provide an important complement to existing and future programs at lepton-beam facilities.
Investigations of timelike hard exclusive reactions have already attracted growing interest, with pioneering measurements of timelike Compton scattering at Jefferson Lab providing an early experimental test of GPD universality~\cite{CLAS:2021lky}.
A quantitative comparison of GPDs accessed through spacelike DVMP at the future EIC and timelike exclusive Drell-Yan processes at K10 would provide a natural extension of this program.
The kaon beam at K10 further extends studies of the partonic structure of baryons into the strange quark sector by inducing nucleon-to-hyperon transitions.

\subsubsection{Kaon PDFs} 

Pion and kaon PDFs are of particular interest because pions and kaons are both Goldstone bosons and quark-antiquark bound states.
Ref.~\cite{CHANG2024138820} points out that the ratio of the $x$-dependence of the cross sections for kaon- and pion-induced Drell-Yan reactions and $J/\Psi$ production is sensitive to the meson PDFs.
The $K^-/\pi^-$ ratio is sensitive to the difference between the $\overline{u}$ quark distributions in the kaon and the pion.
The NA3/WA39 data show a drop in the cross sections at large $x$ in the kaon/pion induced reactions~\cite{Badier1983, CORDEN1980411}.
This indicates a softer $\overline{u}$-quark distribution in the kaon than in the pion.
On the other hand, the $K^+/\pi^+$ ratio is sensitive to the gluon distributions in the mesons.
This is because $q \overline{q}$ annihilation is suppressed in the kaon-induced reaction:
The $\overline{s}$ quark in the kaon annihilates with only sea quarks, while the $\overline{d}$ quark annihilates with the valence $d$ quarks in the nucleon.
The gluon-gluon fusion contribution is dominant in the case of the kaon.
The experimental data for these reactions were taken more than 40~years ago.
New high-precision measurements at K10 combined with the existing data will provide improved constraints on quark and gluon distributions in mesons.
% over several beam energies -> Removed because 10 GeV can be the lowest energy for these reactions.

%%%%%%%%%%%%%%%%%%%%%%%%%%%%%%%%%%%%%%%%%%%%%%%%%%%%%%%%%%%%%%%%%%%%%%
\subsection{Physics with Antiproton and Antideuteron Beams} \label{sec:pbar}

The K10 beam line is not only a kaon beam line.
Because the RF and ES separators select particles by velocity, the same beam line can be tuned to deliver separated antiproton ($\bar{p}$) beams and, at a much lower intensity, antideuteron ($\bar{d}$) beams.
In the momentum range of K10, up to about 10~GeV/$c$, $\bar{p}p$ collisions reach center-of-mass energies from $\sqrt{s}\simeq 2.4$~GeV (at 2~GeV/$c$) to $\sqrt{s}\simeq 4.5$~GeV (at 10~GeV/$c$).
This range covers the production thresholds of all hyperon–antihyperon pairs up to $\bar{\Omega}\Omega$, the whole charmonium region including the $XYZ$ states, the predicted mass range of the lightest charmonium hybrids, and the thresholds of the lightest open-charm meson pairs.
The antiproton program at K10, therefore, extends the multi-strangeness physics described in Sec.~\ref{sec:k10program} to a complementary production mechanism and opens access to the charm sector.
Antideuteron beams in the GeV/$c$ region, which cannot be provided by antiproton storage rings, give access to a small but timely program connected to astroparticle physics.

%%%%%%%%%%%%%%%%%%%%%%%%%%%%%%%%%%%%%%%%%%%%%%%%%%%%%%%%%%%%%%%%%%
\subsubsection{Antiproton beams at K10 and relation to PANDA}

The broadest physics program with antiprotons in this energy region has been formulated by the PANDA collaboration for the High Energy Storage Ring (HESR) at FAIR~\cite{PANDA:PPR, PANDA:PhaseOne}.
PANDA will use a phase-space-cooled, internal-target $\bar{p}$ beam of 1.5–15~GeV/$c$ with a design luminosity of $2\times10^{32}$~cm$^{-2}$s$^{-1}$ and a momentum spread down to $\Delta p/p\sim10^{-5}$. The K10 beam is a different tool.
%The ES option provides $1.5\times10^{7}$ $\bar{p}$ per spill at 4~GeV/$c$ with a $\bar{p}:\pi^-$ ratio of 81:1 (Table~\ref{tbl:K10ESResult}).
%On a 10-cm liquid-hydrogen target, this corresponds to an average luminosity of $L\simeq 8\times10^{29}$~cm$^{-2}$s$^{-1}$, or about 70~nb$^{-1}$ per day, which is two orders of magnitude below the PANDA design value.
The $\bar{p}$ intensity and purity available at K10 follow directly from the beam line studies of Sec.~\ref{sec:beamline}.
For the baseline RF lattice, DecayTURTLE gives $(4.6$--$5.9)\times10^{6}$ $\bar{p}$ per spill at 5.5~GeV/$c$ and $(1.4$--$1.9)\times10^{6}$ at 10~GeV/$c$, with $\bar{p}:\pi^{-}$ ratios of 1:6.3 and 1:15, respectively (Table~\ref{tbl:K10RFResultPbar}).
The optimized lattice operated with a fixed central stopper ($\pm8.99$~mm, calibrated for $K^{-}/\pi^{-}\ge8$ at 8~GeV/$c$) improves this substantially.
The multi-particle tracking scan of Fig.~\ref{fig:fixed_stopper_scan} delivers $\bar{p}$ yields between $2\times10^{7}$ and $9\times10^{7}$ per spill over the whole 4--10~GeV/$c$ range; the values extracted for the $\bar{p}$ beam are collected in Table~\ref{tbl:pbarBeam}.
The momentum dependence is governed by the $\bar{p}$ phase slip in the dual-cavity system.
Because the stopper phase is calibrated for kaons, the $\bar{p}$ transmission is a strong function of momentum, and it is largest where the $\bar{p}$ phase slip approaches the anti-resonance condition.
At 10~GeV/$c$, this configuration delivers $9\times10^{7}$ $\bar{p}$ per spill with $\bar{p}:\pi^{-}\simeq13$:1, so that the antiproton, and not the pion, is the dominant species in the beam.
A dedicated $\bar{p}$-tuned phasing, in which the second cavity cancels the pion kick with the $\bar{p}$ velocity taken as the reference, is expected to realize a comparable condition across the full 4--10~GeV/$c$ range.
Taking a conservative reference value of $5\times10^{7}$ $\bar{p}$ per spill, a 10-cm liquid-hydrogen target corresponds to an average luminosity of $L\simeq2.6\times10^{30}$~cm$^{-2}$s$^{-1}$, or about 230~nb$^{-1}$ per day, still about two orders of magnitude below the PANDA design value.

Each beam particle is momentum-analyzed with a resolution of $\sim$0.1\% (Sec.~\ref{sec:beamline}), which translates into a center-of-mass energy resolution of $\Delta\sqrt{s}\simeq1$–2~MeV per event, compared with a few tens of keV for a cooled beam in the HESR.

Precision resonance scans in formation, such as the line-shape measurement of narrow charmonium-like states planned at PANDA, cannot be performed at K10 with comparable precision. %Therefore, they cannot be performed at K10 with comparable precision.
However, coarse energy scans remain possible: the beam momentum can be stepped, and within each setting, the event-by-event beam momentum measurement divides the momentum bite into $\sqrt{s}$ bins of 1–2~MeV.
This is sufficient for states with widths of several MeV or more, such as $\chi_{c0}$, $\eta_c$, $\psi(3770)$ and most of the $XYZ$ candidates, but not for the $J/\psi$, $\psi(2S)$ or $X(3872)$ line shapes.

The strengths of K10 lie elsewhere:
(i) a separated, particle-by-particle tagged beam that can be used with thick targets and a free choice of nuclear targets;
(ii) a missing-mass spectrometer designed for $\Xi^*$ and $\Omega^*$ spectroscopy, which is directly applicable to $\bar{p}$-induced hyperon production;
(iii) the possibility of delivering antideuterons; and
(iv) availability within the timeline of the extended Hadron Experimental Facility.
Following the termination of LEAR at CERN and the antiproton program at Fermilab, and pending the completion of HESR at FAIR, secondary $\bar{p}$ beams of a few GeV/$c$ are available at very few facilities worldwide.
K10 and $\pi20$ would be among the few sources of high-intensity, separated antiproton---and antideuteron---beams for hadron physics.
A comparable development is the RF-separated kaon and antiproton beam proposed for the M2 beam line at the CERN SPS~\cite{Gerbershagen:2023M2RF}.

\begin{figure}[tbp]
 \centering
 \includegraphics[width=0.75\textwidth]{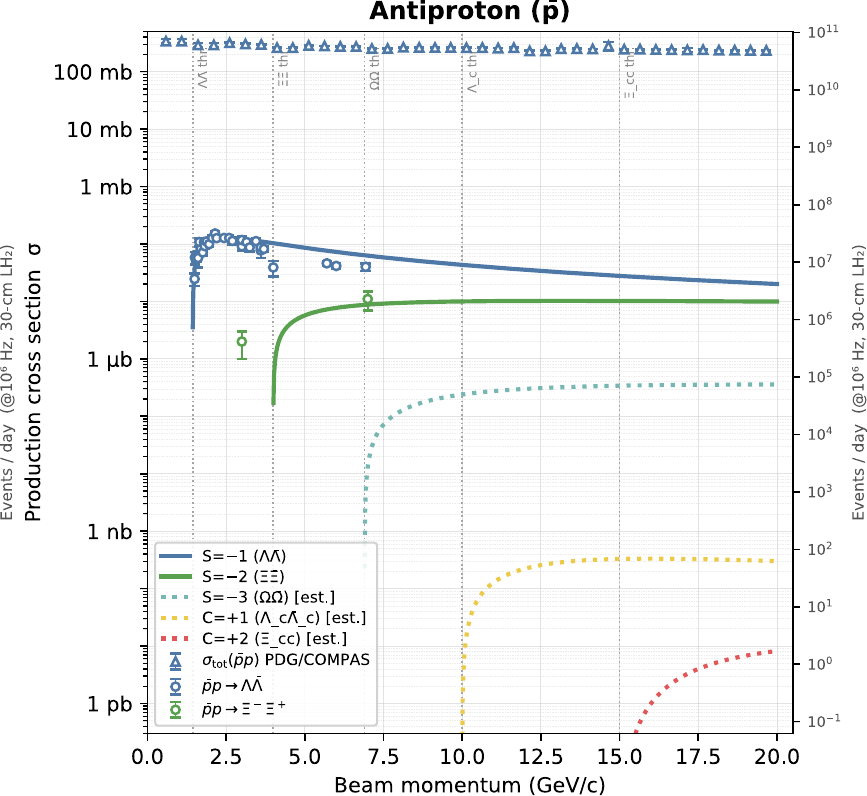}
 \caption{Physics reach of antiproton beams at K10.
           Cross sections of selected $\bar{p}p$ reactions are shown as a function of the $\bar{p}$ beam momentum (lower axis) and the center-of-mass energy (upper axis).
           Vertical lines indicate the thresholds of hyperon--antihyperon pairs, charmonium and exotic states in formation, and open-charm pairs.
           Shaded bands show the momentum ranges covered by the ES and RF options of K10 and by the $\pi20$ beam line.}
 \label{fig:pbarReach}
\end{figure}

The physics reach of the K10 $\bar{p}$ beam is summarized in Fig.~\ref{fig:pbarReach}, and representative reactions with estimated yields are listed in Table~\ref{tbl:pbarYield}.

\begin{table}[tbp]
 \begin{center}
  \caption{Expected $\bar{p}$ intensity and purity at K10 with the optimized RF lattice and the fixed central stopper ($\pm8.99$~mm), extracted from the multi-particle tracking scan of Fig.~\ref{fig:fixed_stopper_scan}.
           Yields are per spill for a 15~kW primary beam loss on a Pt target and a 5.2-s spill cycle; they scale by a factor of about 1.7 for the 25~kW loss assumed in Table~\ref{tbl:K10RFResultPbar}.
           The stopper phase is calibrated for the $K$-tuned mode, so these values should be regarded as a lower bound for dedicated $\bar{p}$-tuned operation.}
  \label{tbl:pbarBeam}
  \vspace{3mm}
  \begin{tabular}{cccc} \hline \hline
  $p$ [GeV/$c$] & $\bar{p}$/spill & $\bar{p}:\pi^{-}$ & $\bar{p}:K^{-}$ \\ \hline
   4 & $3.3\times10^{7}$ & 1.0:1 & 4.8:1 \\
   5 & $4.7\times10^{7}$ & 1.8:1 & 1.7:1 \\
   6 & $4.1\times10^{7}$ & 2.0:1 & 1:1.4 \\
   7 & $9.4\times10^{7}$ & 6.3:1 & 1.1:1 \\
   8 & $2.2\times10^{7}$ & 1.8:1 & 1:4.5 \\
   9 & $3.7\times10^{7}$ & 4.1:1 & 1:2.7 \\
  10 & $9.1\times10^{7}$ & 13:1  & 1.2:1 \\
  \hline \hline
  \end{tabular}
 \end{center}
\end{table}

\begin{table}[tbp]
 \begin{center}
  \caption{Representative $\bar{p}$- and $\bar{d}$-induced reactions at K10.
           $p_{\rm th}$ is the threshold beam momentum (resonance momentum for formation).
           Yields are raw numbers of produced events per day, before branching ratios, acceptance, and efficiency, for $5\times10^{7}$~$\bar{p}$/spill (Table~\ref{tbl:pbarBeam}), a 5.2-s spill cycle, and a 10-cm liquid-hydrogen target ($\simeq230$~nb$^{-1}$/day).
           Cross sections are order-of-magnitude values from data or models as indicated.}
  \label{tbl:pbarYield}
  \vspace{3mm}
  \begin{tabular}{lcccc} \hline \hline
  Reaction & $p_{\rm th}$ [GeV/$c$] & $\sigma$ & Ref. & Events/day\\ \hline
  $\bar{p}p\to\bar\Lambda\Lambda$ & 1.44 & $\sim$10--100~$\mu$b &\cite{Klempt:2002ap} & $10^{6}$--$10^{7}$ \\
  $\bar{p}p\to\bar\Xi^{+}\Xi^{-}$ & 2.62 & $\sim$2~$\mu$b (3~GeV/$c$) &\cite{Musgrave:1965} & $\sim5\times10^{5}$ \\
  $\bar{p}p\to\bar\Xi\,\Xi^{*}$ & 3.27$^{c}$ & $\sim$1~$\mu$b (est.) &\cite{PANDA:PPR} & $\sim2\times10^{5}$ \\
  $\bar{p}p\to\bar\Omega^{+}\Omega^{-}$ & 4.94 & $\sim$2~nb (model) &\cite{Kaidalov:1994} & $\sim5\times10^{2}$ \\
  $\bar{p}p\to J/\psi$ (formation) & 4.07 & 5~$\mu$b (peak)$^{a}$ & -- & $\sim7\times10^{3}$ $^{a}$ \\
  $\bar{p}p\to D\bar{D}$ & 6.41 & $\sim$10--100~nb (model) &\cite{Haidenbauer:2014DD} & $10^{3}$--$10^{4}$ \\
  $\bar{d}A$ inelastic ($A\le12$) & -- & $\sim$0.1--0.5~b &\cite{Denisov:1971,ALICE:2020dbar} & beam-limited$^{b}$\\ \hline \hline
 \end{tabular}
\end{center}
 {\footnotesize
 $^{a}$ Breit--Wigner peak value; the yield assumes a $\pm1$\% momentum bite, over which the effective cross section averages to $\sim$30~nb.\\
 $^{b}$ Limited by the $\bar{d}$ intensity, estimated from coalescence to be of the order of $10^{2}$~$\bar{d}$/spill at 4--5~GeV/$c$ (Sec.~\ref{sec:dbar}).\\
 $^{c}$ For $\Xi(1530)$; higher for heavier $\Xi^{*}$, \textit{e.g.}, 4.23~GeV/$c$ for $\Xi(1820)$.}
\end{table}

%%%%%%%%%%%%%%%%%%%%%%%%%%%%%%%%%%%%%%%%%%%%%%%%%%%%%%%%%%%%%%%%%%%%
\subsubsection{Hyperon--antihyperon production and multi-strange baryon spectroscopy}

Hyperon–antihyperon pair production, $\bar{p}p\to\bar{Y}Y$, is the natural link between the antiproton program and the $\Xi$ and $\Omega$ spectroscopy that is central to K10.
In $\bar{p}p$ annihilation, all strange quarks are created from the vacuum, whereas in $K^-p$ reactions, strangeness is introduced by the beam.
The two mechanisms populate excited states with different weights, so comparing them provides an additional handle on the internal structure of the produced baryons, for example, on the $\lambda$- and $\rho$-mode assignments discussed in Sec.~\ref{sec:keyquestions}.

The thresholds are at 1.44~GeV/$c$ for $\bar\Lambda\Lambda$, 2.62~GeV/$c$ for $\bar\Xi\Xi$ and 4.94~GeV/$c$ for $\bar\Omega\Omega$.
Excited cascades are reached in $\bar{p}p\to\bar\Xi\,\Xi^{\ast}$ (for example, 4.23~GeV/$c$ for $\Xi(1820)$), and excited $\Omega$ states in $\bar{p}p\to\bar\Omega\,\Omega^{*}$ above about 6.2~GeV/$c$ (for $\Omega(2012)$).
The $\bar\Omega\Omega$ channels require the RF option.
The antihyperon in the final state provides a clean tag and allows the excited baryon to be identified in the missing mass of the $\bar{Y}$, independent of its decay mode.
Because the weak decays of hyperons are self-analyzing, the polarizations and spin correlations of the pair are measured at the same time; this provides access to the spin structure of the production mechanism and constrains the spin–parity of the produced states.

The $\bar\Lambda\Lambda$ channel was measured precisely near the threshold by PS185 at LEAR~\cite{Klempt:2002ap}.
The $\bar\Xi\Xi$ cross section is known only from early bubble-chamber data at the $\mu$b level~\cite{Musgrave:1965}, and $\bar\Omega\Omega$ production has never been observed; model estimates are on the order of nb~\cite{Kaidalov:1994}.
With the luminosity given above, K10 would record about $5\times10^{5}$ $\bar\Xi\Xi$ pairs and about $5\times10^{2}$ $\bar\Omega\Omega$ pairs per day before efficiencies (Table~\ref{tbl:pbarYield}).
This enables a first measurement of $\bar\Omega\Omega$ production and a systematic study of $\bar\Xi\Xi^{*}$ production, which is part of the PANDA ``day-one'' program~\cite{PANDA:PhaseOne} and can be carried out at K10 with the missing-mass technique.

%%%%%%%%%%%%%%%%%%%%%%%%%%%%%%%%%%%%%%%%%%%%%%%%%%%%%%%%%%%%%%%%%%%%
\subsubsection{Exploring Kaonic Baryonium with Antiproton Beams}

%\textcolor{red}{Ryo Kobayakawa} \\

Nucleon–antinucleon systems provide a distinctive hadronic environment in
which strong attraction and short-range annihilation coexist. Possible
baryon–antibaryon bound or resonant states have therefore attracted
long-standing interest in the context of baryonium. A pronounced
near-threshold enhancement was observed in the $p\bar p$ spectrum in
$J/\psi\to\gamma p\bar p$~\cite{Bai:2003}. More recently, BESIII observed
an anomalous structure in $J/\psi\to\gamma 3(\pi^+\pi^-)$ near the
$p\bar p$ threshold~\cite{BESIII:2024X1880}. Near-threshold structures
have also been reported in the $p\bar\Lambda$ system
~\cite{BES:2004pLambda}. Such enhancements, however, do not by themselves
establish a genuine pole, since final-state interactions can produce
similar structures~\cite{Sibirtsev:2005}. In addition,
nucleon–antinucleon annihilation typically leads to multi-meson final
states, which complicates exclusive spectroscopy of a possible
baryon–antibaryon state~\cite{Amsler:1998RMP}.

Adding a kaon to a nucleon–antinucleon pair introduces a new degree of freedom, leading to a three-body system governed by distinct two-body interactions. 
The $\bar K N$ interaction is strongly attractive, particularly in the isospin-$0$ channel, and is closely related to the $\Lambda(1405)$ resonance ~\cite{Hyodo:2008}.
This attraction has motivated extensive studies of kaonic nuclear systems, with the simplest few-body system being $\bar KNN$.
Evidence for a $\bar KNN$ quasi-bound state has been reported in exclusive measurements by the J-PARC E15 experiment~\cite{J-PARCE15:2020gbh} and, more recently, by the LEPS2 experiment~\cite{Kobayakawa:2026}.
These results motivate extending the same physics question to systems containing a nucleon–antinucleon pair and a kaon.

In the $K^+p\bar p$ system, the kaon interacts differently with the proton and the antiproton.
The $K^+p$ interaction is repulsive, whereas the $K^+\bar p$ interaction is the charge-conjugate counterpart of the strongly attractive $\bar K N$ interaction~\cite{Hyodo:2008, Jido:2008}.
The presence of the kaon may therefore reorganize the internal structure of the $p\bar p$ pair.
One possible scenario is a more compact three-body configuration with an enhanced short-range $p\bar p$ overlap. 
Another possibility is an asymmetric configuration in which the $K^+\bar p$ pair develops a $\bar\Lambda(1405)$-like correlation, reducing the overlap between the proton and antiproton. 
Kaonic baryonium therefore provides a new few-body system in which the effect of a meson on a baryon–antibaryon system can be investigated.

\begin{figure}[t]
  \centering
  \includegraphics[width=0.92\textwidth]{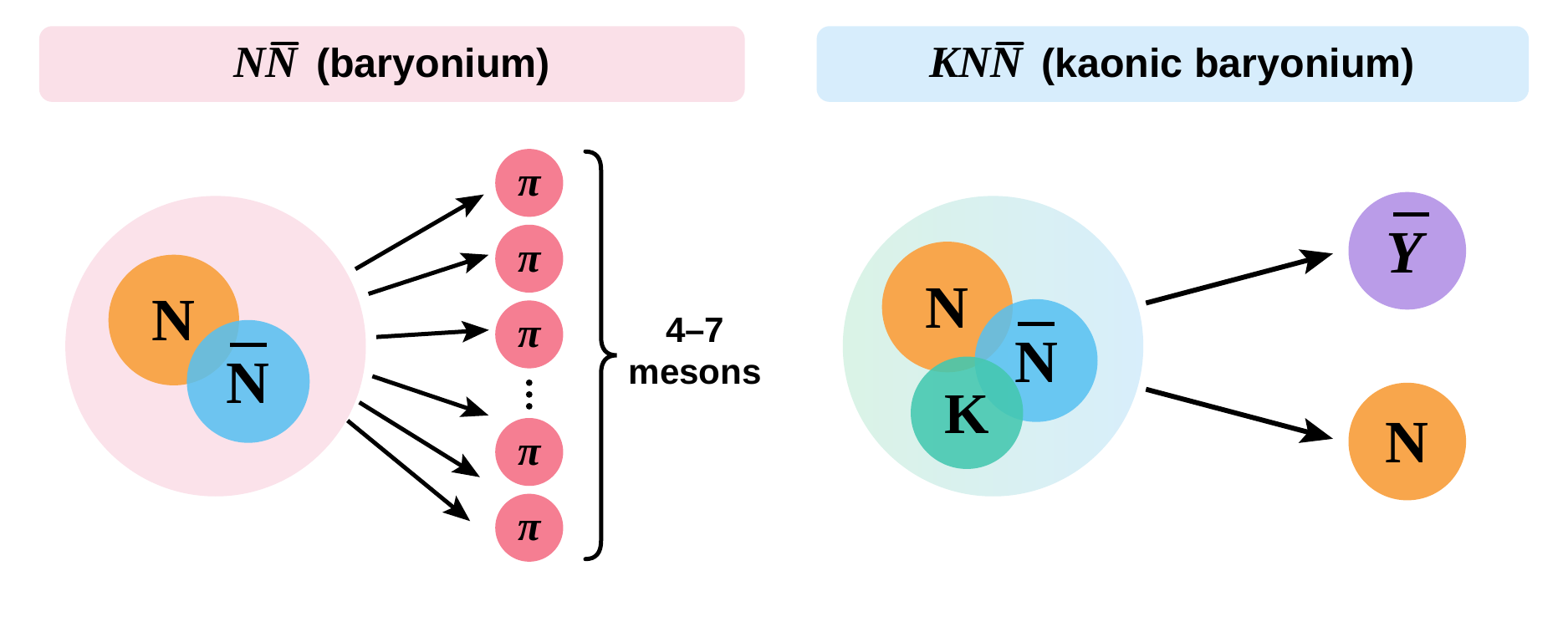}
  \caption{
    Schematic comparison of the decay topology of a
    nucleon--antinucleon system and kaonic baryonium.
    Direct $N\bar N$ annihilation typically produces a multi-meson final state, whereas kaonic baryonium can access a two-body non-mesonic $p\bar Y$ final state through kaon absorption on the antinucleon.
    The latter provides a simpler topology for exclusive spectroscopy.
  }
  \label{fig:decay_concept}
\end{figure}

An important experimental advantage of kaonic baryonium is the possibility of a simple two-body non-mesonic decay.
Non-mesonic antikaon absorption in kaonic nuclear systems leads to $YN$ final states.
The corresponding charge-conjugate $K^+\bar N$ interaction in the $K^+p\bar p$ system allows access to a $p\bar Y$
final state.
Compared with the multi-meson final states characteristic of direct $N\bar N$ annihilation, this two-body topology is experimentally much simpler and is well suited to exclusive invariant-mass spectroscopy, as illustrated in Fig.~\ref{fig:decay_concept}. In particular, the $p\bar\Lambda$ channel provides a characteristic final state for the present search.

The high-momentum antiproton beam planned at the J-PARC K10 beam line provides an opportunity to search for such a kaonic-baryonium system.
We propose to investigate the positively charged strangeness-$+1$ system $X^+$ through
\begin{equation}
    \bar p d \rightarrow \Sigma^- X^+,
    \qquad
    X^+ \rightarrow p\bar\Lambda \>.
    \label{eq:kbaryonium_reaction}
\end{equation}
When the $\Sigma^-$ is emitted in the forward direction, it carries a large fraction of the incident antiproton momentum, minimizing the momentum transferred to the $X^+$ system.
At an incident antiproton momentum of $6~\mathrm{GeV}/c$ and $M_X\simeq2.35~\mathrm{GeV}/c^2$, the kinematic minimum of the momentum transfer is approximately $0.6~\mathrm{GeV}/c$.

In both the J-PARC E15 and LEPS2 measurements, the $\bar KNN$ signal component was concentrated in the sub-GeV/$c$ momentum-transfer region.
These observations provide an empirical reference for the formation kinematics of a hadronic three-body state and motivate examining the $p\bar\Lambda$ invariant mass together with the momentum transfer in the present search. 
The combination of invariant-mass information and production kinematics provides an important handle for separating a localized three-body component from non-resonant and quasi-free processes.

The proposed reaction also provides a well-constrained experimental signature.
The $X^+$ candidate is reconstructed from the $p\bar\Lambda$ system, with the $\bar\Lambda$ identified through its charged weak decay $\bar\Lambda\to\bar p\pi^+$.
The forward $\Sigma^-$ can be tagged by missing mass, allowing both the $p\bar\Lambda$ invariant mass and the production momentum transfer to be determined event by event.

A search for kaonic baryonium at K10 would therefore extend baryon–antibaryon spectroscopy to a new class of three-body hadronic systems.
The addition of a kaon introduces a strongly flavor-dependent interaction that may substantially modify the internal structure of the nucleon–antinucleon pair.
At the same time, the two-body $p\bar Y$ decay provides a considerably simpler experimental signature than the multi-meson final states characteristic of direct $N\bar N$ annihilation.
By combining the $p\bar\Lambda$ invariant mass with the momentum-transfer dependence, the proposed measurement can search for a kaonic-baryonium component while investigating how the presence of a meson modifies a baryon–antibaryon system.

%%%%%%%%%%%%%%%%%%%%%%%%%%%%%%%%%%%%%%%%%%%%%%%%%%%%%%%%%%%%%%%%%%%%%%%%
\subsubsection{Charmonium, exotic hadrons, glueballs and hybrids}

Antiproton–proton annihilation is a gluon-rich environment, which is expected to favor the production of states with explicit gluonic degrees of freedom.
Unlike $e^+e^-$ annihilation, which forms only states with $J^{PC}=1^{--}$, $\bar{p}p$ annihilation can directly form all non-exotic quantum numbers.
States with exotic $J^{PC}$ are accessible in production together with a light recoil meson, \textit{e.g.}, $\bar{p}p\to X\pi^0$ or $X\eta$.

In the light-quark sector, the Crystal Barrel experiment at LEAR established the $f_0(1500)$ in $\bar{p}p$ annihilation at rest, one of the leading scalar-glueball candidates~\cite{Amsler:1995glueball, Amsler:1998RMP}.
Lattice QCD predicts the lightest glueballs at about 1.7~GeV ($0^{++}$), 2.4~GeV ($2^{++}$), and 2.6~GeV ($0^{-+}$), as well as glueballs with exotic quantum numbers above 4~GeV~\cite{Morningstar:1999rf}.
With K10 momenta of 2--10~GeV/$c$, the tensor and pseudoscalar glueball regions can be studied in production, \textit{e.g.}, $\bar{p}p\to G\,\pi^0$ or $G\,\eta$, at energies well above those available at LEAR.

In the charm sector, K10 covers the formation of all charmonium states from the $\eta_c$ (3.69~GeV/$c$) and $J/\psi$ (4.07~GeV/$c$) through the $\chi_{cJ}$ and $h_c$ (5.2--5.7~GeV/$c$) to the $\psi(3770)$ (6.58~GeV/$c$), as well as the $X(3872)$ (6.99~GeV/$c$).
The $4.07$~GeV/$c$ $J/\psi$ formation momentum lies in the region where the beam line already provides an intense $\bar{p}$ beam of $3\times10^{7}$--$5\times10^{7}$ per spill (Table~\ref{tbl:pbarBeam}).
Charged charmonium-like states, such as the $Z_c(3900)$, are produced in $\bar{p}p\to Z_c^{\pm}\pi^{\mp}$ above 7.6~GeV/$c$, or formed on the neutron in a deuterium target ($\bar{p}n\to Z_c^-$)~\cite{Brambilla:2019esw}.
Lattice QCD predicts the lightest charmonium hybrid supermultiplet, containing the exotic $1^{-+}$ and the non-exotic $(0,1,2)^{-+}$ and $1^{--}$ members, at 4.2--4.4~GeV~\cite{Liu:2012ze}.
The non-exotic members can be formed directly within the K10 range ($\sqrt{s}\le4.5$~GeV), while the production of the exotic member with a recoiling $\pi^0$ requires momenta close to the upper end of the range (about 9--10~GeV/$c$); the higher momenta available at $\pi20$ are complementary here.
Finally, the thresholds of $D\bar{D}$ (6.41~GeV/$c$), $D\bar{D}^*$ (6.99~GeV/$c$) and $D_s\bar{D}_s$ (7.26~GeV/$c$) are within reach, so near-threshold open-charm production can be measured.
Its cross section is uncertain by an order of magnitude or more~\cite{Haidenbauer:2014DD}, and a measurement is itself important for charm physics with antiprotons.

For all these topics, the achievable statistics at K10 are lower than at PANDA, and the program should concentrate on channels where production cross sections are at the nb level or above, where exclusive final states can be reconstructed, and where nuclear targets or the missing-mass technique provide an advantage.

%%%%%%%%%%%%%%%%%%%%%%%%%%%%%%%%%%%%%%%%%%%%%%%%%%%%%%%%%%%%%%%%%%%%%%%
\subsubsection{Searching for a \texorpdfstring{$4^{++}$}{4++} Glueball on the Pomeron Trajectory in Antiproton--Proton Annihilation}

%\textcolor{red}{Takatsugu Ishikawa} \\

We propose an energy scan of exclusive hyperon–antihyperon production in
antiproton–proton annihilation.
\[
\bar pp\to G_{4^{++}}\to
\bar\Lambda\Lambda,
\bar\Sigma\Sigma,
\bar\Xi\Xi,
\bar\Omega\Omega \>,
\]
to search for an isoscalar $J^{PC}=4^{++}$ resonance and test its possible
interpretation as a glueball on the Pomeron trajectory. Antiproton annihilation
provides access to gluonic intermediate configurations; however, conventional 
meson production and nonresonant processes must also be included.

The Pomeron describes vacuum exchange in high-energy scattering~\cite{Donnachie:1992ny}. Its possible
connection to physical even-spin glueballs is supported by pure-gauge lattice
calculations of glueball Regge trajectories~\cite{Meyer:2004jc}. An illustrative
linear continuation of the soft-Pomeron trajectory,
$\alpha_P(t)\simeq1.08+0.25\,t/\mathrm{GeV}^2$, gives
$\alpha_P(M_G^2)=4$ at $M_G\simeq3.42$~GeV.
Equivalently, taking $M_{2^{++}}=1.9$~GeV and
$\alpha'=0.25$~GeV$^{-2}$ gives
$M_{4^{++}}^2=M_{2^{++}}^2+2/\alpha'$ and $M_{4^{++}}\simeq3.41$~GeV.
These estimates motivate an exploratory mass window of $3.0$--$3.8$~GeV;
they are not established full-QCD mass predictions. Mixing with
$q\bar q$ states and curvature of the trajectory remain possible.

For a proton at rest, 
\begin{equation}
    s=2m_p^2+2m_p\sqrt{p_{\bar p}^2+m_p^2} \>.
\end{equation}
The proposed mass window requires $p_{\bar p}\simeq3.74$--$6.69$~GeV/$c$,
with $M_G\simeq3.42$~GeV reached near $5.20$~GeV/$c$.
Beam settings should cover this interval, with finer steps guided by the
observed line shape and experimental energy resolution. No particular
resonance width or absolute production rate is assumed.

The hyperon channels offer complementary spin and flavor information.
For spin-$1/2$ baryon pairs, $P=(-1)^{L+1}$ and $C=(-1)^{L+S}$ require
$S=1$ and odd $L$ for $4^{++}$; the lowest allowed wave is $\,{}^3F_4$.
The corresponding near-threshold partial width behaves as $q^7$ for a
smooth decay vertex, where $q$ is the final-state momentum. For the
spin-$3/2$ $\Omega\bar\Omega$ pair, a $\,{}^7P_4$ wave is allowed,
with a $q^3$ threshold factor. The threshold at approximately $3.345$~GeV
therefore makes this channel especially interesting despite its limited
phase space. Flavor-singlet couplings provide a useful benchmark for
comparing the octet channels after centrifugal and phase-space corrections;
the relative octet and decuplet couplings are independent, so an absolute
$\Omega\bar\Omega$ branching ratio cannot be inferred from flavor symmetry.

The experimental strategy combines excitation functions, production angular
distributions, and hyperon weak-decay correlations in a simultaneous
partial-wave analysis. Direct $\bar pp$ formation of a $4^{++}$ state allows
$\,{}^3F_4$ and $\,{}^3H_4$ initial waves; hence, no universal angular shape
should be imposed. A common resonance pole and phase motion across several
channels would distinguish a resonance from a threshold enhancement.
Establishing a gluonic interpretation would additionally require decay-pattern tests and consistency with a glueball trajectory, rather than relying on spin or mass alone. This study would complement the $K^+p$ elastic-scattering scan by testing whether vacuum exchange has an observable timelike resonance counterpart.

%%%%%%%%%%%%%%%%%%%%%%%%%%%%%%%%%%%%%%%%%%%%%%%%%%%%%%%%%%%%%%%%%%%
\subsubsection{Charm Production and Multi-Parton Process}

When considering hard scattering processes, it is common to examine collisions between individual partons. 
However, it has been pointed out that when extreme and rare configurations, such as $x \rightarrow 1$, are required for partons 
as in the case of production near the threshold—reactions involving the contributions of multiple coherent partons can become relatively
important~\cite{brod:2001}. 
Particularly in the case of charm production, its mass scale makes it appropriate to consider hard scattering processes while simultaneously making it suitable to consider short-range processes.
In this sense, as well, when studying the coherent contributions of multiple partons, charm production near the threshold becomes important. 
By measuring the rise of the production cross section from the threshold and the differences among final states, and by comparing these with theoretical calculations that include other production mechanisms, it is possible to verify the components in which multiple partons are involved.
If such contributions can be identified, they will provide clues for understanding how short-range correlations inside hadrons manifest in charm production, which will lead to research exploring the relationship between the parton picture and effective degrees of freedom.  

The antiproton beam that will become available at the K10 beamline is expected to be useful from the above perspective.
In particular, exclusive $\bar{p}p \rightarrow D\bar{D}$ production is a promising channel, as the pair annihilation reaction of two light valence quarks is expected to play an important role. 
(For the $\bar{p}$-nucleus cases, see Refs.~\cite{Sibirtsev:1999js, Shyam:2016bzq}.)
The production threshold for $D\bar{D}$ production is approximately 6.4~GeV/c in terms of antiproton momentum.
It is relatively close to the threshold at the K10 beamline, and it is also expected that differences in production mechanisms can be investigated through angular distributions. 
Regarding theoretical predictions for this channel, a double-handbag model has been proposed in which the valence quark pairs $ud$ and $\bar{u}\bar{d}$ are involved in $c\bar{c}$production,  and the remaining $u$ and $\bar{D}$ form $D$ pairs with the heavy quarks~\cite{Gorist:2013}. 
This can be considered a specific multi-parton picture that utilizes a scalar [$ud$] diquark. 
On the other hand, the cross section and angular distribution are also altered by charm baryon exchange, constituent quark models, and initial/final state interactions~\cite{Haiden;2014}. 
There are significant discrepancies of several orders of magnitude among the predicted production cross sections provided by various theoretical predictions, suggesting that it is difficult to identify the mechanism of this reaction without experimental input. 
Furthermore, the channel ratio ($D^+D^-/D^0\bar{D^0}$) also strongly depends on the production mechanism, and measurement results are eagerly awaited.
As described above, little is currently known about  $\bar{p}p \rightarrow D\bar{D}$ exclusive production, suggesting that our understanding of multi-parton configurations within protons has not yet advanced.
Therefore, by advancing our understanding of multi-parton reactions through the measurement of the angular dependence, channel ratios, and energy dependence of these reactions, 
we hope to take a step toward exploring the relationships of effective degrees of freedom.

%%%%%%%%%%%%%%%%%%%%%%%%%%%%%%%%%%%%%%%%%%%%%%%%%%%%%%%%%%%%%%%%%%
\subsubsection{Charm and strangeness in nuclei}

Nuclear targets are straightforward to use with the K10 external beam.
Antiproton annihilation on a nucleus produces charmonium and open-charm hadrons nearly at rest in the nucleus when the beam momentum is chosen close to the formation or production threshold.
The $A$ dependence of $J/\psi$ and $\psi(2S)$ production then measures the charmonium--nucleon absorption cross section, a key input for the interpretation of charmonium suppression in heavy-ion collisions, and $D$ and $\bar{D}$ mesons produced near the threshold probe the in-medium properties of charmed mesons and the possible existence of $D$-mesic 
nuclei~\cite{Tsushima:1998ru, Hayano:2008vn, Hosaka:2016ypm}.
In the strangeness sector, the transverse-momentum correlation of $\Lambda\bar\Lambda$ and $\Xi\bar\Xi$ pairs produced in nuclei is sensitive to the antihyperon--nucleus potential, which is otherwise unknown, and tests the $G$-parity relation between baryon and antibaryon potentials~\cite{Pochodzalla:2008ju}.
These measurements benefit from the free choice of targets (from $^2$H to Pb) and from the thick-target luminosity available with an external beam.
The charm measurements are rate-limited and will be optimized together with the beam intensity at 4--8~GeV/$c$.

%%%%%%%%%%%%%%%%%%%%%%%%%%%%%%%%%%%%%%%%%%%%%%%%%%%%%%%%%%%%%%%%%%%%
\subsubsection{Production of Polarized Antiprotons through the Production and Weak Decay of Antilambda Hyperons}

%\textcolor{red}{Takatsugu Ishikawa} \\

Polarized antiprotons would considerably extend the physics opportunities
at the K10 beamline. In antiproton-proton annihilation, polarization
observables provide information on the interference and relative phases
of reaction amplitudes that cannot be obtained from differential cross
sections alone. For reactions such as
$\bar{p}p\to\pi^+\pi^-$ and $K^+K^-$, the analyzing power is sensitive
to the interference between spin-flip and spin-non-flip 
amplitudes~\cite{Hasan:1992sm, El-Bennich:2003phi}. For vector-meson production,
such as $\bar{p}p\to\phi\phi$~\cite{JETSET:1998akg}, polarization
observables can provide further constraints on the spin structure and
relative phases of the production amplitudes, offering powerful tools
for hadron spectroscopy and for distinguishing meson-exchange and
multi-gluon annihilation mechanisms, including possible OZI-rule
violation~\cite{Ellis:1988jwa, Ellis:1999er}.

Polarized antiprotons would also provide direct access to the
spin-dependent nucleon-antinucleon interaction. In elastic
$\bar{p}p$ scattering, a polarization component normal to the scattering
plane produces a left-right asymmetry characterized by the analyzing
power $A_y$. This observable is sensitive to the interference between
spin-independent and spin-dependent amplitudes and therefore provides
information on the spin-orbit interaction. Measurements with polarized
antiprotons at K10 could thus open complementary programs in both
antiproton annihilation and spin-dependent nucleon-antinucleon
interactions.

Experimental use of polarized antiprotons, however, has been severely limited because no practical method has yet been established for producing an intense polarized antiproton beam~\cite{PAX:2005leu, Nikolaev:2007ys, Augustyniak:2012vu}.

The planned K10 beamline at the J-PARC Hadron Experimental Facility offers an attractive environment in which to explore this possibility. K10 is designed as a separated secondary beamline using radio-frequency separators, which can suppress the large pion background and enhance the usable antiproton component. While experiments with unpolarized antiprotons will naturally constitute the first stage of the physics program, adding polarization would substantially extend the range of observables accessible at K10. In particular, polarized antiprotons would enable measurements of analyzing powers and other spin-dependent observables in antiproton–proton scattering and annihilation reactions.

We have investigated a possible method for producing polarized antiprotons at such a facility through the sequential reactions
\begin{equation}
    \bar p p \rightarrow \bar\Lambda\Lambda, \qquad
    \bar\Lambda \rightarrow \pi^+\bar p \>.
\end{equation}
The incident secondary antiproton beam itself does not need to be polarized. The reaction $\bar p p\to\bar\Lambda\Lambda$ produces $\bar\Lambda$ antihyperons with a sizable polarization $\mathbf P_{\bar \Lambda}$
even for unpolarized initial particles, as demonstrated by the PS185 experiment~\cite{Barnes:1996si} at LEAR/CERN. The subsequent parity-violating weak decay transfers this polarization to the daughter antiproton and, at the same time, generates an additional self-polarization. The daughter polarization is described by the Lee-Yang formalism~\cite{Lee:1957qs, E756:2000rge, HyperCP:2004not}
with the decay parameters $\alpha_{\bar\Lambda}$, $\beta_{\bar\Lambda}$, and $\gamma_{\bar\Lambda}$:
\begin{equation}
     \mathbf P_{\bar p}=
     \frac{(\alpha_{\bar\Lambda}+\mathbf P_{\bar\Lambda}\!\cdot\!\hat{\mathbf q})\hat{\mathbf q}
     +\beta_{\bar\Lambda}(\mathbf P_{\bar\Lambda}\!\times\!\hat{\mathbf q})
    +\gamma_{\bar\Lambda}\hat{\mathbf q}\!\times\!(\mathbf P_{\bar\Lambda}\!\times\!\hat{\mathbf q})}
     {1+\alpha_{\bar\Lambda}\mathbf P_{\bar\Lambda}\!\cdot\!\hat{\mathbf q}} \>,
\end{equation}
where $\hat{\mathbf q}$ is the daughter-antiproton direction
in the $\bar\Lambda$ rest frame. The term proportional to $\alpha_{\bar\Lambda}$ gives the self-polarization, whereas the remaining terms describe spin transfer from the parent. Since the production and decay involve different reference frames, the polarization is handled with a Lorentz-covariant polarization four-vector. 

A Monte Carlo feasibility study was performed using the measured PS185 differential cross sections and $\bar\Lambda$ polarizations at incident antiproton momenta of 1.642 and $1.918~\mathrm{GeV/c}$. The simulation shows strong correlations among the momentum, emission angle, and polarization of the daughter antiprotons. In particular, selecting high-momentum antiprotons provides a strongly longitudinally polarized sample. For daughter-antiproton momenta above approximately $0.8~\mathrm{GeV/c}$, the sideways polarization is constrained to be close to zero, whereas the longitudinal polarization remains large in magnitude; at the highest momenta, it is typically on the order of $-0.8$ to $-0.9$.

This feature is especially useful for a realistic K10 beamline because the large longitudinal polarization can be converted into transverse polarization during magnetic moment analysis. According to the Thomas-Bargmann-Michel-Telegdi equation~\cite{Bargmann:1959gz}, the spin rotates relative to the momentum as the antiproton trajectory is bent in a magnetic field. For an antiproton momentum of about $1~\mathrm{GeV/c}$, the relative spin rotation is approximately 2.6 times the bending angle. Thus, momentum selection and magnetic transport can serve not only to define the secondary antiproton beam but also to control its polarization direction. A longitudinally polarized antiproton sample produced through $\bar\Lambda$ decay could, therefore, be transformed into a transversely polarized sample suitable for measurements of single-spin observables.

A polarized-antiproton capability at K10 would open physics opportunities beyond those available with an unpolarized beam. In elastic $\bar p p$ scattering, for example, transverse polarization would make it possible to measure the analyzing power and thereby probe the spin-orbit component of the nucleon–antinucleon interaction. In annihilation reactions, polarization observables could constrain interference and relative phases among competing amplitudes, providing additional sensitivity to the spin-parity of intermediate states and reaction mechanisms relevant to hadron spectroscopy. Polarized antiprotons could therefore become a distinctive extension of the K10 physics program.

The present study is a generator-level feasibility investigation. A practical implementation at K10 will require further studies of $\bar\Lambda$ production, decay-volume acceptance, particle separation, momentum selection, magnetic transport, spin precession, and the resulting ensemble-averaged polarization. Measurements of the $\bar p p\to\bar\Lambda\Lambda$ differential cross section and $\bar\Lambda$ polarization at the incident momentum selected for K10 will also be important for reliable estimates of the polarized-antiproton intensity and polarization. Nevertheless, the method provides a possible route from an intense unpolarized secondary antiproton beam to a polarized antiproton beam without spin filtering or a polarized storage ring. Details of the formalism, simulation procedure, and quantitative results are described elsewhere.

%%%%%%%%%%%%%%%%%%%%%%%%%%%%%%%%%%%%%%%%%%%%%%%%%%%%%%%%%%%%%%%%%%%
\subsubsection{Antideuteron Beams} \label{sec:dbar}

Antideuterons are produced at the K10 production target by the coalescence of an antiproton and an antineutron.
Their flux is strongly suppressed with respect to antiprotons because the 30-GeV primary beam is not far above the production threshold for two antinucleons ($E_{\rm lab}\simeq 17\,m_p$).
Nevertheless, even a few hundred tagged $\bar{d}$ per spill would allow a unique program since no antiproton storage ring can accelerate antideuterons.

\begin{figure}[tbp]
 \centering
 \includegraphics[width=\textwidth]{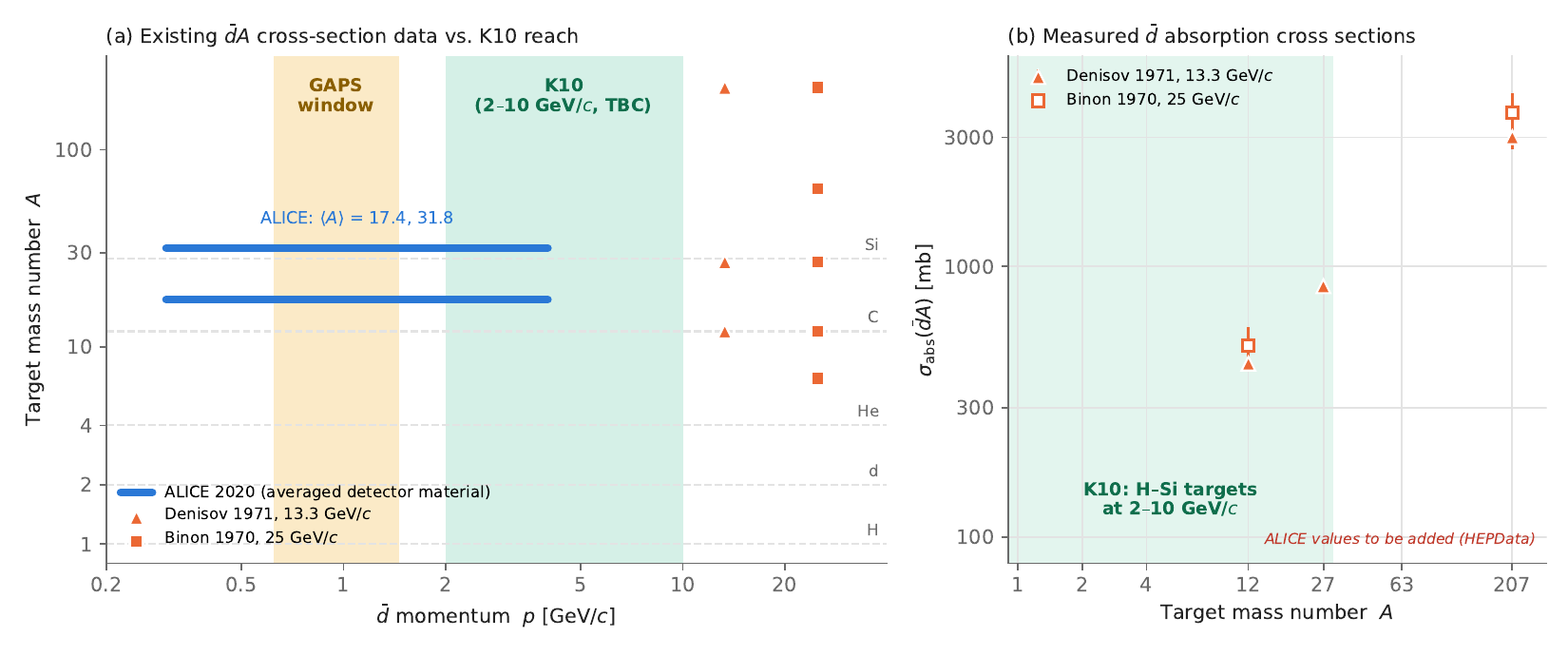}%
 \caption{Left: coverage of existing antideuteron--nucleus inelastic cross-section measurements in beam momentum and target mass number, compared with the momentum range of K10.
           The ALICE measurement constrains the inelastic cross section on an averaged detector material element ($\langle A\rangle=17.4$ for $0.3\le p<0.9$~GeV/$c$ and $\langle A\rangle=31.8$ for $0.9\le p<4$~GeV/$c$) rather than on an identified nucleus~\cite{ALICE:2020dbar}; the beam measurements at 13.3 and 25~GeV/$c$ are from Refs.~\cite{Denisov:1971, Binon:1970}.
           Horizontal lines indicate targets relevant for cosmic-ray propagation (H, He) and for detector materials (C, Si); the vertical band shows the $\bar{d}$ momentum window of GAPS.
           Right: absorption cross sections measured with $\bar{d}$ beams on identified nuclei as a function of $A$.
           The ALICE result does not appear in this panel because it is an effective-medium constraint, derived from the $\bar{d}/d$ ratio as a function of momentum, and cannot be assigned to a single target nucleus.
           Together, the two panels show that no measurement on an identified nucleus exists below 13~GeV/$c$, which is precisely the region relevant for cosmic-ray antideuteron searches and accessible at K10.}
 \label{fig:dbarXsec}
\end{figure}

The main motivation comes from astroparticle physics.
Low-energy cosmic-ray antideuterons are regarded as a nearly background-free signature of dark-matter annihilation or decay~\cite{vonDoetinchem:2020vbj}, and dedicated searches are underway with AMS-02 and the balloon experiment GAPS~\cite{Aramaki:2015laa}.
Interpreting these searches requires the inelastic cross sections of antideuterons on the interstellar gas (H, He) and on detector materials (C, Si, Al) at momenta of 0.5--10~GeV/$c$.
The only constraint at these momenta comes from ALICE, which bounded the $\bar{d}$ inelastic cross section from the measured $\bar{d}/d$ ratio in p--Pb collisions over $0.3\le p<4$~GeV/$c$~\cite{ALICE:2020dbar}.
That result applies to an averaged detector material element, $\langle A\rangle=17.4$ below 0.9~GeV/$c$ and $\langle A\rangle=31.8$ above, and is quoted as a $1\sigma$ and $2\sigma$ allowed band rather than as a cross section on an identified nucleus; it is consistent with the Glauber parameterization used in GEANT4 above 0.9~GeV/$c$, while the lowest interval, $0.3\le p<0.47$~GeV/$c$, allows an excess of up to a factor of 2.1.
Measurements with a $\bar{d}$ beam on selected nuclei exist only from the 1970s, at 13.3 and 25~GeV/$c$~\cite{Binon:1970, Denisov:1971}.
A $\bar{d}$ beam at K10 would therefore provide the first direct transmission measurements on individual light nuclei anywhere in the momentum region relevant for cosmic-ray antideuteron searches, converting an effective-medium constraint into target-by-target cross sections.
As shown in Fig.~\ref{fig:dbarXsec}, a $\bar{d}$ beam at K10 would provide direct transmission measurements on individual light nuclei in the momentum region most relevant for cosmic-ray studies, which is not covered by existing data.
The same measurements with $\bar{p}$ beams, and the measurement of the $\bar{p}$ and $\bar{d}$ production yields at the K10 production target itself, would further constrain the production and propagation models of cosmic-ray antinuclei.

Beyond astroparticle physics, $\bar{d}$-induced reactions provide access to the annihilation of a two-antinucleon system on nucleons and nuclei, including $\bar{p}n$ annihilation with a spectator antineutron and quasi-free $\bar{n}p$ reactions.

%\cdrremark{An estimate of the $\bar{d}$ intensity and purity at K10 (ES and RF options, 2--10~GeV/$c$) is requested from the beam line group. The Sanford--Wang parameterizations does not apply to $\bar{d}$; a coalescence-based estimate, checked against existing $pA\to\bar{d}X$ data, is needed.}
%%%%%%%%%%%%%%%%%%%%%%%%%%%%%%%%%%%%%%%%%%%%%%%%%%%%%%%%%%%%%%
\paragraph{Expected $\bar{d}$ intensity:} No parameterization of the Sanford–Wang type exists for antideuterons, and the $\bar{d}$ yield must instead be estimated from coalescence.
In the coalescence picture, the invariant $\bar{d}$ yield is proportional to the square of the invariant $\bar{p}$ yield evaluated at the same momentum per nucleon,
\begin{equation}
  E_{\bar d}\frac{d^{3}N_{\bar d}}{dp_{\bar d}^{3}}
  \;=\; B_{2}\left(E_{\bar p}\frac{d^{3}N_{\bar p}}{dp_{\bar p}^{3}}\right)^{2}_{\,p_{\bar p}=p_{\bar d}/2} \>,
  \label{eq:coalescence}
\end{equation}
with a coalescence parameter $B_{2}$ of the order of $10^{-2}$~GeV$^{2}$/$c^{3}$, as found in small collision systems.
Two effects suppress the K10 yield with respect to higher-energy data.
First, the 30-GeV primary beam is only about $1.8$ times above the threshold for producing two antinucleons ($E_{\rm lab}\simeq17\,m_{p}$), so the $\bar{p}$ spectrum at the momentum per nucleon required for a $\bar{d}$ of a few GeV/$c$ lies far out on the steeply falling edge of the production spectrum.
Second, Eq.~(\ref{eq:coalescence}) is quadratic in that yield, so the suppression enters twice.
Scaling the $\bar{d}/\bar{p}$ ratios of order $10^{-4}$ observed with 70-GeV proton beams~\cite{Binon:1970, Denisov:1971} to the J-PARC primary energy, we obtain
\begin{equation}
  \frac{N_{\bar d}}{N_{\bar p}} \;\sim\; 10^{-6}\mbox{--}10^{-5}
  \label{eq:dbar_ratio}
\end{equation}
at $p_{\bar d}=4$--6~GeV/$c$, decreasing by roughly an order of magnitude for every additional 2~GeV/$c$.
Combined with the $\bar{p}$ intensities of Table~\ref{tbl:pbarBeam}, this corresponds to on the order of $10^{2}$ $\bar{d}$ per spill at 4--5~GeV/$c$, that is, a few tens of $\bar{d}$ per second, falling to a few $\bar{d}$ per spill above 8~GeV/$c$.
This is the level required for the transmission measurements discussed above, and it is the reason why the $\bar{d}$ entry of Table~\ref{tbl:pbarYield} is beam-limited rather than cross-section-limited.
The estimate carries at least an order-of-magnitude uncertainty.
It should be confirmed by a dedicated calculation and, ultimately, by a direct measurement of the $\bar{d}$ production yield at the K10 production target itself, which is, in any case, one of the physics goals listed above.

%%%%%%%%%%%%%%%%%%%%%%%%%%%%%%%%%%%%%%%%%%%%%%%%%%%%%%%%%
\paragraph{$\bar{d}$ beam purity:} Purity is not a limitation for antideuterons.
The velocity difference between $\bar{d}$ and the other negative species is two orders of magnitude larger than the $K^{-}$--$\pi^{-}$ difference that drives the separator design.
At 4~GeV/$c$, $\beta_{\bar d}=0.905$ against $\beta_{\bar p}=0.974$ and $\beta_{\pi^{-}}\simeq1$, and even at 10~GeV/$c$ the $\bar{d}$--$\bar{p}$ difference is $\Delta\beta=1.3\times10^{-2}$, compared with $\Delta\beta_{K\pi}=1.7\times10^{-3}$ at 8~GeV/$c$.
A single separator stage phased for $\bar{d}$, combined with a time-of-flight measurement over the $\sim$10-m analyzing section ($\Delta t_{\bar d\bar p}=2.6$~ns at 4~GeV/$c$ and $0.44$~ns at 10~GeV/$c$), therefore, provides unambiguous particle-by-particle tagging.
The practical challenge at K10 is rate, not identification.

%\paragraph{Summary of the Antiproton and Antideuteron Program:}
\bigskip
In summary, the separated $\bar{p}$ beam at K10 extends the multi-strangeness program to $\bar{p}p\to\bar{Y}Y$ production, including the first observation of $\bar\Omega\Omega$ pairs and the spectroscopy of $\Xi^*$ and $\Omega^*$ produced through a different mechanism.
It also opens the possibility of searches for kaonic baryonium.
It provides access to charmonium, $XYZ$, glueball, and hybrid regions, as well as to open-charm thresholds, with an emphasis on production reactions and nuclear targets that complement the high-luminosity formation experiments at PANDA.
Near-threshold $p\bar p \to D\bar D$ production provides an additional opportunity
to investigate multi-parton dynamics through its energy dependence, angular distributions,
and channel ratios.
Nuclear targets also provide opportunities to study charmonium absorption,
in-medium charm, and antihyperon--nucleus interactions.
The antiproton beam further opens the possibility, if polarization can be realized,
of measuring spin-dependent nucleon--antinucleon interactions and polarization observables.
The $\bar{d}$ beam offers a unique measurement of antideuteron–nucleus cross sections in the region relevant to cosmic-ray antinuclei searches.
A quantitative assessment of this program requires the $\bar{p}$ and $\bar{d}$ beam intensities for the RF option, which will be evaluated in the next phase.

%%%%%%%%%%%%%%%%%%%%%%%%%%%%%%%%%%%%%%%%%%%%%%%%%%%%%%%%%%%%%%%%%%%%
\subsection{Probing Exchange Mechanisms through an Energy Scan
of \texorpdfstring{$K^+p$}{K+p} Elastic Scattering}

%\textcolor{red}{Takatsugu Ishikawa} \\

We propose a systematic energy scan of $K^+p$ elastic scattering.
Using a separated positive-kaon beam over a momentum range of approximately
$2$--$10$~GeV/$c$, we aim to investigate the exchange mechanisms governing
forward hadron scattering by measuring differential cross sections over
common intervals of the squared four-momentum transfer $t$.

In the high-energy, small-$|t|$ limit, hadron scattering is naturally described
in terms of Regge exchanges rather than isolated meson exchanges with
fixed-spin propagators. Contributions from ordinary meson Regge trajectories
become relatively suppressed as the energy increases, while Pomeron exchange,
carrying the quantum numbers of the vacuum, is expected to 
dominate~\cite{Donnachie:1992ny}. However, the K10 energy range should not be assumed to be a pure
Pomeron regime. A combined Regge analysis of kaon-nucleon scattering finds
that both $f_2$ and Pomeron exchanges are important above a laboratory
momentum of approximately $3$~GeV/$c$~\cite{Yu:2019ciz}. This makes an energy
scan particularly useful for determining the relative contributions of
meson and Pomeron exchanges and testing their interference.

The principal observables are the energy dependence of $d\sigma/dt$ at fixed
$t$ and the evolution of the forward diffraction slope. In a single-Regge-pole,
high-energy approximation,
\begin{equation}
\begin{array}{l}
    \displaystyle
    \mathcal{M}(s,t)\propto\beta(t)(s/s_0)^{\alpha(t)} \>,\\
    \displaystyle
    \frac{d\sigma}{dt}\propto(s/s_0)^{2\alpha(t)-2} \>,\\
\end{array}
\end{equation}
where $s$ is the squared center-of-mass energy, $s_0$ is a reference scale,
$\alpha(t)$ is the exchanged trajectory, and $\beta(t)$ is its residue.
For a linear trajectory $\alpha(t)=\alpha(0)+\alpha't$ and an
energy-independent residue, the forward slope defined by
$d\sigma/dt\simeq C(s)e^{B(s)t}$ satisfies
$B(s)=B_0+2\alpha^\prime\ln(s/s_0)$.
Measurements at several beam momenta can therefore constrain the effective
trajectory intercept, its slope, and the momentum-transfer dependence of
the hadron–exchange couplings. A realistic analysis will include coherent
meson and Pomeron amplitudes, their relative phases, and finite-energy
kinematic effects.

If a polarized proton target is available, measurements of the analyzing
power would provide additional sensitivity to the interference between
spin-flip and non-flip amplitudes. Existing $K^+p$ polarization data show
energy dependence above $6$~GeV/$c$ compatible with interference between
the Pomeron and other Regge exchanges~\cite{SACLAY-SERPUKHOV-DUBNA-MOSCOW:1976rmq}. 
Combining cross section and
spin measurements would thus constrain the spin structure of the exchange
amplitudes more strongly than cross sections alone. The proposed study
would test the transition toward Pomeron dominance and constrain the
effective properties of vacuum exchange in nonperturbative strong
interactions, rather than directly determining the mass or spin of a unique
exchanged particle.

%%%%%%%%%%%%%%%%%%%%%%%%%%%%%%%%%%%%%%%%%%%%%%%%%%%%%%%%%%%%%%%%%%%%%%
\subsection{Inverse Pion Electroproduction}

\begin{figure}[!ht]
\centering
{
    \includegraphics[width=0.9\textwidth,keepaspectratio]{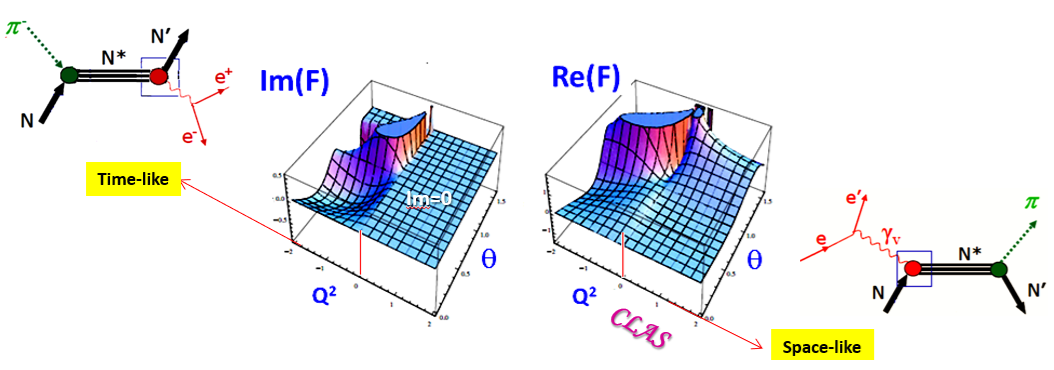}
} 
\centerline{\parbox{1\textwidth}{
\caption[] {\protect\small
   Inverse pion electroproduction $\pi N\to e^+e^- N$ vs pion electroproduction $\gamma^\ast N \to \pi N$.
\label{figIEP}    
   } } 
} 
\end{figure}

Inverse pion electroproduction (IPE), $\pi^- p\to e^+e^- n$, plays a special role in resonance physics. IPE is the only process that allows the determination of electromagnetic nucleon and pion form factors in the intervals $0 < k^2 < 4M^2$ and
$0 < k^2 < 4m^2$, which are kinematically unattainable from the $e^+e^-$ initial state
(Fig.~\ref{figIEP}). Here $M$ and $m$ denote the nucleon and pion masses, respectively. IPE measurements will significantly complement electroproduction $\gamma^\ast N \to \pi N$\footnote{The majority of the pion electroproduction (about 95\%) came from the CLAS Collaboration.} studies of how baryon properties evolve with increasing momentum transfer, including the time-like virtual photon case.
%---------------------------------------------------------------
%-------------------------------------------------------------

Let us note that IPE cross sections are 1000 times smaller than those of double-pion reactions. The initial measurement was done by Leonid Nemenov's group at JINR, Dubna (see mini-review in Ref.~\cite{Blokhintseva:1981hn}). Recently, the HADES Collaboration at GSI reported new measurements at $\sqrt{s} = 
1.49~\mathrm{GeV}$~\cite{AbouYassine:2022hmt}.

%%%%%%%%%%%%%%%%%%%%%%%%%%%%%%%%%%%%%%%%%%%%%%%%%%%%%%%%%%%%%%%%%%%%%%
\subsection{A Unified Framework Across Multi-Experiment Vector Meson Physics Programs: J-PARC and Jefferson Lab}

%---------------------------------------------------------------
\begin{figure}[!ht]
\centering
{
    \includegraphics[width=0.6\textwidth,keepaspectratio]{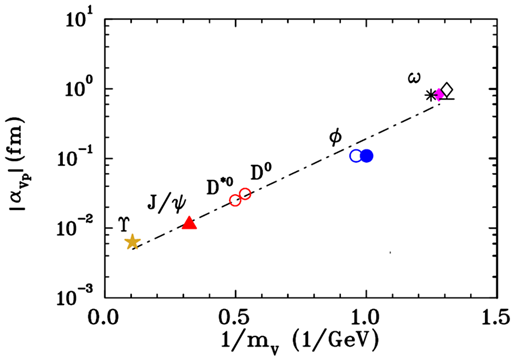}
} 
\centerline{\parbox{1\textwidth}{
\caption[] {\protect\small
Comparison of $|\alpha_{Vp}|$, where $V$ is a vector meson, estimated from threshold $V$ photoproduction on the proton target assuming VMD versus the inverse mass of the $V$s, \textit{i.e.}, $1/m_V$. Input data for phenomenological analyses came from A2 at MAMI (magenta filled 
diamond)~\cite{Strakovsky:2014wja}, ELPH (black open diamond)~\cite{Ishikawa:2019rvz}, and CBELSA/TAPS (black asterisk)~\cite{Han:2022khg} Collaborations for the $\omega$-meson case; CLAS6 (blue filled circle)~\cite{Strakovsky:2020uqs} and LEPS (black open circle)~\cite{Han:2022khg} Collaborations for the $\phi$-meson case; GlueX, 007, and CLAS12 (red filled triangle) Collaborations for the J/{\ensuremath{\psi}}-meson case~\cite{Strakovsky:2026qkv}; and theoretical predictions from the Center for Nuclear Femtography (yellow filled star)~\cite{Strakovsky:2021vyk, Guo:2021ibg} for the $\Upsilon$-meson case. The black dash-dotted line is a hypothetical fit $|\alpha_{Vp}| ~\propto exp(1/m_V)$ to the data from Refs.~\cite{Strakovsky:2014wja, Strakovsky:2020uqs, Strakovsky:2026qkv, Strakovsky:2021vyk} and corrected by the nucleon pole form factor~\cite{Strakovsky:2026qkv}. Using this phenomenological scaling curve, one can predict scattering lengths for open-charm cases, $D^0$ and $D^{\ast 0}$, shown by open red circles.}}
\label{figSL} } 
\end{figure}
%-------------------------------------------------------------

Another interesting physics opportunity is provided by the aspect of the J-PARC Hadronic Facility K10 and $\pi 20$ beamlines, which can measure near-threshold vector meson production using low- and high-energy negative pion beams. For the hadron-induced reactions, K10 and $\pi 20$ can measure $\pi^- p \to \phi~n$ and $\pi^- p \to J/\psi~n$ at thresholds that are free from VMD, which is an important input for phenomenology (partial-wave analysis, PWA).

%%%%%%%%%%%%%%%%%%%%%%%%%%%%%%%%%%%%%%%%%%%%%%%%%%%%%%%%%%%%%%%%%%
\paragraph{$\pi^- p \to J/\psi~n$:} Upcoming J-PARC threshold measurements of the reactions $\pi^- p \to J/\psi~n \to (l^+l^-)~n$ will help evaluate the possible role of heavy LHCb pentaquarks, $P_c$ states~\cite{LHCb:2019kea}, in low-energy J/{\ensuremath{\psi}} production and the effects caused by the nucleon form factor. At the threshold, the proton form factor should reveal itself. However, if the process goes via some resonance/pentaquark, there may be a slightly different form factor than in the photoproduction case.

Besides the form factor suppression, we expect a smaller scattering length due to the ``young effect''~\cite{Feinberg:1980yu, Strakovsky:2026qkv}, where the reaction, rather than proceeding through the vector meson-proton interaction, proceeds through the interaction of the recently produced $Q\bar{Q}$ pair, which is smaller than that of the fully formed vector meson.

Polarized measurements are essential for model-independent PWA. J/{\ensuremath{\psi}} is somewhat polarized. Still, it is much less polarized than Drell-Yan dileptons, as Fermilab measurements of the polarization of J/{\ensuremath{\psi}} in $pA$ inclusive production at $800~\mathrm{GeV}$ have shown~\cite{NuSea:2000vgl, NuSea:2003fkm}. The J/{\ensuremath{\psi}} polarization matrix is measured via the angular distribution of electrons in $J/\psi \to e^+e^-$ decay. The J-PARC measurements may also help resolve the polarization effects in quarkonium production.

A key distinction of the $\pi^- p \to J/\psi~n$ reaction at J-PARC is that, unlike photon-induced reactions --- where a photon creates a quark pair $Q\bar{Q}$ at the interaction point, as seen in Jefferson Lab with GlueX, 007, and CLAS12 --- the pion-induced process involves two quarks that are already separated from the beginning. However, in an $s$-channel resonance process, $c\bar{c}$ separation may be different from that in $J/\psi$ photoproduction. 

%%%%%%%%%%%%%%%%%%%%%%%%%%%%%%%%%%%%%%%%%%%%%%%%%%%%%%%%%%%%%%%%%%%%
\paragraph{$\pi^-p \to \phi~n$:} New $\pi^-p \to \phi~n$ measurements allow us to understand the dynamics of $s\bar{s}$ production at the threshold. It is free from VMD and allows for determining the $\phi p$ scattering length independently of  photoproduction at Jefferson Lab~\cite{Strakovsky:2020uqs}. There are no threshold measurements for $\pi^-p \to \phi~n$, and the J-PARC K10 facility is capable of performing them.
Theoretical predictions for {\ensuremath{\phi}} production cross section span a wide range, from $1~\mu\mathrm{b}$ to $60~\mu\mathrm{b}$ at $W = 2~\mathrm{GeV}$, depending on the interpretations of these limits~\cite{Kim:2016cxr, Wang:2024qnk, Chung:1997tu, Lee:2026kcd, Xie:2007qt, Doring:2008sv}. The hybridized Regge model, for instance, predicts a huge difference between the thresholds for $\phi$ and $J/\psi$ production by a factor of $10^6$~\cite{Kim:2016cxr}.

The sharp rise near the threshold in the reaction $\pi^-p \to \phi~n \to (K^+K^-)n$ is due to sub-threshold $N^\ast$ contributions. To explain the discrepancy around $W \approx 2.15~\mathrm{GeV}$, one can introduce a new $N^\ast(2150)$ decaying into $N\phi$~\cite{Lee:2026kcd}. As an alternative, Ref.~\cite{Wang:2024qnk} proposes $N^\ast(2080)$, decaying into $N\phi$ as well.

There are baryons with branching fractions (BFs) to $N\omega$ and $N\rho$~\cite{ParticleDataGroup:2024cfk}. If one can trust the LHCb pentaquarks~\cite{LHCb:2019kea}, then we will have an $NJ/\psi$ resonance. Then the question is: why are there no baryons with $N\phi$ BF? Or have we not observed them yet?

At first glance, no $N\phi$ yet, perhaps because $J/\psi$ is easier to detect than $\phi$ through its decay to $e^+e^-$ and/or $\mu^+\mu^-$.

The presence of a pentaquark with $N\phi$ branching (which contains an $s\bar{s}$ pair) is not excluded. The problem is that it may be too wide, so it is not clearly visible. It has been suggested that there should be a bound state in the $N\phi$ potential. In the case of $N\rho$ ($N\omega$), these may be usual $qqq$ states that create a new light $q\bar{q}$ pair during decay. The problem is not exotic but rather due to large mass; for example, the width of N(1900) [$3/2^+$] is about $250~\mathrm{MeV}$. Additionally, 
Okubo–Zweig–Iizuka (OZI)~\cite{Okubo:1963fa, Zweig:1964jf, Iizuka:1966fk} is suppressed for ordinary $qqq$ states.

%%%%%%%%%%%%%%%%%%%%%%%%%%%%%%%%%%%%%%%%%%%%%%%%%%%%%%%%%%%%%%%%%%%%
\subsection{International Context and Complementarity}

Hadron spectroscopy is being actively pursued worldwide using a variety of experimental approaches~\cite{Gross:2022hyw}.
Experiments such as Belle~II~\cite{Belle-II:2018jsg} and LHCb~\cite{Johnson:2024omq} have achieved major progress through high-statistics reconstruction of hadronic decays in collider environments, while Jefferson Lab pursues baryon spectroscopy using electromagnetic~\cite{Burkert:2019kxy, Pauli:2022ehd} and kaon~\cite{KLF:2020gai} probes.
At GSI and FAIR in Germany, complementary hadron-physics programs are being pursued using a variety of primary, secondary, and heavy-ion beams~\cite{Messchendorp:2025men, HADES:2026uwd}.
The High Intensity Heavy Ion Accelerator Facility (HIAF) in China is also considering secondary pion and kaon beams for future hadron-spectroscopy programs~\cite{Chen:2025ppt}, although these plans are still at an early stage.

In this international landscape, the K10 program provides a distinctive capability through the combination of high-intensity separated kaon beams and missing-mass techniques.
Unlike reconstruction-based measurements, which identify hadronic states through their decay channels, K10 can access states directly through their production reactions with a well-defined initial state.
This approach enables systematic spectroscopy and absolute production cross-section measurements without requiring the reconstruction of a specific decay mode.
Measurements of subsequent decays can then provide complementary information on quantum numbers and decay properties.
In particular, K10 will provide systematic access to $\Xi$ and $\Omega$ baryons, as well as baryon--baryon interactions such as the $\Omega N$ system, which remain difficult to investigate with other experimental approaches.

The K10 program also strongly complements the $\pi20$ program at J-PARC.
While $\pi20$ focuses on charmed baryons, K10 emphasizes the multi-strangeness sector.
Together, the K10 and $\pi20$ programs will establish a common experimental framework for systematically exploring baryon structure across different flavor sectors, providing new insights into non-perturbative QCD and the emergence of hadronic matter.

%%%%%%%%%%%%%%%%%%%%%%%%%%%%%%%%%%%%%%%%%%%%%%%%%%%%%%%%%%%%%%%%%
\subsection{Expected Physics Outcomes}

The K10 program is expected to provide experimental information that is difficult to obtain at existing facilities, particularly through the systematic production and spectroscopy of multi-strangeness hadrons using high-intensity separated kaon beams.
By combining direct production, missing-mass spectroscopy, and exclusive measurements in a fixed-target environment, K10 will provide complementary information on both the production and decay properties of hadronic states.

A central outcome will be systematic experimental information on the excitation spectra of $\Xi$ and $\Omega$ baryons.
At present, experimental knowledge in these sectors remains sparse, and many theoretically expected states and quantum-number assignments are still uncertain.
K10 will make it possible to move from isolated observations toward systematic spectroscopy over a broad mass range.
Such measurements will clarify the flavor dependence of baryon excitation spectra and provide new constraints on spin-dependent interactions, internal excitation modes, and possible quark correlations.
They will also provide stringent benchmarks for lattice QCD, constituent-quark models, and other theoretical approaches to non-perturbative QCD.

Measurements of baryon--baryon interactions in the multi-strangeness sector will provide another important outcome.
In particular, studies of the $\Omega N$ interaction will extend experimental knowledge of hadronic forces into a sector that is presently almost unexplored.
Such information will test theoretical predictions from lattice QCD and effective interaction models and provide new microscopic input for understanding the role of strangeness in dense hadronic matter.

Beyond the core multi-strangeness program, K10 will open a broader range of opportunities in hadron physics.
Studies of exotic hadrons and quarkonium production will explore unconventional hadronic configurations and threshold dynamics, while measurements of structure functions and related observables will probe the partonic structure of hadrons.
Antiproton- and antideuteron-induced reactions will extend these studies to baryon--antibaryon dynamics, spin-dependent interactions, multi-parton processes, and antinucleus interactions.
Measurements of hadron production and scattering with pion and kaon beams will provide complementary information on resonance properties and reaction mechanisms.

These different measurements address hadron structure from complementary perspectives.
Spectroscopy probes the excitation structure of hadrons, interaction measurements constrain the forces acting between them, and structure measurements provide information on the underlying quark and gluon degrees of freedom.
By combining these approaches within a common experimental program, K10 will help connect descriptions based on hadrons, effective constituent degrees of freedom, and partons.

Systematic comparisons across different flavor sectors will further clarify which features of hadron structure are universal and which arise from the masses and interactions of the constituent quarks.
Together with the $\pi20$ program, K10 will extend these comparisons from the strange sector toward the charm sector.

Through these studies, K10 is expected to provide new experimental constraints on how effective degrees of freedom emerge from the underlying quark and gluon dynamics of QCD and to contribute to a more unified understanding of the structure and interactions of hadronic matter.

\clearpage
%=====================================================%
\section{Experimental Concept of K10} \label{sec:beamline}
%=====================================================%

The K10 beamline is designed to provide high-intensity, high-momentum, and high-purity separated hadron beams for next-generation hadron spectroscopy experiments at the extended J-PARC Hadron Experimental Facility.
Its primary objective is to enable systematic studies of multi-strangeness baryons and baryon–baryon interactions using high-intensity kaon beams combined with missing-mass techniques.

The K10 physics program requires intense $K^-$ beams over a broad momentum range extending up to approximately $10~\mathrm{GeV/c}$.
Such beams are essential for accessing high-momentum transfer reactions and for producing systems involving multi-strangeness baryons, including the $\Omega N$ system discussed in the previous section.

The conceptual design of the K10 beamline and spectrometer has, therefore, been optimized to achieve:
\begin{itemize}
    \item High kaon intensity and purity,
    \item Good momentum resolution,
    \item Large geometrical acceptance,
    \item Efficient particle identification,
    \item Flexibility for future hadron physics programs.
\end{itemize}

%%%%%%%%%%%%%%%%%%%%%%%%%%%%%%%%%%%%%%%%%%%%%%%%%%%%%%%%%%%%%
\subsection{Beamline Concept}

%\textcolor{red}{Takahashi, Hwang} \\

The K10 beamline is designed to deliver well-separated charged secondary beams with a momentum of up to 10 GeV/$c$.
The particle separation is achieved by electrostatic (ES) separators
in the existing K1.8 and K1.8BR beamlines.
The ES separation, however, becomes increasingly difficult at high momentum because the separation by an ES separator is approximately proportional to $1/p^3$.
Therefore, we need RF separators instead for a momentum region above several GeV/$c$.

%---------------------------------------------------------------
\begin{figure}[!ht]
\centering
{
    \includegraphics[width=0.6\textwidth]{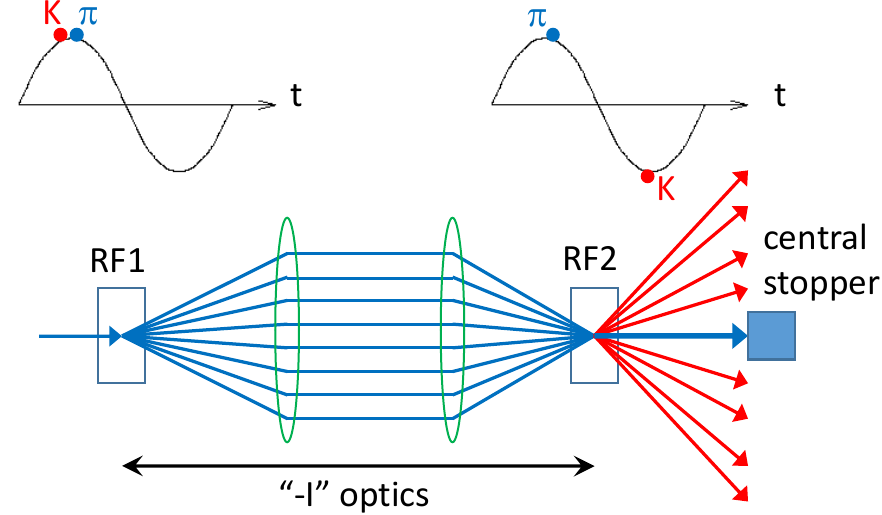}
} 
\centerline{\parbox{1\textwidth}{
\caption[] {\protect\small
The principle of particle separation using two RF cavities.
\label{fig:RF2Principle} } }
} 
\end{figure}
%-------------------------------------------------------------
The principle of particle separation using RF cavities is schematically shown in Fig.~\ref{fig:RF2Principle}.
In this method, two RF cavities (RF1 and RF2) are located in the beamline, and the optics between the two cavities are set so that the transport matrix is equal to ``$-I$''.
If the RF amplitudes of the two cavities are the same, the sum of the beam deflections from the two cavities is
\begin{eqnarray}
    D &=& -A \sin\left(\omega t\right) + A \sin\left(\omega t + \Delta \phi\right) \\
    &=& 2A \sin\frac{\Delta \phi}{2} \cos\left(\omega t + \frac{\Delta \phi}{2}\right) \>,
\end{eqnarray}
where $\omega t$ is the phase at the first cavity, and $\Delta \phi$ is the phase difference between the two cavities.
The minus sign in the first line comes from the ``$-I$'' optics between the two cavities.
The amplitude $A$ is given by
\begin{equation}
    A = \frac{eEl}{pc\beta} \>,
\end{equation}
where $e$, $p$, and $\beta$ are the charge, momentum, and velocity of the particle, respectively, and $E$ and $l$ denote the field gradient and the effective length of the cavity, respectively.
When the phase at the second cavity is set to be the same as that of the first cavity for an unwanted particle, namely $\pi$, the deflection of the particle is canceled regardless of the phase it passes through in the first cavity, and it is absorbed by a central stopper downstream.
On the other hand, the phase of the second cavity for particles with other masses and velocities ($K^-$ or $\bar{p}$) differs by
\begin{eqnarray}
    \Delta \phi^u_w
    &=& \frac{2 \pi f L}{c}\left(\frac{1}{\beta_w} - \frac{1}{\beta_u}\right) \\
    &\sim& \frac{\pi f L}{c} \frac{m^2_w - m^2_u}{p^2 c^2} \>,
\end{eqnarray}
they are deflected by $2 A \sin \frac{\Delta \phi^u_w}{2}$ at most, depending on the phase at the first cavity, and pass outside of the central stopper.
Here, $f$ is the RF frequency, $L$ is the distance between the two cavities, $p$ is the momentum, and $\beta_w$/$\beta_u$ and $m_w$/$m_u$ are the velocities and masses of the wanted/unwanted particles, respectively.

%---------------------------------------------------------------
\begin{figure}[!ht]
\centering
{
    \includegraphics[width=0.8\textwidth]{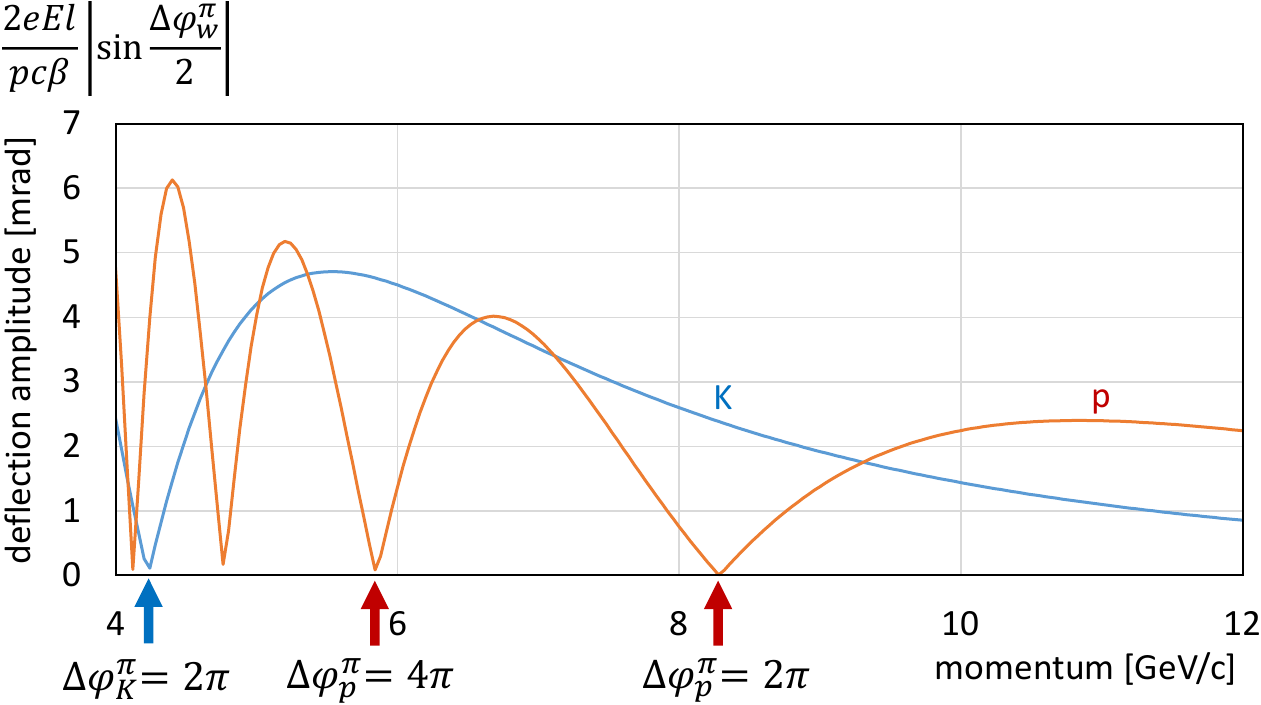}
} 
\centerline{\parbox{1\textwidth}{
\caption[] {\protect\small
Momentum dependence of the deflection amplitude for $K^-$ (blue) and $\bar{p}$ (red) in the case that the RF phases of the two cavities are the same for $\pi^-$.
Since the deflection for $\pi^-$ is always canceled, the usable region is the momentum region in which the deflection for $K^-$ or $\bar{p}$ is large.
\label{fig:RF2Separation} } }
} 
\end{figure}
%-------------------------------------------------------------
For example, assuming $\pi^-$ as the unwanted particle, the momentum dependence of the deflection amplitude for $K^-$ and $\bar{p}$ in the case of $f = 2.857$~GHz and $L = 16.8$~m is plotted in Fig.~\ref{fig:RF2Separation}.
The deflection for the wanted particle is also canceled in the momentum range corresponding to
\begin{equation}
    \Delta \phi^u_w = 2 n \pi \,\,\, (n = 1, 2, 3, ...) \>,
\end{equation}
whereas the deflection reaches its maximum in the range that satisfies
\begin{equation}
    \Delta \phi^u_w = (2 n - 1) \pi \,\,\, (n = 1, 2, 3, ...) \>.
\end{equation}

Another operating mode can be considered where the phase of the second cavity is tuned to be the same as that of the first cavity for a desired particle ($K^-$ or $\bar{p}$).
Then, the deflection of the desired particle is always canceled, while the unwanted particle ($\pi^-$) is deflected depending on the phase difference and is eliminated with a slit.

%---------------------------------------------------------------
\begin{figure}[!ht]
\centering
{
    \includegraphics[width=\textwidth]{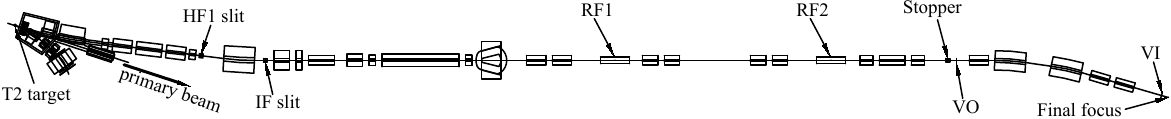}
} 
\centerline{\parbox{1\textwidth}{
\caption[] {\protect\small
Layout of the K10 beamline.
\label{fig:K10RFLayout} } }
} 
\end{figure}
\begin{figure}[!ht]
\centering
{
    \includegraphics[width=\textwidth]{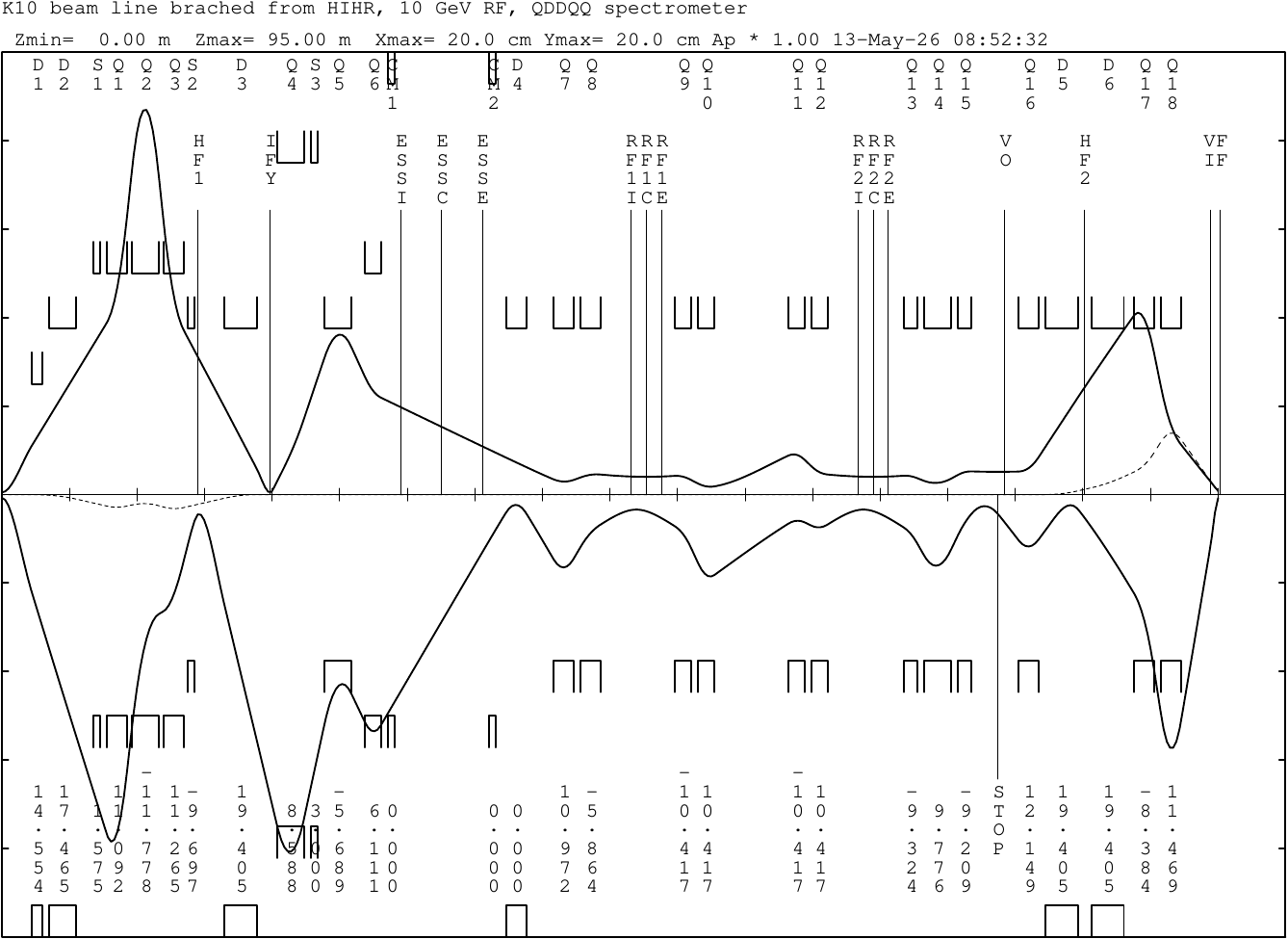}
} 
\centerline{\parbox{1\textwidth}{
\caption[] {\protect\small
First-order beam envelope of the K10 beamline.
The upper and lower panels show the vertical and horizontal directions, respectively.
The dashed line indicates the horizontal dispersion.
\label{fig:K10RFEnvelope} } }
} 
\end{figure}
%-------------------------------------------------------------
The baseline layout and beam envelope of the RF option of the K10 beamline are shown in Fig.~\ref{fig:K10RFLayout} and Fig.~\ref{fig:K10RFEnvelope}, respectively.
The total length of the baseline beamline is $89.6 \sim 90.2$~m, depending on the configuration of the beam spectrometer.
The RF frequency and the distance between the cavities are set to 2.857~GHz and 16.8~m, respectively. The effective length of the cavities is 2.25~m.

The production angle of secondary particles is chosen to be $3^\circ$, which is smaller than that of the existing K1.8 beamline ($6^\circ$).
It significantly enhances the production yield of $K^-$ and $\bar{p}$ beams because their production cross-sections at $3^\circ$ are about 5 times larger than those at $6^\circ$, according to the empirical formula by Sanford and Wang~\cite{SanfordWang1967}.
This configuration improves the achievable beam intensity in the high-momentum region required for the K10 physics program.

The beamline consists of three sections: the front-end section, the separation section, and the analyzing section.
In the front-end section, secondary beams produced at the production target are extracted from the primary beamline and focused vertically at the intermediate (IF) slit to reduce the so-called cloud pions.
The optics are also tuned to make the beams almost achromatic at the IF slit.
In the separation section, the optics are tuned to obtain a parallel and narrow beam at the RF cavity, and the transport matrix of ``$-I$'' is realized between the cavities by using four quadrupoles with the same field gradient.
After being analyzed with a beam spectrometer, the beam is focused on an experimental target in both horizontal and vertical directions.

As for the beam spectrometer, we have two types of configurations.
Type.I consists of two dipole(D) magnets and three quadrupoles (Q) in the order QDDQQ, as shown in Fig.~\ref{fig:K10RFEnvelope}.
In the transport matrix of the section from VO to VI, the condition of point-to-point focus is satisfied in the horizontal direction, and the horizontal magnification and momentum dispersion are tuned so that sufficient momentum resolution is achieved.

%---------------------------------------------------------------
\begin{figure}[!ht]
\centering
{
    \includegraphics[width=\textwidth]{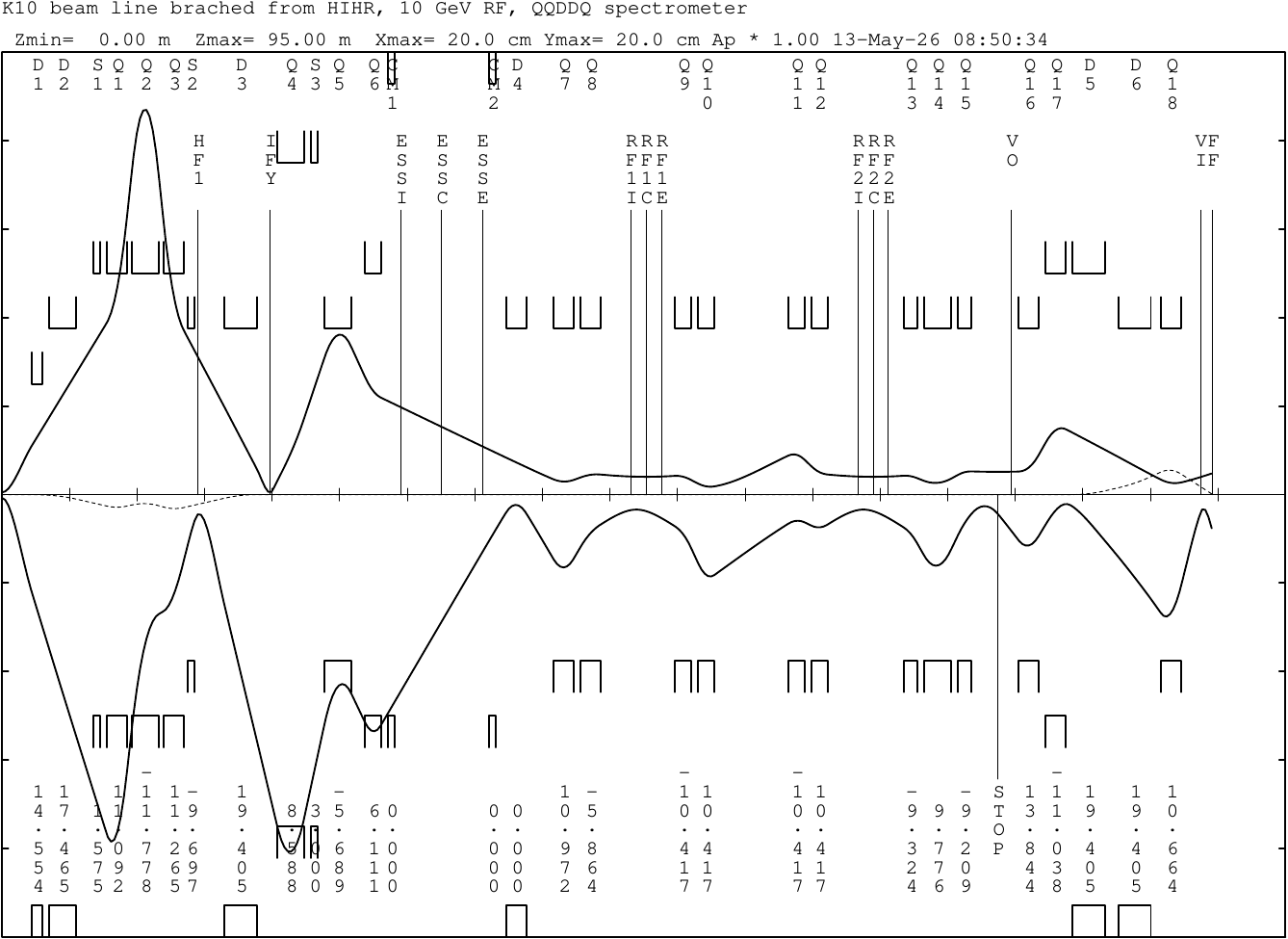}
} 
\centerline{\parbox{1\textwidth}{
\caption[] {\protect\small
Same as Fig.~\ref{fig:K10RFEnvelope} but for Type.II of the beam spectrometer.
\label{fig:K10RFEnvelope2} } }
} 
\end{figure}
%-------------------------------------------------------------
Another design, Type.II, has a QQDDQ configuration (Fig.~\ref{fig:K10RFEnvelope2}).
It also realizes the point-to-point focus from VO to VI.
The expected momentum resolution is 0.087~\%.

Compared with Type.II, the vertical beam size in the analyzing section of Type.I is so large that it causes a transmission problem when the phase of the second cavity is tuned to $\pi^-$'s ($\pi$-tuned mode).
Type.I spectrometer, therefore, can be used only with a slit in the $K$-tuned or $\bar{p}$-tuned mode.
On the other hand, Type.II can be operated with the central stopper in the $\pi$-tuned mode as well as the slit in the $K$- or $\bar{p}$-tuned mode.

%%%%%%%%%%%%%%%%%%%%%%%%%%%%%%%%%%%%%%%%%%%%%%%%%%%%%%%%%%%%%%%%%%%%
\subsubsection{Baseline Performance}

Optics calculations and particle-transport simulations have been performed to evaluate the expected performance of the baseline K10 beamline design.

%---------------------------------------------------------------
\begin{table}[!ht]
 \begin{center}
  \caption{\protect\small
Expected $K^-$ intensity per spill and purity ($K^-$:$\pi^-$) of the K10 beamline.
The beam loss of 25~kW at the production target and the spill repetition of 4.24~s were assumed.
The production cross-section was calculated using the Sanford and Wang formula.
Slit conditions are varied to achieve a moderate purity for each case.
The field gradient of RF cavities is also varied in the range from 5 to 9~MV/m.
Decay muons and so-called cloud pions were not included.
}
  \label{tbl:K10RFResultK}
  \vspace{1mm}
  \begin{tabular}{cccc} \hline \hline
  & Type.I (QDDQQ) & Type.II (QQDDQ) & Type.II (QQDDQ) \\
  & $K$-tuned mode & $\pi$-tuned mode & $K$-tuned mode \\ \hline
  5.5~GeV/$c$ & $3.6 \times 10^6$ (1:8.1) & $2.8 \times 10^6$ (1:2.4) & $3.8 \times 10^6$ (1:7.4) \\
    7~GeV/$c$ & $4.8 \times 10^6$ (1:7.0) & $3.6 \times 10^6$ (1:1.8) & $5.1 \times 10^6$ (1:6.5) \\
   10~GeV/$c$ & $3.4 \times 10^6$ (1:13)  & $2.2 \times 10^6$ (1:2.3) & $3.7 \times 10^6$ (1:12)  \\
   \hline \hline
  \end{tabular}
 \end{center}
\end{table}
%---------------------------------------------------------------
%---------------------------------------------------------------
\begin{table}[!ht]
 \begin{center}
  \caption{\protect\small
Expected $\bar{p}$ intensity per spill and purity ($\bar{p}$:$\pi^-$) of the K10 beamline.
The same beam condition as in Table~\ref{tbl:K10RFResultK} was assumed.
\label{tbl:K10ESResult}
}
  \label{tbl:K10RFResultPbar}
  \vspace{1mm}
  \begin{tabular}{cccc} \hline \hline
  & Type.I (QDDQQ) & Type.II (QQDDQ) & Type.II (QQDDQ) \\
  & $K$-tuned mode & $\pi$-tuned mode & $K$-tuned mode \\ \hline
  5.5~GeV/$c$ & $4.6 \times 10^6$ (1:6.3) & $4.1 \times 10^6$ (1:1.6) & $5.9 \times 10^6$ (1:6.3) \\
    7~GeV/$c$ & $3.8 \times 10^6$ (1:6.9) & $3.5 \times 10^6$ (1:1.9) & $5.0 \times 10^6$ (1:6.5) \\
   10~GeV/$c$ & $1.4 \times 10^6$ (1:16)  & $1.3 \times 10^6$ (1:3.8) & $1.9 \times 10^6$ (1:15)  \\
   \hline \hline
  \end{tabular}
 \end{center}
\end{table}
%---------------------------------------------------------------
%---------------------------------------------------------------
\begin{figure}[!ht]
\centering
{
  \begin{tabular}{ccc}
  Type.I ($K$-tuned mode) & Type.II ($\pi$-tuned mode) & Type.II ($K$-tuned mode) \\
  \includegraphics[width=0.3\textwidth]{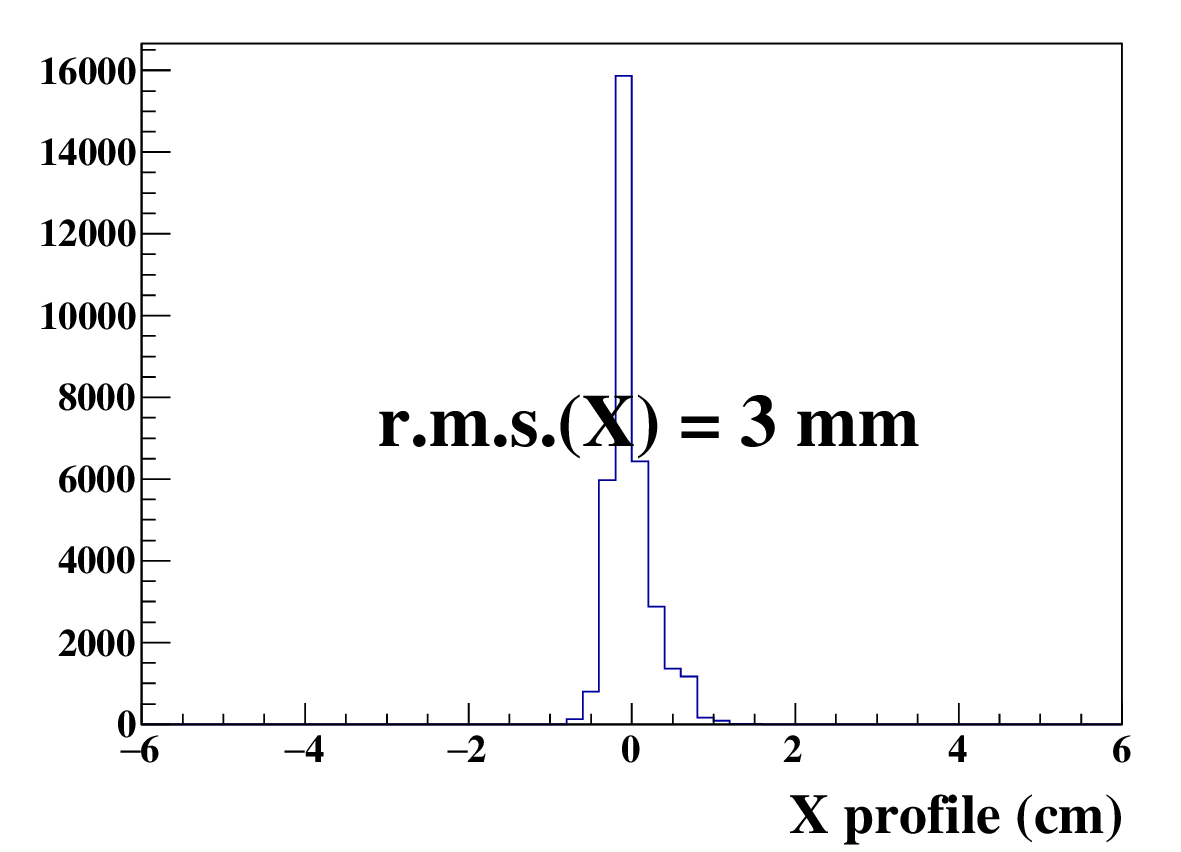} &
  \includegraphics[width=0.3\textwidth]{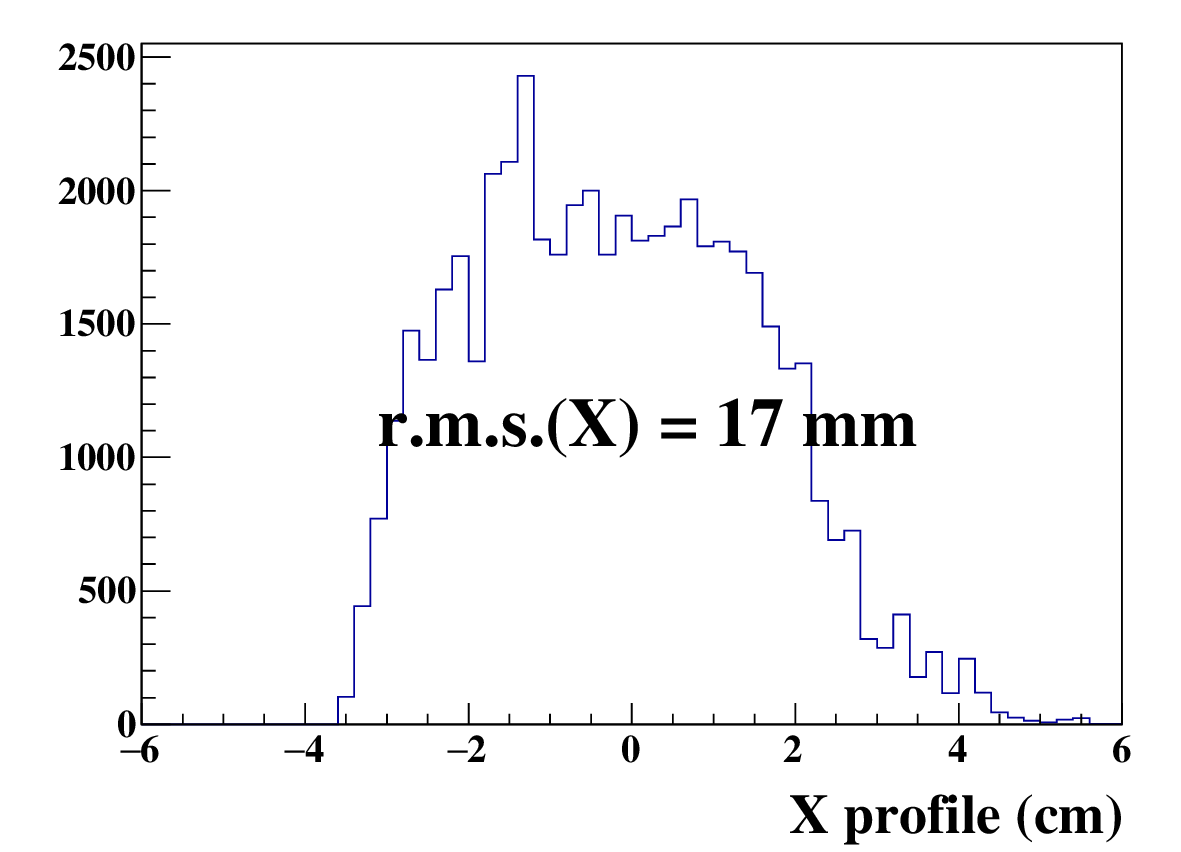} &
  \includegraphics[width=0.3\textwidth]{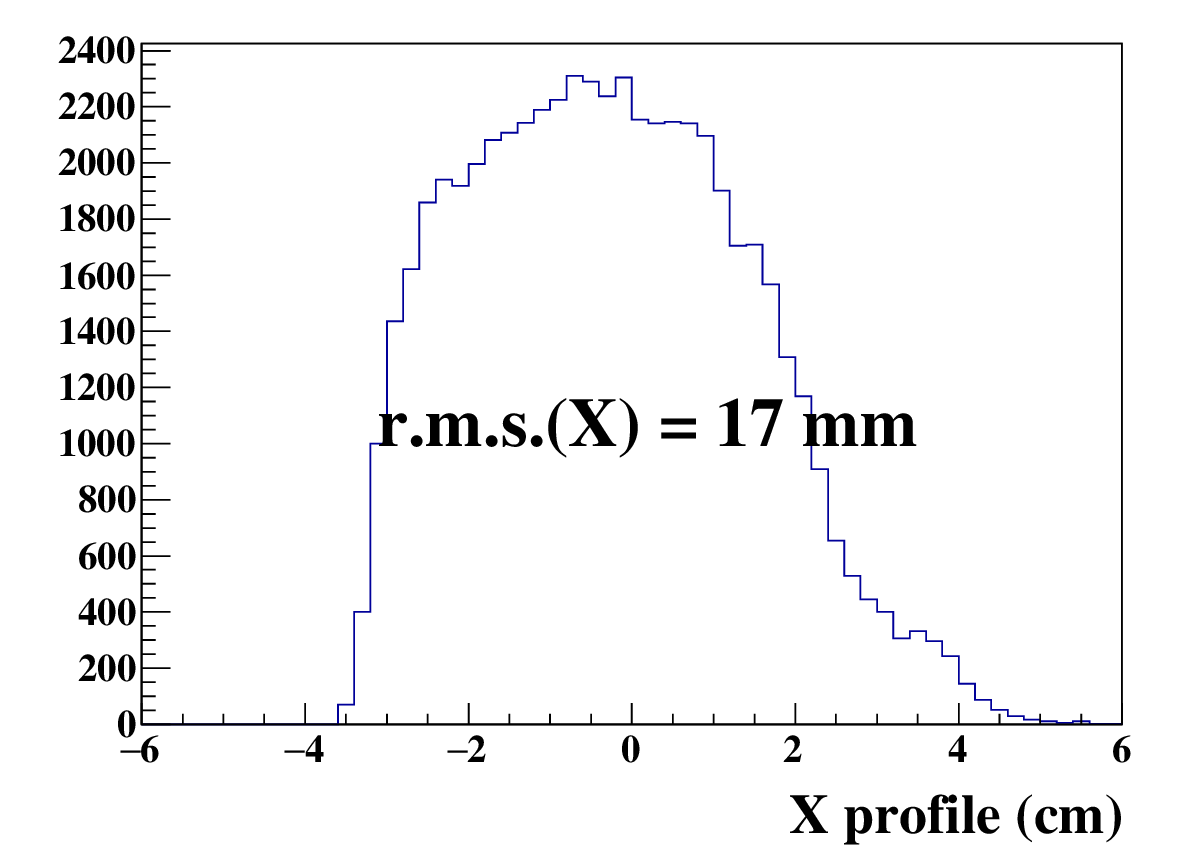} \\
  \includegraphics[width=0.3\textwidth]{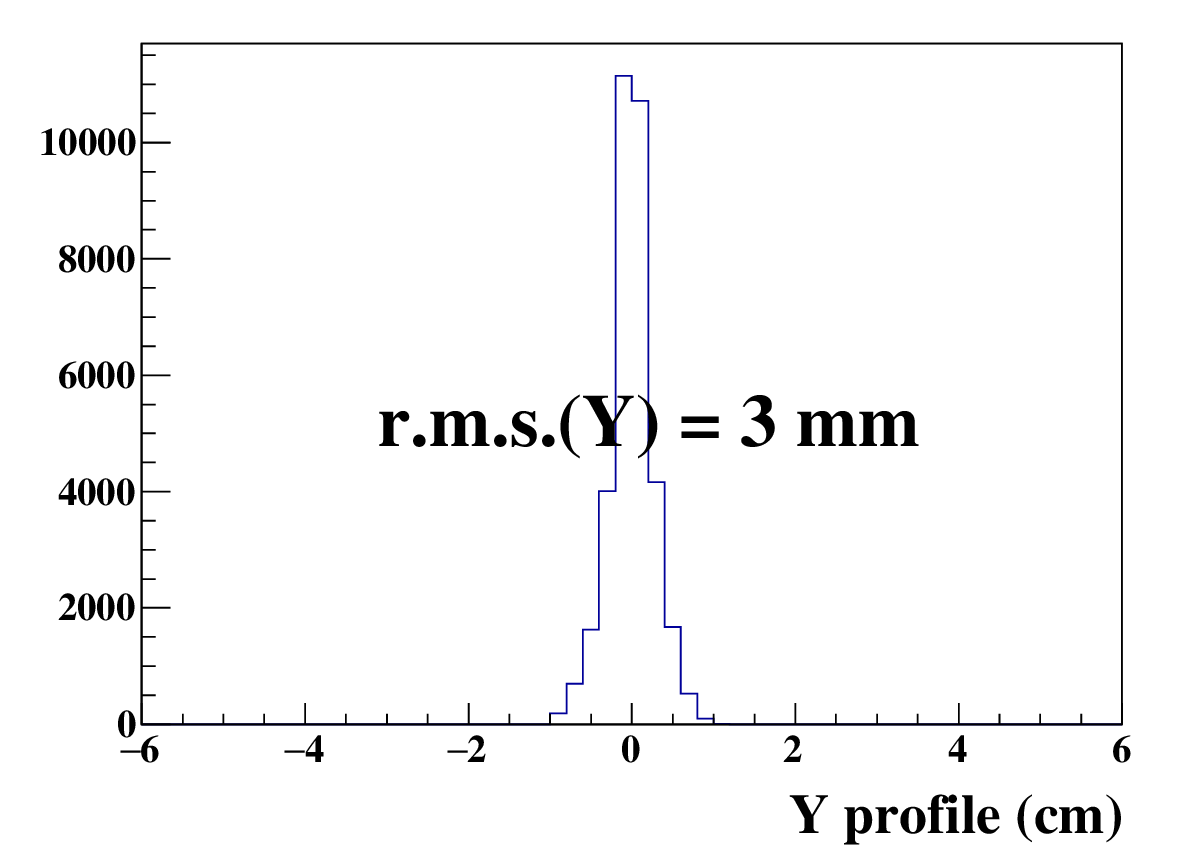} &
  \includegraphics[width=0.3\textwidth]{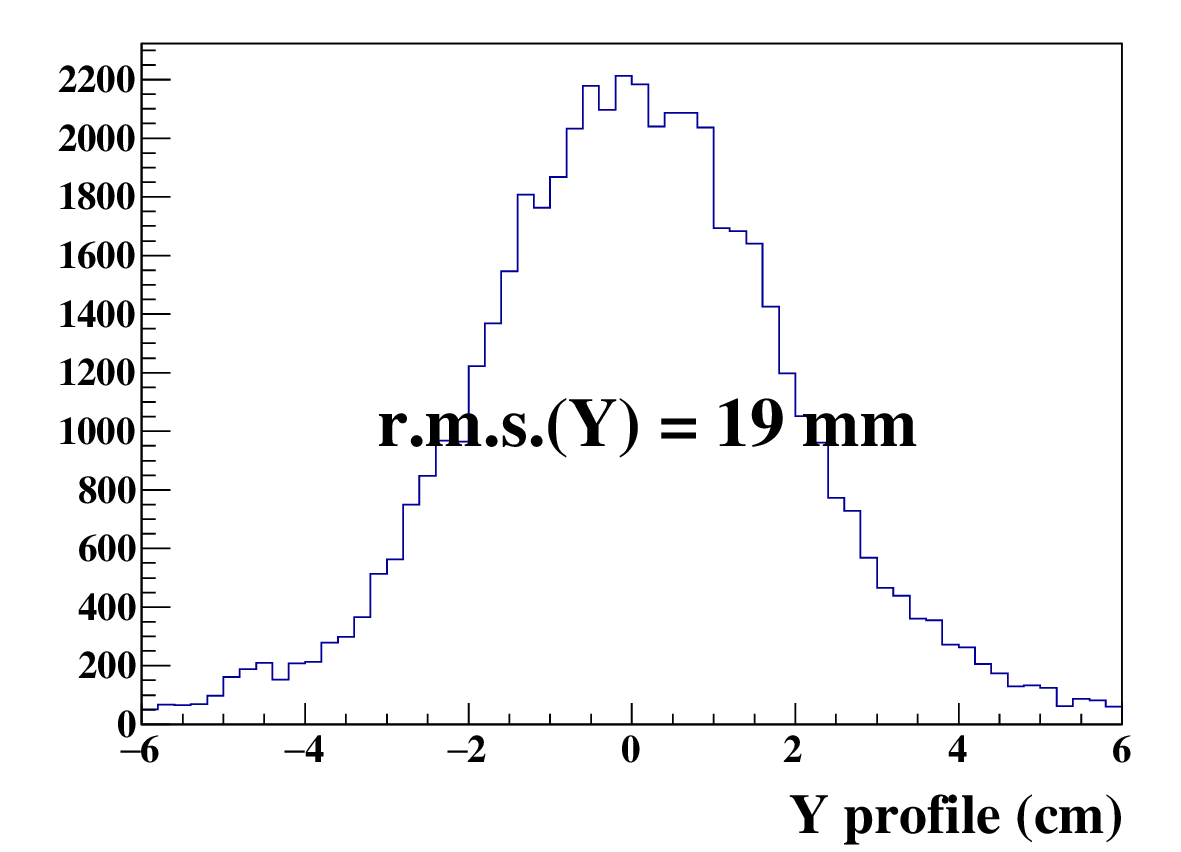} &
  \includegraphics[width=0.3\textwidth]{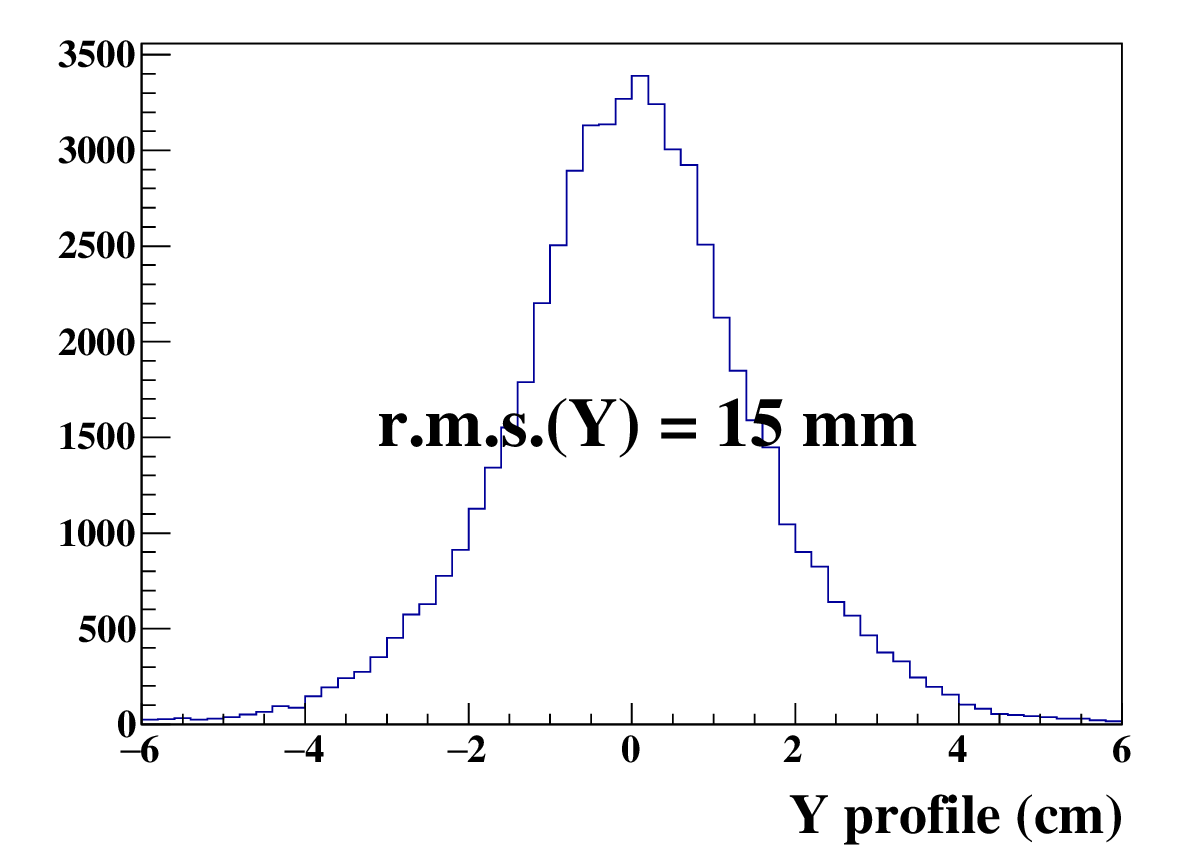}
  \end{tabular}
} 
\centerline{\parbox{1\textwidth}{
\caption[] {\protect\small
Expected beam profile at the final focusing point for each type of beam spectrometer and operation mode.
\label{fig:K10RFProfileFF} } }
} 
\end{figure}
%-------------------------------------------------------------
The beam intensity and purity of the K10 beamline were estimated using a ray-tracing code, DecayTURTLE~\cite{TURTLE}, assuming a beam loss of 25~kW at the production target and a spill repetition of 4.24~s.
The results for $K^-$ and $\bar{p}$ beams are summarized in Table~\ref{tbl:K10RFResultK} and Table~\ref{tbl:K10RFResultPbar}, respectively, for each type of beam spectrometer and operational mode.
The horizontal and vertical beam profiles are shown in Fig.~\ref{fig:K10RFProfileFF}.
Type.II has an advantage in terms of intensity and purity, whereas Type.I provides a much smaller beam spot size at the experimental target.
Assuming the position resolution of tracking devices located at VO and VI is $\sigma_x = 300$~$\mu$m, the expected momentum resolution is 0.09~\% for both types of beam spectrometers.

The studies indicate that the beamline can achieve:
\begin{itemize}
    \item Kaon intensities of the order of $10^6$–$10^7$ particles per spill,
    \item Momentum resolution of approximately $0.1\%$.
    \item High beam purity is suitable for precision spectroscopy measurements,
    \item Beam spot sizes are compatible with high-resolution spectrometer operation.
\end{itemize}

The achievable beam intensity and purity depend on the momentum region and operational mode.
The RF-separator scheme is essential for maintaining sufficient kaon intensity in the high-momentum region above approximately $6~\mathrm{GeV/c}$.

These results define the baseline performance used as a reference for the subsequent optimization studies.

%%%%%%%%%%%%%%%%%%%%%%%%%%%%%%%%%%%%%%%%%%%%%%%%%%%%%%%%%%%%%%%%%%%%
\subsection{Spectrometer Concept}\label{detectors}

%\textcolor{red}{Shirotori, Ahn} \\

The spectrometer system for the K10 beamline is designed 
as a highly versatile facility capable of satisfying the requirements across all planned experimental programs. 
Utilizing high-intensity $K^-$ and $\bar{p}$ beams at incident momenta of 5--10~GeV/$c$, 
the primary physics objective is to determine the masses and decay properties of produced hadrons 
through a combination of missing-mass and invariant-mass techniques. 
Because high-energy beam reactions generate charged particles 
with momenta up to 10~GeV/$c$ that are predominantly concentrated at forward angles, 
a dipole magnet is employed as the central tracking component.
By placing a stationary target directly inside the magnet gap, 
the spectrometer maximizes multi-particle acceptance over a wide angular range. 
Building upon the multi-purpose design concept of the MARQ spectrometer originally developed for the $\pi20$ beamline~\cite{MARQ}, 
this setup serves as the primary infrastructure for multi-strangeness baryon spectroscopy, including $\Xi^*$ and $\Omega^*$ states.

Probing the low-energy $\Omega N$ system requires extending this spectrometer concept 
to accommodate larger final-state particle multiplicities than those in $\Omega^*$ spectroscopy. 
High-momentum reaction products emitted at forward angles, such as $K^+ K^+ \pi^-$ ($K^+ \pi^+ \pi^-$), 
that establish the $S = -3$ strangeness condition, 
are detected with high momentum resolution on the order of a few $10^{-3} (\sigma)$ over a large acceptance. 
Conversely, the $\Omega^- n$ decay chain produces slow daughter pions ($\pi^-$ with $p < 1$~GeV/$c$) emitted 
at backward angles up to $\theta_{\rm LAB} \sim 90^\circ$. 
To effectively capture these low-momentum pions, auxiliary tracking detectors must surround the target inside the dipole gap. 
These inner detectors are designed with a minimal material budget to prevent performance degradation caused 
by multiple scattering and secondary nuclear interactions of slow pions.
In addition to wide angular coverage, the spectrometer requires precise vertex reconstruction capabilities 
to distinguish the finite flight paths of intermediate $\Omega^-$, $\Xi^-$, and $\Lambda$ hyperons.
This is essential for suppressing severe combinatorial backgrounds. 
Achieving a momentum resolution of $\Delta p / p \le 0.2\% (\sigma)$ for final-state particles 
ensures an $\Omega N$ invariant-mass resolution of $\sim 1$~MeV ($\sigma$), 
a precision comparable to or narrower than the expected resonance width. 
This integrated spectrometer configuration effectively balances high-momentum forward tracking with wide-angle, low-momentum detection, 
fulfilling the stringent experimental demands across all planned physics programs at K10.

Overall, the spectrometer system integrates high-resolution tracking detectors 
and advanced particle-identification (PID) devices with a central dipole magnet. 
The main sub-systems comprise:
\begin{itemize}
    \item A large dipole magnet and an in-magnet target system,
    \item High-rate-capable tracking and timing detectors,
    \item High-resolution tracking detectors surrounding the target system,
    \item Large-acceptance downstream detectors for particles emitted in the forward and lateral directions, 
    \item A dedicated PID system utilizing time-of-flight (TOF) and Cherenkov counters, and
    \item A beamline spectrometer for high-precision momentum analysis of incident beam particles.
\end{itemize}
By combining upstream beam momentum analysis with downstream reaction-product tracking, the system enables high-precision missing-mass and invariant-mass spectroscopy.

%%%%%%%%%%%%%%%%%%%%%%%%%%%%%%%%%%%%%%%%%%%%%%%%%%%%%%%%%%%%%%%%%%%%
\subsubsection{Large Dipole Magnet and In-Magnet Target System} 

The core component of the spectrometer is a large-aperture superconducting dipole magnet, 
adopting a design concept inspired by the LHCb dipole magnet~\cite{LHCbMag}. 
To ensure a wide angular acceptance for multi-particle final states, 
the magnet features a large aperture that houses the in-magnet target system. 
Operating with a high magnetic field of a few Tesla, 
it provides sufficient bending power ($\int B \, dl$) to achieve high momentum resolution ($\Delta p / p \le 0.2\%$) 
for charged reaction products with momenta up to 10~GeV/$c$.

Installed directly inside the magnet gap, 
the target system utilizes liquid hydrogen ($\text{LH}_2$) or liquid deuterium ($\text{LD}_2$) depending on the reaction channel. 
The target cell is designed with a transverse size sufficient to fully cover the incident beam profile, 
while its length is optimized to provide an effective mass thickness of a few~$\text{g/cm}^2$ to guarantee high reaction yields. 
To prevent degradation of momentum and vertex resolutions, 
the target container cell walls and surrounding vacuum windows are constructed with an extremely thin material budget, 
thereby minimizing multiple Coulomb scattering of slow recoil and daughter particles emitted near the primary reaction vertex.

%%%%%%%%%%%%%%%%%%%%%%%%%%%%%%%%%%%%%%%%%%%%%%%%%%%%%%%%%%%%%%%%%%
\subsubsection{High-Resolution Tracking and Timing Detectors} In the beam-passing region and immediately forward of the target, 
high particle fluxes demand tracking and timing detectors with high-rate capability and fine segmentation. 
To operate stably under beam intensities of several MHz without severe hit occupancy or signal pile-up, 
finely segmented sensor geometries are indispensable.

For these high-rate environments, proven technologies such as the scintillating fiber (FT) detectors and Cherenkov timing detectors 
developed for the MARQ spectrometer serve as the primary baseline. 
Building upon these established techniques, 
next-generation detector technologies, developed in close synergy with major international projects such as the Electron-Ion Collider (EIC)~\cite{EIC} 
and CERN experiments (\textit{e.g.}, ALICE and CMS), are considered to further enhance performance. 
AC-coupled Low Gain Avalanche Detectors (AC-LGADs)~\cite{AC-LGAD}, 
leveraging technological advances from CMS timing upgrades (ETL) and EIC R\&D, enable true 4D tracking 
by simultaneously delivering high spatial resolution ($\lesssim 10$--$30\,\mu\text{m}$) and sub-50~ps timing precision. 
Monolithic Active Pixel Sensors (MAPS)~\cite{MAPS}, benefiting from state-of-the-art developments in the ALICE ITS upgrades, 
offer ultra-high granularity with an extremely low material budget, 
making them ideal for precise vertex determination and inner tracking near the target. 
In addition, Micro-Pattern Gaseous Detectors (MPGDs), such as Gas Electron Multipliers (GEMs) and Micromegas~\cite{Micromegas}, 
provide robust, high-rate tracking across large areas downstream of the target, ensuring stable operation under intense hadronic backgrounds.

%%%%%%%%%%%%%%%%%%%%%%%%%%%%%%%%%%%%%%%%%%%%%%%%%%%%%%%%%%%%%%%%%%%
\subsubsection{Target and Vertex Detectors} 

The target system is designed to accommodate liquid hydrogen ($\text{LH}_2$), liquid deuterium ($\text{LD}_2$), 
and solid nuclear targets, depending on the requirements of specific physics programs. 
To fully exploit these targets, high-resolution tracking detectors are configured to surround the target cell, 
establishing a wide-angular-coverage vertexing system directly inside the magnetic gap.

The high-rate advanced tracking technologies described above, including MAPS adapted from ALICE-style low-mass inner trackers, 
AC-LGADs inspired by EIC and CMS 4D-tracking developments, and fine-pitch MPGDs, are seamlessly integrated into this target-surrounding subsystem. 
Precise vertex reconstruction is of paramount importance for the spectroscopy of multi-strangeness baryons 
and investigations of baryon–baryon interactions involving weakly decaying hyperons ($\Omega^-$, $\Xi^-$, and $\Lambda$). 
In particular, studies of the $\Omega N$ system necessitate the accurate identification and reconstruction of rare, 
low-cross-section final states such as $\Xi^- \Lambda$. 
By surrounding the target with these advanced, low-material tracking layers, 
the system achieves superior vertex resolution to resolve displaced decay vertices ($\beta\gamma c\tau \sim \text{a few cm}$), 
suppressing severe combinatorial backgrounds while maximizing the geometrical acceptance 
for slow decay products emitted at backward and large side angles.

%%%%%%%%%%%%%%%%%%%%%%%%%%%%%%%%%%%%%%%%%%%%%%%%%%%%%%%%%%%%%%%%%%
\subsubsection{Large-Acceptance Downstream Detectors} 

To measure reaction products and decay daughters scattered over wide solid angles in both forward and lateral directions, 
large-acceptance downstream tracking and timing detector arrays are deployed. 
For tracking across the full acceptance, the drift chambers developed for the MARQ spectrometer serve as the primary baseline. 
In the high-flux forward region, high-rate capability is essential, requiring fine-pitch MPGDs 
such as GEMs and Micromegas (further informed by large-scale applications in ALICE and CMS), 
or fast drift chambers to prevent hit occupancy and efficiency loss. 
Conversely, at side angles where hit rates are significantly lower, the high-rate requirement is relaxed; 
instead, minimizing the material budget becomes critical to prevent energy loss 
and multiple Coulomb scattering for low-momentum recoil nucleons and decay pions ($\pi^-$ with $p < 1$~GeV/$c$).

The downstream timing system for time-of-flight (TOF) measurements and particle identification (PID) similarly builds upon the timing detector wall architecture, 
comprising Resistive Plate Chambers (RPCs) and plastic scintillators, established for MARQ. 
In the high-flux forward region, fast-response, high-rate-capable detectors, 
such as finely segmented plastic scintillator hodoscope arrays~\cite{MARQ-TOF}, are deployed to manage high event rates without pile-up. 
In the lateral region with moderate hit rates, Multi-gap Resistive Plate Chambers (MRPCs)~\cite{MRPC} from the timing wall provide cost-effective, excellent time resolution over large active surface areas to extend wide-angle coverage.

%%%%%%%%%%%%%%%%%%%%%%%%%%%%%%%%%%%%%%%%%%%%%%%%%%%%%%%%%%%%%%%%%%%%%
\subsubsection{Particle Identification Systems} 

Particle identification is achieved using a combination of complementary detector systems optimized for particle velocity, momentum, and emission angle. 
At lateral and large side angles, where reaction products and decay daughters are emitted with relatively low momenta and velocities, 
clean $\pi/K/p$ separation is effectively provided by TOF measurements using plastic scintillators and RPCs. 
Conversely, forward-emitted particles carry high momenta of up to several~GeV/$c$, exceeding the separation threshold of standard TOF techniques. 
To achieve reliable hadron identification in the high-momentum forward region, a Ring Imaging Cherenkov (RICH) detector~\cite{MARQ-RICH}, 
currently under development for the MARQ spectrometer, is employed. 
Because scattered high-momentum particles spread over a wide angular acceptance downstream of the dipole magnet, 
the RICH detector requires large physical dimensions and wide active coverage.

In addition to hadronic PID, the spectrometer integrates specialized subdetectors for lepton identification. 
For electron, positron, and $\gamma$-ray identification, 
advanced Cherenkov concepts developed for next-generation facilities such as the EIC, 
including the Barrel Imaging Calorimeter (BIC)~\cite{BIC} architecture, are adopted alongside synergies with CERN PID methodologies. 
Furthermore, a dedicated muon identification system, consisting of heavy absorber layers interleaved with tracking planes, 
is installed downstream to cleanly identify muons and isolate rare leptonic and semileptonic decay channels. 
Together, these complementary PID sub-systems ensure high separation efficiency for pions, kaons, protons, electrons, and muons 
over the entire momentum and angular phase space, 
providing the background suppression necessary for reconstructing exclusive and semi-exclusive final states in the K10 program.

%%%%%%%%%%%%%%%%%%%%%%%%%%%%%%%%%%%%%%%%%%%%%%%%%%%%%%%%%%%%%%%%%%%
\subsubsection{Beamline Spectrometer} 

The beamline spectrometer detector system measures the momentum, trajectory, 
and particle species of incoming beam particles ($K^-$ and $\bar{p}$) prior to their interaction inside the target cell. 
To determine the beam momentum with high precision under beam fluxes reaching several MHz, 
high-rate tracking detectors developed for the MARQ spectrometer, such as FT detectors, serve as the primary baseline, 
alongside options such as fine-pitch MPGDs or silicon strip detectors. 
Upstream of the target, a dedicated beam PID system identifies incident kaons and anti-protons while rejecting beam contaminants such as pions and electrons. 
This PID suite integrates threshold-type gas and silica aerogel Cherenkov counters alongside a beam Ring Imaging Cherenkov (B-RICH) detector, 
which is currently under development for MARQ. 
Downstream of the PID counters, fast beam timing detectors, such as Cherenkov timing counters or plastic scintillators, 
provide the primary time-zero ($T_0$) reference signal for TOF measurements. 
Furthermore, advanced sensor technologies driven by EIC and CERN (ALICE/CMS) R\&D, 
including AC-LGADs for ultra-precise $T_0$ timing and MAPS for high-resolution beam tracking, 
are considered to ensure precise tracking and timing measurements.

%%%%%%%%%%%%%%%%%%%%%%%%%%%%%%%%%%%%%%%%%%%%%%%%%%%%%%%%%%%%%%%%%
\subsection{DAQ Concept}\label{SRODAQ}

%\textcolor{red}{Shirotori, Honda} \\

In the K10 experiment, the hadronic reaction rate is estimated 
to reach several MHz based on the total cross section of the $K^- p$ reaction at 
5–10~GeV/$c$~\cite{ParticleDataGroup:2024cfk}. 
Simulations using the JAM hadronic reaction model~\cite{JAM} indicate an average charged-particle multiplicity of several per event.
Under these high-rate conditions, a detector system comprising over 100,000 readout channels is expected 
to generate data at throughputs reaching several tens of GB/s (several hundred Gbps). 
Beyond the challenge of a high-rate beam environment, 
hardware-trigger architectures suffer from rigidities when adapting to experimental configuration changes. 
The K10 spectrometer is designed as a versatile facility supporting diverse physics programs, 
including multi-strangeness baryon spectroscopy, exotic hadron searches, nucleon structure studies, and experiments with nuclear targets. 
Because beam momenta, target configurations, and sub-detector combinations vary substantially across these programs, 
fixed hardware-trigger systems would require extensive, time-consuming reconfigurations for each run. 
To eliminate trigger dead time, physical bottlenecks, and hardware rigidity, 
we will adopt a triggerless streaming-readout data acquisition (SRODAQ) system~\cite{T103}. 
In this architecture, data digitization is decoupled from event selection: 
front-end electronics (FEE) continuously stream digitized signals aligned to a global time frame to a computing cluster, 
where event selection is performed entirely in software.

To operate this triggerless architecture stably under a beam rate of several MHz, 
an efficient online software filtering pipeline is implemented to reduce the data rate to approximately 1~GB/s. 
In the first stage, lightweight distributed processes apply simple selection criteria using fast-response timing detectors 
to quickly reject a large fraction of obvious background events with minimal computational overhead. 
The pre-filtered data stream is then delivered to a High-Level Filter (HLF) process for advanced event reconstruction and data reduction. 
Although high beam rates cause multiple uncorrelated tracks to overlap within the same time window, 
the HLF isolates target physics events from the background by correlating multiple independent parameters. 
Specifically, the HLF cross-references sub-nanosecond global time synchronization, 
fast time-of-flight (TOF) information, and multi-dimensional spatial tracking constraints provided by the K10 spectrometer. 
This multi-parameter correlation enables unambiguous track identification, effective background suppression, 
and efficient extraction of physics events of interest. 
The full-scale SRODAQ system will integrate approximately 1,000 FEE modules and several tens of DAQ servers, 
with the computing cluster and network infrastructure optimized for the required data throughput and processing algorithms.

\clearpage
%=====================================================%
\section{Design Optimization and Development of K10}
%=====================================================%

Building on the conceptual design of the K10 beamline and the experimental systems described in the previous section, further studies have been carried out to optimize the beamline performance and to develop the detector, instrumentation, and data-acquisition systems.
This section summarizes the current status of these optimization and development activities.

Detailed beam-transport and particle-tracking simulations have been carried out to evaluate and optimize the K10 beamline, while detector and readout systems are being developed to meet the requirements of the proposed physics program.
The studies performed so far indicate that the principal beamline and experimental requirements can be addressed with realistic extensions of existing and emerging technologies.
The present results provide a solid technical basis for the K10 concept, while further optimization and engineering studies will refine the design toward implementation.

The K10 program builds on extensive experience accumulated through hadron-physics experiments at the J-PARC Hadron Experimental Facility, including beamline operation and detector development.
At the same time, advanced detector technologies are being developed for major experimental programs worldwide, including those at CERN and the Electron-Ion Collider (EIC).
The K10 detector concept is intended to benefit from these broader developments by incorporating technologies suitable for high-rate tracking and particle identification.
For data acquisition, the K10 concept builds on streaming-readout and high-rate DAQ developments being pursued within the SPADI alliance.

%%%%%%%%%%%%%%%%%%%%%%%%%%%%%%%%%%%%%%%%%%%%%%%%%%%%%%%%%%%%%%%%%
\subsection{Beamline Optimization}

%\textcolor{red}{Takahashi, Hwang} \\

% \textcolor{red}{
% The baseline beamline design and its expected performance are described in Sec.~3.1.
% Building on this reference design, further beam-optics optimization and particle-tracking studies have been carried out to explore potential improvements in beam transport, particle separation, and delivered beam intensity.
% }
% These studies indicate that high-intensity and high-purity separated kaon beams can be delivered over the momentum range required for the K10 physics program.
% \textcolor{red}{
% The optimization also explores the potential for extending K10 operation beyond the nominal 10~GeV/$c$ momentum range.
% }

% In particular, the RF-separator scheme provides an effective solution for high-momentum kaon separation above several GeV/$c$, where conventional electrostatic separation becomes increasingly difficult.
% Simulation studies demonstrate that the required beam intensity, purity, and momentum resolution can be achieved with realistic cavity parameters and beamline optics.
% The electrostatic-separator option also provides flexibility for lower-momentum operation and alternative experimental configurations, complementing the RF-separator baseline of the K10 beamline.

% The present conceptual studies demonstrate that the beamline performance required for systematic spectroscopy of multi-strangeness baryons and studies of the $\Omega N$ system is technically feasible.

As described in Sec.~3.1, the baseline design of the K10 beamline successfully establishes the fundamental framework for delivering separated high-momentum secondary beams. Building upon this reference design, recent multi-objective optimization studies have been carried out to explore potential performance improvements. By optimizing the beam optics and autonomously pruning redundant quadrupoles, the physical footprint of the beamline was compressed from 92.2~m to 78.4~m. This structural optimization significantly mitigates in-flight kaon decay and substantially expands the transverse angular acceptance, ultimately yielding a nearly five-fold enhancement in the delivered kaon intensity (up to $\sim 10^8$ particles per spill at 8~GeV/$c$) while maintaining exceptional beam purity ($K^-/\pi^- \ge 8$).

These comprehensive studies demonstrate that high-intensity and high-purity separated kaon beams can be robustly delivered over the momentum range required for the primary K10 physics program. The optimization results also clearly demarcate the physical boundary of the transverse RF-separator scheme, which is highly effective at around 8~GeV/$c$ but faces inherent limitations above 10--12~GeV/$c$. This finding provides compelling justification for integrating a complementary longitudinal Time-of-Flight (ToF) scheme to extend the K10 operation to higher momenta. Together with the electrostatic-separator option, which provides flexibility for lower-momentum operations, the present conceptual and optimization studies confirm that the beamline performance required for systematic spectroscopy of multi-strangeness baryons and $\Omega N$ systems is technically highly feasible.

%%%%%%%%%%%%%%%%%%%%%%%%%%%%%%%%%%%%%%%%%%%%%%%%%%%%%%%%%%%%%%
\subsubsection{Exploration of Beamline Configurations}

The baseline design of the K10 secondary beamline at J-PARC features a physical footprint of $92.2\text{ m}$. Because the relativistic decay length ($d = \beta \gamma c \tau$) for an $8\text{ GeV/}c$ charged kaon ($m_K = 0.4937\text{ GeV/}c^2$) is approximately $60.14\text{ m}$, the survival rate over the baseline path length is restricted to merely $21.59\%$, governed by Poissonian in-flight decay $N(L) = N_0 \exp(-L/d)$. Compressing the total beamline length directly curtails the transit time, mitigating severe decay losses and boosting delivered particle intensity.

Simultaneously, secondary beam capture requires expanding the transverse angular acceptance while strictly bounding the beam envelope within physical apertures. To overcome the conflicting trade-offs between acceptance maximization, length minimization, and final spot compression, a multi-objective evolutionary optimization strategy based on NSGA-II was implemented. The optimization enforced the following physical and technical boundaries:
\begin{enumerate}
    \item \textbf{Combined-Function Bends:} Quadrupole gradients were allocated to selected dipole magnets (D1-D3, D5, D6), restricted to $|K_1| \le 0.2\text{ m}^{-2}$ to ensure standard electromagnet manufacturability.
    \item \textbf{Hardware and Drift Margins:} Inter-magnet drift clearances were bounded by $L_{\text{drift}} \ge 0.5\text{ m}$ to accommodate vacuum pumps, beam diagnostic stations, and flanges. An uninterrupted drift space exceeding $6.0\text{ m}$ was strictly maintained for experimental branching.
    \item \textbf{Sparsity-Driven Pruning:} An $L_{1/2}$-norm regularized penalty dynamically drove the excitation of non-essential quadrupoles toward zero ($K_1 \to 0$), enabling autonomous structural pruning.
    \item \textbf{Separation Schemes:} A strict point-to-point $-I$ transfer matrix condition ($R_{12}=R_{34}=0$) was enforced across the RF separator cavities to ensure complete kick cancelation for on-momentum pions. In parallel, a longitudinal Time-of-Flight (ToF) scheme utilizing C-band RF phase slippage was integrated as a complementary separation mechanism.
\end{enumerate}

%%%%%%%%%%%%%%%%%%%%%%%%%%%%%%%%%%%%%%%%%%%%%%%%%%%%%%%%%%%%%%%%%%%%
\subsubsection{Optimized Beam Optics and Yield Enhancement}

\begin{figure}[htbp]
    \centering
    \includegraphics[width=0.92\textwidth]{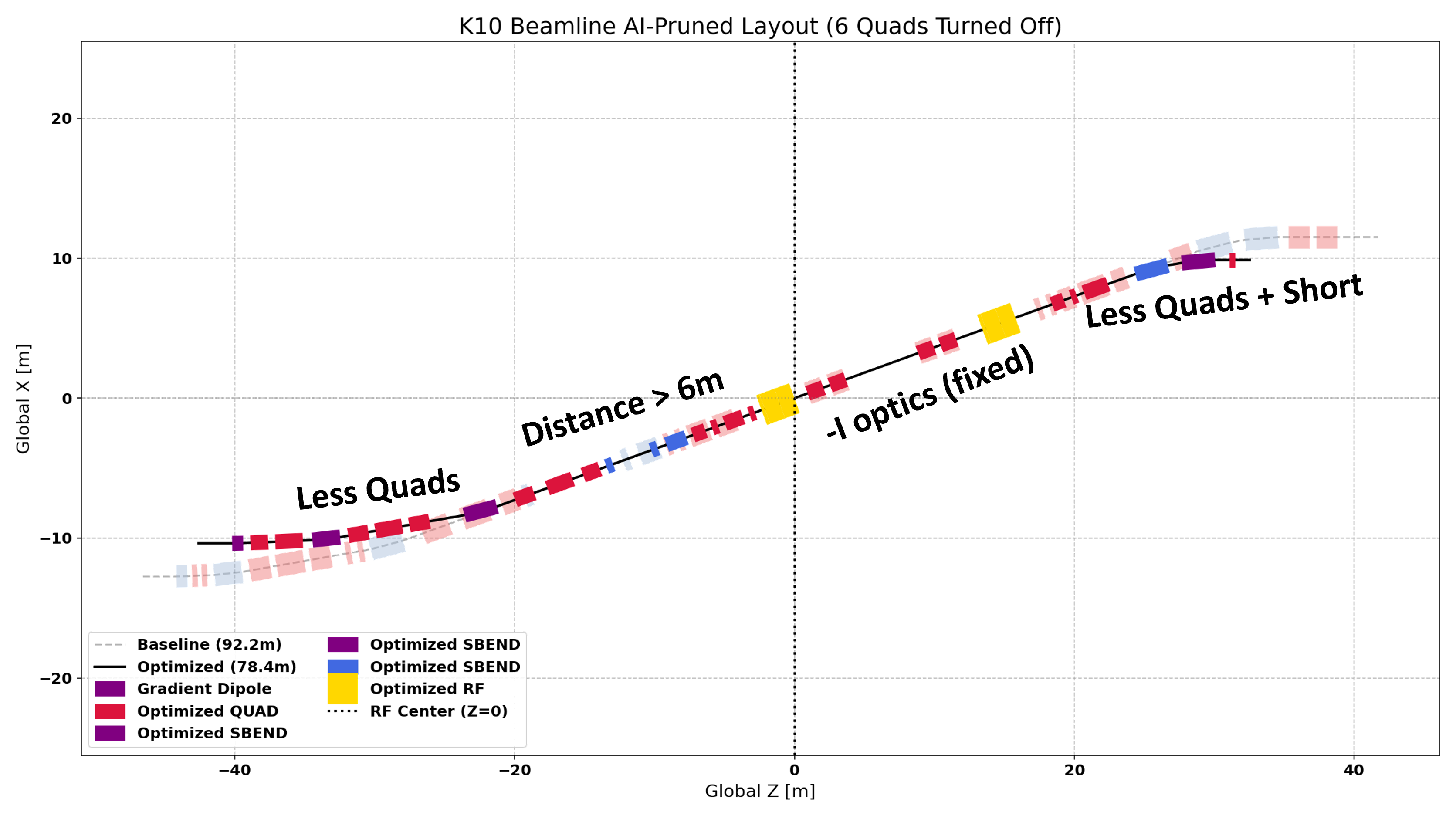}
    \caption{Floor plan comparison between the baseline design ($92.2\text{ m}$) and the optimized AI-pruned layout ($78.4\text{ m}$), illustrating the deactivation of 6 redundant quadrupoles and the symmetrical placement of the dual RF deflector cavities around $Z=0$.}
    \label{fig:layout}
\end{figure}

The optimization converged upon an extraordinarily compact lattice layout. As depicted in Figure~\ref{fig:layout}, the physical length was compressed from $92.2\text{ m}$ to $78.4\text{ m}$ (a reduction of $13.8\text{ m}$). This geometric compaction was achieved by autonomously turning off 6 redundant quadrupole magnets, significantly reducing construction costs and power consumption while eliminating nonlinear optical aberrations.

\begin{figure}[htbp]
    \centering
    \includegraphics[width=0.88\textwidth]{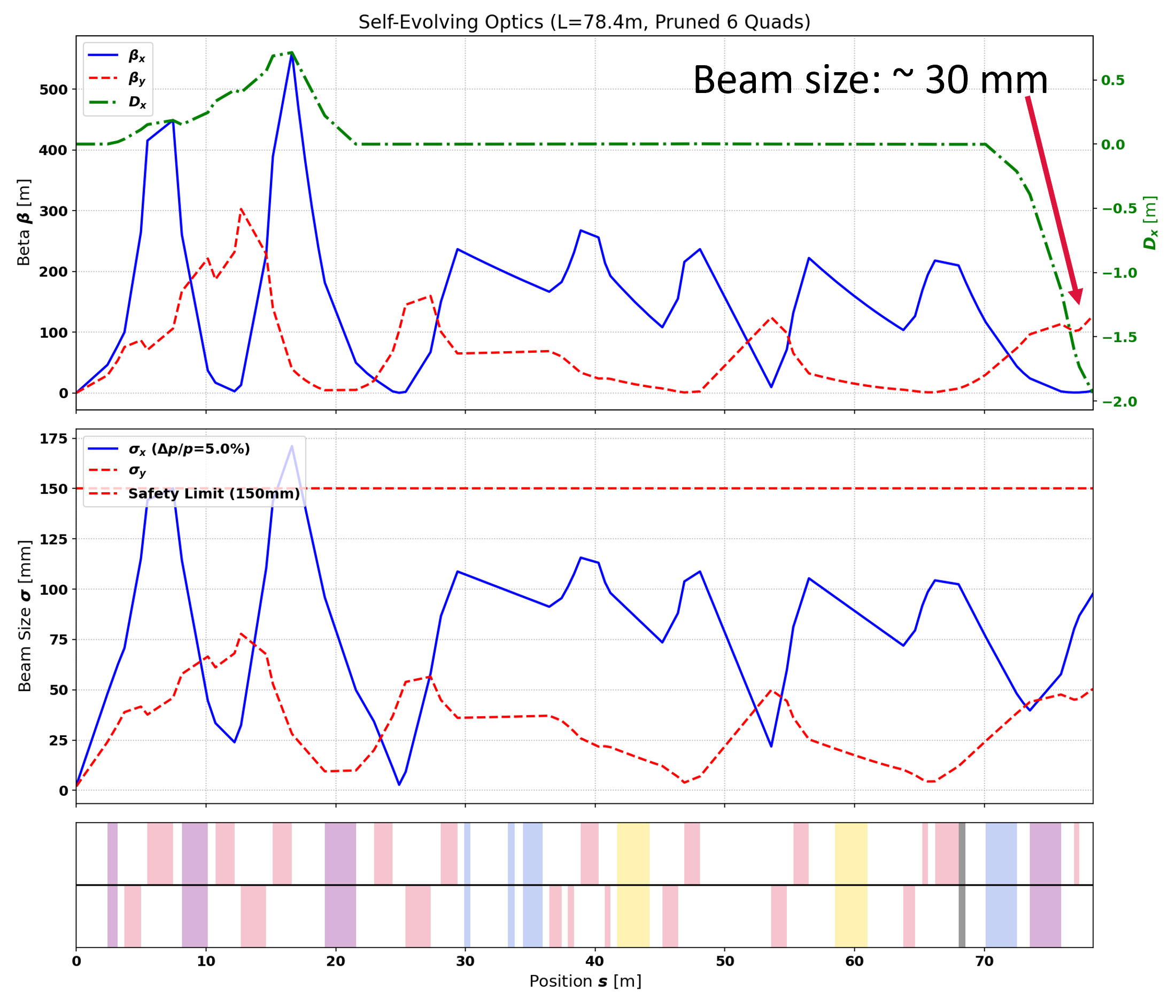}
    \caption{Self-evolving beam optics along the $78.4\text{ m}$ pruned lattice. Top: Horizontal ($\beta_x$), vertical ($\beta_y$) beta functions, and horizontal dispersion ($D_x$). Bottom: RMS beam envelopes with dispersion, remaining comfortably within the $150\text{ mm}$ safety aperture, achieving a focused spot of $\sim 30\text{ mm}$ at the final target.}
    \label{fig:optics}
\end{figure}

The optical functions ($\beta_x, \beta_y, D_x$) and beam envelope profiles along the optimized $78.4\text{ m}$ lattice are presented in Figure~\ref{fig:optics}. The transverse beam envelope (evaluated at $\Delta p/p = \pm 5.0\%$) remains safely bounded within the conservative $150\text{ mm}$ physical aperture limit throughout the entire line. The dispersion function $D_x$ is strictly suppressed to zero across the RF cavity drift space ($s \approx 30$--$55\text{ m}$) to preserve transverse separation integrity before being strategically excited in the downstream spectrometer dipole section, resulting in a final focal spot size of $\sigma \approx 30\text{ mm}$ at the experimental target.

\begin{figure}[htbp]
    \centering
    \includegraphics[width=0.92\textwidth]{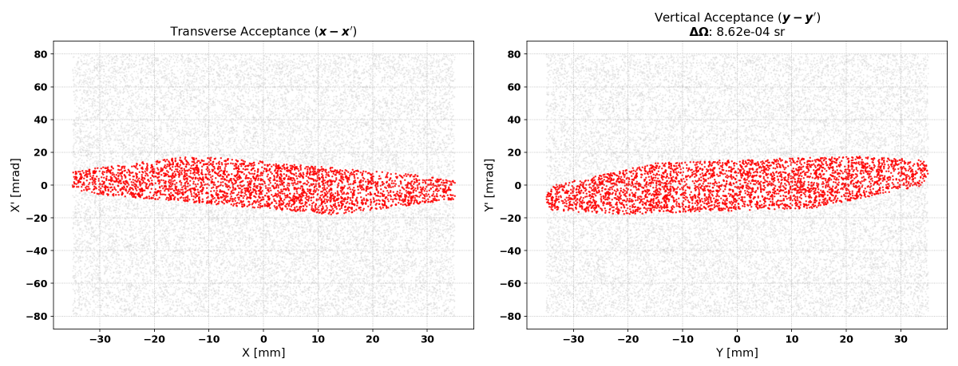}
    \caption{Decoupled transverse horizontal ($x-x'$) and vertical ($y-y'$) phase-space acceptance evaluated via multi-particle tracking, establishing a high angular acceptance of $\Delta\Omega = 8.62 \times 10^{-4}\text{ sr}$ ($0.862\text{ msr}$).}
    \label{fig:acceptance}
\end{figure}

By shortening the flight path to $78.4\text{ m}$, the kaon decay survival rate increases from $21.59\%$ to $27.17\%$, providing an immediate $1.26\times$ flux gain. Furthermore, particle tracking evaluations shown in Figure~\ref{fig:acceptance} demonstrate a well-balanced transverse acceptance of $\Delta\Omega = 8.62 \times 10^{-4}\text{ sr}$ ($0.862\text{ msr}$). Under the design-constrained momentum bandwidth of $\pm 6\%$ ($\Delta p/p \approx 6.65\%$), the total acceptance product reaches:
\begin{equation}
    \Delta\Omega \cdot \Delta p \approx 5.7\text{ msr}\cdot\%,
\end{equation}
representing a four-fold ($4.0\times$) enlargement over the baseline ($1.43\text{ msr}\cdot\%$). Combining the decay mitigation ($1.26\times$) and the geometric acceptance expansion ($4.0\times$), the net kaon intensity at the target is enhanced by approximately five-fold:
\begin{equation}
    I_K \propto \eta_{\text{sur}} \cdot \Delta\Omega \cdot \Delta p \approx 1.26 \times 4.0 \approx 5.04 \times I_{\text{baseline}} \>.
\end{equation}

%%%%%%%%%%%%%%%%%%%%%%%%%%%%%%%%%%%%%%%%%%%%%%%%%%%%%%%%%%%%
\subsubsection{Transverse Separation Purity and Spectrometer Performance}

To validate particle separation, tracking simulations were performed using $20,000$ Kaons and $400,000$ Pions, strictly reflecting the Sanford-Wang production ratio of $\pi: K = 20:1$ at $8\text{ GeV/}c$. Dual RF cavities operating at $2857\text{ MHz}$ were phased so that the net vertical deflection kick for pions cancels out via the intermediate $-I$ matrix ($\Delta y'_{\pi,\text{net}} \approx 0$), concentrating them into a sharp central core. Conversely, the velocity difference ($\Delta\beta \approx 1.71 \times 10^{-3}$) induces a relative phase slip of $\Delta\phi \approx \pi$, causing kaons to receive coherent additive kicks that scatter them into an extended U-shaped vertical profile.
\begin{figure}[htbp]
    \centering
    \includegraphics[width=0.95\textwidth]{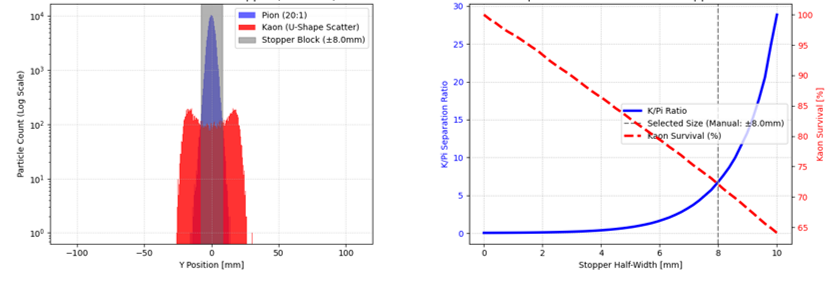}
    \caption{Particle separation characteristics at the central stopper. Left: Vertical profile showing the dense central pion peak and the wide U-shaped kaon scattering envelope shielded by the $\pm 8.0\text{ mm}$ stopper. Right: Trade-off curve between $K/\pi$ purity ratio and kaon survival efficiency as a function of stopper half-width.}
    \label{fig:separation}
\end{figure}

As shown in Figure~\ref{fig:separation} (left), introducing a central beam stopper with a half-width of $\pm 8.0\text{ mm}$ successfully intercepts the overwhelming majority of pions while transmitting the deflected kaon wings. Figure~\ref{fig:separation} (right) presents the performance trade-off: at the chosen stopper size of $\pm 8.0\text{ mm}$, approximately $73\%$ of the kaons survive, while the pion contamination is suppressed by orders of magnitude, achieving a final separation purity of:
\begin{equation}
    K/\pi \approx 7.0 \quad (\pi:K \approx 1:7) \>.
\end{equation}
This represents a monumental inversion of the initial $20:1$ pion background.

\begin{figure}[htbp]
    \centering
    \includegraphics[width=0.95\textwidth]{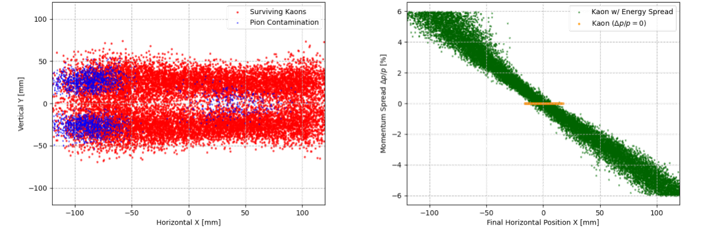}
    \caption{Particle tracking distributions at the final target plane. Left: Spatial cross-section ($X-Y$) showing purified kaons and residual pion background. Right: High-resolution momentum dispersion correlation ($X$ vs $\Delta p/p$), benchmarking the off-momentum kaon spread against a monochromatic reference ($\Delta p/p = 0$).}
    \label{fig:target_dist}
\end{figure}

Figure~\ref{fig:target_dist} (left) confirms the final beam cross-section at the target plane, showing clean kaon transmission with negligible pion overlap. Figure~\ref{fig:target_dist} (right) illustrates the horizontal position-momentum correlation ($X$ versus $\Delta p/p$). The strong linear dispersion ($D_x \approx -1.8\text{ m}$) separates the momentum spectrum across the horizontal plane. Comparing the finite-spread distribution against a monochromatic reference beam ($\Delta p/p = 0$) demonstrates that the intrinsic betatron spot size remains minimal, yielding an outstanding momentum resolution:
\begin{equation}
    \sigma_p = \frac{\sqrt{R_{11}^2 x_0^2 + R_{12}^2 {x'_0}^2}}{|R_{16}|} \approx 0.12\% \>.
\end{equation}

%%%%%%%%%%%%%%%%%%%%%%%%%%%%%%%%%%%%%%%%%%%%%%%%%%%%%%%%%%%%%%%%%%
\subsubsection{Multi-Particle Tracking and Momentum Operability Window with Fixed Stopper}

In practical secondary beamline operations, continuously adjusting the mechanical slit aperture of the heavy beam stopper across varying momenta is operationally challenging. To evaluate the robustness and operability bandwidth of the optimized lattice under realistic operational conditions, a single fixed stopper half-width was calibrated at the design momentum of $8.0\text{ GeV/}c$ to guarantee $K^-/\pi^- \ge 8.0$ ($8:1$). Multi-particle tracking simulations determined this calibrated half-width to be $w_{\text{fixed}} = \pm 8.99\text{ mm}$, yielding a single-stage kaon transmission of $68.0\%$ at $8.0\text{ GeV/}c$. 

\begin{figure}[htbp]
    \centering
    \includegraphics[width=0.95\textwidth]{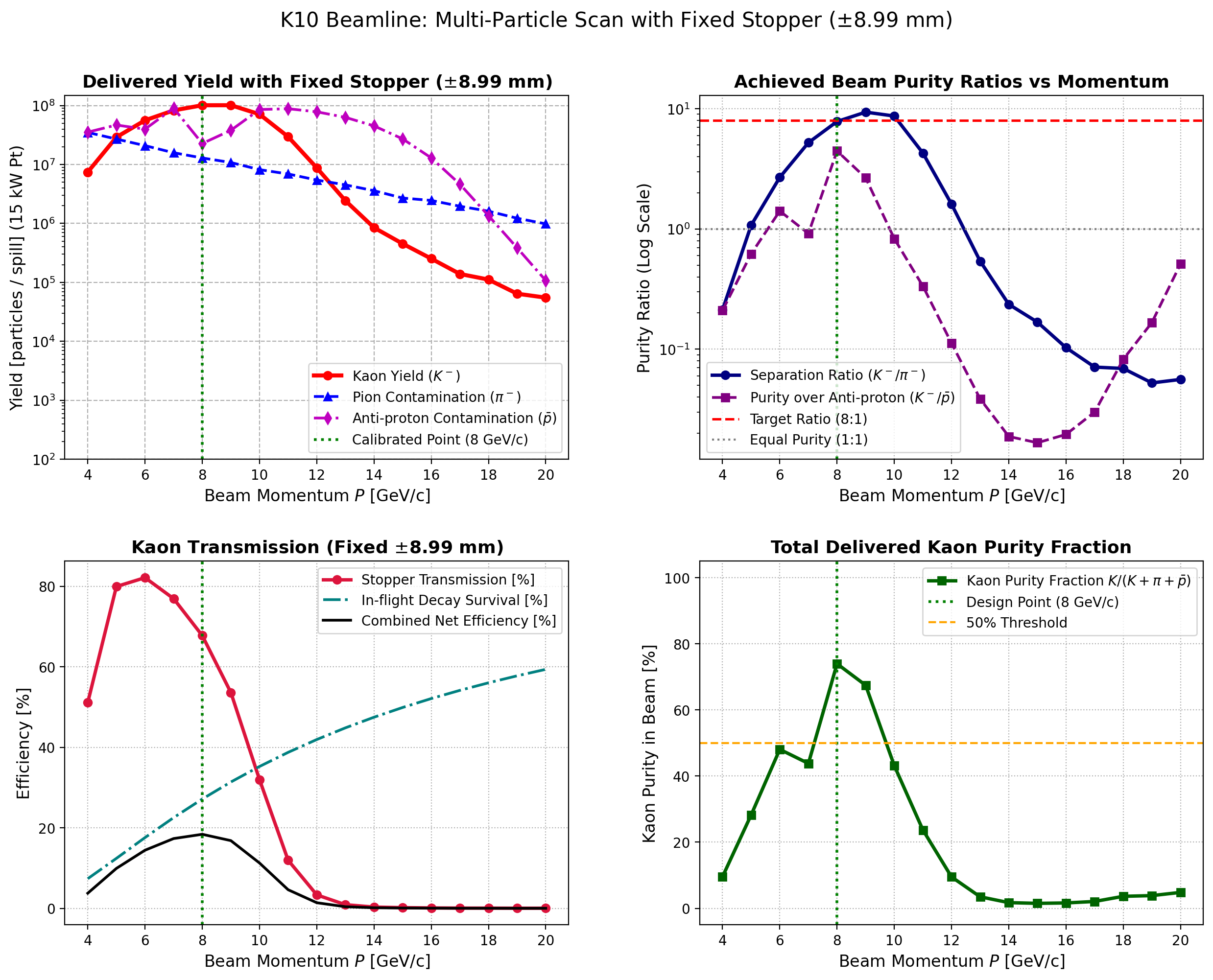}
    \caption{Multi-particle scan and yield performance across $4.0$--$20.0\text{ GeV/}c$ using a fixed central stopper ($\pm 8.99\text{ mm}$ calibrated for $K/\pi \ge 8.0$ at $8.0\text{ GeV/}c$). Top-left: Absolute delivered yield per spill for $K^-$, $\pi^-$, and $\bar{p}$ assuming $15\text{ kW}$ loss on a Pt target. Top-right: Achieved separation ratios ($K^-/\pi^-$ and $K^-/\bar{p}$) versus momentum. Bottom-left: Stopper transmission, in-flight decay survival, and combined net efficiency for kaons. Bottom-right: Total delivered kaon purity fraction, demonstrating that kaons constitute the majority species ($>50\%$) exclusively in the $7.5$--$9.5\text{ GeV/}c$ window, peaking at $74.0\%$ at $8.0\text{ GeV/}c$.}
    \label{fig:fixed_stopper_scan}
\end{figure}

Applying this fixed $\pm 8.99\text{ mm}$ absorber across the entire momentum range of $4.0$ to $20.0\text{ GeV/}c$, multi-particle tracking was performed for negative pions ($\pi^-$), negative kaons ($K^-$), and anti-protons ($\bar{p}$). The absolute particle yields delivered to the experimental target were evaluated using the empirical Sanford-Wang production cross-sections on a platinum (Pt) target under a nominal primary beam loss of $15\text{ kW}$ ($30\text{ GeV}$ primary protons, J-PARC $5.2\text{ s}$ spill cycle). The comprehensive results are summarized in Figure~\ref{fig:fixed_stopper_scan}.

%%%%%%%%%%%%%%%%%%%%%%%%%%%%%%%%%%%%%%%%%%%%%%%%%%%%%%%%%%%%%%%%%%%%
\subsubsection{Delivered Yield and Harmonic Antiproton Suppression at 8~GeV/\texorpdfstring{$c$}{c}}

As illustrated in Figure~\ref{fig:fixed_stopper_scan} (top-left), the delivered $K^-$ intensity reaches a clear plateau around the design momentum, providing approximately $1.0 \times 10^8\text{ kaons/spill}$ (corresponding to $\approx 1.9 \times 10^7\text{ }K^-/\text{s}$). At this point, the leaked pion contamination is suppressed to $1.2 \times 10^7\text{ particles/spill}$, successfully sustaining the design separation ratio of:
\begin{equation}
    K^- / \pi^- \approx 8.0 \quad (\pi^- : K^- \approx 1 : 8) \>,
\end{equation}
which further peaks at $9.5:1$ near $9.0\text{ GeV/}c$ (Figure~\ref{fig:fixed_stopper_scan}, top-right).

Remarkably, tracking reveals an intrinsic harmonic suppression of the heavy anti-proton ($\bar{p}$) background at $8.0\text{ GeV/}c$. The relative RF phase slippage of anti-protons with respect to pions scales with the mass-squared difference:
\begin{equation}
    \frac{\Delta\phi_{\bar{p}\pi}}{\Delta\phi_{K\pi}} \approx \frac{m_{\bar{p}}^2 - m_\pi^2}{m_K^2 - m_\pi^2} \approx \frac{(0.938)^2 - (0.140)^2}{(0.494)^2 - (0.140)^2} \approx 3.84 \>.
\end{equation}
At $8.0\text{ GeV/}c$, where $\Delta\phi_{K\pi} \approx 100.9^\circ$, the anti-proton phase slip advances to:
\begin{equation}
    \Delta\phi_{\bar{p}\pi} \approx 3.84 \times 100.9^\circ = 387.5^\circ \equiv 27.5^\circ \pmod{360^\circ} \>.
\end{equation}
Because this phase advance completes an entire $360^\circ$ RF cycle with a residual phase of only $27.5^\circ$, the net vertical deflection kick imparted to anti-protons remains minimal ($\Delta\theta_{\bar{p}} \approx 1.15\text{ mrad}$). Consequently, the majority of the anti-proton flux remains trapped within the central core and is absorbed by the $\pm 8.99\text{ mm}$ stopper. This serendipitous harmonic cancelation yields an anti-proton suppression ratio of $K^-/\bar{p} \approx 4.5:1$ at $8.0\text{ GeV/}c$.

Taking into account the simultaneous contamination from both pions and anti-protons, the total delivered kaon beam purity fraction is:
\begin{equation}
    f_K = \frac{N(K^-)}{N(K^-) + N(\pi^-) + N(\bar{p})}
\end{equation}
is evaluated in Figure~\ref{fig:fixed_stopper_scan} (bottom-right). The beamline achieves a clear peak purity of $f_K = 74.0\%$ at the $8.0\text{ GeV/}c$ design point, safely exceeding the $50\%$ majority threshold within a well-defined momentum band of $7.5$ to $9.5\text{ GeV/}c$. Furthermore, the combined net efficiency (the product of stopper transmission and in-flight decay survival, Figure~\ref{fig:fixed_stopper_scan}, bottom-left) attains its global maximum of $18.5\%$ precisely at $8.0\text{ GeV/}c$.

%%%%%%%%%%%%%%%%%%%%%%%%%%%%%%%%%%%%%%%%%%%%%%%%%%%%%%%%%%%%%%%%%
\subsubsection{Physical Breakdown above \texorpdfstring{12~GeV/$c$}{12~GeV/c} and Justification for Longitudinal Separation}

Figure~\ref{fig:fixed_stopper_scan} also clearly delineates the physical boundary of conventional transverse RF separation. As the momentum increases beyond $10\text{ GeV/}c$, two compounding degradation mechanisms emerge:
\begin{enumerate}
    \item \textbf{Decay of Transverse Deflection Kick ($1/P^3$):} Because the single-cavity kick diminishes as $\theta_0 \propto 1/P$ and the phase slip scales as $\Delta\phi \propto 1/P^2$, the net kaon deflection kick plummets rapidly ($\Delta\theta_K \propto 1/P^3$). At $12.0\text{ GeV/}c$, the kaon deflection angle decreases to merely $1.29\text{ mrad}$, causing the deflected spatial envelope to fall entirely inside the $\pm 8.99\text{ mm}$ stopper boundaries. As a consequence, kaon stopper transmission collapses from $68.0\%$ at $8.0\text{ GeV/}c$ to $3.1\%$ at $12.0\text{ GeV/}c$, and drops below $0.1\%$ beyond $14.0\text{ GeV/}c$.
    \item \textbf{Anti-proton Resonance Overspill:} Around $11$--$13\text{ GeV/}c$, the anti-proton phase slip approaches the anti-resonance condition ($\Delta\phi_{\bar{p}\pi} \approx 180^\circ$). In this regime, anti-protons receive the maximum constructive vertical kick and bypass the stopper, while kaons are completely blocked. As shown in Figure~\ref{fig:fixed_stopper_scan} (top-right), the $K^-/\bar{p}$ ratio deteriorates to a severe minimum of $0.02:1$ (a $50$-fold anti-proton excess).
\end{enumerate}

These empirical tracking results demonstrate that while the optimized K10 transverse lattice operates at exceptional purity ($74\%$) and yield ($10^8\text{ /spill}$) at $8.0\text{ GeV/}c$, transverse separation is fundamentally incapable of delivering purified beams at $P \ge 12.0\text{ GeV/}c$. This finding provides compelling, rigorous physical justification for the longitudinal Time-of-Flight (ToF) separation scheme (Option-2) as an indispensable prerequisite for future beamline operations exceeding $10\text{ GeV/}c$.

%%%%%%%%%%%%%%%%%%%%%%%%%%%%%%%%%%%%%%%%%%%%%%%%%%%%%%%%%%%%%%%
\subsection{Detector and Instrumentation Developments}

%\textcolor{red}{Shirotori, Ahn} \\

The detector and instrumentation R\&D for the K10 program achieves high technical feasibility 
by directly leveraging the extensive development for the multi-purpose MARQ spectrometer designed for the $\pi20$ beamline, 
alongside collaborative frameworks with the EIC project and CERN experiments (such as ALICE and CMS). 
Because the K10 spectrometer shares core requirements with MARQ, 
such as multi-MHz high-rate operation, wide-acceptance tracking, and high-purity PID, 
the baseline detector concepts are solidly supported by ongoing prototype construction and evaluation. 
Furthermore, dedicated joint R\&D plans with international working groups from the EIC and CERN communities provide a clear path toward incorporating next-generation silicon, gaseous, and optical PID technologies.

%%%%%%%%%%%%%%%%%%%%%%%%%%%%%%%%%%%%%%%%%%%%%%%%%%%%%%%%%%%%%%%%
\subsubsection{Tracking and Vertexing Detectors} 

High technical feasibility for the tracking system is guaranteed by adopting the mature detector designs established for the MARQ spectrometer as the primary baseline. 
For tracking across full acceptances, drift chambers and FT detectors developed for MARQ provide robust and proven performance. 
For high-rate forward tracking, MPGDs, including fine-pitch GEMs and Micromegas, 
are being developed in synergy with ongoing MPGD R\&D for EIC, ALICE, CMS, and future hadron facilities. 
To achieve ultimate primary and displaced vertex resolution around the target, MAPS and AC-LGADs serve as primary technological upgrades. 
The feasibility of these advanced silicon devices is secured through close collaboration with both the EIC community (such as the ePIC SVT group) and CERN developments, 
benefiting from ALICE's pioneering work on ultra-lightweight MAPS integration and CMS's expertise in AC-LGAD 4D-timing sensors (ETL), 
including sensor characterization, ASIC design, and low-mass support structures.

%%%%%%%%%%%%%%%%%%%%%%%%%%%%%%%%%%%%%%%%%%%%%%%%%%%%%%%%%%%%%%%%%%
\subsubsection{Particle Identification Systems} 

The PID suite similarly builds upon established MARQ detector technologies to ensure immediate experimental readiness. 
Beam particle identification upstream of the target combines threshold gas and silica aerogel Cherenkov counters with a dedicated B-RICH counter. 
The technical feasibility of the B-RICH detector has been directly demonstrated through the T106 test-beam experiment at J-PARC~\cite{T106}, 
which successfully verified its Cherenkov angle resolution and single-photon detection efficiency under realistic beam conditions. 
For downstream forward hadronic PID, a wide-area RICH detector currently under development for MARQ serves as the baseline. 
Large-area timing arrays utilizing MRPCs and plastic scintillator hodoscopes 
from the MARQ timing-wall architecture provide reliable TOF measurements with sub-100~ps time resolution over lateral acceptances. 
In addition, for specialized lepton identification, joint R\&D with EIC and CERN PID consortia is pursued 
to optimize the BIC architecture, focusing on radiator selection and high-density photosensors (\textit{e.g.}, SiPMs and MCP-PMTs).

%%%%%%%%%%%%%%%%%%%%%%%%%%%%%%%%%%%%%%%%%%%%%%%%%%%%%%%%%%%%%%%%%%%%
\subsubsection{Streaming DAQ and Readout Instrumentation} 

To realize the triggerless streaming-readout architecture (SRODAQ) described in Sec.~3.3, front-end electronics (FEE) 
and computing infrastructure are being developed within the SPADI (Streaming-readout Processing and Acquisition Development Infrastructure) alliance framework. 
The SRODAQ system continuously digitizes and timestamps detector signals from over 100,000 channels without hardware trigger dead time. 
Proof-of-concept demonstration and full system-level integration were established during the T103 test-beam experiment at the J-PARC K1.8BR beamline in 2024. 
In T103, which was specifically dedicated to evaluating the streaming DAQ architecture, 
a multi-thousand-channel streaming readout system successfully recorded continuous data streams under 1~MHz particle fluxes. 
Development of High-Level Filter (HLF) software algorithms, incorporating sub-nanosecond global time alignment, fast spatial tracking, and TOF correlations, 
is actively progressing to validate online data reduction from several tens of GB/s down to the $\sim 1$~GB/s storage limit. 
These successful DAQ beam tests and collaborative detector R\&D plans confirm that the core technologies for K10 are on a solid trajectory toward technical feasibility.

%%%%%%%%%%%%%%%%%%%%%%%%%%%%%%%%%%%%%%%%%%%%%%%%%%%%%%%%%%%%%%%%%%%%%%%
\subsection{Synergy with Existing J-PARC Programs}

%\textcolor{red}{Shirotori} \\

The K10 program possesses strong scientific and technological synergies with ongoing 
and planned experimental programs at the J-PARC Hadron Experimental Facility (HEF), most notably with the $\pi20$ beamline project. 
Both programs form the core pillars of hadron physics in the extended HEF, 
sharing the overarching goal of establishing a comprehensive understanding of non-perturbative QCD across different flavor sectors. 
While the $\pi20$ program focuses on charmed baryon spectroscopy, 
K10 addresses multi-strangeness hadron spectroscopy ($\Xi^\ast$ and $\Omega^\ast$) and hadron–hadron interactions ($\Omega N$). 
The two programs utilize complementary production mechanisms: pion-induced reactions for charm and separated kaon-induced reactions for strangeness, 
and directly share the underlying design concept of the multipurpose MARQ spectrometer. 
Sub-detector technologies, including widely accepted tracking systems, high-rate detectors, high-performance PID devices, 
and the streaming-readout data acquisition architecture (SRODAQ) 
developed for MARQ, can be naturally adapted to the K10 spectrometer, drastically reducing technical risk and engineering overhead.

This synergy is further reinforced by the extensive operational experience and experimental milestones achieved 
through recent beam tests and existing hadron experiments at J-PARC. 
Key technological components of the K10 instrumentation have already undergone critical validation under realistic beam conditions. 
The streaming DAQ architecture was successfully demonstrated in the T103 test-beam experiment at the K1.8BR beamline in 2024, 
where a multi-thousand-channel readout system based on the SPADI framework operated stably under multi-MHz particle fluxes. 
Similarly, the beam particle-identification counter (B-RICH) was successfully tested in the T106 experiment, 
verifying its optical performance and single-photon detection capabilities. 
Furthermore, expertise accumulated over a decade of high-intensity secondary beam operations, liquid target management, 
and advanced missing-mass spectroscopy in hypernuclear and strangeness physics experiments provides a robust technical baseline for the execution of the K10 program.

Finally, the realization of the K10 program builds on the international user community and collaborative experience developed through the high-$p$ collaboration, which was originally formed to pursue the $\pi20$ physics program.
Bringing together researchers from Japan, Korea, Taiwan, Europe, and the United States, these activities have established a broad international network spanning detector R\&D, beamline optics design, software development, and computing infrastructure, providing an important foundation for the newly established K10 Collaboration.
By closely coordinating activities and sharing common technological platforms, such as High-Level Filter (HLF) online filtering algorithms, 
GEANT4 simulation frameworks, and streaming data management tools, between the $\pi20$ and K10 programs, 
the collaboration effectively optimizes human and financial resources. 
This strong international partnership ensures efficient commissioning and immediate scientific output 
for both programs upon the completion of the J-PARC Hadron Experimental Facility extension.

\clearpage
%=====================================================%
\section{Outlook}
%=====================================================%

The formal establishment of the K10 Collaboration marks an important transition from the formulation of the scientific case toward the full development of the K10 experimental program.
This Yellow Report provides a common scientific vision for the collaboration, with multi-strangeness hadron physics as its central scientific driver while establishing K10 as a broader platform for future hadron physics at J-PARC.

The next phase of the K10 program will focus on translating this scientific vision into concrete experimental programs and technical requirements.
The core multi-strangeness program, including spectroscopy of excited $\Xi$ and $\Omega$ baryons and studies of the $\Omega N$ interaction, will continue to be developed as a primary physics objective.
An experimental proposal for the $\Omega$ program has already been submitted, providing a concrete starting point for the realization of the K10 physics program.
At the same time, the broader physics opportunities discussed in this Yellow Report will provide a basis for developing new experimental ideas and future proposals.
Continued workshops and community discussions will play an important role in refining these physics cases and identifying further opportunities enabled by high-intensity, high-momentum-separated secondary hadron beams.

In parallel, the beamline, spectrometer, detector, and data-acquisition systems will be further developed in close connection with the evolving physics requirements.
The K10 Collaboration will provide a framework for coordinating these activities and for bringing together the physics, accelerator, detector, and instrumentation communities required to advance the project toward realization.
International participation will also contribute to the development of K10 as a long-term experimental program at the extended J-PARC Hadron Experimental Facility.

The K10 beamline is envisioned not as a facility dedicated to a single experiment, but as an evolving experimental platform capable of supporting a broad hadron-physics program over the long term.
Its initial focus on multi-strangeness hadrons provides a well-defined starting point, while its beam capabilities leave room for the program to expand as new experimental and theoretical ideas emerge.
Together with complementary programs such as $\pi20$, K10 is expected to provide a new experimental framework for exploring hadron structure and strong-interaction dynamics across different flavor sectors.

\clearpage
%=====================================================%
\section{Summary}
%=====================================================%

The K10 beamline at the extended J-PARC Hadron Experimental Facility is designed to establish a new experimental capability for hadron physics using high-intensity, high-momentum-separated secondary hadron beams.
Its central scientific driver is the systematic study of multi-strangeness hadrons, while its beam capabilities provide a broader platform for spectroscopy, hadron interactions, hadron structure, and related studies.

A core objective of the K10 program is the systematic spectroscopy of excited $\Xi$ and $\Omega$ baryons and the study of baryon--baryon interactions in the multi-strangeness sector.
These measurements address key questions in non-perturbative QCD, including the flavor dependence of baryon excitations, spin-dependent interactions, internal quark correlations, and the emergence of effective degrees of freedom governing hadron structure.
Studies of the $\Omega N$ interaction will further extend experimental knowledge of hadronic forces into a sector that remains largely unexplored and provide new information relevant to dense hadronic matter.

Beyond this core program, K10 will enable a broad range of complementary studies in exotic hadrons, hadron structure, antiproton- and antideuteron-induced reactions, and hadron production and reaction dynamics.
These measurements will probe hadronic systems from complementary perspectives, ranging from excitation spectra and hadron--hadron interactions to partonic structure and multi-parton dynamics.

A distinctive feature of K10 is the combination of direct hadron production with missing-mass and exclusive measurements in a fixed-target environment.
This approach provides information on both the production and decay properties of hadronic states and enables absolute production cross-section measurements without requiring the reconstruction of a specific decay channel.
Such capabilities are complementary to collider and electromagnetic experiments and will provide experimental information that is difficult to obtain with other approaches.

The K10 program also strongly complements the $\pi20$ beamline at J-PARC.
While K10 focuses primarily on the strange and multi-strange sectors, $\pi20$ focuses on charmed baryons.
Together, the two programs will enable systematic comparisons of hadron structure across different flavor sectors and provide new constraints on how effective degrees of freedom and interaction mechanisms evolve with quark flavor.

Through these studies, K10 is expected to provide an important experimental link between the fundamental quark and gluon degrees of freedom of QCD and the observed structure and interactions of hadronic matter.
The program will contribute not only to the discovery and characterization of hadronic states but also to a more unified experimental understanding of how strongly interacting matter is organized and emerges from QCD.

\clearpage
%==================================================================%
\appendix
\section{Workshop Contributions and Additional Physics Opportunities}

The Workshop on New Frontiers in Hadron Physics at J-PARC $\pi20$ and K10, held at RCNP on August 5--6, 2026, provided an opportunity to discuss a broad range of physics ideas relevant to the future K10 and $\pi20$ programs~\cite{K10Workshop2026}.
The following short contributions summarize the physics topics and perspectives presented at or developed through discussions associated with the workshop.

These contributions are included to document the broader scientific ideas considered during the development of this Yellow Report.
They complement the core physics program described in the main text and illustrate the wider scientific scope associated with K10 and $\pi20$.

% ======================================================================
% Workshop abstracts for Appendix A
% Paste this block after the introductory text in
% \section{Workshop Contributions and Additional Physics Opportunities}
% =====================================================================

%%%%%%%%%%%%%%%%%%%%%%%%%%%%%%%%%%%%%%%%%%%%%%%%%%%%%%%%%
\subsection[High-Purity 8~GeV/c Kaon Beamline Design: Optimizing Acceptance and Longitudinal--Transverse Separation Schemes --- J.-G. Hwang and E.-S. Kim]{High-Purity $8\,\mathrm{GeV}/c$ Kaon Beamline Design: Optimizing Acceptance and Longitudinal--Transverse Separation Schemes}
\begin{center}
\textbf{J.-G. Hwang$^{1}$ and E.-S. Kim$^{2}$}\\
\textit{$^{1}$Kangwon National University}\\
\textit{$^{2}$Korea University}
\end{center}

The efficient extraction of secondary kaon beams is fundamentally constrained by their short decay-in-flight length and overwhelming pion contamination. This study presents a comprehensive geometric and optical optimization of the $8\,\mathrm{GeV}/c$ K10 kaon beamline utilizing a Non-dominated Sorting Genetic Algorithm II (NSGA-II) integrated with a precise particle-tracking framework. To ensure uncompromised transverse separation, a strictly synchronized $-I$ transfer matrix was pre-allocated between the dual RF deflecting cavities, complemented by a dynamic stopper scaled to the pion $2\sigma_y$ spatial envelope. The optimization successfully compressed the total beamline length from $92.2\,\mathrm{m}$ to $78.4\,\mathrm{m}$ by pruning redundant quadrupole magnets while simultaneously expanding the beam acceptance to $5.7\,\mathrm{msr}\cdot\%$. This coupled reduction in decay losses ($1.26\times$) and enhancement in geometric acceptance ($4\times$) yields an approximate five-fold net increase in kaon intensity at the target. Furthermore, the optimized spectrometer lattice maintains a highly precise momentum resolution of $\Delta p/p = 0.12\%$. Particle tracking evaluations, assuming a heavily pion-dominated initial Sanford-Wang production ratio of $\pi: K = 20:1$, demonstrated that the exact phase-matching and U-shaped scattering of kaons through the deflection scheme effectively reversed the beam composition, reaching a final purity of $\pi: K = 1:7$. Alongside this transverse filtering, a longitudinal separation scheme utilizing time-of-flight phase slippage is briefly outlined as a synergistic mechanism to further isolate kaon bunches, providing a cost-effective and high-yield framework for next-generation secondary beamlines.

%%%%%%%%%%%%%%%%%%%%%%%%%%%%%%%%%%%%%%%%%%%%%%%%%%%%%%%%%%%%%%%%%
\subsection[The \texorpdfstring{$\Omega(2012)$}{Omega(2012)} and Line Shapes in Its Production --- Natsumi Ikeno]{The $\Omega(2012)$ and Line Shapes in Its Production}
\begin{center}
\textbf{Natsumi Ikeno}\\
\textit{Kobe University, Kobe, Hyogo 658-0022, Japan}
\end{center}
% Affiliation was not provided in the source file.

The nature of the $\Omega(2012)$, a hadronic molecule or a three-quark state, is still under debate, and its clarification is important for understanding the structure of excited $\Omega$ baryons. Belle measurements have provided crucial experimental information on this issue. In particular, the ratio $R_{\Xi\bar{K}}^{\Xi\pi\bar{K}}$ of the three-body to two-body decay widths has been used to test the molecular picture~[1]. However, two Belle analyzes of the same data reported substantially different values of $R_{\Xi\bar{K}}^{\Xi\pi\bar{K}}$, and theoretical and experimental studies have used different criteria for extracting it.

We therefore calculate the line shape of the experiment for $\Omega(2012)$ production in the $\Xi^- \pi^+ K^-$ and $\Xi^0 K^-$ decay modes, reflecting the $\Xi^*(1530) \bar K$ and $\Xi \bar K$ components~[2]. We adopt a coupled-channel approach in which the $\Omega(2012)$ is dynamically generated from the interaction of the $\Xi^{*}\bar{K}$ and $\Omega\eta$ channels, with $\Xi\bar{K}$ included as a decay channel. Our results reproduce the measured invariant-mass distributions for the $\Xi^{-}\pi^{+}K^{-}$ and $\Xi^{0}K^{-}$ decay modes fairly well in both shape and strength, supporting the molecular picture of the $\Omega(2012)$. We also find that the three-body line shape is sensitive to the cut on the $\pi^{+}\Xi^{-}$ invariant mass.

These results show that a direct comparison of the measured and calculated line shapes provides a more stringent test of the molecular picture than the ratio $R_{\Xi\bar{K}}^{\Xi\pi\bar{K}}$ alone. Further experimental input, including more precise measurements of the $\Omega(2012)$ mass and width, as well as high-statistics invariant-mass distributions, would be valuable. The proposed $\Omega$-baryon spectroscopy program at the J-PARC K10 beam line could provide complementary information on the $\Omega(2012)$.

\medskip
\noindent [1] S.~Jia \textit{et al.} [Belle], Phys.\ Lett.\ B\ \textbf{860}, 139224 (2025).\\
\noindent [2] N.~Ikeno and E.~Oset, arXiv:2609.20654 [hep-ph].

% NOTE: The source file did not provide a title. The title below is provisional.

%%%%%%%%%%%%%%%%%%%%%%%%%%%%%%%%%%%%%%%%%%%%%%%%%%%%%%%%%%%%%%%%
\subsection[Vector-Meson Production Induced by Meson Beams --- Sang-Ho Kim]
{Vector-Meson Production Induced by Meson Beams}
\begin{center}
\textbf{Sang-Ho Kim}\\
\textit{Department of Physics and Origin of Matter and Evolution of Galaxies (OMEG)
Institute, Soongsil University, Seoul 06978, South Korea}
\end{center}
% Affiliation was not provided in the source file; the author name is taken from the uploaded filename.

Pion- and kaon-induced strangeness-production reactions provide valuable insights into hadronic
reaction dynamics and offer access to excited nonstrange baryons and hyperons, respectively.
In vector-meson production, spin-density matrix elements (SDMEs) complement total and
differential cross sections by probing the helicity structure of reaction amplitudes and
helping to identify the underlying production mechanisms.
We analyze SDMEs in both the helicity and Gottfried–Jackson (GJ) frames to examine $s$-channel
helicity conservation and $t$-channel exchange dynamics, respectively.

Our analysis of the $\pi^- p \to K^{*0} \Sigma^0$ and $\pi^- p \to K^{*+} \Sigma^-$ reactions
shows that the $s$-channel $\Delta(2150)1/2^-$ resonance plays a dominant role near the threshold.
For the $K^- p \to \phi \Lambda$ and $K^- p \to \phi \Sigma^0$ reactions, we find that
contributions from $s$-channel $\Lambda^*$ resonances are relatively small in the former,
whereas the $\Sigma(3000)$ resonance plays a significant role in the latter.
In particular, our analysis of the differential cross sections and SDMEs at large $-t$ favors
a spin-parity assignment of $J^P = 5/2^-$ for the $\Sigma(3000)$ resonance.

These findings highlight the importance of combining cross-section and SDME analyzes to
constrain resonance couplings and disentangle competing reaction mechanisms.
Further measurements with pion and kaon beams, particularly at J-PARC, could provide deeper
insights into the spectrum and structure of higher-mass baryon resonances.

% NOTE: The source file did not provide a title or full author information.
% The title below is provisional, and the author is retained as given by the filename.

%%%%%%%%%%%%%%%%%%%%%%%%%%%%%%%%%%%%%%%%%%%%%%%%%%%%%%%%%%%%%%%%%%%
\subsection[Measurement of Proton Structure with K10 --- Yongsun Kim]{Measurement of Proton Structure with K10}
\begin{center}
\textbf{Yongsun Kim}\\
\textit{Department of Physics, Sejong University}
\end{center}

Generalized Parton Distributions (GPDs) provide essential insight into the three-dimensional tomographic structure of quarks and gluons inside nucleons, serving as a primary physics driver for the upcoming Electron-Ion Collider (EIC). In this presentation, we introduce an experimental program at the J-PARC K10 beamline to extract nucleon GPDs utilizing exclusive Drell-Yan reactions, such as $\pi + p \to \mu^+ + \mu^- + n$. These measurements access timelike GPDs that directly complement the spacelike regimes explored at the EIC, offering a rigorous test of structure function universality. Significantly, utilizing an unpolarized/free proton target at J-PARC circumvents systematic uncertainties associated with Fermi motion in nuclear targets, while the kinematics covered in the large-$x$ domain allow direct synergy with \textit{ab initio} lattice QCD calculations via Large Momentum Effective Theory (LaMET). Operating well ahead of the EIC schedule, J-PARC provides linearly independent constraints that are indispensable for flavor separation of GPDs. In addition, secondary kaon beams at K10 enable unique access to strange-quark transition GPDs through the exclusive channel, establishing a competitive and timely hadron physics program.

%%%%%%%%%%%%%%%%%%%%%%%%%%%%%%%%%%%%%%%%%%%%%%%%%%%%%%%%%%%%%%
\subsection[Possible Studies of Generalized Parton Distributions at J-PARC --- S. Kumano]{Possible Studies of Generalized Parton Distributions at J-PARC}
\begin{center}
\textbf{S. Kumano}\\
\textit{Institute of Modern Physics, Chinese Academy of Sciences}\\
\textit{Institute of Particle and Nuclear Studies, KEK}
\end{center}

Masses and spins of hadrons are fundamental quantities in physics; however, their origins are not understood, and their investigation is one of the major purposes of building electron-ion colliders (EICs) in the 2030's. Both quantities can be investigated by generalized parton distributions (GPDs). So far, the GPDs have been investigated mainly through deeply virtual Compton scattering and deeply virtual meson production processes at charged-lepton accelerator facilities. However, they can be investigated at other accelerator facilities, including J-PARC.

At KEK, it is possible to investigate the GPDs by using the $e^+ e^-$ collider KEKB and the hadron-accelerator facility J-PARC. In fact, the first determination of gravitational form factors from actual experimental data was done for the pion by using the two-photon process $\gamma^* + \gamma \to h + \bar h$ in 2018 [1]. At J-PARC, the GPDs can be investigated by the exclusive Drell-Yan process $\pi^- p \to \mu^+ \mu^- B$ [2], where the baryon $B$ could be a nucleon or $\Delta$. In addition, other processes could be investigated for the GPDs. For example, the $2 \to 3$ reaction processes $NN \to N \pi B$ could be used for probing the GPDs in the ERBL (Efremov-Radyushkin-Brodsky-Lepage) region [3]. These experiments are independent measurements, and the obtained data will play a complementary role to those at the charged-lepton accelerator facilities, such as the EICs. Therefore, it is important to realize the hadron-facility experiments at J-PARC along with other possible GPD projects at Fermilab, GSI-FAIR, NICA, AMBER, and HIAF.

\medskip
\noindent [1] S.~Kumano, Qin-Tao~Song, and O.~V.~Teryaev, Phys.\ Rev.\ D\ \textbf{97} (2018) 014020.\\
\noindent [2] T.~Sawada \textit{et al.}, Phys.\ Rev.\ D\ \textbf{93} (2016) 114034; J.-K. Ahn \textit{et al.}, Letter of Intent for J-PARC, LoI\_2019-07; Wen-Chen Chang \textit{et al.}, J-PARC proposal under preparation.\\
\noindent [3] S.~Kumano, M.~Strikman, and K.~Sudoh, Phys.\ Rev.\ D\ \textbf{80} (2009) 074003.

%%%%%%%%%%%%%%%%%%%%%%%%%%%%%%%%%%%%%%%%%%%%%%%%%%%%%%%%%%%%%%%
\subsection[Production of High-Orbital Kaon Excited States in the K-p Reaction --- Ting-Yan Li]{Production of High-Orbital Kaon Excited States in the $K^-p$ Reaction}
\begin{center}
\textbf{Ting-Yan Li}\\
\textit{School of Physical Science and Technology, Lanzhou University, Lanzhou, Gansu 730000, China}
\end{center}
% The author field was empty in the source TeX file; the name is taken from the uploaded filename.
% Affiliation was not provided in the source file.

The spectrum of excited kaons remains incomplete, particularly for states with large orbital angular momentum. The 2025 COMPASS observation of $K'_3(2120)$ and $K_4(2210)$ further motivates quantitative studies of the poorly explored $1F$- and $1G$-wave sectors. We investigate high-orbital kaon production in $K^-p\to K_Jp$, covering established benchmark states including $K^\ast_3(1780)$, $K_2(1770)$, $K_2(1820)$, and $K^\ast_4(2045)$, together with less established or unobserved partners.

The production amplitudes are constructed using an effective Lagrangian. Since the relevant thresholds strongly suppress baryon-pole mechanisms, the calculation is dominated by $t$-channel $\pi$, $\rho$, and $\omega$ exchange. Lorentz-covariant derivative vertices encode the spin and parity of each state, while three-meson couplings are obtained from measured or calculated decay widths. Finite-size effects are included through
\[
    F_t(q)=\left(\frac{\Lambda_t^2-m^2}{\Lambda_t^2-q^2}\right)^2 \>,
\]
and the exchanged-meson propagators are Reggeized. Thus, the cutoff $\Lambda_t$ is the only common adjustable parameter, and its variation provides an estimate of the main model uncertainty.

The production strength is not determined solely by a state's largest decay branching fraction. A light exchanged pion, the $\pi NN$ coupling, and momentum factors can enhance a channel with a modest partial width, whereas propagator suppression can reduce a channel with several allowed decays. The calculation, therefore, retains the coherent sum of all relevant exchanges. For mixed states, a common singlet--triplet convention is used within each multiplet, allowing production data to provide an independent constraint on spin mixing. Because available measurements are sparse, the predictions are intended mainly to identify favorable energy windows and angular regions for future experiments.

Fitting the measured $K^-p\to K^*_3(1780)p$ cross sections gives $\Lambda_t=1.5\pm0.2~\mathrm{GeV}$ with $\chi^2/\mathrm{d.o.f.}\leq0.4$; the same value reproduces the measured forward distribution at $\sqrt{s}=4.08~\mathrm{GeV}$. For the mixed $K_2(1770)$ and $K_2(1820)$ states, production data favor a mixing angle $\theta_{1D}\simeq-30^\circ$. At $\sqrt{s}=4.67~\mathrm{GeV}$, the calculated cross sections agree with the measured $8.7\pm1.7~\mu\mathrm{b}$ and $6.6\pm1.6~\mu\mathrm{b}$, respectively. These results validate the unified treatment and predict a sizable $K^*(1680)$ yield.

For the $1F$ states, the predicted $K^*_4(2045)$ cross section peaks near $25.6~\mu\mathrm{b}$ and is compatible with the measured $36.4\pm12.1~\mu\mathrm{b}$ at $\sqrt{s}=4.08~\mathrm{GeV}$. The $K'_3(2120)$ and its unobserved partner $K_3(1F)$ reach about $1.1$ and $0.9~\mu\mathrm{b}$, respectively, near $\sqrt{s}=4.5~\mathrm{GeV}$, while $K^*_2(1980)$ peaks near $0.5~\mu\mathrm{b}$. In the $1G$ sector, the largest rate is predicted for $K^*_5(2380)$, about $6.5~\mu\mathrm{b}$ near $\sqrt{s}=4.4~\mathrm{GeV}$; the $K'_4(1G)$, $K_4(2210)$, and $K^*_3(1G)$ channels remain smaller but measurable. All channels show strong forward enhancement from $t$-channel exchange, with differential rates reaching tens to hundreds of microbarns and, for $K^*_4(2045)$, nearly $10^3~\mu\mathrm{b}$. Measurements with good acceptance near $\cos\theta_{\mathrm{cm}}=1$, supplemented by invariant-mass and decay analyzes, offer a promising route to confirming high-orbital kaons and constraining their spin mixing. The results provide quantitative guidance for future high-intensity kaon-beam experiments.

%%%%%%%%%%%%%%%%%%%%%%%%%%%%%%%%%%%%%%%%%%%%%%%%%%%%%%%%%%%%%%%
\subsection[Gravitational Form Factor of Nuclei --- Makoto Oka]{Gravitational Form Factor of Nuclei}
\begin{center}
\textbf{Makoto Oka}\\
\textit{RIKEN Nishina Center, Wako 351-0198, Japan}\\
\textit{Department of Physics, Tohoku University, Sendai 980-8578, Japan}
\end{center}
\noindent\textit{Work was done together with Yoshitaka Hatta and Tomohiro Oishi.}

We report the study of the gravitational form factors of nuclei using a relativistic mean-field (RMF) theory approach. We compute the mass radius and other radii associated with the energy-momentum tensor derived from the RMF Lagrangian for spin-0 doubly-magic nuclei and their vicinity across the nuclear chart. Particular interest is in the D-term of these nuclei, the forward limit of the gravitational form factor $D(t=0)=D$. The dependence on the neutron number $N$ is systematically studied for calcium (Ca), nickel (Ni), zirconium (Zr), tin (Sn), and lead (Pb) isotopes. Remarkably, $|D|$ does not monotonically increase with $N$. Instead, it exhibits local maxima and minima when $N$ equals a magic number and even a sub-magic number. This results in characteristic kinks in the mass, scalar, tensor, and shear radii of these isotopes. Our work for the first time elucidates the strong sensitivity of the various mechanical properties of nuclei to the nuclear shell structure. At modern facilities, such as the J-PARC high-momentum beam lines and the Electron-Ion Collider (EIC), we hope to access information about the nuclear gravitational form factors.

% Yoshitaka Hatta:
% Phys. Dept., Brookhaven National Laboratory, Upton, NY 11973, USA;
% RIKEN BNL Research Center, Brookhaven National Laboratory, Upton, NY 11973, USA.
% Tomohiro Oishi:
% Ibaraki College in National Institute of Technology (KOSEN), Hitachinaka 312-8508, Japan;
% RIKEN Nishina Center, Wako 351-0198, Japan.

%%%%%%%%%%%%%%%%%%%%%%%%%%%%%%%%%%%%%%%%%%%%%%%%%%%%%%%%%%%%%%%%
\subsection[Hyperon Resonances and KbarN Scattering at K10 --- Jun Shi]{Hyperon Resonances and $\bar{K}N$ Scattering at K10}
\begin{center}
\textbf{Jun Shi}\\
\textit{School of Physics and Optoelectronic Engineering, Guangdong University of Technology, Guangzhou 510006, China}
\end{center}
% Affiliation was not provided in the source file.

The study of hyperon ($S=-1$) resonances is essential for understanding hadron structure and nonperturbative QCD dynamics. However, many of these states remain poorly understood, and several ``missing resonances'' predicted by constituent quark models have yet to be confirmed. While $\bar{K}N$ scattering provides an ideal laboratory for investigating these resonances, progress is limited by both experimental and theoretical challenges. Experimentally, most of the available data dates back to the 1970s and 1980s, and the latest measurements of differential cross sections and polarization observables for the channels considered here were published in 2008 and 2009 by the Crystal Ball Collaboration. Moreover, polarization data remain limited in precision, and discrepancies persist between the measurements of $\Sigma^0$ polarization in $K^-p \to \pi^0\Sigma^0$. Theoretically, despite numerous studies using different approaches, ambiguities in the extracted resonance properties remain, due in significant part to the limited precision and consistency of the existing data.

The planned high-intensity, high-purity kaon beams at the J-PARC K10 beamline offer a promising opportunity to address these limitations through new high-statistics measurements. In particular, measurements over an extended energy range could better constrain nonresonant background contributions in $\bar{K}N$ scattering and enable systematic studies of hyperon resonances with masses above $2\,\mathrm{GeV}$. Together with improved polarization measurements, such data would help disentangle overlapping resonances and reduce ambiguities in partial-wave analyses. The K10 project therefore has the potential to establish a more complete hyperon spectrum and provide deeper insight into the internal structure of baryons.

%%%%%%%%%%%%%%%%%%%%%%%%%%%%%%%%%%%%%%%%%%%%%%%%%%%%%%%%%%%%%
\subsection[Structure of Baryon Resonances and Transition GPDs in Meson-Induced Drell--Yan Process at J-PARC --- Sangyeong Son]{Structure of Baryon Resonances and Transition GPDs in Meson-Induced Drell--Yan Process at J-PARC}
\begin{center}
\textbf{Sangyeong Son}\\
\textit{Origin of Matter and Evolution of Galaxies (OMEG) Institute, Soongsil University, Seoul 06978, Korea}
\end{center}
% Affiliation was not provided in the source file; the author name is taken from the uploaded filename.

Generalized parton distributions (GPDs) and transition GPDs provide powerful tools for exploring the internal QCD structure of hadrons and their excitations. Non-diagonal hard exclusive processes involving nucleon-to-resonance transitions offer experimentally feasible probes of the corresponding transition GPDs within the framework of collinear factorization. Alongside recent theoretical developments, experimental investigations of transition GPDs are beginning to emerge, with the first measurements at Jefferson Lab.

Future experimental programs at J-PARC using the $\pi20$ and K10 beam lines may open new opportunities to study transition GPDs in kinematic regions complementary to those explored at other facilities. Such measurements would also provide an important test of the universality of GPDs across different hard exclusive processes in both spacelike and timelike regions. Together with the future studies at the Electron-Ion Collider, experimental programs devoted to hard exclusive reactions at J-PARC will contribute to establishing a more comprehensive picture of hadron structure over a broad kinematic range.

In this context, we investigate the feasibility of pion- and kaon-induced Drell-Yan processes as probes of the $p \to \Delta^{++}$ and $p \to \Lambda$ transition GPDs, respectively. We present benchmark estimates of the corresponding differential cross sections under the anticipated experimental conditions at J-PARC.

%%%%%%%%%%%%%%%%%%%%%%%%%%%%%%%%%%%%%%%%%%%%%%%%%%%%%%%%%%
\subsection[Vector-Meson Scattering Lengths and Threshold Production at J-PARC --- Igor Strakovsky]{Vector-Meson Scattering Lengths and Threshold Production at J-PARC}
\begin{center}
\textbf{Igor Strakovsky}\\
\textit{The George Washington University, Washington, DC 20052, USA}
\end{center}
% Affiliation was not provided in the source file.

High-statistics total cross sections for vector meson, $V$, photoproduction at the threshold: $\gamma p\to \omega p$ (from A2 at MAMI, ELPH, and CBELSA/TAPS), $\gamma p\to \phi p$ (from CLAS6 and LEPS), and $\gamma p\to J/\psi p$ (from GlueX, 007, and CLAS12) allow one to extract the absolute value of the $VN$ scattering length using the VMD model, $|\alpha_{Vp}|$. The ``young'' $V$ hypothesis may explain why the obtained scattering length for the nucleon-$\phi$ meson, compared to the typical hadron size of approximately $1~\mathrm{fm}$, indicates that the proton is more transparent to the $\phi$ meson than to the $\omega$ meson, and is much less transparent to the $J/\psi$ and $\Upsilon$ mesons, $|\alpha_{Vp}|\propto \exp(1/m_V)$. The extended analysis of $\Upsilon$-meson photoproduction using quasi-data from the QCD approach agrees perfectly with the light-meson findings from experimental data. Perturbative QCD predictions support the phenomenological determination of heavy $VN$ scattering lengths. We discuss the role of the nucleon form factor, $F_N$, and calculate a possible correction to the phenomenological scattering length for heavy $V$ photoproduction using the pole form of $F_N$. Upcoming J-PARC threshold measurements using the $\pi20$/K10 hadronic facilities for the reactions $\pi^- p\to n \phi$ and $\pi^- p \to n J/\psi$ will help to evaluate $VN$ scattering lengths. The phenomenological scaling $|\alpha_{VP}|\propto \exp(1/m_V)$ allows us to predict the scattering length for the open charm nucleon interaction. The possible role of heavy LHCb pentaquark $P_{c\bar{c}}$ states in low-energy $J/\psi$ production and the effects of nucleon form factors will also be considered.

%%%%%%%%%%%%%%%%%%%%%%%%%%%%%%%%%%%%%%%%%%%%%%%%%%%%%%%%%%%%%%%%the 
\subsection[Two-Pion Exchange Effects in DD* Potential --- Daiki Suenaga]{Two-Pion Exchange Effects in $DD^\ast$ Potential}
\begin{center}
\textbf{Daiki Suenaga}\\
\textit{Kobayashi-Maskawa Institute for the Origin of Particles and the Universe (KMI), Nagoya University, Nagoya, Aichi 464-8602, Japan}
\end{center}
% Affiliation was not provided in the source file.

In this talk, motivated by the recent HAL QCD lattice results on the $D$--$D^*$ potential at the nearly physical point $m_\pi=146.4$~MeV, I theoretically examine effects from the two-pion exchange (TPE) in the (semi-)long-range parts of the $DD^*$ system. I employ the framework of heavy-meson chiral perturbation theory with heavy-quark spin symmetry. The pion exchanges up to next-to-next-to-leading order (N$^2$LO) are taken into account. To separate the (semi-)long-range contributions, I apply the dispersion-relation method to one-loop diagrams. As a result, we find that the lattice data on the $D$--$D^*$ potential in the regime of $0.5\,{\rm fm} \lesssim r$ is reproduced by adjusting the unknown ${\cal O}(p^2)$ couplings. In particular, it turns out that contributions from isospin-independent N$^2$LO triangle diagrams play a central role in reproducing the lattice data of the form $V^{DD^*}\sim \left({\rm e}^{-m_\pi r}/r\right)^2$ in $1.0\,{\rm fm} \lesssim r\lesssim 2.0\,{\rm fm}$. We also present predictions of other $D^{(*)}$--$D^{(*)}$ potentials, where a similar TPE tail is predicted. Our findings provide useful information on the (semi-)long-range regime of the $D$--$D^*$ potential, focusing on TPEs. Furthermore, my consideration demonstrates that a detailed estimation of the $D^{(*)}D^{(*)}\pi\pi$ coupling is essential to pinpoint the TPE tail. Hence, I propose that, for instance, $\pi\pi \to D^{(*)}D^{(*)}$ scattering would provide a key clue for this issue if possible. Finally, I emphasize that it is inevitable to place importance on ``numerical experiments'' from lattice QCD, in addition to the ``accelerator experiment'', to pursue a deeper understanding of hadron interactions.

%%%%%%%%%%%%%%%%%%%%%%%%%%%%%%%%%%%%%%%%%%%%%%%%%%%%%%%%%%%%%%%
\subsection[Hadron Experimental Facility Extension --- Hitoshi Takahashi]{Hadron Experimental Facility Extension}
\begin{center}
\textbf{Hitoshi Takahashi}\\
\textit{Institute of Particle and Nuclear Studies, KEK}
\end{center}

The Hadron Experimental Facility (HEF) at J-PARC currently has one production target, and experimental physics research is being conducted across a wide range of matter layers, from quarks and leptons to hadrons and nuclei, using various primary and secondary particle beams. However, there are unresolved issues in each of these areas, and to address them, there has been active discussion of a plan to install a second production target and construct new secondary beam lines, such as KL2, HIHR, K1.1/K1.1BR, K10, and $\pi20$.

Although this extension project (HEF-ex) ranked first in budget requests under the current KEK mid-term plan (KEK-PIP2022), it has not yet been implemented. Furthermore, construction costs have increased by over 30\% after the COVID-19 pandemic and the war in Ukraine. Therefore, cost reduction, optimization, and staging plans involving smaller steps are under discussion for the early realization of the project.

KEK has started a new process to determine the next mid-term plan (KEK Vision), and the HEF-ex project must survive intense competition to secure its budget request. Strong support from the community, especially from overseas, is essential for realizing the HEF-ex project.

%%%%%%%%%%%%%%%%%%%%%%%%%%%%%%%%%%%%%%%%%%%%%%%%%%%%%%%%%%%%
\subsection[The Instanton-Induced Interaction and the Hyperfine and Spin-Orbit Splittings of Hadrons --- Sachiko Takeuchi]{The Instanton-Induced Interaction and the Hyperfine and Spin-Orbit Splittings of Hadrons}
\begin{center}
\textbf{Sachiko Takeuchi}\\
\textit{Research Center for Nuclear Physics (RCNP), The University of Osaka, Ibaraki, Osaka 567-0047, Japan}\\
\textit{RIKEN Nishina Center, Wako, Saitama 351-0198, Japan}
\end{center}

Here, we discuss instantons and the light-quark interactions they generate.

Instantons are topological configurations of the QCD color gauge field, defined by their boundary condition: the gauge field's winding number. They connect 
3-dimensional vacua that a continuous gauge transformation cannot transfer. According to pure-gauge lattice QCD calculations, the density of instantons and anti-instantons in the QCD vacuum is about 1 fm$^{-4}$.

In the presence of instantons, a zero-energy mode appears for the massless fermions. There, the left-handed light quarks disappear, and the right-handed light quarks appear. Rewriting the mode as a quark interaction gives a 3-body short-range interaction for the flavor-singlet $uds$ quarks, which we call the instanton-induced interaction (III). The interaction generates a 2-body interaction for the flavor-antisymmetric light quarks, whose strength is inversely proportional to the product of the interacting quark masses, $(m_i m_j)^{-1}$. In flavor-diagonal form, this 2-body force has a color-spin term, which contributes to the hyperfine splitting of hadron masses alongside the color-magnetic term of the one-gluon exchange force (OGE). It also has a spin-orbit force with the opposite sign to that of the OGE. This offers a potential solution to the problem of the OGE having an excessively strong coupling constant ($\alpha_s$) to reproduce the observed hyperfine splitting of hadrons empirically. It also explains the absence of spin-orbit effects in the excited nucleon mass spectrum, even though a strong spin-orbit force exists between the two nucleons.

The rough strength of the III can be determined empirically. The behavior of hadrons with strangeness or charm quarks elucidates the nature of III and provides information on the QCD vacuum.

%%%%%%%%%%%%%%%%%%%%%%%%%%%%%%%%%%%%%%%%%%%%%%%%%%%%%%%%%%%%%%%
\subsection[Theoretical Overview of the Hadron Physics of the \texorpdfstring{$\pi20$}{pi20} and K10 Beamlines at J-PARC --- Makoto Takizawa]{Theoretical Overview of the Hadron Physics of the $\pi20$ and K10 Beamlines at J-PARC}
\begin{center}
\textbf{Makoto Takizawa}\\
\textit{Showa Pharmaceutical University, Machida, Tokyo 194-8543, Japan}\\
\textit{J-PARC Branch, KEK Theory Center, Tokai, Ibaraki 319-1106, Japan}\\
\textit{RIKEN Nishina Center, Wako, Saitama 351-0198, Japan}
\end{center}

Recent experimental results --- the evidence for the reduction of the $\eta'$ mass in nuclei and the absence of a deeply bound $H$-dibaryon --- indicate that we have entered an era in which the instanton-driven structure of the QCD vacuum can be probed experimentally. Against this background, I review the theoretical motivations of the hadron physics programs at the $\pi20$ and K10 beamlines of the extended J-PARC Hadron Experimental Facility, as discussed in the Third White Paper: the emergence of effective degrees of freedom such as constituent quarks and diquarks, the flavor dependence of spin-dependent forces studied through charmed, $\Xi$, and $\Omega$ baryon spectroscopy, and the $\Omega N$ interaction. I then propose a new strategy to isolate the contribution of the instanton-induced interaction to the spin--spin force by combining high-statistics charmed-baryon spectroscopy at $\pi20$ with a quark-model analysis in which the instanton-induced interaction does not act on charm quarks. Prospects for hadron structure-function physics and antiproton-beam physics are also mentioned.

%==================================================================%

\clearpage
%%%%%%%%%%%%%%%%%%%%%%%%%%%%%%%%%%%%%%%%%%%%%%%%%%%%%%%%%%%%%%%%%%%%%%%%%%
%\bibliographystyle{utphys}
%\bibliography{bibliography}
\printbibliography

\end{document}

%% file: author.tex
\thispagestyle{empty}

\begin{center}

{\Large\bfseries Authors}

\vspace{1.5em}

{\itshape The J-PARC K10 Collaboration}

\vspace{0.8em}

Patrick Achenbach$^{1}$,
Breno Agatão$^{2}$,
Jung Keun Ahn$^{3}$,
Takaya Akaishi$^{4}$,
Moskov Amaryan$^{5}$,
Kazuya Aoki$^{6}$,
Ahmad Jafar Arifi$^{7}$,
Shiyeon Beatty$^{3}$,
William Briscoe$^{8}$,
Wen-Chen Chang$^{9}$
% ...

\end{center}

\vspace{1.5em}

{\small
\raggedright

$^{1}$ Johannes Gutenberg University Mainz,
Mainz 55099, Germany

$^{2}$ Universidade de São Paulo,
São Paulo, SP 05508-900, Brazil

$^{3}$ Korea University,
Seoul 02841, Republic of Korea

$^{4}$ Research Center for Nuclear Physics (RCNP), The University of Osaka,
Ibaraki 567-0047, Japan

$^{5}$ Old Dominion University,
Norfolk, VA 23529, USA

$^{6}$ Institute of Particle and Nuclear Studies (IPNS),
High Energy Accelerator Research Organization (KEK),
Tsukuba, Ibaraki 305-0801, Japan

$^{7}$ Japan Atomic Energy Agency (JAEA),
Tokai, Ibaraki 319-1195, Japan

$^{8}$ The George Washington University,
Washington, DC 20052, USA

$^{9}$ Institute of Physics, Academia Sinica,
Taipei 11529, Taiwan

% ...
Seoul 08826, Republic of Korea

}

\vspace{1.5em}

{\footnotesize
\raggedright

\textit{Corresponding authors:}

\begin{sloppypar}
Jung Keun Ahn (ahnjk@korea.ac.kr),
Takaya Akaishi (akaishi@rcnp.osaka-u.ac.jp),
Kazuya Aoki (kazuya.aoki@kek.jp),
Ryotaro Honda (rhonda@post.kek.jp),
Ji-Gwang Hwang (hwang@kangwon.ac.kr),
Natsumi Ikeno (ikeno@maritime.kobe-u.ac.jp),
Takatsugu Ishikawa (ishikawa@rcnp.osaka-u.ac.jp),
Ryo Kobayakawa (kobaryo@rcnp.osaka-u.ac.jp),
Eun-San Kim (eskim1@korea.ac.kr),
Sang-Ho Kim (shkimphy@gmail.com),
Yongsun Kim (kimy@cern.ch),
Shunzo Kumano (shunzo.kumano@kek.jp),
Ting-Yan Li (lity2023@lzu.edu.cn),
GeiYoub Lim (gylim@post.kek.jp),
Koji Miwa (koji.miwa.c4@tohoku.ac.jp),
Yuhei Morino (ymorino@post.kek.jp),
Satoshi N. Nakamura (nue@nex.phys.s.u-tokyo.ac.jp),
Megumi Naruki (m.naruki@scphys.kyoto-u.ac.jp),
Hiroyuki Noumi (noumi@rcnp.osaka-u.ac.jp),
Makoto Oka (makoto.oka@riken.jp),
Kyoichiro Ozawa (ozawa@post.kek.jp),
Fuminori Sakuma (sakuma@ribf.riken.jp),
Shinya Sawada (shinya.sawada@kek.jp),
Jun Shi (junshi@gdut.edu.cn),
Kotaro Shirotori (sirotori@rcnp.osaka-u.ac.jp),
Sangyeong Son (sangyeong.phys@gmail.com),
Igor Strakovsky (igor@gwu.edu),
Daiki Suenaga (suenaga.daiki.j1@f.mail.nagoya-u.ac.jp),
Ken Suzuki (ken.suzuki@rcnp.osaka-u.ac.jp),
Hitoshi Takahashi (hitoshi.takahashi@kek.jp),
Sachiko Takeuchi (sachitak@rcnp.osaka-u.ac.jp),
Makoto Takizawa (takizawa@ac.shoyaku.ac.jp),
Natsuki Tomida (tomida.natsuki.5z@kyoto-u.ac.jp).
\end{sloppypar}

}

%% file: bibliography.bib
@article{Sibirtsev:1999js,
    author = "Sibirtsev, Alexander and Tsushima, Kazuo and Thomas, Anthony William",
    title = "{On studying charm in nuclei through anti-proton annihilation}",
    eprint = "nucl-th/9904016",
    archivePrefix = "arXiv",
    reportNumber = "ADP-99-17-T359, UGI-99-07",
    doi = "10.1007/s100500050353",
    journal = "Eur. Phys. J. A",
    volume = "6",
    pages = "351--359",
    year = "1999"
}

@article{Shyam:2016bzq,
    author = "Shyam, R. and Tsushima, K.",
    title = "{${\bar D}D$ meson pair production in antiproton-nucleus collisions}",
    eprint = "1610.01473",
    archivePrefix = "arXiv",
    primaryClass = "nucl-th",
    doi = "10.1103/PhysRevD.94.074041",
    journal = "Phys. Rev. D",
    volume = "94",
    number = "7",
    pages = "074041",
    year = "2016"
}

@article{Tsushima:1998ru,
    author = "Tsushima, Kazuo and Lu, Ding-Hui and Thomas, Anthony William and Saito, K. and Landau, R. H.",
    title = "{Charmed mesic nuclei}",
    eprint = "nucl-th/9810016",
    archivePrefix = "arXiv",
    reportNumber = "ADP-98-48-T317, OSUNT-98-13",
    doi = "10.1103/PhysRevC.59.2824",
    journal = "Phys. Rev. C",
    volume = "59",
    pages = "2824--2828",
    year = "1999"
}

@article{J-PARCE15:2020gbh,
    author = "Yamaga, T. and others",
    title = "{Observation of a $\bar{K}NN$ bound state in the $^3{\rm He} (K^-, \Lambda p)n$ reaction}",
    doi = "10.1103/PhysRevC.102.044002",
    journal = "Phys. Rev. C",
    volume = "102",
    pages = "044002",
    year = "2020"
}

@article{SanfordWang1967,
      author         = "Sanford, J.R. and Wang, C.L.",
      journal        = "BNL internal reports",
      volume         = "Nos. 11299 and 11479",
      year           = "1962",
      pages          = ""
}

@article{TURTLE,
      author         = "",
      journal        = "\url{http://aea.web.psi.ch/Urs_Rohrer/MyWeb/turtle.htm}",
      volume         = "",
      year           = "",
      pages          = ""
}

@article{JAM,
    author = "Nara, Y. and Otuka, N. and Ohnishi, A. and Niita, K. and Chiba, S.",
    title = "{Study of relativistic nuclear collisions at AGS energies from p + Be to Au + Au with hadronic cascade model}",
    journal = "Phys. Rev. C",
    volume = "61",
    pages = "024901",
    year = "2000",
    doi = "10.1103/PhysRevC.61.024901"
}

@article{Sekihara-omega-n,
    author = "Sekihara, Takayasu and Kamiya, Yuki and Hyodo, Tetsuo",
    title   = {{$N\Omega$ interaction and quasibound states in chiral effective field theory}},
    journal = "Phys. Rev. C",
    volume = "98",
    pages = "015205",
    year = "2018",
    doi = "10.1103/PhysRevC.98.015205"
}

@article{Diakonov:1997mm,
    author = "Diakonov, Dmitri and Petrov, Victor and Polyakov, Maxim V.",
    title = "{Exotic anti-decuplet of baryons: Prediction from chiral solitons}",
    eprint = "hep-ph/9703373",
    archivePrefix = "arXiv",
    reportNumber = "NORDITA-97-19-N, RUB-TPII-02-97",
    doi = "10.1007/s002180050406",
    journal = "Z. Phys. A",
    volume = "359",
    pages = "305--314",
    year = "1997"
}

@article{LEPS:2003wug,
    author = "Nakano, T. and others",
    collaboration = "LEPS",
    title = "{Evidence for a narrow $S = +1$ baryon resonance in photoproduction from the neutron}",
    eprint = "hep-ex/0301020",
    archivePrefix = "arXiv",
    doi = "10.1103/PhysRevLett.91.012002",
    journal = "Phys. Rev. Lett.",
    volume = "91",
    pages = "012002",
    year = "2003"
}

@article{DIANA:2003uet,
    author = "Barmin, V. V. and others",
    editor = "Abov, Yu. G.",
    collaboration = "DIANA",
    title = "{Observation of a baryon resonance with positive strangeness in $K^+$ collisions with Xe nuclei}",
    eprint = "hep-ex/0304040",
    archivePrefix = "arXiv",
    doi = "10.1134/1.1611587",
    journal = "Phys. Atom. Nucl.",
    volume = "66",
    pages = "1715--1718",
    year = "2003"
}

@article{LHCb:2019kea,
    author = "Aaij, Roel and others",
    collaboration = "LHCb",
    title = "{Observation of a narrow pentaquark state, $P_c(4312)^+$, and of two-peak structure of the $P_c(4450)^+$}",
    eprint = "1904.03947",
    archivePrefix = "arXiv",
    primaryClass = "hep-ex",
    reportNumber = "LHCb-PAPER-2019-014 CERN-EP-2019-058",
    doi = "10.1103/PhysRevLett.122.222001",
    journal = "Phys. Rev. Lett.",
    volume = "122",
    number = "22",
    pages = "222001",
    year = "2019"
}

@article{GlueX:2023pev,
    author = "Adhikari, S. and others",
    collaboration = "GlueX",
    title = "{Measurement of the $J/\psi $ photoproduction cross section over the full near-threshold kinematic region}",
    eprint = "2304.03845",
    archivePrefix = "arXiv",
    primaryClass = "nucl-ex",
    reportNumber = "JLAB-PHY-23-3897",
    doi = "10.1103/PhysRevC.108.025201",
    journal = "Phys. Rev. C",
    volume = "108",
    number = "2",
    pages = "025201",
    year = "2023"
}

@article{Strakovsky:2023kqu,
    author = "Strakovsky, Igor and Briscoe, William J. and Chudakov, Eugene and Larin, Ilya and Pentchev, Lubomir and Schmidt, Axel and Workman, Ronald L.",
    title = "{Plausibility of the LHCb $P_c(4312)^+$ in the GlueX $\gamma p \rightarrow J/\psi p$ total cross sections}",
    eprint = "2304.04924",
    archivePrefix = "arXiv",
    primaryClass = "hep-ph",
    reportNumber = "JLAB-PHY-23-3888",
    doi = "10.1103/PhysRevC.108.015202",
    journal = "Phys. Rev. C",
    volume = "108",
    number = "1",
    pages = "015202",
    year = "2023"
}

@article{CLAS:2026lls,
    author = "Chatagnon, P. and others",
    collaboration = "CLAS",
    title = "{Measurement of the near-threshold $J/\psi$ photoproduction cross section with the CLAS12 experiment}",
    eprint = "2602.22128",
    archivePrefix = "arXiv",
    primaryClass = "hep-ex",
    reportNumber = "JLAB-PHY-26-4605",
    doi = "10.1103/lqv1-kf2n",
    journal = "Phys. Rev. C",
    volume = "113",
    number = "6",
    pages = "065203",
    year = "2026"
}

@article{Du:2020bqj,
    author = "Du, Meng-Lin and Baru, Vadim and Guo, Feng-Kun and Hanhart, Christoph and Mei{\ss}ner, Ulf-G and Nefediev, Alexey and Strakovsky, Igor",
    title = "{Deciphering the mechanism of near-threshold $J/\psi$ photoproduction}",
    eprint = "2009.08345",
    archivePrefix = "arXiv",
    primaryClass = "hep-ph",
    doi = "10.1140/epjc/s10052-020-08620-5",
    journal = "Eur. Phys. J. C",
    volume = "80",
    number = "11",
    pages = "1053",
    year = "2020"
}

@article{Azimov:2009ta,
    author = "Azimov, Ya.",
    title = "{Quantum interference of particles and resonances}",
    eprint = "0904.1376",
    archivePrefix = "arXiv",
    primaryClass = "hep-ph",
    doi = "10.1088/0954-3899/37/2/023001",
    journal = "J. Phys. G",
    volume = "37",
    pages = "023001",
    year = "2010"
}

@article{Kim:2016cxr,
    author = "Kim, Sang-Ho and Kim, Hyun-Chul and Hosaka, Atsushi",
    title = "{Heavy pentaquark states $P_c(4380)$ and $P_c(4450)$ in the $J/\psi$ production induced by pion beams off the nucleon}",
    eprint = "1605.02919",
    archivePrefix = "arXiv",
    primaryClass = "hep-ph",
    reportNumber = "INHA-NTG-05-2016",
    doi = "10.1016/j.physletb.2016.10.061",
    journal = "Phys. Lett. B",
    volume = "763",
    pages = "358--364",
    year = "2016"
}

@article{Sibirtsev:1998cs,
    author = "Sibirtsev, A. and Tsushima, K.",
    title = "{$J /\psi$ production in $\pi N$ collisions}",
    eprint = "nucl-th/9810029",
    archivePrefix = "arXiv",
    reportNumber = "UGI-98-32, ADP-98-63-T330",
    month = "10",
    year = "1998"
}

@article{Lu:2015fva,
    author = {L{\"u}, Qi-Fang and Wang, Xiao-Yun and Xie, Ju-Jun and Chen, Xu-Rong and Dong, Yu-Bing},
    title = "{Neutral hidden charm pentaquark states $P_c^0(4380)$ and $P_c^0(4450)$ in $\pi^-p \to J/\psi n$ reaction}",
    eprint = "1510.06271",
    archivePrefix = "arXiv",
    primaryClass = "hep-ph",
    doi = "10.1103/PhysRevD.93.034009",
    journal = "Phys. Rev. D",
    volume = "93",
    number = "3",
    pages = "034009",
    year = "2016"
}

@article{Clymton:2026ahm,
    author = "Clymton, Samson and Ryu, Sun-Young and Ahn, Jung-Keun and Kim, Hyun-Chul",
    title = "{Probing hidden-charm pentaquarks from the $\pi N\rightarrow J/\phi N$ reaction}",
    eprint = "2605.28285",
    archivePrefix = "arXiv",
    primaryClass = "hep-ph",
    reportNumber = "INHA-NTG-04/2026",
    month = "5",
    year = "2026"
}

@article{Wu:2013xma,
    author = "Wu, Jia-Jun and Lee, T.-S. H.",
    title = "{Production of $J/\psi$ on the nucleon and on deuteron targets}",
    eprint = "1303.4967",
    archivePrefix = "arXiv",
    primaryClass = "nucl-th",
    doi = "10.1103/PhysRevC.88.015205",
    journal = "Phys. Rev. C",
    volume = "88",
    number = "1",
    pages = "015205",
    year = "2013"
}

@article{Zhang:2025,
    author = "Zhang, Xu",
    title = "{Pentaquarks Pc in a dynamical coupled-channel approach of
    $\gamma p \to J/\psi p$ reaction}",
    journal = "Eur. Phys. J. C",
    volume = "85",
    pages = "1120",
    year = "2025"
}

@inproceedings{Tomasi-Gustafsson:2004hel,
    author = "Tomasi-Gustafsson, Egle",
    title = "{Charm production in $NN$ and $\gamma N$ collisions}",
    booktitle = "{17th International Baldin Seminar on High Energy Physics Problems}: {Relativistic Nuclear Physics and Quantum Chromodynamics}",
    volume = "V2",
    pages = "231--240",
    year = "2005"
}

@article{007:2026dow,
    author = "Joosten, S. and others",
    collaboration = "007",
    title = "{Near-Threshold $J/\psi \to \mu^+ \mu^-$ Photoproduction and the Gluonic Gravitational Form Factors of the Proton}",
    eprint = "2602.14416",
    archivePrefix = "arXiv",
    primaryClass = "nucl-ex",
    month = "2",
    year = "2026"
}

@article{NA49:2003fxh,
    author = "Alt, C. and others",
    collaboration = "NA49",
    title = "{Observation of an exotic $S = -2$, $Q = -2$ baryon resonance in proton proton collisions at the CERN SPS}",
    eprint = "hep-ex/0310014",
    archivePrefix = "arXiv",
    doi = "10.1103/PhysRevLett.92.042003",
    journal = "Phys. Rev. Lett.",
    volume = "92",
    pages = "042003",
    year = "2004"
}

@article{Strakovsky:2026qkv,
    author = "Strakovsky, Igor I. and Briscoe, William J. and Ahn, Jung Keun and Ryskin, Misha G. and Schmidt, Axel",
    title = "{JLab and J-PARC measurements for $J/\psi$ production at threshold}",
    eprint = "2603.09622",
    archivePrefix = "arXiv",
    primaryClass = "hep-ph",
    doi = "10.1103/3g18-qv5t",
    journal = "Phys. Rev. D",
    volume = "113",
    number = "11",
    pages = "114023",
    year = "2026"
}

@article{Strakovsky:2014wja,
    author = "Strakovsky, I. I. and others",
    title = "{Photoproduction of the $\omega$ meson on the proton near threshold}",
    eprint = "1407.3465",
    archivePrefix = "arXiv",
    primaryClass = "nucl-ex",
    doi = "10.1103/PhysRevC.91.045207",
    journal = "Phys. Rev. C",
    volume = "91",
    number = "4",
    pages = "045207",
    year = "2015"
}

@article{Ishikawa:2019rvz,
    author = "Ishikawa, T. and others",
    title = "{$\omega N$ scattering length from $\omega$ photoproduction on the proton near the threshold}",
    eprint = "1904.02797",
    archivePrefix = "arXiv",
    primaryClass = "nucl-ex",
    doi = "10.1103/PhysRevC.101.052201",
    journal = "Phys. Rev. C",
    volume = "101",
    number = "5",
    pages = "052201",
    year = "2020"
}

@article{Han:2022khg,
    author = "Han, Chengdong and Kou, Wei and Wang, Rong and Chen, Xurong",
    title = "{Extraction of {\ensuremath{\omega}}n, {\ensuremath{\omega}}p, and {\ensuremath{\phi}}N scattering lengths from {\ensuremath{\omega}} and {\ensuremath{\phi}} differential photoproduction cross sections~on a deuterium target}",
    eprint = "2210.11276",
    archivePrefix = "arXiv",
    primaryClass = "hep-ph",
    doi = "10.1103/PhysRevC.107.015204",
    journal = "Phys. Rev. C",
    volume = "107",
    number = "1",
    pages = "015204",
    year = "2023"
}

@article{Strakovsky:2020uqs,
    author = "Strakovsky, Igor I. and Pentchev, Lubomir and Titov, Alexander",
    title = "{Comparative analysis of $\omega p$, $\phi p$, and $J/\psi p$ scattering lengths from A2, CLAS, and GlueX threshold measurements}",
    eprint = "2001.08851",
    archivePrefix = "arXiv",
    primaryClass = "hep-ph",
    doi = "10.1103/PhysRevC.101.045201",
    journal = "Phys. Rev. C",
    volume = "101",
    number = "4",
    pages = "045201",
    year = "2020"
}

@article{Strakovsky:2021vyk,
    author = "Strakovsky, Igor I. and Briscoe, William J. and Pentchev, Lubomir and Schmidt, Axel",
    title = "{Threshold Upsilon-meson photoproduction at the EIC and EicC}",
    eprint = "2108.02871",
    archivePrefix = "arXiv",
    primaryClass = "hep-ph",
    doi = "10.1103/PhysRevD.104.074028",
    journal = "Phys. Rev. D",
    volume = "104",
    number = "7",
    pages = "074028",
    year = "2021"
}

@article{Guo:2021ibg,
    author = "Guo, Yuxun and Ji, Xiangdong and Liu, Yizhuang",
    title = "{QCD Analysis of Near-Threshold Photon-Proton Production of Heavy Quarkonium}",
    eprint = "2103.11506",
    archivePrefix = "arXiv",
    primaryClass = "hep-ph",
    doi = "10.1103/PhysRevD.103.096010",
    journal = "Phys. Rev. D",
    volume = "103",
    number = "9",
    pages = "096010",
    year = "2021"
}

@article{Feinberg:1980yu,
    author = "Feinberg, E. L.",
    title = "{Hadron Clusters and Half Dressed Particles in Quantum Field Theory}",
    doi = "10.1070/PU1980v023n10ABEH005036",
    journal = "Sov. Phys. Usp.",
    volume = "23",
    pages = "629--650",
    year = "1980"
}

@article{NuSea:2000vgl,
    author = "Brown, C. N. and others",
    collaboration = "NuSea",
    title = "{Observation of polarization in bottomonium production at $\sqrt{s}$ = 38.8 GeV}",
    eprint = "hep-ex/0011030",
    archivePrefix = "arXiv",
    reportNumber = "FERMILAB-PUB-00-296-E",
    doi = "10.1103/PhysRevLett.86.2529",
    journal = "Phys. Rev. Lett.",
    volume = "86",
    pages = "2529--2532",
    year = "2001"
}

@article{NuSea:2003fkm,
    author = "Chang, T. H. and others",
    collaboration = "NuSea",
    title = "{$J/\psi$ Polarization in 800-GeV $p-\mathrm{Cu}$ Interactions}",
    eprint = "hep-ex/0308001",
    archivePrefix = "arXiv",
    reportNumber = "FERMILAB-PUB-03-460-E",
    doi = "10.1103/PhysRevLett.91.211801",
    journal = "Phys. Rev. Lett.",
    volume = "91",
    pages = "211801",
    year = "2003"
}

@article{Gell-Mann:1961omu,
    author = "Gell-Mann, Murray",
    title = "{The Eightfold Way: A Theory of strong interaction symmetry}",
    journal = "CTSL-20, TID-12608",
    doi = "10.2172/4008239",
    OPTmonth = "3",
    year = "1961"
}

@article{Okubo:1961jc,
    author = "Okubo, Susumu",
    title = "{Note on unitary symmetry in strong interactions}",
    doi = "10.1143/PTP.27.949",
    journal = "Prog. Theor. Phys.",
    volume = "27",
    pages = "949--966",
    year = "1962"
}

@article{Okubo:1962zzc,
    author = "Okubo, S.",
    title = "{Note on Unitary Symmetry in Strong Interaction. II Excited States of Baryons}",
    doi = "10.1143/PTP.28.24",
    journal = "Prog. Theor. Phys.",
    volume = "28",
    pages = "24--32",
    year = "1962"
}

@article{Briscoe:2015qia,
    author = {Briscoe, William J. and D{\"o}ring, Michael and Haberzettl, Helmut and Manley, D. Mark and Naruki, Megumi and Strakovsky, Igor I. and Swanson, Eric S.},
    title = "{Physics opportunities with meson beams}",
    eprint = "1503.07763",
    archivePrefix = "arXiv",
    primaryClass = "hep-ph",
    doi = "10.1140/epja/i2015-15129-5",
    journal = "Eur. Phys. J. A",
    volume = "51",
    number = "10",
    pages = "129",
    year = "2015"
}

@article{Briscoe:2021cay,
    author = {Briscoe, William J. and D{\"o}ring, Michael and Haberzettl, Helmut and Manley, D. Mark and Naruki, Megumi and Smith, Greg and Strakovsky, Igor and Swanson, Eric S.},
    title = "{Physics Opportunities with Meson Beams for EIC}",
    eprint = "2108.07591",
    archivePrefix = "arXiv",
    primaryClass = "nucl-ex",
    month = "8",
    year = "2021"
}

@article{Okubo:1963fa,
    author = "Okubo, S.",
    title = "{Phi meson and unitary symmetry model}",
    doi = "10.1016/S0375-9601(63)92548-9",
    journal = "Phys. Lett.",
    volume = "5",
    pages = "165--168",
    year = "1963"
}

@inbook{Zweig:1964jf,
    author = "Zweig, G.",
    editor = "Lichtenberg, D. B. and Rosen, Simon Peter",
    title = "{An SU(3) model for strong interaction symmetry and its breaking. Version 2}",
    booktitle = "{Developments in the Quark Theory of Hadrons. Vol. 1. 1964 -- 1978}",
    reportNumber = "CERN-TH-412, NP-14146, PRINT-64-170",
    doi = "10.17181/CERN-TH-412",
    pages = "22--101",
    month = "2",
    year = "1964"
}

@article{Iizuka:1966fk,
    author = "Iizuka, Jugoro",
    title = "{Systematics and phenomenology of meson family}",
    doi = "10.1143/PTPS.37.21",
    journal = "Prog. Theor. Phys. Suppl.",
    volume = "37",
    pages = "21--34",
    year = "1966"
}

@article{Wang:2024qnk,
    author = "Wang, Xiao-Yun and Zhou, Hui-Fang and Liu, Xiang",
    title = "{Prospects for detecting the hidden-strange pentaquarklike state $N^*(2080)$ in the $\pi^-p \rightarrow \phi n$ reaction}",
    eprint = "2404.11078",
    archivePrefix = "arXiv",
    primaryClass = "hep-ph",
    doi = "10.1103/PhysRevD.110.014026",
    journal = "Phys. Rev. D",
    volume = "110",
    number = "1",
    pages = "014026",
    year = "2024"
}

@article{Chung:1997tu,
    author = "Chung, W. S. and Li, Guo-Qiang and Ko, C. M.",
    title = "{Subthreshold phi meson production in heavy ion collisions}",
    eprint = "nucl-th/9611024",
    archivePrefix = "arXiv",
    doi = "10.1016/S0370-2693(97)00374-2",
    journal = "Phys. Lett. B",
    volume = "401",
    pages = "1--8",
    year = "1997"
}

@article{Lee:2026kcd,
    author = "Lee, Dayoung and Nam, Seung-il and Ahn, Jung Keun",
    title = "{Investigation of exotic hadrons via hadronic scattering processes}",
    doi = "10.3938/NPSM.76.119",
    journal = "New Phys. Sae Mulli",
    volume = "76",
    number = "2",
    pages = "119--124",
    year = "2026"
}

@article{Xie:2007qt,
    author = "Xie, Ju-Jun and Zou, Bing-Song and Chiang, Huan-Ching",
    title = "{The role of $N^*(1535)$ in $pp \rightarrow pp \phi$ and $\pi^- p \rightarrow n \phi$ reactions}",
    eprint = "0705.3950",
    archivePrefix = "arXiv",
    primaryClass = "nucl-th",
    doi = "10.1103/PhysRevC.77.015206",
    journal = "Phys. Rev. C",
    volume = "77",
    pages = "015206",
    year = "2008"
}

@article{Doring:2008sv,
    author = "Doring, M. and Oset, E. and Zou, B. S.",
    title = "{The role of the $N^*(1535)$ resonance and the $\pi^- p \rightarrow KY$ amplitudes in the OZI forbidden $\pi N \rightarrow \phi N$ reaction}",
    eprint = "0805.1799",
    archivePrefix = "arXiv",
    primaryClass = "nucl-th",
    doi = "10.1103/PhysRevC.78.025207",
    journal = "Phys. Rev. C",
    volume = "78",
    pages = "025207",
    year = "2008"
}

@article{ParticleDataGroup:2024cfk,
    author = "Navas, S. and others",
    collaboration = "Particle Data Group",
    title = "{Review of Particle Physics}",
    doi = "10.1103/PhysRevD.110.030001",
    journal = "Phys. Rev. D",
    volume = "110",
    number = "3",
    pages = "030001",
    year = "2024"
}

@article{Ireland:2019uwn,
    author = "Ireland, David G. and Pasyuk, Eugene and Strakovsky, Igor",
    title = "{Photoproduction Reactions and Non-Strange Baryon Spectroscopy}",
    eprint = "1906.04228",
    archivePrefix = "arXiv",
    primaryClass = "nucl-ex",
    reportNumber = "JLAB-PHY-19-2948",
    doi = "10.1016/j.ppnp.2019.103752",
    journal = "Prog. Part. Nucl. Phys.",
    volume = "111",
    pages = "103752",
    year = "2020"
}

@article{Isgur:1977ef,
    author = "Isgur, Nathan and Karl, Gabriel",
    title = "{Hyperfine Interactions in Negative Parity Baryons}",
    reportNumber = "Print-77-0822 (TORONTO)",
    doi = "10.1016/0370-2693(77)90074-0",
    journal = "Phys. Lett. B",
    volume = "72",
    pages = "109",
    year = "1977"
}

@article{Nefkens:1997cc,
    author = "Nefkens, B. M. K.",
    editor = "Drechsel, D. and Hohler, G. and Kluge, W. and Leutwyler, H. and Staudenmaier, H. M. and Nefkens, B. M. K.",
    title = "{Decay of heavy $\Delta^*$ resonances by $\eta$ emission}",
    journal = "PiN Newslett.",
    volume = "13",
    pages = "270--275",
    year = "1997"
}

@article{AbouYassine:2022hmt,
    author = "Abou Yassine, R. and others",
    title = "{First measurement of massive virtual photon emission from $N^*$ baryon resonances}",
    eprint = "2205.15914",
    archivePrefix = "arXiv",
    primaryClass = "nucl-ex",
    doi = "10.1016/j.physletb.2026.140338",
    journal = "Phys. Lett. B",
    volume = "875",
    pages = "140338",
    year = "2026"
}

@article{Blokhintseva:1981hn,
    author = "Blokhintseva, T. D. and Nemenov, L. L.",
    title = "{The investigation of the possibility of the independent determination of the nucleon and pion form-factors from the analysis of the differential cross-sections of the reactions $\pi^- p \rightarrow e^+ e^- n$ and $\pi^+ n \rightarrow e^+ e^- p$}",
    reportNumber = "JINR-P1-81-529",
    journal = "Sov. J. Nucl. Phys.",
    volume = "35",
    pages = "565",
    year = "1982"
}

@book{Cheng:1984vwu,
    author = "Cheng, Ta-Pei and Li, Ling-Fong",
    title = "{Gauge Theory of Elementary Particle Physics}",
    isbn = "978-0-19-851961-4",
    publisher = "Oxford University Press",
    address = "Oxford, UK",
    year = "1984"
}

@article{Jaffe:1976ig,
    author = "Jaffe, Robert L.",
    title = "{Multi-Quark Hadrons. 1. The Phenomenology of (2 Quark 2 anti-Quark) Mesons}",
    reportNumber = "SLAC-PUB-1772",
    doi = "10.1103/PhysRevD.15.267",
    journal = "Phys. Rev. D",
    volume = "15",
    pages = "267",
    year = "1977"
}

@inproceedings{Jaffe:1999ze,
    author = "Jaffe, R. L.",
    title = "{Color, spin, and flavor dependent forces in quantum chromodynamics}",
    booktitle = "{Gregory Breit Centennial Symposium}",
    eprint = "hep-ph/0001123",
    archivePrefix = "arXiv",
    reportNumber = "MIT-CTP-2938, MIT-CTP-{\#}-2938",
    doi = "10.1142/9789812811530_0011",
    month = "10",
    year = "1999"
}

@article{Pennington:2013gyq,
    author = "Pennington, M. R.",
    editor = "Fleming, Bonnie",
    title = "{Understanding the baryon and meson spectra}",
    eprint = "1402.5435",
    archivePrefix = "arXiv",
    primaryClass = "nucl-th",
    reportNumber = "JLAB-THY-12-1604",
    doi = "10.1063/1.4826708",
    journal = "AIP Conf. Proc.",
    volume = "1560",
    number = "1",
    pages = "11--20",
    year = "2013"
}

@article{deSwart:1963pdg,
    author = "de Swart, J. J.",
    title = "{The Octet model and its Clebsch-Gordan coefficients}",
    doi = "10.1103/RevModPhys.35.916",
    journal = "Rev. Mod. Phys.",
    volume = "35",
    pages = "916--939",
    year = "1963",
    note = "[Erratum: Rev. Mod. Phys. \textbf{37}, 326--326 (1965)]"
}

@article{Barnes:1996si,
    author = "Barnes, P. D. and others",
    title = "{Observables in high statistics measurements of the reaction $\bar{p} p \rightarrow \bar{\Lambda }\Lambda$}",
    reportNumber = "CERN-PPE-96-058, CERN-PPE-96-58",
    doi = "10.1103/PhysRevC.54.1877",
    journal = "Phys. Rev. C",
    volume = "54",
    pages = "1877--1886",
    year = "1996"
}

@article{Lee:1957qs,
    author = "Lee, T. D. and Yang, Chen-Ning",
    title = "{General Partial Wave Analysis of the Decay of a Hyperon of Spin 1/2}",
    doi = "10.1103/PhysRev.108.1645",
    journal = "Phys. Rev.",
    volume = "108",
    pages = "1645--1647",
    year = "1957"
}

@article{E756:2000rge,
    author = "Luk, K. B. and others",
    collaboration = "E756",
    title = "{Search for direct CP violation in nonleptonic decays of charged $\Xi$ and $\Lambda$ hyperons}",
    eprint = "hep-ex/0007030",
    archivePrefix = "arXiv",
    reportNumber = "LBNL-46257, LBL-46257, FERMILAB-PUB-00-410-A",
    doi = "10.1103/PhysRevLett.85.4860",
    journal = "Phys. Rev. Lett.",
    volume = "85",
    pages = "4860--4863",
    year = "2000"
}

@article{HyperCP:2004not,
    author = "Huang, M. and others",
    collaboration = "HyperCP",
    title = "{New measurement of $\Xi^- \rightarrow \Lambda \pi^-$ decay parameters}",
    reportNumber = "FERMILAB-PUB-04-347-E",
    doi = "10.1103/PhysRevLett.93.011802",
    journal = "Phys. Rev. Lett.",
    volume = "93",
    pages = "011802",
    year = "2004"
}

@article{PAX:2005leu,
    author = "Barone, Vincenzo and others",
    collaboration = "PAX",
    title = "{Antiproton-proton scattering experiments with polarization}",
    eprint = "hep-ex/0505054",
    archivePrefix = "arXiv",
    month = "5",
    year = "2005"
}

@article{Nikolaev:2007ys,
    author = "Nikolaev, Nikolai and Pavlov, Fyodor",
    editor = "Imai, Kenichi and Murakami, Tetsuya and Tanida, Kiyoshi and Saito, Naohito",
    title = "{Spin Filtering of Stored (Anti)Protons: From FILTEX to COSY to AD to FAIR}",
    eprint = "hep-ph/0701175",
    archivePrefix = "arXiv",
    reportNumber = "FZJ-IKP-TH-2007-5",
    doi = "10.1063/1.2750928",
    journal = "AIP Conf. Proc.",
    volume = "915",
    number = "1",
    pages = "932--935",
    year = "2007"
}

@article{Augustyniak:2012vu,
    author = "Augustyniak, W. and others",
    title = "{Polarization of a stored beam by spin-filtering}",
    doi = "10.1016/j.physletb.2012.10.030",
    journal = "Phys. Lett. B",
    volume = "718",
    pages = "64--69",
    year = "2012"
}

@article{Bargmann:1959gz,
    author = "Bargmann, V. and Michel, Louis and Telegdi, V. L.",
    editor = "Damour, Thibault and Todorov, Ivan and Zhilinskii, Boris",
    title = "{Precession of the polarization of particles moving in a homogeneous electromagnetic field}",
    doi = "10.1103/PhysRevLett.2.435",
    journal = "Phys. Rev. Lett.",
    volume = "2",
    pages = "435--436",
    year = "1959"
}

@article{Hasan:1992sm,
    author = "Hasan, A. and others",
    title = "{Differential cross-sections and analyzing powers for $\bar{p} p$ $\rightarrow$ $\pi^- \pi^+$ and $K^- K^+$ from 360 MeV$/c$ to 1550 MeV$/c$}",
    doi = "10.1016/0550-3213(92)90002-S",
    journal = "Nucl. Phys. B",
    volume = "378",
    pages = "3--51",
    year = "1992"
}

@article{El-Bennich:2003phi,
    author = "El-Bennich, Bruno and Kloet, W. M and Loiseau, B.",
    title = "{Annihilation range and final-state interaction in $\bar{p}p$ annihilation into $\pi^- \pi^+$}",
    eprint = "nucl-th/0301100",
    archivePrefix = "arXiv",
    reportNumber = "LPNHE-2003-01",
    doi = "10.1103/PhysRevC.68.014003",
    journal = "Phys. Rev. C",
    volume = "68",
    pages = "014003",
    year = "2003"
}

@article{JETSET:1998akg,
    author = "Evangelista, C. and others",
    collaboration = "JETSET",
    title = "{Study of the reaction $\bar{p} p \rightarrow \phi \phi$ from 1.1 GeV$/c$ to 2.0 GeV$/c$}",
    eprint = "hep-ex/9802016",
    archivePrefix = "arXiv",
    reportNumber = "CERN-EP-98-011, CERN-EP-98-11",
    doi = "10.1103/PhysRevD.57.5370",
    journal = "Phys. Rev. D",
    volume = "57",
    pages = "5370--5381",
    year = "1998"
}

@article{Ellis:1988jwa,
    author = "Ellis, John R. and Gabathuler, Erwin and Karliner, Marek",
    title = "{The OZI Rule Does Not Apply to Baryons}",
    reportNumber = "CERN-TH-5180-88",
    doi = "10.1016/0370-2693(89)91538-4",
    journal = "Phys. Lett. B",
    volume = "217",
    pages = "173--180",
    year = "1989"
}

@article{Ellis:1999er,
    author = "Ellis, John R. and Karliner, M. and Kharzeev, D. E. and Sapozhnikov, M. G.",
    title = "{Hadronic probes of the polarized intrinsic strangeness of the nucleon}",
    eprint = "hep-ph/9909235",
    archivePrefix = "arXiv",
    reportNumber = "CERN-TH-99-236, TAUP-2585-99, JINR-E2-99-249",
    doi = "10.1016/S0375-9474(00)00128-7",
    journal = "Nucl. Phys. A",
    volume = "673",
    pages = "256--278",
    year = "2000"
}

@article{Chen:2025ppt,
    author = "Chen, Xu-Rong and others",
    title = "{Huizhou Hadron Spectrometer: a proposed high-rate experimental setup at the high{\textendash}intensity heavy-ion accelerator facility}",
    eprint = "2511.22864",
    archivePrefix = "arXiv",
    primaryClass = "hep-ex",
    doi = "10.1007/s41365-026-01996-1",
    journal = "Nucl. Sci. Tech.",
    volume = "37",
    number = "8",
    pages = "156",
    year = "2026"
}

@article{KLF:2020gai,
    author = "Amaryan, Moskov and others",
    collaboration = "KLF",
    title = "{Strange Hadron Spectroscopy with Secondary $K_L$ Beam in Hall D}",
    eprint = "2008.08215",
    archivePrefix = "arXiv",
    primaryClass = "nucl-ex",
    month = "8",
    year = "2020"
}

@article{Pauli:2022ehd,
    author = "Pauli, Peter",
    collaboration = "GlueX",
    title = "{The strangeness program at GlueX}",
    eprint = "2209.00360",
    archivePrefix = "arXiv",
    primaryClass = "hep-ex",
    reportNumber = "JLAB-PHY-22-3712",
    doi = "10.1051/epjconf/202227102001",
    journal = "EPJ Web Conf.",
    volume = "271",
    pages = "02001",
    year = "2022"
}

@article{Gross:2022hyw, 
    author = "Gross, Franz and others", 
    title = "{50 Years of Quantum Chromodynamics}", 
    eprint = "2212.11107", 
    archivePrefix = "arXiv", 
    primaryClass = "hep-ph", 
    doi = "10.1140/epjc/s10052-023-11949-2", 
    journal = "Eur. Phys. J. C", 
    volume = "83", 
    pages = "1125", 
    year = "2023" 
}

@article{Burkert:2019kxy,
    author = "Burkert, Volker D.",
    editor = "Beck, R. and Thiel, A. and Thom, U. and Wunderlich, Y.",
    title = "{$N^*$ Experiments and what they tell us about Strong QCD Physics}",
    eprint = "1912.11400",
    archivePrefix = "arXiv",
    primaryClass = "nucl-ex",
    doi = "10.1051/epjconf/202024101004",
    journal = "EPJ Web Conf.",
    volume = "241",
    pages = "01004",
    year = "2020"
}

@article{Roper:2024ovj,
    author = "Roper, L. David and Strakovsky, Igor",
    title = "{Universal mass equation for equal-quantum excited-states sets I}",
    eprint = "2410.11196",
    archivePrefix = "arXiv",
    primaryClass = "hep-ph",
    doi = "10.1140/epja/s10050-025-01577-7",
    journal = "Eur. Phys. J. A",
    volume = "61",
    number = "5",
    pages = "102",
    year = "2025"
}

@article{Roper:2025sli,
    author = "Roper, L. David and Strakovsky, Igor",
    title = "{Universal mass equation for equal-quantum excited-states sets II}",
    eprint = "2506.06496",
    archivePrefix = "arXiv",
    primaryClass = "hep-ph",
    doi = "10.1140/epja/s10050-025-01696-1",
    journal = "Eur. Phys. J. A",
    volume = "61",
    number = "10",
    pages = "225",
    year = "2025"
}

@article{Roper:2026mqz,
    author = "Roper, L. David and Strakovsky, Igor",
    title = "{Universal mass equation for equal-quantum excited-states sets III}",
    eprint = "2611.22945",
    archivePrefix = "arXiv",
    primaryClass = "hep-ph",
    doi = "10.11648/j.ajmp.20261506.14",
    journal = "American Journal of Modern Physics",
    volume = "15",
    number = "6",
    pages = "217-224",
    year = "2026"
}

@article{Johnson:2024omq,
    author = "Johnson, Daniel and Polyakov, Ivan and Skwarnicki, Tomasz and Wang, Mengzhen",
    title = "{Exotic Hadrons at LHCb}",
    eprint = "2403.04051",
    archivePrefix = "arXiv",
    primaryClass = "hep-ex",
    doi = "10.1146/annurev-nucl-102422-040628",
    journal = "Ann. Rev. Nucl. Part. Sci.",
    volume = "74",
    number = "1",
    pages = "583--612",
    year = "2024"
}

@article{Belle-II:2018jsg,
    author = "Altmannshofer, W. and others",
    editor = "Kou, E. and Urquijo, P.",
    collaboration = "Belle-II",
    title = "{The Belle II Physics Book}",
    eprint = "1808.10567",
    archivePrefix = "arXiv",
    primaryClass = "hep-ex",
    reportNumber = "KEK Preprint 2018-27, BELLE2-PUB-PH-2018-001, FERMILAB-PUB-18-398-T, JLAB-THY-18-2780, INT-PUB-18-047, UWThPh 2018-26",
    doi = "10.1093/ptep/ptz106",
    journal = "PTEP",
    volume = "2019",
    number = "12",
    pages = "123C01",
    year = "2019",
    note = "[Erratum: PTEP \textbf{2020}, 029201 (2020)]"
}

@article{Berger:2001zn,
      author         = "Berger, Edgar R. and Diehl, M. and Pire, B.",
      title = "{Probing generalized parton distributions in $\pi N \rightarrow l^+ l^- N$}",
      journal        = "Phys. Lett.",
      volume         = "B523",
      year           = "2001",
      pages          = "265",
      doi = "10.1016/S0370-2693(01)01345-4"
}

@article{Kumano:2009he,
      author         = "Kumano, S. and Strikman, M. and Sudoh, K.",
      title = "{Novel two-to-three hard hadronic processes and possible studies of generalized parton distributions at hadron facilities}",
      journal        = "Phys. Rev.",
      volume         = "D80",
      year           = "2009",
      pages          = "074003",
      doi = "10.1103/PhysRevD.80.074003"
}

@article{Sawada:2016mao,
      author         = "Sawada, T. and others",
      title = "{Accessing proton generalized parton distributions and pion distribution amplitudes with the exclusive pion-induced Drell-Yan process at J-PARC}",
      journal        = "Phys. Rev.",
      volume         = "D93",
      year           = "2016",
      pages          = "114034",
      doi = "10.1103/PhysRevD.93.114034"
}

@article{Qiu:2024mny,
      author         = "Qiu, Jian-Wei and Yu, Zhite",
      title = "{Extracting transition generalized parton distributions from hard exclusive pion-nucleon scattering}",
      journal        = "Phys. Rev.",
      volume         = "D109",
      year           = "2024",
      pages          = "074023",
      doi = "10.1103/PhysRevD.109.074023"
}

@article{Qiu:2022pla,
      author         = "Qiu, Jian-Wei and Yu, Zhite",
      title = "{Single diffractive hard exclusive processes for the study of generalized parton distributions}",
      journal        = "Phys. Rev.",
      volume         = "D107",
      year           = "2023",
      pages          = "014007",
      doi = "10.1103/PhysRevD.107.014007"
}

@article{Qiu:2022bpq,
      author         = "Qiu, Jian-Wei and Yu, Zhite",
       title = "{Exclusive production of a pair of high transverse momentum photons in pion-nucleon collisions for extracting generalized parton distributions}",
      journal        = "JHEP",
      volume         = "08",
      year           = "2022",
      pages          = "103",
      doi = "10.1007/JHEP08(2022)103"
}

@article{Kroll:2019wug,
      author         = "Kroll, P.",
      title = "{Hard exclusive processes involving kaons}",
      journal        = "Eur. Phys. J.",
      volume         = "A55",
      year           = "2019",
      pages          = "76",
      doi = "10.1140/epja/i2019-12747-9"
}

@article{Jia:2026ufq,
      author         = "Jia, Yu and Pire, Bernard and Song, Qin-Tao and Tang, Guang and Wang, Zhe-Yu",
      title = "{Next-to-next-to-leading order QCD corrections to pion (kaon)-induced exclusive Drell-Yan process}",
      year           = "2026",
      note = "arXiv:2607.15214 [hep-ph]"
}

@article{Mueller:2012sma,
      author         = "Mueller, Dieter and Pire, B. and Szymanowski, L. and Wagner, J.",
      title = "{On timelike and spacelike hard exclusive reactions}",
      journal        = "Phys. Rev.",
      volume         = "D86",
      year           = "2012",
      pages          = "031502",
      doi = "10.1103/PhysRevD.86.031502"
}

@article{Diehl:2024bmd,
      author         = "Diehl, Stefan and others",
      title = "{Exploring baryon resonances with transition generalized parton distributions: status and perspectives}",
    eprint = "2405.15386",
    archivePrefix = "arXiv",
      journal        = "Eur. Phys. J.",
      volume         = "A61",
      year           = "2025",
      pages          = "131",
      doi = "10.1140/epja/s10050-025-01552-2"
}

@article{Kroll:2022roq,
      author         = "Kroll, Peter and Passek-Kumericki, Kornelija",
      title = "{Transition GPDs and exclusive electroproduction of $\pi^-\Delta(1232)$ final states}",
      journal        = "Phys. Rev.",
      volume         = "D107",
      year           = "2023",
      pages          = "054009",
      doi = "10.1103/PhysRevD.107.054009"
}

@unpublished{Sawada:2006LoI,
      author         = "Sawada, S. and Ahn, J.-K. and Bhang, H.-C. and Choi, Seonho",
      title          = "{Study of Parton Distribution Function of Mesons via Drell-Yan Process at J-PARC at High-p beamline}",
      year           = "2006",
      howpublished = "J-PARC PAC Letter of Intent, P12"
}

@article{Ji:1996ek,
      author         = "Ji, Xiang-Dong",
      title = "{Gauge-Invariant Decomposition of Nucleon Spin}",
      journal        = "Phys. Rev. Lett.",
      volume         = "78",
      year           = "1997",
      pages          = "610",
      doi = "10.1103/PhysRevLett.78.610"
}

@article{Radyushkin:1996nd,
      author         = "Radyushkin, A. V.",
      title = "{Scaling limit of deeply virtual Compton scattering}",
      journal        = "Phys. Lett.",
      volume         = "B380",
      year           = "1996",
      pages          = "417",
      doi = "10.1016/0370-2693(96)00528-X"
}

@article{Diehl:2003ny,
      author         = "Diehl, M.",
      title = "{Generalized parton distributions}",
      journal        = "Phys. Rept.",
      volume         = "388",
      year           = "2003",
      pages          = "41",
      doi = "10.1016/j.physrep.2003.08.002"
}

@article{Lu:2026cfr,
    author = {L{\"u}, Qi-Fang and Chen, Xurong and Dong, Yu-Bing and Strakovsky, Igor I. and Wang, Xiao-Yun and Xie, Ju-Jun},
    title = "{Exploring interference between $P_{c \bar c}$ resonances and background in the pion-induced reaction}",
    eprint = "2609.23300",
    archivePrefix = "arXiv",
    primaryClass = "hep-ph",
    month = "9",
    year = "2026"
}

@article{CHANG2024138820,
    title = {{Constraining kaon PDFs from Drell-Yan and $J/\psi$ production}},
    journal = {Phys. Lett. B},
    volume = {855},
    pages = {138820},
    year = {2024},
    doi = {https://doi.org/10.1016/j.physletb.2024.138820},
    url = {https://www.sciencedirect.com/science/article/pii/S0370269324003782},
    author = {Wen-Chen Chang and Jen-Chieh Peng and Stephane Platchkov and Takahiro Sawada}
}

@article{Badier1983,
    title = {{Experimental $J/\psi$ hadronic production from 150 GeV/c to 280 GeV/c}},
    journal = {Z. Phys. C},
    volume = {20},
    pages = {101},
    year = {1983},
    doi = {https://doi.org/10.1007/BF01573213},
    author = {J. Badier and others}
}

@article{CORDEN1980411,
    title = {{Experimental results on $J/ψ$ production by $π^\pm$, $K^\pm$, $p$ and $\bar{p}$ beams at 39.5 GeV}},
    journal = {Phys. Lett. B},
    volume = {96},
    number = {3},
    pages = {411--416},
    year = {1980},
    issn = {0370-2693},
    doi = {https://doi.org/10.1016/0370-2693(80)90799-6},
    url = {https://www.sciencedirect.com/science/article/pii/0370269380907996},
    author = {M.J. Corden and J.D. Dowell and J. Garvey and R.J. Homer and M. Jobes and I.R. Kenyon and T. McMahon and R.C. Owen and K.C.T.O. Sumorok and R.J. Vallance and P.M. Watkins and J.A. Wilson and P. Sonderegger and B. Chaurand and A. Romana and R. Salmeron}
}

@article{Semenov-Tian-Shansky:2023bsy,
    author = "Semenov-Tian-Shansky, Kirill M. and Vanderhaeghen, Marc",
    title = "{Deeply virtual Compton process $e^- N \rightarrow e^-\gamma \pi N$ to study nucleon to resonance transitions}",
    doi = "10.1103/PhysRevD.108.034021",
    journal = "Phys. Rev. D",
    volume = "108",
    number = "3",
    pages = "034021",
    year = "2023"
}

@article{CLAS:2023akb,
    author = "Diehl, S. and others",
    collaboration = "CLAS",
    title = "{First Measurement of Hard Exclusive $\pi^-\Delta^{++}$ Electroproduction Beam-Spin Asymmetries off the Proton}",
    reportNumber = "JLAB-PHY-23-3777",
    doi = "10.1103/PhysRevLett.131.021901",
    journal = "Phys. Rev. Lett.",
    volume = "131",
    number = "2",
    pages = "021901",
    year = "2023"
}

@article{brod:2001,
author = {S.J. Brodsky and E. Chudakov and P. Hoyer and J.M. Laget},
title = "Photoproduction of charm near threshold",
journal = {Phys. Lett. B},
volume = {498},
number = {1},
pages = {23-28},
year = {2001},
doi = {https://doi.org/10.1016/S0370-2693(00)01373-3}
}

@article{Gorist:2013,
  author = {Goritschnig, Alexander T. and Pire, Bernard and Schweiger, Wolfgang},
  title = "{Double handbag description of proton-antiproton annihilation into a heavy meson pair}",
  journal = {Phys. Rev. D},
  volume = {87},
  issue = {1},
  pages = {014017},
  numpages = {14},
  year = {2013},
  doi = {10.1103/PhysRevD.87.014017}
}

@article{Haiden;2014,
  author = {Haidenbauer, J. and Krein, G.},
  title = "{Production of charmed pseudoscalar mesons in antiproton-proton annihilation}",
  journal = {Phys. Rev. D},
  volume = {89},
  issue = {11},
  pages = {114003},
  numpages = {15},
  year = {2014},
  doi = {10.1103/PhysRevD.89.114003}
}

@article{Donnachie:1992ny,
    author = "Donnachie, A. and Landshoff, P. V.",
    title = "{Total cross-sections}",
    eprint = "hep-ph/9209205",
    archivePrefix = "arXiv",
    reportNumber = "CERN-TH-6635-92",
    doi = "10.1016/0370-2693(92)90832-O",
    journal = "Phys. Lett. B",
    volume = "296",
    pages = "227--232",
    year = "1992"
}

@article{Yu:2019ciz,
    author = "Yu, Byung-Geel and Kong, Kook-Jin",
    title = "{New combined analysis of elastic and charge exchange $K N(\bar{K}N)$ scattering in the Regge realm}",
    eprint = "1905.07106",
    archivePrefix = "arXiv",
    primaryClass = "hep-ph",
    doi = "10.1103/PhysRevC.100.065206",
    journal = "Phys. Rev. C",
    volume = "100",
    number = "6",
    pages = "065206",
    year = "2019"
}

@article{SACLAY-SERPUKHOV-DUBNA-MOSCOW:1976rmq,
    author = "Gaidot, A. and others",
    collaboration = "Saclay-Serpukhov-Dubna-Moscow",
    title = "{Polarization Measurements in $\pi^+ p, K^+ p$ and $p p$ Elastic Scattering at 45 GeV$/c$ and Comparison with Regge Phenomenology}",
    doi = "10.1016/0370-2693(76)90574-8",
    journal = "Phys. Lett. B",
    volume = "61",
    pages = "103--106",
    year = "1976"
}

@article{Meyer:2004jc,
    author = "Meyer, Harvey B. and Teper, Michael J.",
    title = "{Glueball Regge trajectories and the pomeron: A Lattice study}",
    eprint = "hep-ph/0409183",
    archivePrefix = "arXiv",
    doi = "10.1016/j.physletb.2004.11.036",
    journal = "Phys. Lett. B",
    volume = "605",
    pages = "344--354",
    year = "2005"
}

@misc{E97,
  author      = {Naruki, M. and others},
  title       = {{Cascade baryon spectroscopy at J-PARC high-momentum beamline}},
  howpublished = {J-PARC Proposal E97},
  year        = {2014}
}

@misc{P85,
  author      = {Shirotori, K. and others},
  title       = {{Spectroscopy of Omega Baryons}},
  howpublished = {J-PARC Proposal P85},
  year        = {2021}
}

@article{HEFexWP,
  author        = {Aoki, K. and others},
  title         = {{Extension of the J-PARC Hadron Experimental Facility: Third White Paper}},
  eprint        = {2110.04462},
  archivePrefix = {arXiv},
  primaryClass  = {nucl-ex},
  year          = {2021}
}

@article{arifi,
  author  = {Arifi, A. J. and others},
  title = "{Relativistic corrections to decays of heavy baryons in the quark model}",
  journal = {Phys. Rev. D},
  volume  = {103},
  pages   = {094003},
  year    = {2021},
  doi     = {10.1103/PhysRevD.103.094003}
}

@article{LQCDMorita,
  author  = {Morita, K. and Gongyo, S. and Hatsuda, T. and Hyodo, T. and Kamiya, Y. and Ohnishi, A.},
  title   = {{Probing $\Omega N$ interaction in relativistic heavy-ion collisions}},
  journal = {Phys. Rev. C},
  volume  = {101},
  pages   = {015201},
  year    = {2020},
  doi     = {10.1103/PhysRevC.101.015201}
}

@article{OmegaN_HI,
  author        = {Acharya, S. and others},
  collaboration = {ALICE},
  title         = {{Unveiling the strong interaction between hadrons at the sub-femtometre scale}},
  journal       = {Nature},
  volume        = {588},
  pages         = {232--238},
  year          = {2020},
  doi           = {10.1038/s41586-020-3001-6}
}

@article{MARQ,
  author  = {Shirotori, K. and others},
  title   = {{High-momentum beam line and MARQ spectrometer for charmed baryon spectroscopy at J-PARC}},
  journal = {PoS},
  volume  = {Hadron2013},
  pages   = {130},
  year    = {2013}
}

@misc{LHCbMag,
  author      = {{LHCb Collaboration}},
  title       = {{LHCb Magnet: Technical Design Report}},
  note = {CERN},
  howpublished      = {CERN-LHCC-2000-007},
  year        = {2000}
}

@article{EIC,
  author        = {Abdul Khalek, R. and others},
  title         = {{Science Requirements and Detector Concepts for the Electron-Ion Collider: EIC Yellow Report}},
  journal       = {Nucl. Phys. A},
  volume        = {1026},
  pages         = {122447},
  year          = {2022},
  eprint        = {2103.05419},
  archivePrefix = {arXiv},
  primaryClass  = {hep-ph},
  doi           = {10.1016/j.nuclphysa.2022.122447}
}

@article{AC-LGAD,
  author  = {Giacomini, G. and Chen, W. and D'Amen, G. and Tricoli, A.},
  title   = {{AC-coupled Low Gain Avalanche Detectors (AC-LGAD)}},
  journal = {Nucl. Instrum. Meth. A},
  volume  = {936},
  pages   = {695--697},
  year    = {2019},
  doi     = {10.1016/j.nima.2018.09.062}
}

@article{MAPS,
  author  = {Aglieri Rinella, G.},
  title   = {{The ALPIDE pixel sensor chip for the ALICE Inner Tracking System upgrade}},
  journal = {Nucl. Instrum. Meth. A},
  volume  = {845},
  pages   = {583--587},
  year    = {2017},
  doi     = {10.1016/j.nima.2016.05.016}
}

@article{Micromegas,
  author  = {Giomataris, Y. and Rebourgeard, P. and Robert, J. P. and Charpak, G.},
  title   = {{MICROMEGAS: a high-granularity position-sensitive gaseous detector for high track multiplicities}},
  journal = {Nucl. Instrum. Meth. A},
  volume  = {376},
  pages   = {29--35},
  year    = {1996},
  doi     = {10.1016/0168-9002(96)00175-1}
}

@article{MARQ-TOF,
  author  = {Ishikawa, T. and others},
  title   = {{A high-resolution time-of-flight system for hadron spectroscopy at J-PARC}},
  journal = {Nucl. Instrum. Meth. A},
  volume  = {1039},
  pages   = {167164},
  year    = {2022},
  doi     = {10.1016/j.nima.2022.167164}
}

@article{MRPC,
  author  = {Tomida, N. and others},
  title   = {{Performance of a Multi-gap Resistive Plate Chamber for high-momentum particle identification}},
  journal = {Nucl. Instrum. Meth. A},
  volume  = {1077},
  pages   = {170517},
  year    = {2025},
  doi     = {10.1016/j.nima.2025.170517}
}

@article{MARQ-RICH,
  author  = {Co, D. A. and others},
  title   = {{Development and test of a prototype Ring Imaging Cherenkov detector}},
  journal = {Nucl. Instrum. Meth. A},
  volume  = {1087},
  pages   = {171395},
  year    = {2026},
  doi     = {10.1016/j.nima.2026.171395}
}

@article{BIC,
  author  = {Contalbrigo, M. and others},
  title   = {{The Barrel DIRC / Imaging Cherenkov Detector for the ePIC Experiment at the EIC}},
  journal = {JINST},
  volume  = {18},
  pages   = {C03012},
  year    = {2023},
  doi     = {10.1088/1748-0221/18/03/C03012}
}

@article{PDG,
  author        = {Navas, S. and others},
  collaboration = {Particle Data Group},
  title         = {{Review of Particle Physics}},
  journal       = {Phys. Rev. D},
  volume        = {110},
  pages         = {030001},
  year          = {2024},
  doi           = {10.1103/PhysRevD.110.030001}
}

@article{T103,
  author  = {Shirotori, K. and others},
  title   = {{Evaluation of a streaming-readout data acquisition system for charmed baryon spectroscopy at J-PARC}},
  journal = {Prog. Theor. Exp. Phys.},
  volume  = {2026},
  pages   = {083H01},
  year    = {2026},
  doi     = {10.1093/ptep/ptae083}
}

@article{T106,
  author        = {Shirotori, K. and others},
  title         = {{Performance evaluation of a beam Cherenkov counter for high-momentum kaon beams at J-PARC}},
  journal       = {Prog. Theor. Exp. Phys.},
  note          = {in press},
  year          = {2026},
  archivePrefix = {arXiv},
  primaryClass  = {nucl-ex}
}

@article{PANDA:PPR,
  author        = {Erni, W. and others},
  collaboration = {PANDA},
  title         = {{Physics Performance Report for PANDA: Strong Interaction Studies with Antiprotons}},
  eprint        = {0903.3905},
  archivePrefix = {arXiv},
  primaryClass  = {hep-ex},
  year          = {2009}
}

@article{PANDA:PhaseOne,
  author        = {Barucca, G. and others},
  collaboration = {PANDA},
  title         = {{PANDA Phase One}},
  journal       = {Eur. Phys. J. A},
  volume        = {57},
  pages         = {184},
  year          = {2021},
  doi           = {10.1140/epja/s10050-021-00475-y},
  eprint        = {2101.11877},
  archivePrefix = {arXiv}
}

@article{Gerbershagen:2023M2RF,
  author        = {Gerbershagen, A. and others},
  title         = {{Design of beam optics for RF-separated kaon and antiproton beams in the M2 beam line of the CERN North Area}},
  journal       = {Nucl. Instrum. Meth. A},
  volume        = {1048},
  pages         = {168004},
  year          = {2023},
  doi           = {10.1016/j.nima.2022.168004}
}

@article{Klempt:2002ap,
  author        = {Klempt, E. and Bradamante, F. and Martin, A. and Richard, J.-M.},
  title         = {{Antinucleon--nucleon interaction at low energy: scattering and protonium}},
  journal       = {Phys. Rept.},
  volume        = {368},
  pages         = {119--316},
  year          = {2002},
  doi           = {10.1016/S0370-1573(02)00144-8}
}

@article{Musgrave:1965,
  author        = {Musgrave, B. and others},
  title         = {{Antiproton-proton interactions at 3 GeV/c}},
  journal       = {Nuovo Cim.},
  volume        = {35},
  pages         = {735},
  year          = {1965}
}

@article{Kaidalov:1994,
  author        = {Kaidalov, A. B. and Volkovitsky, P. E.},
  title         = {{Binary reactions in $\bar{p}p$ collisions at intermediate energies}},
  journal       = {Z. Phys. C},
  volume        = {63},
  pages         = {517--524},
  year          = {1994},
  doi           = {10.1007/BF01580332}
}

@article{Haidenbauer:2014DD,
  author        = {Haidenbauer, J. and Krein, G.},
  title         = {{Production of charmed pseudoscalar mesons in antiproton-proton annihilation}},
  journal       = {Phys. Rev. D},
  volume        = {89},
  pages         = {114003},
  year          = {2014},
  eprint        = {1404.4174},
  archivePrefix = {arXiv}
}

@article{ALICE:2020dbar,
  author        = {Acharya, S. and others},
  collaboration = {ALICE},
  title         = {{Measurement of the low-energy antideuteron inelastic cross section}},
  journal       = {Phys. Rev. Lett.},
  volume        = {125},
  pages         = {162001},
  year          = {2020},
  doi           = {10.1103/PhysRevLett.125.162001},
  eprint        = {2005.11122},
  archivePrefix = {arXiv}
}

@article{Binon:1970,
  author        = {Binon, F. and others},
  title         = {{Absorption cross-sections of 25 GeV/c antideuterons in Li, C, Al, Cu and Pb}},
  journal       = {Phys. Lett. B},
  volume        = {31},
  pages         = {230},
  year          = {1970}
}

@article{Denisov:1971,
  author        = {Denisov, S. P. and others},
  title         = {{Measurements of antideuteron absorption and stripping cross sections at the momentum 13.3 GeV/c}},
  journal       = {Nucl. Phys. B},
  volume        = {31},
  pages         = {253},
  year          = {1971}
}

@article{Amsler:1995glueball,
  author        = {Amsler, C. and Close, F. E.},
  title         = {{Evidence for a scalar glueball}},
  journal       = {Phys. Lett. B},
  volume        = {353},
  pages         = {385},
  year          = {1995}
}

@article{Amsler:1998RMP,
  author        = {Amsler, C.},
  title         = {{Proton-antiproton annihilation and meson spectroscopy with the Crystal Barrel}},
  journal       = {Rev. Mod. Phys.},
  volume        = {70},
  pages         = {1293},
  year          = {1998}
}

@article{Morningstar:1999rf,
  author        = {Morningstar, C. J. and Peardon, M. J.},
  title         = {{The glueball spectrum from an anisotropic lattice study}},
  journal       = {Phys. Rev. D},
  volume        = {60},
  pages         = {034509},
  year          = {1999},
  eprint        = {hep-lat/9901004},
  archivePrefix = {arXiv}
}

@article{Brambilla:2019esw,
  author        = {Brambilla, N. and Eidelman, S. and Hanhart, C. and Nefediev, A. and Shen, C.-P. and Thomas, C. E. and Vairo, A. and Yuan, C.-Z.},
  title         = {{The $XYZ$ states: experimental and theoretical status and perspectives}},
  journal       = {Phys. Rept.},
  volume        = {873},
  pages         = {1--154},
  year          = {2020},
  eprint        = {1907.07583},
  archivePrefix = {arXiv}
}

@article{Liu:2012ze,
  author        = {Liu, L. and others},
  collaboration = {Hadron Spectrum},
  title         = {{Excited and exotic charmonium spectroscopy from lattice QCD}},
  journal       = {JHEP},
  volume        = {07},
  pages         = {126},
  year          = {2012},
  eprint        = {1204.5425},
  archivePrefix = {arXiv}
}

@article{Hayano:2008vn,
  author        = {Hayano, R. S. and Hatsuda, T.},
  title         = {{Hadron properties in the nuclear medium}},
  journal       = {Rev. Mod. Phys.},
  volume        = {82},
  pages         = {2949},
  year          = {2010}
}

@article{Hosaka:2016ypm,
  author        = {Hosaka, A. and Hyodo, T. and Sudoh, K. and Yamaguchi, Y. and Yasui, S.},
  title         = {{Heavy hadrons in nuclear matter}},
  journal       = {Prog. Part. Nucl. Phys.},
  volume        = {96},
  pages         = {88--153},
  year          = {2017}
}

@article{Pochodzalla:2008ju,
  author        = {Pochodzalla, J.},
  title         = {{Exploring the potential of antihyperons in nuclei with antiprotons}},
  journal       = {Phys. Lett. B},
  volume        = {669},
  pages         = {306},
  year          = {2008}
}

@article{vonDoetinchem:2020vbj,
  author        = {von Doetinchem, P. and others},
  title         = {{Cosmic-ray antinuclei as messengers of new physics: status and outlook for the new decade}},
  journal       = {JCAP},
  volume        = {08},
  pages         = {035},
  year          = {2020}
}

@article{Aramaki:2015laa,
  author        = {Aramaki, T. and others},
  title         = {{Antideuteron sensitivity for the GAPS experiment}},
  journal       = {Astropart. Phys.},
  volume        = {74},
  pages         = {6--13},
  year          = {2016}
}

@article{Bai:2003,
  author  = {J. Z. Bai and others},
  title   = {Observation of a Near-Threshold Enhancement in the
             $p\bar p$ Mass Spectrum from Radiative
             $J/\psi\to\gamma p\bar p$ Decays},
  journal = {Phys. Rev. Lett.},
  volume  = {91},
  pages   = {022001},
  year    = {2003},
  doi     = {10.1103/PhysRevLett.91.022001}
}

@article{BESIII:2024X1880,
  author  = {M. Ablikim and others},
  title   = {Observation of the Anomalous Shape of $X(1840)$ in
             $J/\psi\to\gamma 3(\pi^+\pi^-)$ Indicating a Second
             Resonance Near $p\bar p$ Threshold},
  journal = {Phys. Rev. Lett.},
  volume  = {132},
  pages   = {151901},
  year    = {2024},
  doi     = {10.1103/PhysRevLett.132.151901},
  eprint  = {2310.17937},
  archivePrefix = {arXiv},
  primaryClass  = {hep-ex}
}

@article{BES:2004pLambda,
  author  = {M. Ablikim and others},
  title   = {Observation of a Threshold Enhancement in the
             $p\bar\Lambda$ Invariant-Mass Spectrum},
  journal = {Phys. Rev. Lett.},
  volume  = {93},
  pages   = {112002},
  year    = {2004},
  doi     = {10.1103/PhysRevLett.93.112002}
}

@article{Sibirtsev:2005,
  author  = {A. Sibirtsev and J. Haidenbauer and S. Krewald
             and Ulf-G. Mei{\ss}ner and A. W. Thomas},
  title   = {Near Threshold Enhancement of the $p\bar p$
             Mass Spectrum in $J/\psi$ Decay},
  journal = {Phys. Rev. D},
  volume  = {71},
  pages   = {054010},
  year    = {2005},
  doi     = {10.1103/PhysRevD.71.054010}
}

@article{Hyodo:2008,
  author  = {Tetsuo Hyodo and Wolfram Weise},
  title   = {Effective $\bar K N$ Interaction Based on Chiral
             $SU(3)$ Dynamics},
  journal = {Phys. Rev. C},
  volume  = {77},
  pages   = {035204},
  year    = {2008},
  doi     = {10.1103/PhysRevC.77.035204}
}

@article{Kobayakawa:2026,
  author  = {R. Kobayakawa and others},
  title   = {Evidence for a $\bar KNN$ Quasi-Bound State in the
             $\gamma d\to K^0\Lambda p$ Reaction},
  journal = {Phys. Lett. B},
  volume  = {880},
  pages   = {140719},
  year    = {2026},
  doi     = {10.1016/j.physletb.2026.140719},
  eprint  = {2606.16258},
  archivePrefix = {arXiv},
  primaryClass  = {nucl-ex}
}

@article{Jido:2008,
  author  = {Daisuke Jido and Yoshiko Kanada-En'yo},
  title   = {$K\bar K N$ Molecule State with $I=1/2$ and
             $J^P=1/2^+$ Studied with a Three-Body Calculation},
  journal = {Phys. Rev. C},
  volume  = {78},
  pages   = {035203},
  year    = {2008},
  doi     = {10.1103/PhysRevC.78.035203},
  eprint  = {0806.3601},
  archivePrefix = {arXiv},
  primaryClass  = {nucl-th}
}

@misc{K10Workshop2026,
  title        = {{Workshop on New Frontiers in Hadron Physics at J-PARC $\pi20$ and K10}},
  howpublished = {\url{https://indico.rcnp.osaka-u.ac.jp/event/2904/}},
  note         = {RCNP, August 5--6, 2026},
  year         = {2026}
}

@article{Messchendorp:2025men,
    author = "Messchendorp, J. G. and others",
    title = "{Hadron Physics Opportunities at FAIR}",
    eprint = "2512.15986",
    archivePrefix = "arXiv",
    primaryClass = "hep-ex",
    month = "12",
    year = "2025"
}

@article{HADES:2026uwd,
    author = "Yassine, R. Abou and others",
    collaboration = "HADES",
    title = "{$\pi$-QCD; Proposal for Experiments at the GSI Pion Beam Facility}",
    eprint = "2609.37548",
    archivePrefix = "arXiv",
    primaryClass = "nucl-ex",
    month = "9",
    year = "2026"
}

@article{CLAS:2021lky,
    author = "Chatagnon, P. and others",
    collaboration = "CLAS",
    title = "{First Measurement of Timelike Compton Scattering}",
    eprint = "2108.11746",
    archivePrefix = "arXiv",
    primaryClass = "hep-ex",
    reportNumber = "JLAB-PHY-21-3488",
    doi = "10.1103/PhysRevLett.127.262501",
    journal = "Phys. Rev. Lett.",
    volume = "127",
    number = "26",
    pages = "262501",
    year = "2021"
}

@article{Tomida:2025Y7,
  author = "Tomida, Natsuki",
  title = "{GPDs measurement using proton beam}",
  doi = "10.22323/1.500.0244",
  journal = "PoS",
  year = 2025,
  volume = "HADRON2025",
  pages = "244"
}

@article{Tomida:2024EPJ,
	author = "Tomida, Natsuki",
	title = {{Study of nucleon structure using hadron beam at J-PARC}},
	DOI= "10.1051/epjconf/202430303005",
	url= "https://doi.org/10.1051/epjconf/202430303005",
	journal = {EPJ Web Conf.},
	year = 2024,
	volume = 303,
	pages = "03005",
}

@article{Ahn:2023hiu,
    author = "Ahn, Jung Keun and Kim, Shin Hyung",
    title = "{Search for $\Theta ^+$ in $K^+d\rightarrow K^0pp$ reaction at J-PARC}",
    doi = "10.1007/s40042-023-00709-w",
    journal = "J. Korean Phys. Soc.",
    volume = "82",
    number = "6",
    pages = "579--585",
    year = "2023"
}

@article{Amaryan:2024koq,
    author = "Amaryan, Moskov J. and Hirama, Shu and Jido, Daisuke and Strakovsky, Igor I.",
    collaboration = "KLF",
    title = "{Search for $\Theta^+$ in $K_L p \rightarrow K^+ n$ reaction in KLF at JLab}",
    eprint = "2401.05887",
    archivePrefix = "arXiv",
    primaryClass = "hep-ex",
    doi = "10.1142/S0217732324500639",
    journal = "Mod. Phys. Lett. A",
    volume = "39",
    number = "14",
    pages = "2450063",
    year = "2024"
}

@article{Iizawa:2023xsi,
    author = {Iizawa, Yutaro and Jido, Daisuke and H{\"u}bsch, Stephan},
    title = "{K+N Elastic Scatterings for Estimation of the In-Medium Quark Condensate with Strange Quarks}",
    eprint = "2308.09397",
    archivePrefix = "arXiv",
    primaryClass = "hep-ph",
    doi = "10.1093/ptep/ptae050",
    journal = "PTEP",
    volume = "2024",
    number = "5",
    pages = "053D01",
    year = "2024"
}

@article{RQCD:2019osh,
    author = {Bali, Gunnar S. and Braun, Vladimir M. and B{\"u}rger, Simon and G{\"o}ckeler, Meinulf and Gruber, Michael and Hutzler, Fabian and Korcyl, Piotr and Sch{\"a}fer, Andreas and Sternbeck, Andr{\'e} and Wein, Philipp},
    collaboration = "RQCD",
    title = "{Light-cone distribution amplitudes of pseudoscalar mesons from lattice QCD}",
    doi = "10.1007/JHEP08(2019)065",
    journal = "JHEP",
    volume = "08",
    pages = "065",
    year = "2019",
    note = "[Addendum: JHEP \bf{11}, 037 (2020)]"
}

@article{Goloskokov:2011rd,
    author = "Goloskokov, S. V. and Kroll, P.",
    title = "{Transversity in hard exclusive electroproduction of pseudoscalar mesons}",
    reportNumber = "WU-B-11-06, WU B 11-06",
    doi = "10.1140/epja/i2011-11112-6",
    journal = "Eur. Phys. J. A",
    volume = "47",
    pages = "112",
    year = "2011"
}

@article{Goloskokov:2009ia,
    author = "Goloskokov, S. V. and Kroll, P.",
    title = "{An Attempt to understand exclusive $\pi^+$ electroproduction}",
    reportNumber = "WU-B-09-06, WU B 09-06",
    doi = "10.1140/epjc/s10052-009-1178-9",
    journal = "Eur. Phys. J. C",
    volume = "65",
    pages = "137--151",
    year = "2010"
}

@article{Muller:1994ses,
    author = {M{\"u}ller, Dieter and Robaschik, D. and Geyer, B. and Dittes, F. -M. and Ho{\v{r}}ej{\v{s}}i, J.},
    title = "{Wave functions, evolution equations and evolution kernels from light ray operators of QCD}",
    eprint = "hep-ph/9812448",
    archivePrefix = "arXiv",
    reportNumber = "NTZ-6-91, NTZ-91-6",
    doi = "10.1002/prop.2190420202",
    journal = "Fortsch. Phys.",
    volume = "42",
    pages = "101--141",
    year = "1994"
}

@article{Diehl:2023nmm,
    author = "Diehl, Stefan",
    title = "{Experimental exploration of the 3D nucleon structure}",
    doi = "10.1016/j.ppnp.2023.104069",
    journal = "Prog. Part. Nucl. Phys.",
    volume = "133",
    pages = "104069",
    year = "2023"
}

@article{STAR:2018uho,
    author = "Adam, Jaroslav and others",
    collaboration = "STAR",
    title = "{The Proton-$\Omega$ correlation function in Au+Au collisions at $\sqrt{s_{NN}}$=200 GeV}",
    eprint = "1808.02511",
    archivePrefix = "arXiv",
    primaryClass = "hep-ex",
    doi = "10.1016/j.physletb.2019.01.055",
    journal = "Phys. Lett. B",
    volume = "790",
    pages = "490--497",
    year = "2019"
}

@article{HALQCD:2018qyu,
    author = "Iritani, Takumi and others",
    collaboration = "HAL QCD",
    title = "{$N\Omega$ dibaryon from lattice QCD near the physical point}",
    eprint = "1810.03416",
    archivePrefix = "arXiv",
    primaryClass = "hep-lat",
    reportNumber = "YITP-18-121, RIKEN-QHP-383, RIKEN-iTHEMS-Report-18",
    doi = "10.1016/j.physletb.2019.03.050",
    journal = "Phys. Lett. B",
    volume = "792",
    pages = "284--289",
    year = "2019"
}

@article{Zhang:2026aly,
    author = "Zhang, Liang and Lyu, Yan and Aoki, Sinya and Doi, Takumi and Hatsuda, Tetsuo and Zhang, Song and Ma, Yu-Gang",
    title = "{$N\Omega$ Dibaryon near Unitarity from Physical-Point Lattice QCD}",
    eprint = "2611.16989",
    archivePrefix = "arXiv",
    primaryClass = "hep-lat",
    reportNumber = "RIKEN-iTHEMS-Report-26, FQSP-2026-3, YITP-26-155",
    month = "11",
    year = "2026"
}
